\documentclass[twocolumn,aps,pre,reprint,superscriptaddress,longbibliography]{revtex4-2}

\usepackage[T1]{fontenc}
\usepackage{amsmath,amssymb,bm}
\usepackage{graphicx}

\newcommand{\bibnotetext}[1]{\setbox0=\hbox{\footnote{#1}}}
\usepackage{tikz}
\usepackage{booktabs}
\usepackage{xcolor}
\usepackage[colorlinks=true,linkcolor=blue,citecolor=blue,urlcolor=blue,bookmarksnumbered=true,pdfpagemode=UseNone,pdfstartview=FitH]{hyperref}
\allowdisplaybreaks

\makeatletter
\def\paragraph{%
  \@startsection{paragraph}{4}{\z@}{1.6ex \@plus.5ex \@minus.2ex}{-1em}%
    {\normalfont\normalsize\itshape}%
}%
\makeatother

\definecolor{cNL}{RGB}{0,90,200}
\definecolor{cSP}{RGB}{220,120,0}
\definecolor{cAT}{RGB}{200,0,40}
\definecolor{cBD}{RGB}{0,120,60}
\definecolor{cCO}{RGB}{60,200,90}

\newcommand{\Kt}{\tilde K}
\newcommand{\Kz}{\tilde K_0}
\newcommand{\Jt}{\tilde J}
\newcommand{\Jz}{\tilde J_0}
\newcommand{\av}[1]{\left[#1\right]_{\rm av}}
\newcommand{\avb}[1]{\left[#1\right]}
\newcommand{\Tr}{\mathrm{Tr}}
\newcommand{\dd}{d}
\newcommand{\Zone}{Z_1}
\newcommand{\ee}[1]{\mathsf s(#1)}

\newcommand{\columnendhere}{\par\vfil\penalty9000\vfilneg}
\newcommand{\belowtable}[1]{\par\nobreak\nointerlineskip\vbox to #1{}}

\begin{document}

\title{Reentrance and temperature chaos in the infinite-range Potts gauge glass}

\author{Hidetoshi Nishimori}
\affiliation{Institute of Integrated Research, Institute of Science Tokyo, Nagatsuta-cho, Midori-ku, Yokohama 226-8501, Japan}
\affiliation{Graduate School of Information Sciences, Tohoku University, Sendai 980-8579, Japan}

\date{December 29, 2026}

\begin{abstract}
Reentrant transitions and temperature chaos are two unusual properties of spin glasses, and a general logical relation between them has recently been proposed [\href{https://doi.org/10.1103/qp1w-qcbs}{Phys.\ Rev.\ E \textbf{112}, 044140 (2025)}]. We provide an explicit example of this relation in the infinite-range $q$-state Potts gauge glass with Gaussian disorder under a ferromagnetic bias. Using one-step replica symmetry breaking, we show that for $q>4$ the triple point, where the paramagnetic, ferromagnetic, and spin glass phases meet, lies on the Nishimori line, unlike in the replica-symmetric approximation. The ferromagnetic--spin glass boundary has a tangent parallel to the temperature axis at the triple point, and its curvature is proportional to the difference between the specific heats of the spin glass and ferromagnetic phases. For integer $q>4$, we prove that this difference is positive under a nondegeneracy condition, so that the boundary is reentrant. Numerical evaluation confirms this result and gives the same sign for noninteger $q$. If the replica solutions represent the equilibrium phases, as is usually assumed, the logical relation implies that the overlap of spin configurations vanishes for at least one pair of distinct temperatures in the spin glass phase. Since it would be unusual for this to occur only for isolated pairs, the results strongly suggest the existence of temperature chaos, which is also supported by an independent two-temperature replica calculation. These properties parallel those of the $p$-spin Ising spin glass [\href{https://doi.org/10.1103/1xrx-rsxn}{Phys.\ Rev.\ E \textbf{114}, 044127 (2026)}]. Temperature chaos concerns the relation between equilibrium states at different temperatures and is notoriously difficult to detect. The present results illustrate that, in gauge-invariant spin glasses, it can instead be inferred from the phase diagram, which is determined at each temperature separately, through the presence of a reentrant transition.
\end{abstract}

\maketitle

\section{Introduction}\label{sec:intro}

Spin glasses are among the most challenging problems in statistical physics, and their applications extend far beyond the original context of disordered magnets \cite{Edwards1975,Sherrington1975,Parisi1979,Parisi1980,Parisi1980a,Talagrand2006,Mezard1987,Nishimori2001,Mezard2009,Charbonneau2023,Zdeborova2016}.
The problem of spin glasses continues to attract attention, and in the present paper, we discuss two unusual properties of spin glasses,  reentrant transitions and temperature chaos. A reentrant transition occurs near the boundary between the ferromagnetic (FM) and spin glass (SG) phases when cooling destroys the ferromagnetic order and drives the system into the less ordered SG phase when the latter exists at finite temperature. Numerical studies of the Edwards--Anderson model \cite{Edwards1975} have found evidence of reentrance in finite dimensions, for the FM--SG boundary in three dimensions \cite{Ceccarelli2011} and for the boundary of the FM phase in two dimensions, where no SG phase exists at finite temperature \cite{Nobre2001,Wang2003,Amoruso2004,Toldin2009,Thomas2011,Liu2025}. The phase diagram away from the reentrant region in three dimensions has also been studied in Ref.~\cite{Hasenbusch2007}.

Temperature chaos means that equilibrium configurations at two distinct temperatures in the SG phase become uncorrelated in the thermodynamic limit, so that the distribution of their overlap is a delta function at the origin. It has been studied by many approaches in mean-field and finite-dimensional models \cite{Bray1987,Banavar1987,Fisher1986,Fisher1988,Kondor1989,Ney-Nifle-1997,Ney-Nifle1998,Parisi2010,Mathieu2001,Bouchaud2001,Aspelmeier2002,Rizzo2003,Houdayer2004,Katzgraber2007b,Fernandez2013,Wang2015,Billoire2018,BaityJesi2021}, but its numerical detection is difficult because the asymptotic behavior often appears only in very large systems. A mathematical proof of temperature chaos exists for generic mixed even $p$-spin models \cite{Panchenko2016}, following an earlier approach to chaos in mixed $p$-spin models \cite{Chen2013}.

Recently, Nishimori, Ohzeki, and Okuyama (NOO hereafter) \cite{Nishimori2025a,Note1}%
\bibnotetext{The argument of NOO on the phase diagram turns out to be incomplete. It does not consider the possibility of an alternative structure of the FM--SG boundary in the three-dimensional phase diagram of the model with correlated disorder. The details will be reported elsewhere. As far as needed in the present paper, the contrapositive of the proposition of NOO is corrected as follows: if (i) an SG phase exists at finite temperature, (ii) the FM--SG boundary is reentrant, and (iii) the vertical line extending from the multicritical point down to zero temperature is not a singular line, then the overlap vanishes for at least one pair of distinct temperatures in the SG phase. Here, a singular line means a line in the SG phase on which the spin correlation function decays algebraically or an infinitesimal uniform field induces a finite magnetization. Compared with the original contrapositive, condition (iii) is added. It is satisfied in the present model, in which the multicritical point is the triple point $\mathrm M$, as explained in Sec.~\ref{sec:chaosNOO}.}
proposed a logical relation between those two phenomena using a model with correlated disorder \cite{Nishimori2024}. Their analysis, with the correction in Ref.~\cite{Note1}, leads to the conclusion that, if an SG phase exists at finite temperature without temperature chaos, the FM--SG boundary either is not reentrant or is reentrant with a singular line extending vertically downward from the multicritical point in the SG phase. By the contrapositive, reentrance without such a singular line implies either that no finite-temperature SG phase exists or that the two-temperature overlap distribution is a delta function at the origin for at least one pair of distinct temperatures in the SG phase, a necessary condition for temperature chaos. It is important to note that the converse, that temperature chaos implies reentrance, does not hold in general. The Sherrington--Kirkpatrick (SK) model \cite{Sherrington1975} has temperature chaos according to a perturbative replica calculation \cite{Rizzo2003}, but its FM boundary is vertical and not reentrant \cite{Toulouse1980,GabayToulouse1981}.

For the fully connected Ising $p$-spin glass with a ferromagnetic bias \cite{Nishimori1999,Gillin2001}, it has been shown that the FM--SG boundary has a vertical tangent at the triple point and is reentrant, with a curvature proportional to the difference between the specific heats of the two phases, and a necessary condition for temperature chaos has been derived \cite{Nishimori2026pspin}. The sign of the specific-heat difference has been determined rigorously, in favor of reentrance, by a computer-assisted proof \cite{Pei2026}. For $p=3$, Zdeborov\'a and Krzakala \cite{KrzakalaZdeborova2010EPL,ZdeborovaKrzakala2010PRB} had earlier explained the slight bending of the boundary obtained with one-step replica symmetry breaking (1RSB) by the crossings of the free energies of states, obtained by following equilibrium states as the temperature is changed. They also pointed out that this state following is equivalent, through a gauge transformation, to the analysis of the FM state on the Nishimori line of the biased model. Reference~\cite{Nishimori2026pspin} instead derived a constraint on the two-temperature overlap from the analytically established boundary through the analysis of NOO, which relies only on exact gauge identities and an argument on the phase diagram. On hierarchical lattices, reentrance \cite{Nobre2001,Hinczewski2005,Guven2008} and temperature chaos \cite{Banavar1987,Aspelmeier2002,Sasaki2003} have been found separately.

In the present paper, we consider the same problem for Potts spins. Spin glasses of $q$-state Potts spins have a discontinuous SG transition for $q>4$ and a dynamical transition at a higher temperature \cite{Gross1985,DeSantis1995,Caltagirone2012}, and are prototypes of mean-field models of the random first-order transition in structural glasses \cite{Kirkpatrick1987,KirkpatrickWolynes1987,ThirumalaiKirkpatrick1988}. The conventional Potts glass \cite{Elderfield1983,Elderfield1983b,Elderfield1983c,Gross1985} has no gauge symmetry, but the Potts gauge glass of Nishimori and Stephen (NS hereafter) \cite{Nishimori1983} with biased Gaussian disorder has $\mathbb Z_q$ gauge symmetry. On its Nishimori line (NL) \cite{Nishimori1981,Nishimori2001}, the internal energy can be evaluated explicitly and the ferromagnetic and spin glass order parameters coincide. In the replica-symmetric (RS) approximation, the triple point of the paramagnetic (PM), FM, and SG phases in the phase diagram of NS for large $q$ deviates from the NL, whereas the RS multicritical point of the discrete version, determined from the instability lines of the PM phase, lies on the NL \cite{Yamaguchi2015}. The origin of this discrepancy has remained unclear. We show that the deviation from the NL is an artifact of the RS approximation. The correspondence between state following and the biased model has been noted also for glassy Potts models \cite{ZdeborovaKrzakala2010PRB}, but the shape of the FM--SG boundary has not been treated.

The model of NS is well suited to the present purpose of studying reentrance and temperature chaos because many of its properties are already known. The exact relations on the NL are available, and the discontinuous transition for $q>4$ produces a jump of the magnetization at the triple point, as in the $p$-spin model with $p\ge3$. The discontinuity disappears as $q\to4^+$, and as $q\to\infty$ the statics reduces to the random energy model (REM) \cite{Derrida1981}, in which temperature chaos has been shown to be absent \cite{Derrida2021}.

We construct a 1RSB theory with the ferromagnetic term for the infinite-range Potts gauge glass with Gaussian disorder. On the NL, the free-energy difference $\beta(f_{\rm FM}-f_{\rm PM})$ between the RS ferromagnetic and paramagnetic branches is shown to be exactly equal to the complexity of the 1RSB spin glass branch. This is the Potts version of a relation obtained by Zdeborov\'a and Krzakala for the $p$-spin model, and it places the triple point for $q>4$ on the NL. The FM--SG boundary has a vertical tangent at the triple point, and its curvature is proportional to the specific-heat difference. For integer $q>4$, we show analytically that this difference is positive at a nondegenerate triple point. Numerical evaluation confirms this result for $q=5$ and $7$ and also gives positive values at all points computed for continuous $q$ in $4.05\le q\le40$. Both the analytical and numerical results thus show that the boundary is reentrant. The curvature diverges as $q\to4^+$ and decreases for large $q$ toward the REM limit. At the triple point, the de Almeida--Thouless (AT) eigenvalue \cite{deAlmeida1978} on the FM side and the Gardner eigenvalue on the SG side coincide and are positive, so that both the RS-FM and 1RSB-SG branches are stable against replicon fluctuations near the triple point.

Through the Potts version of the analysis of NOO, the reentrance of the FM--SG boundary implies that the two-temperature overlap distribution is a delta function at the origin for at least one pair of distinct temperatures in the SG phase, if the RS-FM and 1RSB-SG branches represent the equilibrium phases. Since temperature pairs with and without vanishing overlap are unlikely to coexist in a single SG phase, this strongly suggests temperature chaos in the usual sense. An independent two-temperature replica calculation supports this conclusion. As far as we are aware, the two-temperature overlap of color differences has not been computed before for this model.

We call the subspace with zero magnetization and nonzero spin glass order the SG sector. In this sector, the 1RSB free-energy functional coincides with that of the conventional Potts glass \cite{Carlucci1999,Yamaguchi2015}, so that the border $q_c=4$ between continuous and discontinuous transitions, the dynamical transition, the low-temperature instability of 1RSB, and the reduction to the REM \cite{Gross1985,Goldschmidt1989} are known results. Mathematical results for the conventional Potts glass \cite{Panchenko2018Potts,BatesSohn2024,ChenHB2024Potts,Mourrat2025,Kim2026} do not carry over directly, because the coincidence is a property of the replica free energy for $m=0$, whereas the two models differ in their random variables and order parameters (Sec.~\ref{sec:meaning}). Our own calculations are saddle-point analyses within 1RSB, without a rigorous variational principle.

Sections~\ref{sec:model}--\ref{sec:NLid} introduce the model, the 1RSB free energy, and the identity on the NL. Sections~\ref{sec:nearM}--\ref{sec:phasediag} treat the boundary near the triple point, stability, and numerical phase diagrams. Sections~\ref{sec:conv}--\ref{sec:chaos} discuss the conventional Potts glass, the limit $q\to\infty$, and temperature chaos, and Sec.~\ref{sec:summary} gives a summary. Technical details are given in the Appendices, and the symbols are listed after the Appendices.

\section{Model and Nishimori line}\label{sec:model}

\subsection{Hamiltonian and distribution of disorder}\label{sec:hamiltonian}

At each site $i=1,\dots,N$, we place a $q$-state Potts spin $k_i\in\mathbb Z_q=\{0,1,\dots,q-1\}$ and write $\lambda_i=\omega^{k_i}$ with $\omega=e^{2\pi i/q}$. We call the site variable $k_i$ a spin and its specific value a color. Apart from the standard name $q$-state Potts spin, the word ``state'' is used only for the pure states of replica symmetry breaking (RSB) described in Sec.~\ref{sec:1rsbsub}. The Potts gauge glass \cite{Nishimori1983} is defined by the local energy $\varepsilon_{ij}$ of bond $(ij)$, which is a function of the color difference $k_i-k_j\in\mathbb Z_q$,
\begin{equation}
\mathcal H=\sum_{(ij)}\varepsilon_{ij}(k_i-k_j),\quad
\varepsilon_{ij}(d)\equiv-\frac1q\sum_{r=1}^{q-1}J^{(r)}_{ij}\,\omega^{rd}.
\label{eq:H}
\end{equation}
In the present paper, we treat the infinite-range model, in which the sum $\sum_{(ij)}$ runs over all pairs of sites. The disorder of a bond consists of the $q-1$ variables $J^{(r)}_{ij}$, which satisfy $J^{(q-r)}_{ij}=J^{(r)*}_{ij}$. A bond $(ij)$ is taken in the direction $i<j$. If it is written in the opposite direction, the same energy is represented by $J^{(r)}_{ji}=J^{(q-r)}_{ij}$. We use below the notation
\begin{equation}
\mathsf S(d)\equiv\sum_{r=1}^{q-1}\omega^{rd}=q\delta_{d,0}-1.
\label{eq:Sdef}
\end{equation}
The bond quantity $\mathsf S(k_i-k_j)$ corresponds to $\sigma_i\sigma_j$ in the Ising case and reduces to $\sigma_i\sigma_j$ itself for $q=2$ with $\sigma_i=(-1)^{k_i}$. If all $J^{(r)}_{ij}$ are equal to the same real number $J$, we have $\varepsilon_{ij}(d)=-J\delta_{d,0}+J/q=-(J/q)\mathsf S(d)$, and the usual ferromagnetic Potts model is recovered.

In contrast, we call the model with a single random variable $J_{ij}$ per bond,
\begin{equation}
\begin{split}
\mathcal H^{\rm C}&=-\sum_{(ij)}J_{ij}\,\delta_{k_ik_j}
=-\sum_{(ij)}\frac{J_{ij}}{q}\,\mathsf S(k_i-k_j)+\text{const},\\
J_{ij}&\sim\mathcal N\Big(\frac{J_0^{\rm C}}{N},\frac{J_1^2}{N}\Big),
\end{split}
\label{eq:CPGdef}
\end{equation}
the conventional Potts glass, or simply the conventional model, to distinguish it from the Potts gauge glass. The constant term is $-\sum_{(ij)}J_{ij}/q$, which does not depend on the spin configuration but depends on the disorder sample. The conventional Potts glass is the model studied by Elderfield and Sherrington \cite{Elderfield1983,Elderfield1983b,Elderfield1983c} and by Gross, Kanter, and Sompolinsky (GKS) \cite{Gross1985}. The two models are different, but their mean-field free energies coincide in the subspace with zero magnetization, as discussed in Sec.~\ref{sec:conv}.

NS proposed two types of disorder distribution, a discrete one and a Gaussian one. The present paper treats the Gaussian version, which corresponds to the GPGG model of Yamaguchi \cite{Yamaguchi2015}. Yamaguchi analyzed the discrete version. The distribution of disorder in the Gaussian version is
\begin{equation}
\begin{split}
\mathcal P\{J^{(r)}_{ij}\}={}&(2\pi J^2)^{-(q-1)/2}\\
&\times\exp\Big[-\frac{1}{2J^2}\sum_{r=1}^{q-1}\big(J^{(r)}_{ij}-J_0\big)\big(J^{(q-r)}_{ij}-J_0\big)\Big].
\end{split}
\label{eq:gauss}
\end{equation}
This is the probability density for $q-1$ real variables, namely the two real variables $\sqrt2\,\mathrm{Re}\,J^{(r)}_{ij}$ and $\sqrt2\,\mathrm{Im}\,J^{(r)}_{ij}$ for each conjugate pair $(r,q-r)$, together with the real variable $J^{(q/2)}_{ij}$ when $q$ is even. We consider a ferromagnetic bias $J_0\ge0$. We denote the thermal average for a single sample with fixed disorder by $\langle\,\cdot\,\rangle$ and the average over disorder by $\av{\,\cdot\,}$:
\begin{equation}
\langle A\rangle\equiv\frac{\Tr A\,e^{-\beta\mathcal H}}{\Tr e^{-\beta\mathcal H}},
\quad
\av{\langle A\rangle}\equiv\int\!\Big(\prod_{(ij)}d\mathcal P(J_{ij})\Big)\langle A\rangle .
\label{eq:avdef}
\end{equation}
Here $\beta$ is the inverse temperature, and $\Tr$ denotes the sum over all spin configurations. The deviation from the mean, $\delta J^{(r)}_{ij}\equiv J^{(r)}_{ij}-J_0$, satisfies
\begin{equation}
\av{\delta J^{(r)}_{ij}\,\delta J^{(r')}_{ij}}=J^2\delta_{r',q-r}
\label{eq:Jcov}
\end{equation}
for the same bond. With $\delta\varepsilon(d)\equiv\varepsilon(d)-\av{\varepsilon(d)}$, the mean and covariance of the local energy of a bond are
\begin{equation}
\begin{split}
\av{\varepsilon(d)}&=-\frac{J_0}{q}\mathsf S(d),\\
\av{\delta\varepsilon(d)\,\delta\varepsilon(d')}&=\frac{J^2}{q^2}\sum_{r=1}^{q-1}\omega^{r(d-d')}
=\frac{J^2}{q^2}\mathsf S(d-d').
\end{split}
\label{eq:cov}
\end{equation}
In particular,
\begin{equation}
\av{\delta\varepsilon(d)^2}=\frac{(q-1)J^2}{q^2}
\label{eq:diagcov}
\end{equation}
is independent of $d$. Because of this property, the disorder does not induce a ferromagnetic interaction, in contrast to the conventional Potts glass, as explained in Sec.~\ref{sec:convFM}.

\subsection{Gauge symmetry and Nishimori line}\label{sec:gauge}

We take $\mu_i=\omega^{\tilde k_i}$ with arbitrary $\tilde k_i\in\mathbb Z_q$ at each site. The Hamiltonian $\mathcal H$ is invariant under the transformation
\begin{equation}
\lambda_i\to\lambda_i\mu_i,\qquad
J^{(r)}_{ij}\to J^{(r)}_{ij}\,\mu_i^{\,q-r}\mu_j^{\,r},
\label{eq:gauge}
\end{equation}
as shown in Eq.~(2.8) of NS. This symmetry is the source of the exact relations on the NL, which are absent in the conventional Potts glass. For the discrete distribution $J^{(r)}_{ij}=J\tau_{ij}^{\,r}$ with $\tau_{ij}=\omega^{t_{ij}}$, the transformation \eqref{eq:gauge} is precisely the $\mathbb Z_q$ gauge transformation $t_{ij}\to t_{ij}-\tilde k_i+\tilde k_j$, $k_i\to k_i+\tilde k_i$. We do not analyze the discrete version directly in the present paper.

To keep the energy extensive with the infinite-range interactions, the disorder is scaled as $J=\Jt/\sqrt N$ and $J_0=\Jz/N$, and the distribution \eqref{eq:gauss} is imposed on all the $N_b=N(N-1)/2$ bonds. We define the dimensionless inverse-temperature variables
\begin{equation}
\Kt\equiv\frac{\beta\Jt}{q},\qquad \Kz\equiv\frac{\beta\Jz}{q},
\label{eq:Kdef}
\end{equation}
which are the same as those in Eqs.~(2.21) and (2.22) of NS. As the axes of the phase diagram, we use the temperature-independent ratio of the couplings and the temperature,
\begin{equation}
j_0\equiv\frac{\Kz}{\Kt}=\frac{\Jz}{\Jt},\qquad
T\equiv\Kt^{-1}.
\label{eq:j0T}
\end{equation}
In what follows, we choose the unit of energy as $\Jt/q=1$, with the Boltzmann constant set to unity, so that
\begin{equation}
\Kt=\beta,\qquad T=\Kt^{-1}=\beta^{-1}.
\label{eq:unit}
\end{equation}
All temperatures are expressed in terms of this dimensionless temperature.

By the standard argument using the gauge transformation \eqref{eq:gauge}, given in Sec.~II of NS and in Refs.~\cite{Nishimori1981,Nishimori2001} for the Ising case, the following relations hold exactly to leading order as $N\to\infty$ on the NL defined by
\begin{equation}
q\Jz=\beta\Jt^2\ \Longleftrightarrow\ \Kz=\Kt^{\,2}
\ \Longleftrightarrow\ j_0=\Kt=1/T:
\label{eq:NL}
\end{equation}
\begin{align}
-\frac{\beta}{N}\av{\langle\mathcal H\rangle}&=\frac{(q-1)\Kz}{2},
\label{eq:NLenergy}\\
T^2\av{C_J}&\le \frac{N(q-1)}{2},
\label{eq:Cbound}\\
\av{\langle\lambda_i^r\lambda_j^{q-r}\rangle}
&=\av{\langle\lambda_i^r\lambda_j^{q-r}\rangle\langle\lambda_i^{q-r}\lambda_j^{r}\rangle}.
\label{eq:mQ}
\end{align}
Here $C_J\equiv\beta^2\big(\langle\mathcal H^2\rangle-\langle\mathcal H\rangle^2\big)$ is the specific heat of the whole system for fixed disorder, which corresponds to the temperature derivative at fixed $j_0$. Equation \eqref{eq:mQ} is the gauge identity stating that the ferromagnetic and spin glass order parameters are equal on the NL. Consequently, the NL does not enter the SG phase, as is the case for the Ising model \cite{Nishimori2001,Nishimori1981}. For gauge glasses with Gaussian disorder, including the present model, correlation inequalities on the NL have recently been proven \cite{OkuyamaOhzeki2026Gauge}.

If the same gauge transformation is used off the NL, we have
\begin{equation}
\av{\langle\lambda_i^r\lambda_j^{q-r}\rangle_T}
=\av{\langle\lambda_i^{q-r}\lambda_j^{r}\rangle_{T_p}\langle\lambda_i^r\lambda_j^{q-r}\rangle_T}
\end{equation}
at an arbitrary temperature $T$, where $T_p\equiv1/j_0$ is the temperature of the point on the NL with the same $j_0$. It follows that
\begin{equation}
\big|\av{\langle\lambda_i^r\lambda_j^{q-r}\rangle_T}\big|
\le\av{\big|\langle\lambda_i^{r}\lambda_j^{q-r}\rangle_{T_p}\big|}.
\label{eq:corrineq}
\end{equation}
See Ref.~\cite{Nishimori1981} and Sec.~4.6.2 of Ref.~\cite{Nishimori2001} for the Ising case. The right-hand side is a quantity on the NL and does not depend on the temperature $T$. Therefore, for a value of $j_0$ for which the point on the NL is in the paramagnetic phase, the FM phase does not appear at any temperature. It follows that the boundary of the FM phase below the point where the NL crosses this boundary is either vertical or bends toward larger $j_0$ at lower temperatures, i.e., reentrant. The FM phase does not extend toward smaller $j_0$ on the low-temperature side. For $q>4$ in the present model, this crossing point is the triple point $\mathrm M$ to be determined in Sec.~\ref{sec:NLid}.

\section{1RSB free energy}\label{sec:1rsb}

In this section, we derive by the replica method the 1RSB free energy and its stationarity conditions, and describe their relation to the complexity, which represents the number of states. These results are the starting point of the analysis in Sec.~\ref{sec:NLid} and later. The local stability of the solutions is discussed in Sec.~\ref{sec:stability}, and details of the derivation are given in Appendix~\ref{app:saddle}.

\subsection{Replicas and order parameters}\label{sec:replica}

We prepare $n$ replicas $\{k_i^a\}$ ($a=1,\dots,n$) of the system and average the $n$th power of the partition function $Z=\Tr e^{-\beta\mathcal H}$ over the disorder. The Gaussian integral over the disorder gives
\begin{equation}
\begin{split}
\av{Z^n}=\Tr\exp\Big[\sum_{(ij)}\Big(&-\beta\sum_a\av{\varepsilon(d^a_{ij})}\\
&+\frac{\beta^2}{2}\sum_{a,b}\av{\delta\varepsilon(d^a_{ij})\delta\varepsilon(d^b_{ij})}\Big)\Big],
\end{split}
\label{eq:Zn}
\end{equation}
where $\Tr$ on the right-hand side is the sum over the configurations of all replicas, and $d^a_{ij}\equiv k^a_i-k^a_j$. The first term is $(\beta J_0/q)\sum_a\mathsf S(d^a_{ij})$ by Eq.~\eqref{eq:cov} and can be written in terms of the one-body density of each replica,
\begin{equation}
\rho_a(c)\equiv\frac1N\sum_i\delta_{k^a_i,c}=\frac1q+m_a(c),
\qquad \sum_cm_a(c)=0.
\label{eq:rhodef}
\end{equation}
Since $\mathsf S(d-d')=q\delta_{d,d'}-1$ in Eq.~\eqref{eq:cov}, the second term depends only on whether the color differences of the two replicas on the bond coincide, i.e., on $\delta_{d^a_{ij},d^b_{ij}}$. Here the relation
\begin{equation}
\delta_{d^a_{ij},\,d^b_{ij}}=\delta_{t^{ab}_i,\,t^{ab}_j},\qquad
t^{ab}_i\equiv k^a_i-k^b_i
\label{eq:ttrick}
\end{equation}
holds, because $k^a_i-k^a_j=k^b_i-k^b_j$ is equivalent to $k^a_i-k^b_i=k^a_j-k^b_j$. In other words, the two-site quantity is rewritten as the condition of coincidence of the one-body quantity $t^{ab}_i$ defined at each site. Since the covariance of the disorder in Eq.~\eqref{eq:cov} depends only on the difference $d-d'$ of the two color differences, the two-replica quantities appear only through the overlap distribution
\begin{equation}
P_{ab}(d)\equiv\frac1N\sum_i\delta_{t^{ab}_i,\,d}=\frac1q+Q_{ab}(d),
\qquad\sum_dQ_{ab}(d)=0,
\label{eq:Pdef}
\end{equation}
with $Q_{ab}(d)=Q_{ba}(-d)$. The quantities $m_a(c)$ for each replica, with $q-1$ independent components, and $Q_{ab}(d)$ for each pair of replicas, also with $q-1$ components, are the order parameters of the theory. They correspond to $m_\alpha$ and $q_{\alpha\beta}$ of the SK model.

Counting the sum over pairs of sites and using $J=\Jt/\sqrt N$ and $J_0=\Jz/N$, we rewrite Eq.~\eqref{eq:Zn}, as shown in Appendix~\ref{app:a1}, as
\begin{equation}
\begin{split}
\av{Z^n}=\Tr\exp\Big[&\,nN\frac{(q-1)\Kt^2}{4}
+N\frac{q\Kz}{2}\sum_a\sum_cm_a(c)^2\\
&+N\frac{q\Kt^2}{4}\sum_{a\ne b}\sum_dQ_{ab}(d)^2+o(N)\Big],
\end{split}
\label{eq:beforeHS}
\end{equation}
where $m_a(c)$ and $Q_{ab}(d)$ are functions of the spin configuration. As shown in Appendix~\ref{app:a2}, when the quadratic forms are linearized by the Hubbard--Stratonovich transformation, the exponent separates into a sum over sites. In this transformation, a new integration variable is introduced for each component of $m_a(c)$ and $Q_{ab}(d)$, and the integrals are evaluated at the saddle point as $N\to\infty$. Denoting the new variables by the same symbols $m_a(c)$ and $Q_{ab}(d)$, we find that the free energy per site $f$ is given by
\begin{align}
-\beta f&=\frac{(q-1)\Kt^2}{4}
+\lim_{n\to0}\frac1n\Big[
-\frac{q\Kz}{2}\sum_a\sum_cm_a(c)^2
\nonumber\\
&\qquad-\frac{q\Kt^2}{4}\sum_{a\ne b}\sum_dQ_{ab}(d)^2
+\ln\Tr\,e^{L}\Big],
\label{eq:general}\\
L&=q\Kz\sum_am_a(k^a)
+\frac{q\Kt^2}{2}\sum_{a\ne b}Q_{ab}(k^a-k^b).
\nonumber
\end{align}
Here $\Tr$ denotes the sum over the $n$ replica spins $k^1,\dots,k^n$ at a site. The quantities $m_a(c)$ and $Q_{ab}(d)$ in Eq.~\eqref{eq:general} and below are not the functions of the spin configuration defined in Eqs.~\eqref{eq:rhodef} and \eqref{eq:Pdef}, but variational variables that satisfy $\sum_cm_a(c)=0$ and $\sum_dQ_{ab}(d)=0$. Their values are determined by the stationarity conditions of the free energy under these constraints. We use the same symbols because their values at the saddle point coincide with the averages of the quantities in Eqs.~\eqref{eq:rhodef} and \eqref{eq:Pdef}, as shown in Sec.~\ref{sec:saddlecond}.

\subsection{Color-symmetric ansatz}\label{sec:sym}

The procedure so far is a straightforward extension of the treatment of the SK model from Ising spins to Potts spins. In this subsection, we treat a property that reflects the multicomponent nature of Potts spins and is absent in the Ising case. The order parameters $m_a(c)$ and $Q_{ab}(d)$ have $q-1$ independent components labeled by the color $c$ or the color difference $d$, and we need to decide how these components are related to each other. We consider this question in terms of Fourier components.

The Fourier components of the order parameters,
\begin{equation}
\begin{split}
M^{(r)}_a&\equiv\sum_cm_a(c)\,\omega^{rc}=\frac1N\sum_i\lambda_i^{a\,r},
\\
Q^{(r)}_{ab}&\equiv\sum_dQ_{ab}(d)\,\omega^{rd}
=\frac1N\sum_i\lambda_i^{a\,r}\lambda_i^{b\,(q-r)}
\end{split}
\label{eq:fourierOP}
\end{equation}
with $r=1,\dots,q-1$, are the magnetization of order $r$ and the spin glass order parameter of order $r$ in Eqs.~(2.11) and (2.12) of NS. The last expression in each line is obtained by regarding $m_a(c)$ and $Q_{ab}(d)$ as the functions of the spin configuration in Eqs.~\eqref{eq:rhodef} and \eqref{eq:Pdef} and rewriting them with $\lambda_i^a=\omega^{k_i^a}$. For $r\ne0$, the contribution of the constant $1/q$ vanishes because $\sum_c\omega^{rc}=0$. For $q=2$, only $r=1$ remains, and with $\lambda_i^a=\sigma_i^a=\pm1$ these quantities reduce to the Ising magnetization $\frac1N\sum_i\sigma_i^a$ and overlap $\frac1N\sum_i\sigma_i^a\sigma_i^b$. For $q>2$, there are components with $r=1,\dots,q-1$, satisfying $M^{(q-r)}_a=M^{(r)*}_a$ and $Q^{(q-r)}_{ab}=Q^{(r)*}_{ab}$, and the magnetization and overlap are defined for each power $\lambda_i^r$ of $\lambda_i$. The last expressions are given to show the correspondence with the definitions of NS. In what follows, we use the middle expressions, i.e., the Fourier sums of $m_a(c)$ and $Q_{ab}(d)$, as the definitions of the Fourier components of the variational variables in Eq.~\eqref{eq:general}.

The color-symmetric ansatz is the assumption that these quantities are independent of $r$,
\begin{equation}
M^{(r)}_a=m_a,\qquad Q^{(r)}_{ab}=Q_{ab}\qquad(r=1,\dots,q-1),
\nonumber
\end{equation}
where $m_a$ and $Q_{ab}$ are real numbers that do not depend on the color $c$ or the color difference $d$. By choosing them to be real and independent of $r$, we take the ferromagnetic direction to be $c=0$. Since $\sum_cm_a(c)=0$ and $\sum_dQ_{ab}(d)=0$, the components with $r=0$ vanish, $M^{(0)}_a=Q^{(0)}_{ab}=0$. Using $\sum_{r=0}^{q-1}\omega^{-rc}=q\,\delta_{c,0}$, the inverse Fourier transform gives
\begin{equation}
\begin{split}
m_a(c)&=\frac1q\sum_{r=0}^{q-1}M^{(r)}_a\,\omega^{-rc}
=\frac{m_a}{q}\sum_{r=1}^{q-1}\omega^{-rc}\\
&=\frac{m_a}{q}\big(q\,\delta_{c,0}-1\big).
\end{split}
\nonumber
\end{equation}
The same applies to $Q_{ab}(d)$, and we obtain
\begin{equation}
m_a(c)=m_a\,\mathsf s(c),\qquad
Q_{ab}(d)=Q_{ab}\,\mathsf s(d),
\label{eq:sym}
\end{equation}
where
\begin{equation}
\mathsf s(c)\equiv\frac{\mathsf S(c)}{q}=\delta_{c,0}-\frac1q,
\quad
\sum_c\mathsf s(c)=0,
\quad
\sum_c\mathsf s(c)^2=\frac{q-1}{q}
\label{eq:edef}
\end{equation}
defines a vector with $q$ components labeled by the color $c$. This vector represents the direction that singles out the color $c=0$: only the component with $c=0$ is positive, and the other $q-1$ components are equal and negative. The sans-serif symbols $\mathsf S$ and $\mathsf s$ should be distinguished from the italic symbols that appear later, namely the power sums of the weights $S_k=\sum_cw_c^k$, the cross overlap $s_1$ in Sec.~\ref{sec:chaos}, and the entropy $s_{\rm FM}$.

It is useful to note the difference between $m_a(c)$ and $m_a$. The quantity $m_a(c)$ is the magnetization of replica $a$ for each color $c$, that is, the deviation of the fraction $\rho_a(c)$ of spins with color $c$ from $1/q$, and is a $q$-component vector labeled by $c$. In contrast, $m_a$ is a single number that specifies this vector under the color-symmetric ansatz as the magnitude along the direction $\mathsf s(c)$. From $\rho_a(c)=1/q+m_a(c)$ and Eq.~\eqref{eq:sym}, we have
\begin{equation}
m_a=\frac{q\,\rho_a(0)-1}{q-1},\qquad
Q_{ab}=\frac{q\,P_{ab}(0)-1}{q-1}.
\nonumber
\end{equation}
The quantity $m_a$ is the fraction of spins with color $0$, normalized so that it is $0$ when the colors are random and $1$ when all spins have color $0$. The quantity $Q_{ab}$ is the fraction of sites at which the two replicas have the same color, normalized in the same way. Since all replicas are equivalent for one-replica quantities, we set $m_a=m$. In the framework of Parisi \cite{Parisi1979,Parisi1980,Parisi1980a}, it is the two-replica quantity $Q_{ab}$ that breaks the replica symmetry.

The basis of the color-symmetric ansatz is as follows, and details are given in Appendix~\ref{app:a3}. We call the $q-1$ coefficients $J^{(r)}_{ij}$ ($r=1,\dots,q-1$) in the Fourier expansion of the local energy $\varepsilon_{ij}(d)$ of each bond in Eq.~\eqref{eq:H} the Fourier modes. Since the exponent of the distribution \eqref{eq:gauss} is quadratic in $J^{(r)}_{ij}-J_0$, the mean is $\av{J^{(r)}_{ij}}=J_0$ for all $r$. The strength of fluctuations is also independent of $r$. From $\delta J^{(q-r)}_{ij}=\delta J^{(r)*}_{ij}$ and Eq.~\eqref{eq:Jcov}, we have $\av{|\delta J^{(r)}_{ij}|^2}=\av{\delta J^{(r)}_{ij}\,\delta J^{(q-r)}_{ij}}=J^2$. In other words, the $q-1$ modes have the same mean and the same strength of fluctuations, and no specific mode is favored by the distribution. As a consequence, the permutation of colors $k\to uk$ with $u$ satisfying $\gcd(u,q)=1$ does not change the distribution of disorder. Indeed, in $\varepsilon_{ij}(ud)$, the coefficient $J^{(r)}_{ij}$ multiplies $\omega^{(ru)d}$ and plays the role of the $ru$th mode, so that this permutation only relabels the modes as $r\to ru$. Since the mean and the strength of fluctuations are common to all modes and the pair $(r,q-r)$ is mapped to the pair $(ru,q-ru)$, the distribution \eqref{eq:gauss} remains unchanged. This is a symmetry of the model after the average over disorder, and it acts on the order parameters as the permutation of the mode labels, $M^{(r)}\to M^{(ru)}$ and $Q^{(r)}\to Q^{(ru)}$.

If $q$ is a prime number, any two modes are mapped to each other by such a permutation, and it is natural to assume that $M^{(r)}$ and $Q^{(r)}$ are independent of $r$ in a solution that preserves this symmetry. The values $q=5$ and $7$ used in the numerical calculations are both prime numbers. The RS analysis of NS and the diagonal ansatz for the conventional Potts glass discussed in Sec.~\ref{sec:meaning} are based on the same assumption. The independence of $r$ is, however, an assumption, and the question of whether $r$-dependent solutions are excluded is discussed in Sec.~\ref{sec:ansatzstatus}.

Substituting Eq.~\eqref{eq:sym} into Eq.~\eqref{eq:general}, we obtain
\begin{align}
-\beta f&=\frac{(q-1)\Kt^2}{4}
+\lim_{n\to0}\frac1n\Big[-\frac{(q-1)\Kz}{2}\sum_am^2
\nonumber\\
&\qquad-\frac{(q-1)\Kt^2}{4}\sum_{a\ne b}Q_{ab}^2+\ln\Tr\,e^L\Big],
\label{eq:symf}\\
L&=q\Kz m\sum_a\delta_{k^a,0}-n\Kz m
\nonumber\\
&\quad+\theta\sum_{a\ne b}Q_{ab}\delta_{k^ak^b}
-\frac{\theta}{q}\sum_{a\ne b}Q_{ab},
\qquad \theta\equiv\frac{q\Kt^2}{2}.
\nonumber
\end{align}
In what follows, $m$ is the magnetization and $Q_{ab}$ is the spin glass order parameter. Their definitions in terms of the fractions of colors give $-1/(q-1)\le m,Q_{ab}\le1$, but all solutions treated in the present paper lie in the range $0\le m,Q_{ab}\le1$.

\subsection{1RSB free energy}\label{sec:1rsbsub}

In this subsection, we analyze the free energy \eqref{eq:symf} under the color-symmetric ansatz with the assumption of 1RSB.

In the SG phase, the Boltzmann distribution splits into many components called pure states. In what follows, we simply call these components states, and use the word only in this sense. In 1RSB, the $n$ replicas are divided into $n/x$ blocks of size $x$, and $Q_{ab}$ is set to $q_1$ within the same block and to $q_0$ between different blocks. Replicas in the same block correspond to the same state, and those in different blocks to different states. Hence $q_1$ and $q_0$ are the overlaps between two configurations in the same state and in different states, respectively. The number of Potts colors $q$ is unrelated to the overlaps $q_0$ and $q_1$, which always appear with subscripts.

The interaction term in Eq.~\eqref{eq:symf} can be rewritten as a quadratic form of the numbers of colors counted in each block and can be linearized by a two-stage Hubbard--Stratonovich transformation, as shown in Appendix~\ref{app:a4}. As a result, the replicas decouple completely, and the local field at a site,
\begin{equation}
\begin{split}
h_c&=q\Kz m\,\delta_{c,0}+\sqrt{\Lambda_0}\,z_c+\sqrt{\Lambda_1-\Lambda_0}\,y_c,\\
\Lambda_0&\equiv q\Kt^2q_0,\qquad \Lambda_1\equiv q\Kt^2q_1,
\end{split}
\label{eq:hc}
\end{equation}
appears for $c=0,1,\dots,q-1$. We consider the range $0\le q_0\le q_1$ so that the local field is written in terms of real Gaussian variables. The variables $z_c$ and $y_c$ are independent standard normal variables. The variable $z_c$ is common to all blocks and represents the part common to all states, whereas $y_c$ is independent for each block and represents the part that differs from state to state. We write the averages over the $q$ Gaussian variables as
\begin{equation}
E_z[F]\equiv\int\Big(\prod_{c=0}^{q-1}Dz_c\Big)F,
\qquad
E_y[F]\equiv\int\Big(\prod_{c=0}^{q-1}Dy_c\Big)F,
\label{eq:Ezy}
\end{equation}
with $Dz=e^{-z^2/2}\dd z/\sqrt{2\pi}$, and denote the coefficient of the $c=0$ component, i.e., the ferromagnetic field, and the one-site partition function by
\begin{equation}
H\equiv q\Kz m,\qquad \Zone\equiv\sum_{c=0}^{q-1}e^{h_c}.
\label{eq:Hdef}
\end{equation}
Taking the limit $n\to0$ and analytically continuing the block size $x$, introduced as an integer, to a real number in the range $0<x\le1$, we obtain
\begin{align}
&-\beta f_{\rm 1RSB}(m,q_1,q_0,x)
\nonumber\\
&\quad=\frac{(q-1)\Kt^2}{4}
-\frac{(q-1)\Kz}{2}m^2-\Kz m
\nonumber\\
&\qquad-\frac{(q-1)\Kt^2}{4}\Big[(x-1)q_1^2-xq_0^2\Big]
\nonumber\\
&\qquad-\frac{\Kt^2}{2}\Big[(q+x-1)q_1-xq_0\Big]
\nonumber\\
&\qquad+\frac1x\,E_z\ln E_y\big[\Zone^{\,x}\big].
\label{eq:main}
\end{align}
The order parameters $m$, $q_1$, and $q_0$ and the block size $x$ are determined by the stationarity conditions of this function. Because of the change of sign associated with the limit $n\to0$, the stationary point with respect to $q_1$, $q_0$, and $x$ is not a minimum of the free energy. When the stationarity conditions have several solutions, we compare the free energies and the stability of these solutions. Solutions of the stationarity conditions form families that move continuously with parameters such as the temperature. We call such a family a branch, and name the branches according to the type of solution: the paramagnetic branch (PM branch) with $m=q_0=q_1=0$, the RS ferromagnetic branch (RS-FM branch) with $q_0=q_1=Q$ and $m>0$, the 1RSB spin glass branch (1RSB-SG branch) with $m=q_0=0$ and $q_1>0$, and so on. A sector defined in Sec.~\ref{sec:saddlecond} is a subspace of the order parameters, and a branch is a specific family of solutions in it. For example, the 1RSB-SG branch lies in the SG sector. For the RS-FM branch on the NL, we have $\Kz=\Kt^2$ and $q_0=q_1=Q=m$, so that $H=\Lambda_0=\Lambda_1$. The term with $y_c$ drops out, and the local field becomes $h_c=H\delta_{c,0}+\sqrt H\,z_c$. That is, the coefficient of $\delta_{c,0}$ coincides with the variance.

\subsection{Stationarity conditions}\label{sec:saddlecond}

The stationarity conditions are derived by Gaussian integration by parts, as shown in Appendix~\ref{app:a5}. There appear the one-site weight and the average within a state weighted by $\Zone^x$,
\begin{equation}
w_c=\frac{e^{h_c}}{\Zone},\qquad
\langle\,\cdot\,\rangle_x\equiv\frac{E_y[\Zone^x\,\cdot\,]}{E_y[\Zone^x]}.
\label{eq:xtilt}
\end{equation}
The stationarity condition on the one-body side, obtained by varying Eq.~\eqref{eq:general} with respect to $m_a(c)$ under the constraint $\sum_cm_a(c)=0$, is
\begin{equation}
\rho_a(c)=E_z\big\langle w_c\big\rangle_x
\qquad(c=0,\dots,q-1).
\label{eq:rhoiswc}
\end{equation}
The weight $w_c$, which satisfies $w_c\ge0$ and $\sum_cw_c=1$, is an effective representation of the one-site spin distribution in a pure state. The variable $y$ is an auxiliary variable representing the variation of the local field from state to state. Since the one-replica quantities do not depend on the replica ($m_a=m$), the right-hand side of Eq.~\eqref{eq:rhoiswc} is independent of $a$, and we drop $a$ and write $\rho(c)\equiv E_z\langle w_c\rangle_x$ below.

For $\Kz=0$, i.e., $j_0=0$, all terms containing $m$ in Eq.~\eqref{eq:symf} vanish, and $m$ is not determined by the stationarity conditions. In this case, the local field \eqref{eq:hc} is symmetric with respect to the colors, and Eq.~\eqref{eq:rhoiswc} gives $\rho(c)=1/q$. We therefore take $m=0$, which is consistent with this result. In general, we call the subspace of solutions with zero magnetization ($m=0$) and spin glass order ($q_1>0$) the SG sector, and distinguish it from the paramagnetic solution ($m=q_0=q_1=0$). For $m=0$, all terms containing $\Kz$ vanish, so that the free energy in the SG sector is independent of $\Kz$.

The two-replica overlap distribution $P_{ab}(d)$ takes two values depending on whether $a$ and $b$ are in the same block, i.e., the same state, or in different blocks. We write them as $P_1(d)$ and $P_0(d)$. The values at $d=0$, for which the colors of the two spins coincide, together with $\rho(0)$, are given by
\begin{align}
\rho(0)&=E_z\big\langle w_0\big\rangle_x,
\label{eq:prob0}\\
P_1(0)&=E_z\Big\langle \sum_c w_c\,w_c\Big\rangle_x,
\label{eq:prob1}\\
P_0(0)&=E_z\sum_c \big\langle w_c\big\rangle_x\big\langle w_c\big\rangle_x.
\label{eq:prob2}
\end{align}
Here $\rho(0)$ is the probability that a spin has the ferromagnetic color $c=0$, $P_1(0)$ is the probability that the colors of two spins drawn independently from the same state coincide, and $P_0(0)$ is the probability that the colors of spins drawn from two different states coincide. In $P_1$, the two factors are inside the same $\langle\,\cdot\,\rangle_x$, which corresponds to drawing twice from the same state. In $P_0$, the factors are averaged separately, which corresponds to drawing once from each of two different states. In terms of these quantities, the stationarity conditions are written as
\begin{align}
\rho(0)&=\frac1q+\frac{q-1}{q}\,m,
\label{eq:sadm}\\
P_1(0)&=\frac1q+\frac{q-1}{q}\,q_1,
\label{eq:sadq1}\\
P_0(0)&=\frac1q+\frac{q-1}{q}\,q_0.
\label{eq:sadq0}
\end{align}
The right-hand sides are precisely $\rho_a(0)$ and $P_{ab}(0)$ obtained by substituting Eq.~\eqref{eq:sym} into Eqs.~\eqref{eq:rhodef} and \eqref{eq:Pdef}, and the stationarity conditions require that the definitions of the order parameters hold self-consistently. The components with $c\ne0$ and $d\ne0$ are satisfied automatically, together with the normalization, because the components $c=1,\dots,q-1$ of the local field \eqref{eq:hc} have the same distribution. Therefore, as shown in Appendix~\ref{app:a5}, the color-symmetric ansatz \eqref{eq:sym} is closed under the stationarity conditions. The stationarity condition with respect to $x$ is
\begin{equation}
\begin{split}
&-\frac{(q-1)\Kt^2}{4}\big(q_1^2-q_0^2\big)
-\frac{\Kt^2}{2}\big(q_1-q_0\big)\\
&-\frac{1}{x^2}E_z\ln E_y\big[\Zone^{\,x}\big]+\frac1xE_z\big\langle\ln\Zone\big\rangle_x=0.
\end{split}
\label{eq:sadx}
\end{equation}
As shown in Appendix~\ref{app:a5}, in deriving Eq.~\eqref{eq:sadq1}, the condition with respect to $q_1$ factorizes as
\begin{equation}
(x-1)\Big[-(q-1)q_1-1+q\,E_z\big\langle\textstyle\sum_cw_c^2\big\rangle_x\Big]=0.
\label{eq:factor}
\end{equation}
This condition is satisfied identically for $x=1$ and then does not constrain $q_1$.

\subsection{Special cases}\label{sec:special}

\subsubsection{RS limit ($q_1=q_0=Q$)}\label{sec:RSlimit}
In this case, $\Lambda_1=\Lambda_0$, the $y$ dependence disappears, and so does the $x$ dependence. We obtain
\begin{equation}
\begin{split}
-\beta f_{\rm RS}={}&\frac{(q-1)\Kt^2}{4}
-\frac{(q-1)\Kz}{2}m^2-\Kz m\\
&+\frac{(q-1)\Kt^2}{4}Q^2-\frac{(q-1)\Kt^2}{2}Q\\
&+E_z\ln\sum_ce^{h_c},
\end{split}
\label{eq:RS}
\end{equation}
where $h_c=q\Kz m\,\delta_{c,0}+\sqrt{q\Kt^2Q}\,z_c$. As shown in Appendix~\ref{app:a6}, when the local field is rewritten in terms of Fourier components, this expression coincides without approximation with Eq.~(3.1) of NS, and the stationarity conditions \eqref{eq:sadm} and \eqref{eq:sadq1} are equivalent to $m=E_z[\langle\lambda^r\rangle]$ and $Q=E_z[\langle\lambda^r\rangle\langle\lambda^{q-r}\rangle]$ ($r\ne0$) of NS. For the paramagnetic solution $m=Q=0$, we have $-\beta f=\ln q+(q-1)\Kt^2/4$, in agreement with Eq.~(3.16) of NS.

\begin{figure}[tb]
\centering
\begin{tikzpicture}[x=2.2cm,y=3.0cm,>=stealth,font=\small]
\draw[->] (0,0) -- (3.3,0) node[below] {$\bar j_0$};
\draw[->] (0,0) -- (0,1.55) node[left] {$\bar T$};
\foreach \x in {1,2} \draw (\x,0) -- (\x,-0.03) node[below] {$\x$};
\node[below] at (0,-0.03) {$0$};
\draw (2.714,0) -- (2.714,-0.03) node[below] {$2.714$};
\draw (0,0.5) -- (-0.04,0.5) node[left] {$0.5$};
\draw (0,1) -- (-0.04,1) node[left] {$1$};
\draw (0,0.2741) -- (-0.04,0.2741) node[left] {$0.274$};
\draw[dashed,domain=0.305:1.45,samples=80] plot ({1/\x},\x);
\draw[thick,domain=0.2741:1.3,samples=80] plot ({2*\x+1/(2*\x)},\x);
\draw[thick] (0,0.2741) -- (2.3724,0.2741);
\draw[thick] (2.3724,0.2741) .. controls (2.47,0.15) and (2.6,0.03) .. (2.714,0);
\fill (2.3724,0.2741) circle (1.6pt);
\draw[fill=white] (2,0.5) circle (1.8pt);
\node[above left] at (2,0.5) {$\mathrm M$};
\node at (1.0,0.6) {PM};
\node at (2.95,0.62) {FM};
\node at (1.0,0.13) {SG};
\node[right] at (0.72,1.4) {NL};
\end{tikzpicture}
\caption{Schematic phase diagram of the Potts gauge glass for large $q$ in the RS approximation, after Fig.~3 of NS \cite{Nishimori1983}. The solid curves are first-order transitions. The PM--FM boundary is $\bar j_0=2\bar T+1/(2\bar T)$, and the dashed curve is the NL, $\bar j_0=1/\bar T$. The filled circle is the RS triple point. The open circle at $(2,1/2)$, where the NL meets the PM--FM boundary, is the position of the triple point $\mathrm M$ in 1RSB (Sec.~\ref{sec:largeq}). The temperature $\bar T\simeq0.274$ of the PM--SG transition and the value $\bar j_0\simeq2.714$ of the FM--SG boundary at $\bar T=0$ are those of NS (see Appendix~\ref{app:j5}). The code used to draw this schematic figure was produced with assistance from the generative-AI tools described in Sec.~\ref{sec:methods}.}
\label{fig:NSRS}
\end{figure}
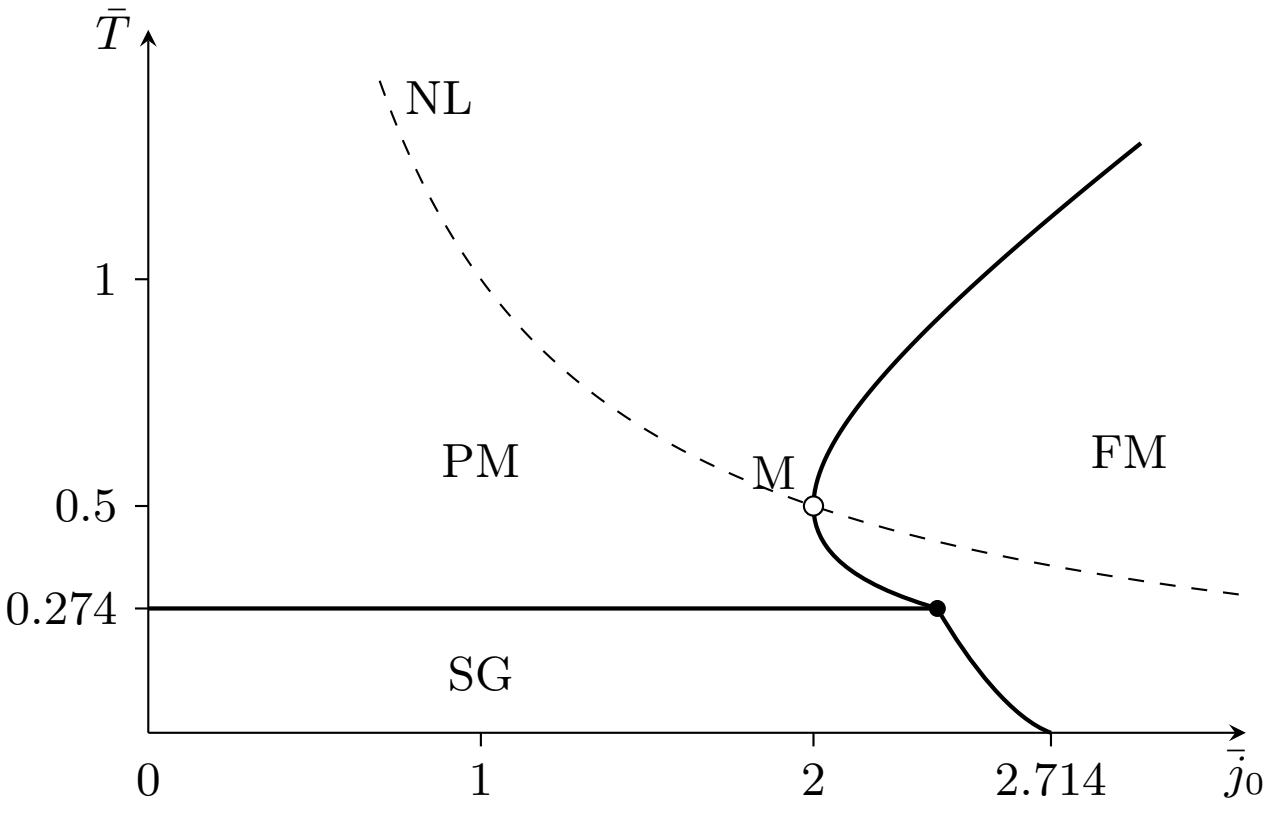

Figure~\ref{fig:NSRS} reproduces schematically the phase diagram for large $q$ obtained by NS from this RS free energy \cite{Nishimori1983}. It is drawn in the variables $\bar j_0$ and $\bar T$ scaled for large $q$ in Eq.~\eqref{eq:largeqscale}, in which the NL is $\bar j_0=1/\bar T$. All transitions are of first order. The NL crosses the PM--FM boundary at $(\bar j_0,\bar T)=(2,1/2)$, but the PM--SG boundary lies at a lower temperature, and the triple point is located off the NL. This is an unusual situation. In the SK model \cite{Sherrington1975,Nishimori1981}, in the Ising $p$-spin model with a ferromagnetic bias \cite{KrzakalaZdeborova2010EPL,Nishimori2026pspin}, and in the RS analysis of the discrete version of the Potts gauge glass \cite{Yamaguchi2015}, the multicritical or triple point lies on the NL. Resolving this anomaly is one of the purposes of the present paper. We show in Sec.~\ref{sec:NLid} that the triple point lies exactly on the NL for any $q>4$ in color-symmetric 1RSB, and in Sec.~\ref{sec:largeq} that, for large $q$, it is located at $(2,1/2)$ and the FM--SG boundary becomes vertical. The condition $q>4$ is imposed because, in 1RSB, the transition is discontinuous only for $q>4$. For $q\le4$, the transition is continuous, as discussed in Secs.~\ref{sec:Meq} and \ref{sec:meaning}.

\subsubsection{Spin glass phase ($q_0=0$)}
Within the SG sector with $m=0$, the present paper treats the branch with $q_0=0$. The conditions $m=0$ and $q_0=0$ satisfy Eqs.~\eqref{eq:sadm} and \eqref{eq:sadq0} identically, because $\langle w_c\rangle_x=1/q$ by symmetry. The free energy is then
\begin{equation}
\begin{split}
-\beta f_{\rm SG}={}&\frac{(q-1)\Kt^2}{4}
-\frac{(q-1)\Kt^2}{4}(x-1)q_1^2\\
&-\frac{\Kt^2(q+x-1)}{2}q_1\\
&+\frac1x\ln E_y\Big[\Big(\sum_ce^{\sqrt{\Lambda_1}y_c}\Big)^x\Big].
\end{split}
\label{eq:SGf}
\end{equation}

\subsubsection{Identity at $x=1$ and the complexity}
Setting $x=1$ in Eq.~\eqref{eq:SGf} and using $E_y[\sum_ce^{\sqrt{\Lambda_1}y_c}]=qe^{\Lambda_1/2}$, we find
\begin{equation}
\begin{split}
-\beta f_{\rm SG}\big|_{x=1}
&=\frac{(q-1)\Kt^2}{4}-\frac{q\Kt^2q_1}{2}+\ln q+\frac{\Lambda_1}{2}\\
&=\ln q+\frac{(q-1)\Kt^2}{4},
\end{split}
\label{eq:x1slice}
\end{equation}
which is independent of $q_1$ and coincides with the free energy of the paramagnetic phase. This is the explicit form, in the present model, of a general property of the 1RSB random first-order transition \cite{Kirkpatrick1987,KirkpatrickWolynes1987,Kirkpatrick1989,Monasson1995}.

The meaning of this identity and the relation between $x$ and the number of states are well known in the general theory of 1RSB \cite{Monasson1995,Kirkpatrick1989,CastellaniCavagna2005,Mezard2009}. Since the present paper only applies these results to the present model, we summarize here the results used in Sec.~\ref{sec:NLid} and later, and give the derivation in Appendix~\ref{app:a7} for the reader's convenience.

We write the number of states with free-energy density around $f$ as $e^{N\Sigma(f)}$ and call $\Sigma(f)\ge0$ the complexity or configurational entropy. Let $\hat\varphi(x)\equiv-\beta f_{\rm 1RSB}(x)$ denote the 1RSB free energy with $q_1$ at its stationary value for each $x$. Then, in the range where the stationary branch corresponds to actual states, the relations
\begin{equation}
x\,\hat\varphi(x)=\Sigma(f^*)-x\beta f^*,\qquad \Sigma'(f^*)=x\beta
\label{eq:xPhi}
\end{equation}
and
\begin{equation}
\Sigma=-x^2\,\frac{\partial\hat\varphi}{\partial x}
\label{eq:SigmaPhi}
\end{equation}
hold. Here $f^*$ is the free energy of the dominant states when the states are counted with the weight $e^{-x\beta Nf}$, and $x\beta$ is the variable conjugate to $f$ in the Legendre transformation of the complexity $\Sigma(f)$. The value $x=1$ corresponds to counting the states with the usual Boltzmann weight, and Eq.~\eqref{eq:xPhi} becomes $\hat\varphi(1)=\Sigma-\beta f^*$.

Two characteristic temperatures appear upon cooling. At the dynamical transition temperature $T_d$, a solution with $q_1\ne0$ first appears at $x=1$. Since Eq.~\eqref{eq:factor} is satisfied identically at $x=1$, $q_1$ is determined there by the condition that the expression in the square brackets of Eq.~\eqref{eq:factor} vanishes. Below $T_d$, the complexity $\Sigma$ of the states that dominate at $x=1$ decreases as the temperature is lowered and vanishes at the static transition temperature, or the Kauzmann temperature, $T_s<T_d$. For $T_s<T<T_d$, exponentially many states with $\Sigma>0$ contribute, and their sum reproduces the paramagnetic free energy. This is the content of Eq.~\eqref{eq:x1slice}. At $T_s$, the stationary value $x^*$ of $x$ is equal to $1$. The free energy and the internal energy are continuous with those of the paramagnetic phase there, and no latent heat appears. For $T<T_s$, the value $x^*<1$ is determined by the condition \eqref{eq:sadx}, which states that the formal complexity vanishes. At $x=1$, Eqs.~\eqref{eq:xPhi} and \eqref{eq:SigmaPhi} give the number of actual states only for $T\ge T_s$, where $x=1$ lies in the range of $x$ with $\Sigma\ge0$. At the static transition point, however, $x^*=1$ and $\Sigma=0$, so that the counting of actual states and the formal 1RSB branch are connected, and the complexity at $x=1$ used for the triple point in Sec.~\ref{sec:NLid} retains its meaning. As is conventional, $T_d$ is determined here by the static 1RSB calculation. It should be distinguished from $T_s$, which is determined by the comparison of equilibrium free energies.

\section{Identity on the Nishimori line and the triple point}\label{sec:NLid}

In this section, we show directly from the free-energy functional that, on the NL, the free-energy difference $\beta(f_{\rm FM}-f_{\rm PM})$ between the RS ferromagnetic and paramagnetic branches is exactly equal to the complexity of the 1RSB spin glass branch at $x=1$ (Sec.~\ref{sec:identity}). This identity implies that the triple point $\mathrm M$ for $q>4$ lies on the NL. We further reduce the conditions that determine the location of $\mathrm M$ to an equation for a single variable, and determine $\mathrm M$ completely from its solution (Sec.~\ref{sec:Meq}).

\subsection{Triple point on the Nishimori line}\label{sec:identity}

We compute the $x$ derivative at $x=1$ of the free energy \eqref{eq:SGf} of the SG branch ($m=q_0=0$), $\sigma\equiv\partial_x(-\beta f_{\rm SG})|_{x=1}$. Since $q_1$ satisfies the stationarity condition, the total and partial derivatives with respect to $x$ coincide. The derivative of $\ln E_y[\Zone^{\,x}]/x$ at $x=1$ is $-\ln E_y[\Zone]+E_y[\Zone\ln\Zone]/E_y[\Zone]$, and hence
\begin{equation}
\begin{split}
\sigma={}&-\frac{(q-1)\Kt^2}{4}q_1^2-\frac{\Kt^2}{2}q_1
-\ln E_y[\Zone]\\
&+\frac{E_y[\Zone\ln \Zone]}{E_y[\Zone]},\qquad
\Zone=\sum_ce^{\sqrt{\Lambda_1}y_c}.
\end{split}
\label{eq:sigma0}
\end{equation}
We rewrite this expression in terms of $\Lambda_1=q\Kt^2q_1$. The local fields $h_c=\sqrt{\Lambda_1}\,y_c$ are independent Gaussian variables with mean $0$ and variance $\Lambda_1$, and we use $h_c$ themselves as the integration variables. We have $E_y[\Zone]=q\,e^{\Lambda_1/2}$. The last term is the average of $\ln\Zone$ over the distribution weighted by $\Zone$. We expand $\Zone=\sum_{c'}e^{h_{c'}}$ and apply to each term the identity
\begin{equation}
e^{h_{c'}-\Lambda/2}\prod_c\frac{e^{-h_c^2/2\Lambda}}{\sqrt{2\pi\Lambda}}
=\prod_c\frac{e^{-(h_c-\Lambda\delta_{c,c'})^2/2\Lambda}}{\sqrt{2\pi\Lambda}},
\label{eq:girsanov}
\end{equation}
which follows by completing the square for the color $c'$. The weight $e^{h_{c'}-\Lambda/2}$ changes the mean of $h_{c'}$ from $0$ to $\Lambda$ and leaves its variance and the distributions of the other fields unchanged. By the color symmetry, the sum over $c'$ is equal to $q\,e^{\Lambda_1/2}$ times the average for $c'=0$, and this factor cancels the denominator. We obtain
\begin{equation}
\begin{split}
&\frac{E_y[\Zone\ln\Zone]}{E_y[\Zone]}\\
&\quad=\int\prod_c\bigg[\frac{\dd h_c}{\sqrt{2\pi\Lambda_1}}\,e^{-(h_c-\Lambda_1\delta_{c,0})^2/2\Lambda_1}\bigg]\ln\sum_ce^{h_c}\\
&\quad\equiv\mathcal L_{\rm NL}(\Lambda_1).
\end{split}
\label{eq:Lfun}
\end{equation}
In terms of standard normal variables $z_c$, this function is written as $\mathcal L_{\rm NL}(\Lambda)=E_z[\ln\sum_ce^{h_c}]$ with $h_c=\Lambda\delta_{c,0}+\sqrt\Lambda\,z_c$. The function $\mathcal L_{\rm NL}(\Lambda)$ is the local free energy for the local field in which the mean and the variance of the field of color $0$ are both equal to $\Lambda$. We thus have
\begin{equation}
\sigma=-\frac{(q-1)\Lambda_1^2}{4q^2\Kt^2}-\frac{(q+1)\Lambda_1}{2q}+\mathcal L_{\rm NL}(\Lambda_1)-\ln q.
\label{eq:sigma}
\end{equation}
By Eq.~\eqref{eq:SigmaPhi}, the complexity at $x=1$ is $\Sigma=-\sigma$. In what follows, we use $\sigma$ as a function of $\Lambda$ also away from the stationary point, and we therefore denote it by a letter different from $\Sigma$, which represents the number of actual states.

We next evaluate the RS-FM branch on the NL \eqref{eq:NL}. On the NL, $\Kz=\Kt^2$, and in RS, $m=Q$. Hence the coefficient of $\delta_{c,0}$ and the variance in the local field \eqref{eq:hc} are both equal to $H=q\Kt^2m\equiv\Lambda$, and the distribution of the local field is the same as that on the right-hand side of Eq.~\eqref{eq:Lfun}. Substituting $\Kz=\Kt^2$ and $Q=m=\Lambda/(q\Kt^2)$ into Eq.~\eqref{eq:RS}, we have
\begin{equation}
-\beta f_{\rm FM}^{\rm NL}
=\frac{(q-1)\Kt^2}{4}-\frac{(q-1)\Lambda^2}{4q^2\Kt^2}-\frac{(q+1)\Lambda}{2q}
+\mathcal L_{\rm NL}(\Lambda),
\end{equation}
and comparison with Eq.~\eqref{eq:sigma} gives
\begin{equation}
\begin{split}
-\beta f_{\rm FM}^{\rm NL}(\Lambda,\Kt)
&=\sigma(\Lambda,\Kt)+\ln q+\frac{(q-1)\Kt^2}{4}\\
&=\sigma+\big(-\beta f_{\rm PM}\big).
\end{split}
\label{eq:identity}
\end{equation}
That is, the dimensionless free-energy difference of the RS-FM branch on the NL relative to the PM branch, $\varphi^{\rm NL}_{\rm FM}-\varphi_{\rm PM}$ with $\varphi\equiv-\beta f$, is exactly the complexity of the 1RSB-SG branch at $x=1$ with the sign reversed, $\sigma=-\Sigma|_{x=1}$. In terms of $f$, we have $\beta\big(f^{\rm NL}_{\rm FM}-f_{\rm PM}\big)=\Sigma|_{x=1}$. This identity leads to the following two properties of the FM branch on the NL.
\begin{enumerate}
\renewcommand{\labelenumi}{(\roman{enumi})}
\item The equality $\varphi^{\rm NL}_{\rm FM}=\varphi_{\rm PM}$, i.e., the degeneracy of PM and FM, is equivalent to $\sigma=0$, i.e., $\Sigma=0$.
\item Since the RS-FM branch is a stationary point with respect to $m$ and $Q$, and hence with respect to $\Lambda$ along $m=Q$, we have $\partial_\Lambda\varphi^{\rm NL}_{\rm FM}=0$. Since $\varphi_{\rm PM}$ does not depend on $\Lambda$, Eq.~\eqref{eq:identity} gives $\partial_\Lambda\sigma=0$.
\end{enumerate}
Therefore, the point on the NL at which the PM and RS-FM branches are degenerate is given by $\Lambda>0$ and $\Kt$ that satisfy $\sigma(\Lambda,\Kt)=0$ and $\partial_\Lambda\sigma(\Lambda,\Kt)=0$ simultaneously.

On the other hand, the static transition at which the 1RSB-SG branch becomes degenerate with the PM branch is determined by the same two conditions. To see this, we expand the free energy of the 1RSB-SG branch around $x=1$. At $x=1$, we have $\varphi_{\rm SG}=\varphi_{\rm PM}$ independently of $q_1$ by Eq.~\eqref{eq:x1slice}, and the first derivative with respect to $x$ is $\sigma$ by definition. Hence, with $\Lambda_1=q\Kt^2q_1$,
\begin{equation}
\varphi_{\rm SG}(q_1,x)=\varphi_{\rm PM}+(x-1)\,\sigma(\Lambda_1,\Kt)+O\big((x-1)^2\big).
\label{eq:SGexpand}
\end{equation}
The nontrivial 1RSB-SG branch with $x<1$ is determined by the stationarity conditions with respect to $q_1$ and $x$. The stationarity condition with respect to $q_1$ becomes $(x-1)\,\partial_{q_1}\sigma+O((x-1)^2)=0$ from Eq.~\eqref{eq:SGexpand}, and the factor $x-1$ in Eq.~\eqref{eq:factor} corresponds to this factor. Exactly at $x=1$, this condition is satisfied identically and does not determine $q_1$, but if we divide it by $x-1$ and then take the limit $x\to1^-$, it becomes $\partial_\Lambda\sigma=0$. The stationarity condition with respect to $x$ is $\sigma+O(x-1)=0$, which becomes $\sigma=0$ as $x^*\to1$. Since the static transition occurs at $x^*=1$ (Sec.~\ref{sec:special}), the static transition point between SG and PM is also determined by $\sigma=0$ and $\partial_\Lambda\sigma=0$.

Since $\sigma$ is a quantity in the SG sector and does not depend on $\Kz$, these two equations determine $\Kt$, i.e., the static transition temperature $T_s$, together with $\Lambda$, independently of $j_0$. In the $(j_0,T)$ phase diagram, the static transition line between PM and SG is a horizontal line at this temperature. The condition for the degeneracy of PM and FM on the NL obtained from (i) and (ii) and the condition for the static transition between PM and SG just obtained are both the simultaneous equations $\sigma=0$ and $\partial_\Lambda\sigma=0$ for $\sigma(\Lambda,\Kt)$ in Eq.~\eqref{eq:sigma}, i.e., exactly the same equations. Therefore their solutions $(\Lambda,\Kt)$ coincide, and the static transition line between PM and SG passes through the point on the NL at which PM and FM are degenerate. The three phases PM, FM, and SG are degenerate at this point. In other words, the triple point $\mathrm M$, as a nontrivial coexistence point in the color-symmetric 1RSB theory, lies exactly on the NL for any $q>4$. Since the same $\Lambda$ appears as $\Lambda=q\Kt^2m$ in the RS-FM branch on the NL and as $\Lambda_1=q\Kt^2q_1$ in the 1RSB-SG branch, we also have $m_{\rm M}=q_{1{\rm M}}$ at $\mathrm M$.

The word ``exactly'' above means that the result holds without numerical approximation within the color-symmetric ansatz \eqref{eq:sym} and 1RSB. We do not claim the absence of saddle points outside the color-symmetric ansatz, as discussed in Sec.~\ref{sec:ansatzstatus}. In RS, the triple point of the Gaussian version deviates from the NL \cite{Nishimori1983,Yamaguchi2015}, as described in Sec.~\ref{sec:RSlimit} and shown in Fig.~\ref{fig:NSRS}. This problem has been resolved by the inclusion of RSB.

Equation \eqref{eq:identity} has a physical interpretation. For $T_s\le T<T_d$, Eq.~\eqref{eq:xPhi} at $x=1$ gives $\varphi_{\rm PM}=\Sigma-\beta f^*$, so that Eq.~\eqref{eq:identity} can be written as $\varphi^{\rm NL}_{\rm FM}=-\beta f^*$. That is, the free energy of the FM branch on the NL is equal to the free energy of a single state that carries the equilibrium distribution of the model with $j_0=0$. For the $p$-spin model, Zdeborov\'a and Krzakala \cite{ZdeborovaKrzakala2010PRB} obtained a relation with the same content from the correspondence between the following of equilibrium states and the FM state on the NL through planting and a gauge transformation. They also stated, with reference to NS, that a similar correspondence exists for glassy Potts models, but did not give the formulas for Potts spins. The derivation in this subsection establishes the relation as an identity for the free-energy functional of color-symmetric 1RSB, without using this correspondence.

\subsection{Equation determining the triple point}\label{sec:Meq}

In summary, the triple point $\mathrm M$ is determined by the solution $(\Lambda,\Kt)=(\Lambda_{\rm M},\Kt_s)$ with $\Lambda>0$ of
\begin{equation}
\sigma(\Lambda,\Kt)=0,\qquad
\frac{\partial\sigma(\Lambda,\Kt)}{\partial\Lambda}=0.
\label{eq:Mcond}
\end{equation}
Here $\Kt_s\equiv1/T_s$ is the inverse temperature of the static transition. The variable $\Kt$ appears only in the first term on the right-hand side of Eq.~\eqref{eq:sigma}, in the form $1/\Kt^2$, and the second equation can be written as an equation linear in $\Kt^2$. We therefore solve the second equation for $\Kt^2$ and substitute the result into the first equation to eliminate $\Kt$. This procedure yields a single equation for $\Lambda$.

To write the solution of the second equation for $\Kt^2$ in a simple form, we use the following identity for the local field on the NL, which holds for arbitrary $\Lambda\ge0$ without using the stationarity conditions:
\begin{equation}
E_z[w_0]=E_z[S_2],
\label{eq:NLlocal}
\end{equation}
where $h_0=\Lambda+\sqrt\Lambda\,z_0$, $h_c=\sqrt\Lambda\,z_c$ ($c\ne0$), $w_c=e^{h_c}/\Zone$, and $S_2\equiv\sum_cw_c^2$. Equation \eqref{eq:NLlocal} can be shown as follows. We choose a color $C$ uniformly from the $q$ colors and, given $C$, generate the local fields by $h_c=\Lambda\delta_{c,C}+\sqrt\Lambda\,z_c$. When the whole set of $q$ local fields $h=(h_0,\dots,h_{q-1})$ is given, the conditional probability that $C=c$ is, by Bayes' formula,
\begin{equation}
P(C=c\mid h)=\frac{P(h\mid C=c)}{\sum_{c'}P(h\mid C=c')}.
\label{eq:Bayes}
\end{equation}
Given $C=c$, the variables $z_{c'}$ are independent standard Gaussian variables, so that each $h_{c'}$ is an independent Gaussian variable with mean $\Lambda\delta_{c',c}$ and variance $\Lambda$. The joint distribution is the product of the distributions of the components,
\begin{equation}
P(h\mid C=c)=\prod_{c'=0}^{q-1}\frac{1}{\sqrt{2\pi\Lambda}}\exp\Big[-\frac{(h_{c'}-\Lambda\delta_{c',c})^2}{2\Lambda}\Big].
\label{eq:Phc}
\end{equation}
The only part of the sum in the exponent that depends on $c$ is $-(h_c-\Lambda)^2/(2\Lambda)+h_c^2/(2\Lambda)=h_c-\Lambda/2$. Therefore $P(h\mid C=c)$ is proportional to $e^{h_c}$ apart from a factor independent of $c$, and Eq.~\eqref{eq:Bayes} gives $P(C=c\mid h)=e^{h_c}/\sum_{c'}e^{h_{c'}}=w_c$. The condition of the NL that the mean and the variance are both equal to $\Lambda$ manifests itself here as the coincidence of the conditional probability with $w_c$. Consequently, the average over $C$ and $h$ satisfies
\begin{equation}
E[w_C]=E\Big[\sum_cP(C=c\mid h)\,w_c\Big]=E\Big[\sum_cw_c^2\Big],
\label{eq:EwC}
\end{equation}
and by the permutation symmetry of colors, both sides are equal to the averages with $C$ fixed to $0$, i.e., to the two sides of Eq.~\eqref{eq:NLlocal}.

The left- and right-hand sides of Eq.~\eqref{eq:NLlocal} are the quantities that give the one-site magnetization and overlap in RS. In other words, Eq.~\eqref{eq:NLlocal} states for the local field the same content as Eq.~\eqref{eq:mQ}, namely that the ferromagnetic and spin glass order parameters are equal on the NL. This is why the stationarity conditions for $m$ and $Q$ coincide below.

We write the local free energy for the local field $h_0=H+\sqrt\Lambda\,z_0$, $h_c=\sqrt\Lambda\,z_c$ ($c\ne0$) as $\mathcal L(H,\Lambda)\equiv E_z[\ln\Zone]$, so that $\mathcal L_{\rm NL}(\Lambda)=\mathcal L(\Lambda,\Lambda)$. Its first derivatives are given by Gaussian integration by parts as $\mathcal L_H=E_z[w_0]$ and $\mathcal L_\Lambda=\frac12E_z[1-S_2]$. Here and in what follows, variables written as subscripts of a function denote partial derivatives, e.g., $\mathcal L_H\equiv\partial\mathcal L/\partial H$. These expressions are shown together with the second derivatives in Eq.~\eqref{eq:Lderivs} of Sec.~\ref{sec:curvnum}. We use them and Eq.~\eqref{eq:NLlocal} in the chain rule $\mathcal L'_{\rm NL}=\mathcal L_H+\mathcal L_\Lambda$, and introduce the known function of $\Lambda$,
\begin{equation}
\mu(\Lambda)\equiv\frac{q\,E_z[w_0]-1}{q-1},
\label{eq:mudef}
\end{equation}
where $h_0=\Lambda+\sqrt\Lambda\,z_0$ and $h_c=\sqrt\Lambda\,z_c$ ($c\ne0$). We then have
\begin{equation}
\mathcal L'_{\rm NL}(\Lambda)=\frac{q+1}{2q}+\frac{q-1}{2q}\,\mu(\Lambda).
\label{eq:LNLprime}
\end{equation}
The function $\mu(\Lambda)$ should be distinguished from the variational variable $m$, and is defined for any $\Lambda$ independently of the stationarity conditions.

Differentiating Eq.~\eqref{eq:sigma} with respect to $\Lambda$ and using Eq.~\eqref{eq:LNLprime}, we can write the second equation of Eq.~\eqref{eq:Mcond} as $-(q-1)\Lambda/(2q^2\Kt^2)+(q-1)\mu(\Lambda)/(2q)=0$, which gives
\begin{equation}
\Kt^2=\frac{\Lambda}{q\,\mu(\Lambda)}.
\label{eq:Kt2sol}
\end{equation}
This is the solution of the second equation for $\Kt^2$ mentioned above. Equation \eqref{eq:Kt2sol} can also be written as $\Lambda=q\Kt^2\mu(\Lambda)$, which is equivalent to the self-consistency condition of the RS-FM branch on the NL. Indeed, since $\rho(0)=E_z[w_0]$ in RS, the stationarity condition \eqref{eq:sadm} for $m$ becomes $m=\mu(\Lambda)$ on the NL, where $h_0=\Lambda+\sqrt\Lambda\,z_0$, and substitution of $\Lambda=q\Kt^2m$ gives $\Lambda=q\Kt^2\mu(\Lambda)$. By Eq.~\eqref{eq:NLlocal}, the stationarity condition for $Q$ gives the same equation, so that $m=Q=q_1$. Substituting Eq.~\eqref{eq:Kt2sol} into the first equation of Eq.~\eqref{eq:Mcond} to eliminate $\Kt$, we obtain a single equation for $\Lambda$,
\begin{equation}
\begin{split}
&W(\Lambda_{\rm M})=\frac{(q-1)\Lambda_{\rm M}}{4q}\,\mu(\Lambda_{\rm M}),\\
&W(\Lambda)\equiv\mathcal L_{\rm NL}(\Lambda)-\ln q-\frac{(q+1)\Lambda}{2q}.
\end{split}
\label{eq:Weq}
\end{equation}
Its nontrivial root determines the triple point completely as
\begin{equation}
\begin{split}
&m_{\rm M}=q_{1{\rm M}}=\mu(\Lambda_{\rm M}),\qquad
\Kt_s^2=\frac{\Lambda_{\rm M}}{q\,\mu(\Lambda_{\rm M})},\\
&T_{\rm M}=\Kt_s^{-1},\qquad j_{0{\rm M}}=\Kt_s.
\end{split}
\label{eq:Mfrom}
\end{equation}
In this way, the determination of the triple point, which in general requires solving the stationarity conditions of the FM and SG branches together with the conditions that the free energies of the three phases are equal, has been reduced to the single equation \eqref{eq:Weq} for the single variable $\Lambda$. The required numerical calculations are therefore only a root search and Gaussian averages.

The existence and the choice of the nontrivial root can be summarized as follows. From Eq.~\eqref{eq:LNLprime}, we have $W'(\Lambda)=\frac{q-1}{2q}\mu(\Lambda)$ and $W(0)=0$. From Eq.~\eqref{eq:NLlocal} and $S_2\ge1/q$, we have $\mu(\Lambda)>0$ for $\Lambda>0$, and hence $W(\Lambda)>0$ for $\Lambda>0$. Since Eq.~\eqref{eq:sigma} can be written as $\sigma(\Lambda,\Kt)=W(\Lambda)-\frac{(q-1)\Lambda^2}{4q^2\Kt^2}$, if we define
\begin{equation}
g(\Lambda)\equiv\frac{(q-1)\Lambda^2}{4q^2\,W(\Lambda)},
\label{eq:gdef}
\end{equation}
then $\sigma$ is negative for $\Kt^2<g(\Lambda)$ and vanishes for $\Kt^2=g(\Lambda)$. The two equations in Eq.~\eqref{eq:Mcond} are then equivalent to $\Kt^2=g(\Lambda)$ and $g'(\Lambda)=0$, so that the triple point corresponds to a stationary point of $g$. On the high-temperature side, where $\Kt^2$ is smaller than the minimum of $g$, we have $\sigma<0$ for all $\Lambda>0$. When $\Kt^2$ reaches the minimum of $g$ upon cooling, the FM branch on the NL becomes degenerate with the PM branch for the first time. Therefore, when there are several roots, we choose as $\Lambda_{\rm M}$ the minimum point that gives
\begin{equation}
\Kt_s^2=\min_{\Lambda>0}g(\Lambda).
\label{eq:gmin}
\end{equation}
This minimum always exists for $q>4$. For small $\Lambda$, the expansion \eqref{eq:muexp} in Appendix~\ref{app:g1} gives $g(\Lambda)=1-\frac{q-4}{3q}\Lambda+O(\Lambda^2)$, so that $g$ decreases from $1$ if $q>4$. For large $\Lambda$, the inequality $\mu\le1$ implies $W(\Lambda)\le\frac{q-1}{2q}\Lambda$, so that $g(\Lambda)\ge\Lambda/(2q)$, and $g$ diverges as $\Lambda\to\infty$. Therefore $g$ takes its minimum at an interior point of the range $\Lambda>0$, and the minimum value is smaller than $1$. For $q=5$ and $7$, $g$ has only one local minimum in the range $0<\Lambda\le60$, and the nontrivial root of Eq.~\eqref{eq:Weq} coincides with this minimum point. We have not shown, however, that the local minimum is unique for general $q$.

Since $g(\Lambda)=\Lambda^2/[2q\int_0^\Lambda\mu(\Lambda')\,\dd\Lambda']$, which follows from $W'=\frac{q-1}{2q}\mu$ and $W(0)=0$, the condition $g''(\Lambda_{\rm M})\ge0$ at the minimum point is equivalent to
\begin{equation}
\lambda_{\mathsf s}(\mathrm M)\equiv1-q\Kt_s^2\,\mu'(\Lambda_{\rm M})\ge0.
\label{eq:lamsdef}
\end{equation}
We call the triple point nondegenerate if $\lambda_{\mathsf s}(\mathrm M)>0$. The quantity $\lambda_{\mathsf s}(\mathrm M)$ is identified in Sec.~\ref{sec:replicon} with the replicon eigenvalue at $\mathrm M$. The choice of the minimum point is also made within the color-symmetric ansatz on the NL and does not include a comparison with solutions outside the ansatz.

For $\Lambda=0$, i.e., the PM solution, we have $\mathcal L_{\rm NL}(0)=\ln q$ and $\mu(0)=0$, and $\sigma(0,\Kt)=\partial_\Lambda\sigma(0,\Kt)=0$ hold for any $\Kt$. That is, $\Lambda=0$ is a trivial solution, and the identity \eqref{eq:identity} can single out the triple point only in the case of a discontinuous transition ($q>4$), for which a nontrivial solution $\Lambda_{\rm M}>0$ exists. For a continuous transition ($q\le4$), the condition for the instability of the PM solution, $\Kt=1$, must be used separately. In this case, the triple point also lies on the NL, at $j_{0\rm M}=T_{\rm M}=1$, but this fact does not follow directly from the identity.

\section{Phase diagram near the triple point: Vertical tangent and curvature}\label{sec:nearM}

In this section, we determine analytically the shape of the FM--SG boundary in the vicinity of $\mathrm M$ and examine whether it is reentrant. Expanding the coexistence condition around $\mathrm M$ to second order, we find that the tangent of the boundary is vertical and that the curvature is determined by the difference between the specific heats of the two phases at $\mathrm M$ (Sec.~\ref{sec:curvature}). The specific heats are given by closed analytical expressions for the second derivatives at the single point $\mathrm M$. For integer $q>4$, we show from these expressions that the difference is positive at a nondegenerate triple point, and we evaluate them numerically (Sec.~\ref{sec:curvnum}). The result is compared with the boundary obtained by direct numerical tracing from the equality of the free energies (Sec.~\ref{sec:bdynum}). Details of the derivation are given in Appendix~\ref{app:curvature}.

\subsection{Formulas for the vertical tangent and the curvature}\label{sec:curvature}

\subsubsection{Two properties at $\mathrm M$}
The slope of the FM--SG boundary at $\mathrm M$ is determined by the ratio of the $T$ and $j_0$ derivatives of the function $F(T,j_0)\equiv f_{\rm FM}-f_{\rm SG}$, whose zero represents the boundary, as shown below. We first establish two properties at $\mathrm M$ that determine these two derivatives.

The first property, which determines $F_T$, is that the entropies of the two phases are equal at $\mathrm M$. Since $\mathrm M$ lies on the NL, the internal energy is given exactly by Eq.~\eqref{eq:NLenergy}. Along the NL, the region above $\mathrm M$ is PM and that below is FM, and Eq.~\eqref{eq:NLenergy} is a continuous function of $\Kz$ only. Hence the internal energies per site of the two phases are equal, $u_{\rm PM}(\mathrm M)=u_{\rm FM}(\mathrm M)$. This equality can also be confirmed directly on the RS-FM branch without using the exact energy. Differentiating Eq.~\eqref{eq:RS} with $(m,Q)$ at their stationary values and $j_0$ fixed, we have $d(-\beta f_{\rm FM})/d\Kt=\frac{q-1}{2}\big[\Kt(1-Q^2)+j_0m^2\big]$, which reduces to the PM value $(q-1)\Kt_s/2$ at $\mathrm M$, where $Q=m$ and $j_0=\Kt_s$. In addition, the PM--SG transition occurs at $x^*=1$ and has no latent heat, as seen in Eq.~\eqref{eq:x1slice} and Appendix~\ref{app:a7}, so that $u_{\rm SG}(\mathrm M)=u_{\rm PM}(\mathrm M)$. Since the free energies of the three phases are also equal at $\mathrm M$, we obtain
\begin{equation}
s_{\rm FM}(\mathrm M)=s_{\rm SG}(\mathrm M).
\label{eq:sM}
\end{equation}
It should be noted that the origins of this equality are different on the FM and SG sides.

The second property, which determines $F_{j_0}$, is that the $j_0$ derivative of the FM free energy does not vanish at $\mathrm M$. When Eq.~\eqref{eq:RS} is differentiated with respect to $\Kz$, the contributions from the $\Kz$ dependence of $(m,Q)$ drop out because $(m,Q)$ is at a stationary point. The variable $\Kz$ appears explicitly in $-\frac{(q-1)\Kz}{2}m^2-\Kz m$ and in the local field $H=q\Kz m$, and the derivative of the local free energy $\mathcal L(H,\Lambda)\equiv E_z[\ln\Zone]$ is $\mathcal L_H=E_z[w_0]$, as given in Eq.~\eqref{eq:Lderivs}. Using the stationarity condition for $m$, $qE_z[w_0]=1+(q-1)m$ in Eq.~\eqref{eq:sadm}, we have
\begin{equation}
\begin{split}
\frac{\partial(-\beta f_{\rm FM})}{\partial\Kz}
&=-\frac{q-1}{2}m^2-m+qm\,E_z[w_0]=\frac{q-1}{2}m^2,\\
\frac{\partial(-\beta f_{\rm FM})}{\partial j_0}&=\frac{(q-1)\Kt}{2}m^2,
\end{split}
\label{eq:dfdj}
\end{equation}
where we used $\Kz=j_0\Kt$. For $q>4$, the transition is discontinuous and $m_{\rm M}\ne0$, so that this quantity does not vanish.

\subsubsection{Vertical tangent}
For the function $F(T,j_0)=f_{\rm FM}(T,j_0)-f_{\rm SG}(T)$ defined above, the boundary is given by $F=0$ and passes through $\mathrm M=(T_{\rm M},j_{0{\rm M}})$. We write $\delta T\equiv T-T_{\rm M}$ and $\delta j_0\equiv j_0-j_{0{\rm M}}$. Since $f=-T\varphi$ and $s=-\partial f/\partial T$, and since $f_{\rm SG}$ does not depend on $j_0$ because $m=0$, the two properties above are written as
\begin{equation}
\begin{gathered}
F_T\big|_{\mathrm M}=-s_{\rm FM}+s_{\rm SG}=0,\\
F_{j_0}\big|_{\mathrm M}=\frac{\partial f_{\rm FM}}{\partial j_0}\bigg|_{\mathrm M}
=-\frac{q-1}{2}m_{\rm M}^2\ne0.
\end{gathered}
\label{eq:FTFj}
\end{equation}
Since $F_{j_0}\ne0$, the implicit function theorem implies that $F=0$ can be solved uniquely as $j_0=j_0(T)$ in the vicinity of $\mathrm M$, and
\begin{equation}
\left.\frac{dj_0}{dT}\right|_{\mathrm M}=-\frac{F_T}{F_{j_0}}\bigg|_{\mathrm M}=0.
\label{eq:vert}
\end{equation}
That is, the FM--SG boundary has a vertical tangent at $\mathrm M$, and
\begin{equation}
\delta j_0=\kappa\,\delta T^2+o(\delta T^2),
\qquad \kappa\equiv\frac12\left.\frac{d^2j_0}{dT^2}\right|_{\mathrm M}.
\label{eq:expansion}
\end{equation}
The coefficient $\kappa$ of the quadratic term is the target of this section. We call it the curvature of the boundary for brevity. The geometric curvature of the boundary in the $(j_0,T)$ plane at $\mathrm M$ is $2|\kappa|$. Since the FM--SG boundary lies at $T<T_{\rm M}$, the derivatives here are one-sided derivatives from the low-temperature side, and $\kappa$ is the second-order coefficient in the phase diagram with coordinates $(j_0,T)$. For a continuous transition with $m_{\rm M}=0$, such as for $q=4$, $F_{j_0}$ also vanishes, and the above argument does not apply as it stands.

\subsubsection{Curvature}
We expand the condition for the boundary, $F(T,j_0(T))=0$, around $\mathrm M$ to second order in $\delta T$. In the two-variable Taylor expansion of $F$,
\begin{equation}
\begin{split}
0={}&F_T\,\delta T+F_{j_0}\,\delta j_0+\frac12F_{TT}\,\delta T^2\\
&+F_{Tj_0}\,\delta T\,\delta j_0+\frac12F_{j_0j_0}\,\delta j_0^2+\cdots,
\end{split}
\end{equation}
there is no first-order term because $F_T|_{\mathrm M}=0$. On the boundary, $\delta j_0=O(\delta T^2)$, and hence the cross term is $O(\delta T^3)$ and the term with $\delta j_0^2$ is $O(\delta T^4)$. Neither term contributes at second order as long as the coefficients are finite, which is discussed in Sec.~\ref{sec:regularity}. Therefore, to the accuracy of $\delta T^2$, only $F_{j_0}\,\delta j_0$ and $\frac12F_{TT}\,\delta T^2$ remain, and we obtain
\begin{equation}
\kappa=-\frac{F_{TT}}{2F_{j_0}}\bigg|_{\mathrm M}.
\label{eq:KFF}
\end{equation}
Differentiating $F_T=-s_{\rm FM}+s_{\rm SG}$ once more with respect to $T$ and using the specific heat $C=T\,\partial s/\partial T$ at fixed $j_0$, we have
\begin{equation}
F_{TT}\big|_{\mathrm M}=\frac{C_{\rm SG}-C_{\rm FM}}{T_{\rm M}}.
\label{eq:FTT}
\end{equation}
The $T$ derivative here is taken at fixed $j_0$. Its difference from the derivative along the boundary, $(\partial s_{\rm FM}/\partial j_0)(dj_0/dT)$, vanishes at $\mathrm M$ by Eq.~\eqref{eq:vert}. Substituting Eqs.~\eqref{eq:FTFj} and \eqref{eq:FTT} into Eq.~\eqref{eq:KFF} and using $T_{\rm M}=\Kt_s^{-1}$, we obtain
\begin{equation}
\kappa=\frac{\Kt_s\,(C_{\rm SG}-C_{\rm FM})|_{\mathrm M}}{(q-1)\,m_{\rm M}^2}.
\label{eq:Kpotts}
\end{equation}
The denominator $(q-1)m_{\rm M}^2$ is twice the value at $\mathrm M$ of $\partial(-\beta f_{\rm FM})/\partial\Kz$, which represents the jump of the quantity conjugate to $j_0$ between the FM and SG phases. Hence
\begin{equation}
\begin{split}
&\text{the boundary bends toward reentrance at second order}\\
&\quad\Longleftrightarrow\ \kappa>0
\ \Longleftrightarrow\ C_{\rm SG}>C_{\rm FM}\ \text{at}\ \mathrm M,
\end{split}
\label{eq:reentcond}
\end{equation}
and the problem is reduced to the sign of the specific-heat difference at the single point $\mathrm M$. The vertical tangent holds irrespective of the sign of $\kappa$. The constraint \eqref{eq:corrineq} from gauge symmetry (Sec.~\ref{sec:gauge}) excludes $\kappa<0$ as long as the boundary determined by the equality of the free energies is the equilibrium boundary, so that the question is whether $\kappa=0$ or $\kappa>0$. If $\kappa=0$, the shape of the boundary is determined by the terms of third or higher order. If $\kappa>0$, when the temperature is lowered with $j_0$ fixed at a value $j_{0{\rm M}}+\eta$ slightly larger than $j_{0{\rm M}}$, the system goes through PM, FM, and SG in this order, and the transition from FM to SG occurs at $T_{\rm M}-T\simeq\sqrt{\eta/\kappa}$.

\subsubsection{Regularity of the expansion}\label{sec:regularity}
The above expansion requires that $f_{\rm FM}(T,j_0)$ be twice differentiable with respect to $(T,j_0)$ in the vicinity of $\mathrm M$. Since $f_{\rm FM}$ is the value of the free energy made stationary with respect to the variational variables $(m,Q)$, it suffices that the stationary solution $(m^*,Q^*)$ be a smooth function of $(T,j_0)$. By the implicit function theorem, this holds if the Hessian $\mathsf H_{\rm FM}$ with respect to $(m,Q)$ at the stationary point is nondegenerate. As shown in Appendix~\ref{app:e5}, the determinant at $\mathrm M$ is $\det\mathsf H_{\rm FM}=-\frac12\big[(q-1)\Kt_s^2\big]^2\lambda_{\mathsf s}(\mathrm M)\,\nu$ with the positive number $\nu$ defined in Eq.~\eqref{eq:nudef}, so that the Hessian is nondegenerate if $\lambda_{\mathsf s}(\mathrm M)>0$. Numerically, $\det\mathsf H_{\rm FM}=-0.0152$ for $q=5$ and $-0.296$ for $q=7$.

On the SG side, the stationarity condition for $q_1$ factorizes as $(x-1)G=0$, as in Eq.~\eqref{eq:factor}, and does not determine $q_1$ at $x=1$. We therefore define the SG branch with $x<1$ as the solution of $G(\Kt,x,q_1)=0$, from which the factor $x-1$ has been removed, together with the stationarity condition with respect to $x$, $\varphi_x=0$. Here $\varphi$ stands for $\varphi_{\rm SG}(\Kt,x,q_1)=-\beta f_{\rm SG}$ in Eq.~\eqref{eq:SGf}, and the function $G$ is $\Kt^2/2$ times the expression in the square brackets in Eq.~\eqref{eq:factor}, as given in Eq.~\eqref{eq:EfactorG} of the Appendix. Since $\varphi_{xq_1}=0$ at $\mathrm M$, as shown in Appendix~\ref{app:e3}, the Jacobian matrix of these two equations with respect to $(q_1,x)$ is triangular, and its determinant is $G_{q_1}\varphi_{xx}$. At $x=1$, Eq.~\eqref{eq:girsanov} allows us to write $G=\frac{(q-1)\Kt^2}{2}\big[\mu(q\Kt^2q_1)-q_1\big]$, so that
\begin{equation}
\begin{split}
G_{q_1}\big|_{\mathrm M}&=-\frac{(q-1)\Kt_s^2}{2}\Big[1-q\Kt_s^2\,\mu'(\Lambda_{\rm M})\Big]\\
&=-\frac{(q-1)\Kt_s^2}{2}\,\lambda_{\mathsf s}(\mathrm M).
\end{split}
\label{eq:Gq1M}
\end{equation}
Here $\lambda_{\mathsf s}(\mathrm M)$ is the quantity defined in Eq.~\eqref{eq:lamsdef}, which is the replicon eigenvalue at $\mathrm M$ for the eigenvector proportional to the vector $\mathsf s$ of Eq.~\eqref{eq:edef}, as derived in Sec.~\ref{sec:replicon}. The equality of $\lambda_{\mathsf s}(\mathrm M)$ and this replicon eigenvalue follows from the fact that $\mu'(\Lambda)$ is equal to the eigenvalue of the replicon matrix for this eigenvector, as shown in Appendix~\ref{app:dbranch}. Numerically, $\lambda_{\mathsf s}(\mathrm M)=0.0133$ for $q=5$ and $0.0571$ for $q=7$, and $\varphi_{xx}|_{\mathrm M}=0.00314$ for $q=5$ and $0.0614$ for $q=7$, which are all positive. Therefore, by the implicit function theorem, the SG branch is uniquely determined as a smooth branch through $\mathrm M$, and the derivatives of $q_1$ and $x^*$ with respect to $\Kt$ are finite. In addition, since $\varphi_{\Kt x}|_{\mathrm M}>0$ from Eq.~\eqref{eq:PhiKx} in Sec.~\ref{sec:curvnum}, we have $dx^*/d\Kt=-\varphi_{\Kt x}/\varphi_{xx}<0$, and this branch enters the region $x^*<1$ on the low-temperature side.

The regularity of the expansion on the SG side is thus reduced to the condition that neither the replicon eigenvalue nor $\varphi_{xx}$ vanishes. For integer $q>4$, the inequality $\varphi_{xx}|_{\mathrm M}>0$ is derived in Sec.~\ref{sec:signproof}, so that the regularity of both branches is reduced to the single condition $\lambda_{\mathsf s}(\mathrm M)>0$, i.e., to the nondegeneracy of the minimum of $g$ in Eq.~\eqref{eq:gmin}.

\subsection{Specific-heat difference and the value of the curvature}\label{sec:curvnum}

We evaluate the right-hand side of Eq.~\eqref{eq:Kpotts} at the single point $\mathrm M$ without tracing the boundary numerically. The specific heats of the two phases are written as closed analytical expressions for second derivatives. For integer $q$, the sign of their difference is determined analytically, and the expressions are then evaluated numerically at $\mathrm M$. The comparison with the result of direct numerical tracing of the boundary is carried out in Sec.~\ref{sec:bdynum}.

\subsubsection{FM side}
We write the RS free energy \eqref{eq:RS} as $\varphi_{\rm FM}(m,Q;\Kt,j_0)$ and define the function with $(m,Q)$ at their stationary values as
\begin{equation}
\hat\varphi_{\rm FM}(\Kt,j_0)\equiv\varphi_{\rm FM}\big(m^*(\Kt,j_0),Q^*(\Kt,j_0);\Kt,j_0\big).
\label{eq:hvFM}
\end{equation}
By the same procedure as in the paper on the $p$-spin model \cite{Nishimori2026pspin}, we differentiate the stationarity conditions with respect to $\Kt$ and eliminate the $\Kt$ derivatives of $(m^*,Q^*)$ to obtain
\begin{equation}
\begin{split}
&C_{\rm FM}=\Kt_s^2\,\frac{d^2\hat\varphi_{\rm FM}}{d\Kt^2}
=\Kt_s^2\Big[\varphi_{\Kt\Kt}
-\bm v^{\!\top}\mathsf H_{\rm FM}^{-1}\bm v\Big],\\
&\bm v=\begin{pmatrix}\varphi_{m\Kt}\\ \varphi_{Q\Kt}\end{pmatrix},
\qquad
\mathsf H_{\rm FM}=\begin{pmatrix}\varphi_{mm}&\varphi_{mQ}\\ \varphi_{mQ}&\varphi_{QQ}\end{pmatrix}.
\end{split}
\label{eq:CFMonshell}
\end{equation}
Here $\varphi$ in the partial derivatives stands for $\varphi_{\rm FM}$, and the right-hand side is evaluated at $\mathrm M$. The second term is the contribution from the movement of $(m,Q)$ with $\Kt$. Each of the six partial derivatives is the sum of two terms. One is obtained by differentiating the polynomial part of Eq.~\eqref{eq:RS} directly. The other is obtained by differentiating the last term of Eq.~\eqref{eq:RS}, i.e., the local free energy $\mathcal L(H,\Lambda)=E_z[\ln\Zone]$ introduced in Sec.~\ref{sec:Meq}, by the chain rule with $H=qj_0\Kt m$ and $\Lambda=q\Kt^2Q$. As shown in Appendix~\ref{app:e1}, the first and second derivatives of $\mathcal L$ are given by
\begin{equation}
\begin{aligned}
\mathcal L_H&=E_z[w_0],\qquad
\mathcal L_{HH}=E_z[w_0-w_0^2],\\
\mathcal L_\Lambda&=\tfrac12E_z[1-S_2],\qquad
\mathcal L_{H\Lambda}=-E_z[w_0^2-w_0S_2],\\
\mathcal L_{\Lambda\Lambda}&=-\tfrac12E_z[S_2-4S_3+3S_2^2],
\end{aligned}
\label{eq:Lderivs}
\end{equation}
where $S_3\equiv\sum_cw_c^3$, and the local field at $\mathrm M$ is $h_c=\Lambda_{\rm M}\delta_{c,0}+\sqrt{\Lambda_{\rm M}}\,z_c$. All six partial derivatives are therefore written in terms of these Gaussian averages, and the explicit forms of the derivatives are given in Eqs.~\eqref{eq:phimm}--\eqref{eq:phiKK} of Appendix~\ref{app:e2}.

\subsubsection{SG side}
We set $m=q_0=0$ and consider the function
\begin{equation}
\hat\varphi_{\rm SG}(\Kt,x)\equiv\varphi_{\rm SG}\big(\Kt,x,q_1(\Kt,x)\big)
\label{eq:PhiHat}
\end{equation}
with $q_1$ determined by its stationarity condition. The physical SG branch is the one along $x^*(\Kt)$ determined further by the stationarity condition with respect to $x$,
\begin{equation}
\hat\varphi_x\big(\Kt,x^*(\Kt)\big)=0.
\label{eq:xstar}
\end{equation}
Here and in what follows in this section, $\hat\varphi$ without the label of a phase stands for $\hat\varphi_{\rm SG}$, and its subscripts denote partial derivatives with respect to $(\Kt,x)$. The specific heat requires the second total derivative along this branch. The first derivative is $d\hat\varphi/d\Kt=\hat\varphi_{\Kt}$ by Eq.~\eqref{eq:xstar}. Differentiating once more and using $dx^*/d\Kt=-\hat\varphi_{\Kt x}/\hat\varphi_{xx}$, which follows from the $\Kt$ derivative of Eq.~\eqref{eq:xstar}, we have
\begin{equation}
\frac{d^2\hat\varphi}{d\Kt^2}
=\hat\varphi_{\Kt\Kt}-\frac{\hat\varphi_{\Kt x}^2}{\hat\varphi_{xx}}.
\label{eq:envelope2nd}
\end{equation}
The second term is the contribution from the movement of $x^*$ with $\Kt$.

The first term is obtained from the identity at $x=1$. Equation \eqref{eq:x1slice} is an identity in $\Kt$,
\begin{equation}
\hat\varphi_{\rm SG}(\Kt,1)=-\beta f_{\rm PM}(\Kt)\qquad\text{for any }\Kt,
\label{eq:x1beta}
\end{equation}
which can be differentiated twice with $x$ fixed at $1$. At $\mathrm M$, where $x^*=1$, we have $\hat\varphi_{\Kt\Kt}=d^2(-\beta f_{\rm PM})/d\Kt^2$. Therefore
\begin{equation}
\begin{gathered}
C_{\rm SG}(\mathrm M)=C_{\rm PM}(\mathrm M)
-\Kt_s^2\,\frac{\hat\varphi_{\Kt x}^2}{\hat\varphi_{xx}}\bigg|_{\mathrm M},\\
C_{\rm PM}=\frac{(q-1)\Kt^2}{2}.
\end{gathered}
\label{eq:CSGbound}
\end{equation}
For integer $q>4$, we show in Sec.~\ref{sec:signproof} that $\hat\varphi_{xx}|_{\mathrm M}>0$ if the triple point is nondegenerate. Since $\hat\varphi_{\Kt x}|_{\mathrm M}>0$ from Eq.~\eqref{eq:PhiKx} below, it follows that $C_{\rm SG}(\mathrm M)<C_{\rm PM}(\mathrm M)$. The specific heat can jump at the static transition even though the free energy and its first derivative are continuous, and the second term of Eq.~\eqref{eq:CSGbound} is this jump.

Furthermore, as shown in Eq.~\eqref{eq:factor}, the stationarity condition for $q_1$ factorizes as $\varphi_{q_1}=(x-1)G$. At $\mathrm M$, $x=1$ and $G=0$, so that both $\varphi_{xq_1}=G+(x-1)G_x$ and $\varphi_{\Kt q_1}=(x-1)G_{\Kt}$ vanish, and $\hat\varphi_{\Kt x}$ and $\hat\varphi_{xx}$ coincide with the partial derivatives at fixed $q_1$. As shown in Appendix~\ref{app:e3}, they are given by
\begin{align}
\hat\varphi_{\Kt x}\big|_{\mathrm M}&=\frac{(q-1)\Kt_s}{2}\,q_{1{\rm M}}^2,
\label{eq:PhiKx}\\
\hat\varphi_{xx}\big|_{\mathrm M}&=
\mathrm{Var}\big[\ln\Zone\big]-\frac{(q-1)\Kt_s^2}{2}q_{1{\rm M}}^2-\Kt_s^2q_{1{\rm M}},
\label{eq:Phixx}
\end{align}
where $\mathrm{Var}[\ln\Zone]$ is the variance of $\ln\Zone$ at $\mathrm M$. On the SG side, where $m=0$ and $\Lambda_0=0$ in Eq.~\eqref{eq:hc}, the average at $\mathrm M$ is taken over independent local fields $h_c$ with mean $0$ and variance $\Lambda_{\rm M}$, with the weight $\Zone$. By Eq.~\eqref{eq:girsanov}, this average of a function invariant under permutations of the colors, such as $\ln\Zone$, is equal to the average $E_z$ over the local field on the FM side, as shown in Appendix~\ref{app:e3}. We therefore have $\mathrm{Var}[\ln\Zone]=E_z[(\ln\Zone)^2]-E_z[\ln\Zone]^2$. Combining these results, we obtain
\begin{equation}
\begin{split}
C_{\rm SG}={}&\frac{(q-1)\Kt_s^2}{2}\\
&-\Kt_s^2\,\frac{\big[\tfrac{(q-1)\Kt_s}{2}q_{1{\rm M}}^2\big]^2}
{\mathrm{Var}[\ln\Zone]-\tfrac{(q-1)\Kt_s^2}{2}q_{1{\rm M}}^2-\Kt_s^2q_{1{\rm M}}}.
\end{split}
\label{eq:CSGfinal}
\end{equation}
Apart from the parameters at $\mathrm M$, this expression contains only the first two moments of $\ln\Zone$.

\subsubsection{Sign of the specific-heat difference for integer $q$}\label{sec:signproof}
For integer $q>4$, the ordering $C_{\rm FM}<C_{\rm SG}<C_{\rm PM}$ at $\mathrm M$ follows from Eqs.~\eqref{eq:CFMonshell} and \eqref{eq:CSGbound} without numerical evaluation if the triple point is nondegenerate, i.e., if $\lambda_{\mathsf s}(\mathrm M)>0$ in Eq.~\eqref{eq:lamsdef}. We outline the derivation here and give the details in Appendix~\ref{app:e5}.

We define two numbers at $\mathrm M$ by
\begin{equation}
\begin{split}
\Theta&\equiv(q-1)\Kt_s^2m_{\rm M}^2=\frac{q-1}{q}\Lambda_{\rm M}m_{\rm M},\\
\nu&\equiv1-\frac{q^2\Kt_s^2}{q-1}E_z\big[S_2-3S_3+2S_2^2\big]\\
&=\lambda_{\mathsf s}(\mathrm M)+\frac{q^2\Kt_s^2}{q-1}E_z\big[S_3-S_2^2\big],
\end{split}
\label{eq:nudef}
\end{equation}
where the last expression uses $\mu'(\Lambda)=\frac{q}{q-1}E_z[S_2-2S_3+S_2^2]$, shown in Eq.~\eqref{eq:muprimeB} of Appendix~\ref{app:e1}. Since $S_3-S_2^2=\sum_cw_c(w_c-S_2)^2$ is positive unless all $w_c$ are equal, and since $\lambda_{\mathsf s}(\mathrm M)\ge0$ at the minimum point of $g$, we have $\nu>0$. On the NL, the relations $E_z[w_0^2]=E_z[S_3]$ and $E_z[w_0S_2]=E_z[S_2^2]$ hold for the same reason as Eq.~\eqref{eq:NLlocal}. With these relations, Eqs.~\eqref{eq:CFMonshell} and \eqref{eq:CSGbound} reduce to
\begin{equation}
C_{\rm PM}-C_{\rm FM}=\Theta\Big(\frac1\nu-\frac12\Big),\qquad
C_{\rm PM}-C_{\rm SG}=\frac{\Theta^2}{4\,\hat\varphi_{xx}},
\label{eq:Cdiffs}
\end{equation}
where $\hat\varphi_{xx}$ is the value at $\mathrm M$ given in Eq.~\eqref{eq:Phixx}. The positivity of this denominator is established in Eq.~\eqref{eq:phixxbound} below, independently of Eq.~\eqref{eq:Cdiffs}.

We next introduce two functions of the local field,
\begin{equation}
\begin{split}
V&\equiv\ln\Zone-\bar h,\qquad \bar h\equiv\frac1q\sum_ch_c,\\
U&\equiv\sum_ch_cw_c-\bar h-\frac{q-1}{q}\Lambda_{\rm M},
\end{split}
\label{eq:UVdef}
\end{equation}
and write their variances and covariance with respect to $E_z$ as $\mathrm{Var}[V]=E_z[V^2]-E_z[V]^2$ and $\mathrm{Cov}(V,U)=E_z[VU]-E_z[V]E_z[U]$. Gaussian integration by parts gives
\begin{equation}
\begin{gathered}
E_z[U]=0,\qquad \mathrm{Cov}(V,U)=\Theta,\\
\mathrm{Var}[U]=\Theta\,(2-\nu),\qquad
\hat\varphi_{xx}=\mathrm{Var}[V]-\frac\Theta2.
\end{gathered}
\label{eq:covid}
\end{equation}
The last relation is Eq.~\eqref{eq:Phixx} rewritten with $\mathrm{Var}[\ln\Zone]=\mathrm{Var}[V]+\Lambda_{\rm M}/q$, which holds because $\bar h$ is independent of the differences $h_c-\bar h$. Taking the difference of the two equations in Eq.~\eqref{eq:Cdiffs} and using Eq.~\eqref{eq:covid}, we obtain
\begin{equation}
C_{\rm SG}-C_{\rm FM}
=\frac{\mathrm{Var}[V]\,\mathrm{Var}[U]-\mathrm{Cov}(V,U)^2}{2\,\nu\,\hat\varphi_{xx}}.
\label{eq:dCcov}
\end{equation}
The numerator is positive by the Cauchy--Schwarz inequality, in which the equality is excluded because $V$ and $U$ are not linearly related. The same inequality gives $\mathrm{Var}[V]>\Theta/(2-\nu)$, and therefore
\begin{equation}
\hat\varphi_{xx}\big|_{\mathrm M}>\frac{\Theta\,\nu}{2\,(2-\nu)}>0.
\label{eq:phixxbound}
\end{equation}
From Eqs.~\eqref{eq:Cdiffs}, \eqref{eq:dCcov}, and \eqref{eq:phixxbound}, we conclude that, for integer $q>4$ at a nondegenerate triple point,
\begin{equation}
C_{\rm FM}<C_{\rm SG}<C_{\rm PM},\qquad \kappa>0.
\label{eq:ordering}
\end{equation}
By Eq.~\eqref{eq:reentcond}, this result shows analytically that the phase boundary between RS-FM and 1RSB-SG is reentrant in the vicinity of the triple point.

The scope of this result is as follows. The integration by parts and the Cauchy--Schwarz inequality are applied to the Gaussian field with $q$ components, so that the derivation is restricted to integer $q$. The result concerns the RS-FM branch and the color-symmetric 1RSB-SG branch that meet at $\mathrm M$ and does not exclude other saddle points. The condition $\lambda_{\mathsf s}(\mathrm M)>0$ is needed for the regularity of the two branches discussed in Sec.~\ref{sec:regularity}, and we have not proven it for all integers $q>4$. It holds for sufficiently large integer $q$, for which $\lambda_{\mathsf s}(\mathrm M)\to1$, as shown in Appendix~\ref{app:j8}. Numerically, $\lambda_{\mathsf s}(\mathrm M)$ increases monotonically from $0.0133$ at $q=5$ to $0.333$ at $q=40$ for the twelve integer values of $q$ listed in Table~\ref{tab:covcheck} of Appendix~\ref{app:e5}.

\subsubsection{Numerical results}
The numerical values are shown in Table~\ref{tab:curv}. For integer $q$, they serve as a verification of the result of Sec.~\ref{sec:signproof} and give the magnitude of the curvature. For both $q=5$ and $7$, the triple point is nondegenerate, as seen from the values of $\lambda_{\mathsf s}(\mathrm M)$ quoted in Sec.~\ref{sec:regularity}, and we find $C_{\rm FM}<C_{\rm SG}<C_{\rm PM}$, i.e., $\kappa>0$, in agreement with Eq.~\eqref{eq:ordering}. The boundary is therefore reentrant. As described in Appendix~\ref{app:e5}, the relations for $U$ in Eq.~\eqref{eq:covid} were also confirmed by product Gauss--Hermite quadrature for $q=5$, $6$, $7$, and $8$. The order $C_{\rm FM}<C_{\rm SG}<C_{\rm PM}$ is also consistent with the upper bound \eqref{eq:Cbound} on the specific heat on the NL. This upper bound is $C\le(q-1)\Kt^2/2$ per site, which is saturated by $C_{\rm PM}$. The decrease of $\kappa$ from $0.904$ to $0.203$ as $q$ goes from $5$ to $7$ occurs because the denominator $(q-1)m_{\rm M}^2$ increases rapidly from $0.068$ to $0.57$, although $C_{\rm SG}-C_{\rm FM}$ also increases.

\begin{table}[tb]
\caption{Specific heats and the curvature $\kappa$ at $\mathrm M$. The specific heats are the values per site at fixed $j_0$ in units of $\Jt/q=1$. The numbers have been obtained by the quadrature of the Laplace-transform representation described in Appendix~\ref{app:f5}.}
\label{tab:curv}
\begin{ruledtabular}
\begin{tabular}{lccccc}
$q$ & $C_{\rm FM}$ & $C_{\rm SG}$ & $C_{\rm PM}$ & $C_{\rm SG}-C_{\rm FM}$ & $\kappa$\\
\hline
5 & 1.547208 & 1.609195 & 1.963991 & $+0.061987$ & $+0.90428$\\
7 & 1.513410 & 1.634755 & 2.705967 & $+0.121345$ & $+0.20267$\\
\end{tabular}
\end{ruledtabular}
\end{table}

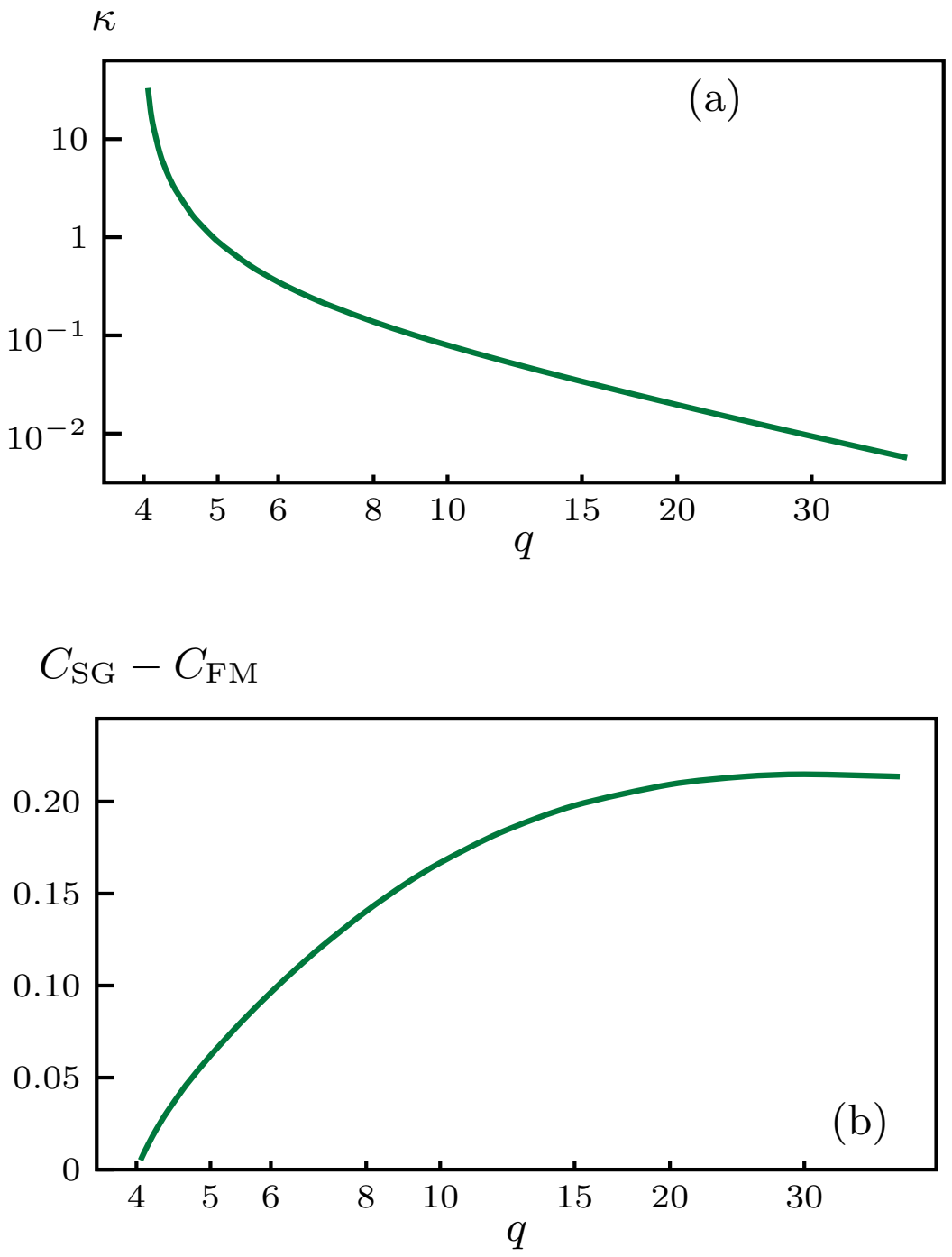
\begin{figure}[tb]
\centering
\begin{tikzpicture}[x=5.6cm,y=0.72cm]
\draw[thick] (0.55,-2.5) rectangle (1.65,1.8);
\foreach \xx/\lb in {0.60206/4, 0.69897/5, 0.77815/6, 0.90309/8, 1/10,
                     1.17609/15, 1.30103/20, 1.47712/30}
  {\draw[thick] (\xx,-2.5)--(\xx,-2.42); \node[below,font=\scriptsize] at (\xx,-2.5) {\lb};}
\foreach \yy/\lb in {-2/{$10^{-2}$}, -1/{$10^{-1}$}, 0/{$1$}, 1/{$10$}}
  {\draw[thick] (0.55,\yy)--(0.573,\yy); \node[left,font=\scriptsize] at (0.55,\yy) {\lb};}
\node[below,font=\small] at (1.10,-2.85) {$q$};
\node[above,font=\small] at (0.55,1.95) {$\kappa$};
\draw[very thick,cBD] plot[smooth] coordinates
  {(0.6075,1.5200) (0.6128,1.1964) (0.6232,0.8545) (0.6335,0.6425)
   (0.6435,0.4858) (0.6628,0.2563) (0.6721,0.1668) (0.6990,-0.0437)
   (0.7404,-0.2851) (0.7782,-0.4554) (0.8129,-0.5866) (0.8451,-0.6932)
   (0.9031,-0.8612) (0.9542,-0.9920) (1.0000,-1.0999) (1.0792,-1.2729)
   (1.1761,-1.4692) (1.3010,-1.70736) (1.3979,-1.88500) (1.4771,-2.02705)
   (1.6021,-2.24728)};
\node[font=\small] at (1.35,1.4) {(a)};
\end{tikzpicture}

\vspace{4mm}
\begin{tikzpicture}[x=5.6cm,y=13.5cm]
\draw[thick] (0.55,0) rectangle (1.65,0.245);
\foreach \xx/\lb in {0.60206/4, 0.69897/5, 0.77815/6, 0.90309/8, 1/10,
                     1.17609/15, 1.30103/20, 1.47712/30}
  {\draw[thick] (\xx,0)--(\xx,0.0045); \node[below,font=\scriptsize] at (\xx,0) {\lb};}
\foreach \yy/\lb in {0/0, 0.05/0.05, 0.10/0.10, 0.15/0.15, 0.20/0.20}
  {\draw[thick] (0.55,\yy)--(0.573,\yy); \node[left,font=\scriptsize] at (0.55,\yy) {\lb};}
\node[below,font=\small] at (1.10,-0.020) {$q$};
\node[above,font=\small] at (0.62,0.256) {$C_{\rm SG}-C_{\rm FM}$};
\draw[very thick,cBD] plot[smooth] coordinates
  {(0.6075,0.00512) (0.6128,0.00983) (0.6232,0.01822) (0.6335,0.02556)
   (0.6435,0.03210) (0.6628,0.04348) (0.6721,0.04854) (0.6990,0.06199)
   (0.7404,0.08065) (0.7782,0.09627) (0.8129,0.10970) (0.8451,0.12135)
   (0.9031,0.14043) (0.9542,0.15518) (1.0000,0.16673) (1.0792,0.18320)
   (1.1761,0.19784) (1.3010,0.209266) (1.3979,0.213568) (1.4771,0.214795)
   (1.6021,0.213559)};
\node[font=\small] at (1.55,0.025) {(b)};
\end{tikzpicture}
\caption{Dependence on $q$ of (a) the curvature $\kappa$, on a double logarithmic scale, and (b) the specific-heat difference at $\mathrm M$, with a logarithmic scale for the horizontal axis only. The curves connect 21 points in the range $4.05\le q\le40$ computed by the Laplace-transform representation described in Appendix~\ref{app:f5}. The specific-heat difference in (b) tends to zero as $q\to4^+$ and has a maximum of about $0.215$ near $q\simeq30$ in the range examined. The numerical data and plotting code used to generate this figure were produced with assistance from the generative-AI tools described in Sec.~\ref{sec:methods}.}
\label{fig:qdep}
\end{figure}

\subsubsection{Dependence on $q$}
The above calculation does not require $q$ to be an integer. Using the fact that the $q-1$ components with $c\ne0$ are independent and identically distributed, we rewrite the inverse powers of $\Zone$ and $\ln\Zone$ by the Laplace transformation. The $q$-dimensional Gaussian integrals then become the $(q-1)$th powers of one-dimensional integrals, and $q$ can be treated as a continuous variable. The method is described in Appendix~\ref{app:f5}. The computational cost does not depend on $q$. The result of a scan over $4<q\le40$ by this method is shown in Fig.~\ref{fig:qdep}. We found $\kappa>0$ at all 21 points computed. For the twelve integer values of $q$ among them, the triple point is nondegenerate and the positive sign is the one derived in Sec.~\ref{sec:signproof}. For noninteger $q$, to which that derivation does not apply, this is a confirmation at a finite number of points and not a proof that the sign does not change over the whole interval.

The behavior at both ends can be obtained analytically. The side $q\to4$ is treated in Appendices~\ref{app:g1}--\ref{app:g3}, and the side of large $q$ in Appendix~\ref{app:j7}. As $q\to4^+$, with $\epsilon\equiv q-4$, we have $m_{\rm M}=\epsilon/7+O(\epsilon^2)$ and $C_{\rm SG}-C_{\rm FM}=\frac{3}{28}\epsilon+O(\epsilon^2)$, and the curvature diverges as
\begin{equation}
\kappa=\frac{7}{4\epsilon}-\frac{3379}{1680}+O(\epsilon).
\label{eq:kappaeps-main}
\end{equation}
The specific-heat difference tends to zero, but the denominator $(q-1)m_{\rm M}^2\propto\epsilon^2$ vanishes at one order higher. This divergence reflects the fact that the transition becomes continuous at $q=4$, where $m_{\rm M}\to0$ and the premise $F_{j_0}\ne0$ of the argument for the vertical tangent breaks down. It should be noted that the results for noninteger $q$ are obtained by extending the Gaussian-integral representation of the color-symmetric free energy with $q$ regarded as a real parameter. The model itself and the arguments using gauge symmetry concern integer values of $q$.

For large $q$, we have $\Kt_s\sim2\sqrt{\ln q/q}$, as shown in Sec.~\ref{sec:largeq}. For integer $q\to\infty$, the minimum point of $g$ in Eq.~\eqref{eq:gmin} satisfies $\Lambda_{\rm M}\sim4\ln q$ and $m_{\rm M}\to1$, as shown in Appendix~\ref{app:j8}, and Eq.~\eqref{eq:Kpotts} gives
\begin{equation}
\kappa(q)=\frac{2\,\Delta C(q)\sqrt{\ln q}}{q^{3/2}}\,[1+o(1)],\qquad \Delta C\equiv C_{\rm SG}-C_{\rm FM}.
\label{eq:Klargeq-main}
\end{equation}
The asymptotic form of $\Delta C(q)$ is not determined by the scan over $q\le40$, and hence the law of decay of $\kappa$ is not determined either. The quantity to be compared directly with the leading-order phase diagram, in which the boundary is a vertical line, is the curvature in the variables scaled for large $q$, $\bar\kappa=(q/\ln q)^{3/2}\kappa$. For integer $q$, the relations of Sec.~\ref{sec:signproof} combined with the Poincar\'e inequality for Gaussian variables give $0<\Delta C<\Theta(1-\nu)/\nu$, from which $\Delta C\to0$ and $\bar\kappa\to0$ follow as $q\to\infty$, as shown in Appendix~\ref{app:j8}. The boundary thus approaches a vertical line also in the scaled variables. The upper bound $\Theta(1-\nu)/\nu$ on $\Delta C$ decays very slowly with $q$ and does not determine the law of decay of $\kappa$. Numerically, $\bar\kappa$ decreases with $q$ in the range examined, as shown in Appendix~\ref{app:j7}, where an upper bound on $|\kappa|$ following from the bound \eqref{eq:Cbound} on the specific heat is also given under the premise that both branches represent equilibrium phases.

\subsection{Verification by direct numerical tracing of the boundary}\label{sec:bdynum}

Independently of Sec.~\ref{sec:curvnum}, we solved numerically, at each temperature, the stationarity conditions of the RS-FM branch and the color-symmetric 1RSB-SG branch ($m=q_0=0$) simultaneously with the equality of the free energies, $-\beta f_{\rm FM}=-\beta f_{\rm SG}$, and thereby traced the FM--SG boundary directly just below $\mathrm M$. For both $q=5$ and $7$, the boundary bends from $\mathrm M$ toward increasing $j_0$, and $\delta j_0/(T-T_{\rm M})^2$ approaches a value consistent with $\kappa$ in Sec.~\ref{sec:curvnum} as $\mathrm M$ is approached. Numerical details and the relative positions of the boundary and the other lines are described together with the phase diagrams in Sec.~\ref{sec:phasediag}.

\section{Replicon stability}\label{sec:stability}

In this section, we examine the local stability of the RS-FM and 1RSB-SG branches, whose free energies have been compared to determine the FM--SG boundary, by means of replicon eigenvalues. We derive the AT eigenvalue $\lambda_{\rm AT}$ for the RS-FM branch and the Gardner eigenvalue $\lambda_{\rm G}$, which represents the instability of the 1RSB solution itself, for the 1RSB-SG branch, and show that the two coincide exactly and are positive at the triple point $\mathrm M$ (Sec.~\ref{sec:replicon}). We then show that, just below $\mathrm M$, there is a temperature range $T_{\rm AT}<T<T_{\rm M}$ in which both branches are replicon stable, where $T_{\rm AT}$ is the temperature at which $\lambda_{\rm AT}$ vanishes on the FM--SG boundary. In this range, the procedure of determining the boundary by comparing the free energies of the two branches is meaningful (Sec.~\ref{sec:window}). From Sec.~\ref{sec:replicon} on, we focus on the results and leave the details of the derivations to the Appendices. The derivation of the eigenvalues in Sec.~\ref{sec:replicon} is given in Appendix~\ref{app:replicon}. The AT eigenvalue is derived in Appendices~\ref{app:d1}--\ref{app:d6}, and the Gardner eigenvalue in Appendix~\ref{app:d9}. The representation of the 1RSB-SG branch with $x<1$ used in Sec.~\ref{sec:window} for the numerical calculation of the Gardner temperature $T_{\rm G}$, at which $\lambda_{\rm G}$ vanishes, is given in Appendix~\ref{app:f7}.

\subsection{Replicon eigenvalues (AT and Gardner)}\label{sec:replicon}

We shift the order parameters around the RS solution as $m_a(c)\to m_a(c)+\epsilon_a(c)$ and $Q_{ab}(d)\to Q_{ab}(d)+\eta_{ab}(d)$, and consider the second variation of Eq.~\eqref{eq:general}. The subspace of the fluctuations that consist only of $\eta_{ab}(d)$ and satisfy
\begin{equation}
\sum_b\eta_{ab}(d)=0\qquad\text{for all }a,d
\label{eq:replsector}
\end{equation}
is the replicon sector, and the instability from RS to RSB occurs in this direction. Under this condition, the mixing with $\epsilon_a(c)$ drops out, and the Hessian takes the form $2\theta\,[\,I-2\theta\mathcal R\,]$ with $\theta=q\Kt^2/2$, where $I$ is the identity matrix. We call the matrix $\mathcal R$ appearing here the replicon matrix. It is the $q\times q$ matrix in the space of $d$,
\begin{equation}
\begin{split}
\mathcal R(d_1,d_2)={}&E_z\Big[\delta_{d_1d_2}\pi_2(d_1)-2\,\pi_3(d_1,d_2)\\
&+\pi_2(d_1)\pi_2(d_2)\Big],\\
\pi_2(d)={}&\sum_cw_cw_{c-d},\\
\pi_3(d_1,d_2)={}&\sum_cw_cw_{c-d_1}w_{c-d_2},
\end{split}
\label{eq:replicon}
\end{equation}
where $w_c=e^{h_c}/\Zone$ and $h_c$ is the local field in RS. The stability condition is
\begin{equation}
\lambda_{\rm AT}\equiv1-q\Kt^2\,\lambda_{\max}\big(\mathcal R\big)>0,
\label{eq:lamAT}
\end{equation}
where $\lambda_{\max}$ is the largest eigenvalue excluding the uniform direction. In the paramagnetic phase, $w_c=1/q$ and $\mathcal R=\frac1qI-\frac1{q^2}\bm1\bm1^{\rm T}$, where $\bm1$ is the vector with all components equal to $1$. This gives $\lambda_{\rm AT}=1-\Kt^2$. For $q=2$, Eq.~\eqref{eq:lamAT} reduces to the AT condition of the SK model, $1-\Kt^2E_z[\mathrm{sech}^4h]>0$, as shown in Appendix~\ref{app:dq2}. Here $h\equiv(h_0-h_1)/2$ is half the difference between the two components of the local field. For the RS local field given below Eq.~\eqref{eq:RS}, it takes the usual form for the SK model, $h=\Kz m+\Kt\sqrt Q\,z$, where $z\equiv(z_0-z_1)/\sqrt2$ is a standard normal variable.

On the SG side, the stability of the 1RSB solution itself is the issue. For the conventional Potts glass, GKS \cite{Gross1985} showed that the 1RSB solution becomes unstable at low temperatures and that a phase with continuous RSB appears. By the correspondence discussed in Sec.~\ref{sec:conv}, a similar instability is expected also in the SG sector of the present model, and we estimate the temperature at which it occurs. Let $\mathcal B$ be the block to which $a$ belongs, and consider the fluctuations for pairs of replicas within the same block satisfying $\sum_{b\in\mathcal B}\eta_{ab}(d)=0$. We call this sector of fluctuations the innermost replicon. As shown in Appendix~\ref{app:d9}, the calculations in Appendices~\ref{app:d1}--\ref{app:d6} go through without change, except that the one-site average is replaced by $\langle\,\cdot\,\rangle_x$, and we obtain
\begin{equation}
\begin{split}
\mathcal R_1(d_1,d_2)={}&E_z\Big\langle
\delta_{d_1d_2}\pi_2(d_1)-2\,\pi_3(d_1,d_2)\\
&+\pi_2(d_1)\pi_2(d_2)\Big\rangle_x,\\
\lambda_{\rm G}\equiv{}&1-q\Kt^2\,\lambda_{\max}\big(\mathcal R_1\big),
\end{split}
\label{eq:lamG}
\end{equation}
where $w_c$ is constructed from the 1RSB local field \eqref{eq:hc}. We call the temperature at which $\lambda_{\rm G}$ vanishes the Gardner temperature $T_{\rm G}$. Below this temperature, the stationary 1RSB solution becomes unstable in this direction, and a more general RSB structure needs to be examined. This is the instability of 1RSB found by Gardner \cite{Gardner1985} in the Ising $p$-spin model, and $T_{\rm G}$ corresponds to $T_2$ of GKS. For $q=3$, $\lambda_{\rm G}$ coincides, up to normalization, with the innermost replicon eigenvalue derived by Luchinskaya and Tareeva \cite{Lutchinskaia1992} and by Gribova \textit{et al.} \cite{Gribova2003} for the conventional Potts glass, as shown in Appendix~\ref{app:dlit}.

\subsubsection{Coincidence at the triple point}
At $\mathrm M$, the replicon matrix \eqref{eq:replicon} on the FM side and the replicon matrix \eqref{eq:lamG} on the SG side coincide as whole matrices. The reason is the same as for the identity in Sec.~\ref{sec:NLid}. The local field of the RS-FM solution on the NL is $h_0=\Lambda+\sqrt\Lambda z_0$, $h_c=\sqrt\Lambda z_c$ ($c\ne0$). On the SG side at $x=1$, the average weighted by $\Zone$, $\langle F\rangle_1=E_y[\Zone F]/E_y[\Zone]$, is equal, by Eq.~\eqref{eq:girsanov}, to the average over independent Gaussian fields $h_c$ with mean $\Lambda_1\delta_{c,0}$ and variance $\Lambda_1$ for observables invariant under a common shift of the colors. The quantities $\pi_2$ and $\pi_3$ and their products have this invariance, and $\Lambda=\Lambda_1$ at $\mathrm M$, so that
\begin{equation}
\lambda_{\rm AT}\big(\mathrm M\big)=\lambda_{\rm G}\big(\mathrm M\big).
\label{eq:lamMeq}
\end{equation}
The eigenvalues of the two matrices for the other eigenvectors also coincide, and the replicon stability at $\mathrm M$ is determined by a single number. For $q=7$, $\lambda_{\rm AT}(\mathrm M)$ and $\lambda_{\rm G}(\mathrm M)$ are both $+0.05715$. The stability of the 1RSB solution at the static transition point is qualitatively consistent with the perturbative analysis by Cwilich and Kirkpatrick \cite{Cwilich1989} of the conventional Potts glass for small $q-4$. However, the coincidence of the free-energy functionals of the two models in the SG sector does not imply the coincidence of their full Hessians, and the stability of the present model must be judged by the replicon matrix of the present model. This point is discussed in Sec.~\ref{sec:meaning}.

\subsubsection{Three types of eigenvalues}
For any integer $q\ge4$, the eigenvalues of $\mathcal R$ in the zero-sum subspace are classified into three types, as shown in Appendix~\ref{app:dbranch}. Here an eigenvector of the $q\times q$ matrix $\mathcal R$ is a vector with $q$ components $v(d)$ labeled by the color difference $d=0,1,\dots,q-1$, and the zero-sum subspace consists of the vectors with $\sum_dv(d)=0$. The three types are distinguished by the relation of the eigenvectors to the vector $\mathsf s$ whose $q$ components are $\mathsf s(d)=\delta_{d,0}-1/q$ in Eq.~\eqref{eq:edef}. This vector singles out the color difference $d=0$ and has equal components for all $d\ne0$. The first type belongs to the eigenvector proportional to $\mathsf s$, which we call the mode in the direction of $\mathsf s$, with degeneracy $1$. The second belongs to the modes that are even under the sign reversal of the color difference $d\to-d$, i.e., $v(-d)=v(d)$, and orthogonal to $\mathsf s$. The third belongs to the modes odd under $d\to-d$, i.e., $v(-d)=-v(d)$. The degeneracies of the second and third types are $(q-3)/2$ and $(q-1)/2$ for odd $q$, and both are $(q-2)/2$ for even $q$.

The eigenvalues of $I-q\Kt^2\mathcal R$ at $\mathrm M$ are $0.013275$ (direction of $\mathsf s$), $0.30979$ (even and orthogonal to $\mathsf s$), and $0.32438$ (odd, twofold) for $q=5$, and $0.057149$, $0.58933$ (twofold), and $0.62184$ (threefold) for $q=7$. The smallest $\lambda$ belongs to the mode in the direction of $\mathsf s$, which corresponds to the fluctuation $\eta_{ab}(d)=\delta Q_{ab}\,\mathsf s(d)$ that changes only the magnitude $Q_{ab}$ of the overlap while preserving the form of the color-symmetric ansatz \eqref{eq:sym}. The other two types of eigenvalues are larger by more than an order of magnitude.

We denote the eigenvalues of $I-q\Kt^2\mathcal R$ in the direction of $\mathsf s$, for the even modes orthogonal to $\mathsf s$, and for the odd modes by $\lambda_{\mathsf s}$, $\lambda_{{\rm even}\perp}$, and $\lambda_{\rm odd}$, respectively. The ordering $\lambda_{\mathsf s}\le\lambda_{{\rm even}\perp}\le\lambda_{\rm odd}$ holds for any integer $q\ge4$ for the families of local fields of RS-FM and color-symmetric 1RSB-SG, as shown in Appendix~\ref{app:dbranch}. Therefore, the zero of the innermost replicon eigenvalue $\lambda_{\rm G}$ can be obtained from the mode in the direction of $\mathsf s$ alone.

\subsection{Temperature range where both branches are replicon stable}\label{sec:window}

From $\lambda_{\rm AT}(\mathrm M)>0$ and continuity, the RS-FM solution is replicon stable in the vicinity of $\mathrm M$. On the SG side, the 1RSB solution is also replicon stable just below the static transition. Therefore, sufficiently close to $\mathrm M$, there is a finite range in which both of the compared branches are replicon stable, and the procedure of determining the boundary by comparing the free energies of these two branches is meaningful. We have examined, however, only the replicon sector of the RS-FM branch and the fluctuations within the same block of the 1RSB-SG branch. We have not evaluated the fluctuations of the overlap between different blocks, the longitudinal modes, 1RSB branches with nonzero magnetization, or solutions with finite amplitudes that are not symmetric with respect to the colors. This is therefore neither a complete proof of local stability nor a determination of the global equilibrium, and the following statements refer to the two compared branches.

Among the instabilities not covered by the replicon analysis, that in which the magnetization $m$ or the overlap $q_0$ grows continuously from the SG branch can be examined by linear response. For the 1RSB-SG solution with $m=q_0=0$, the weight $\langle w_c\rangle_x=1/q$ does not depend on $z$, and its response to a small change $\delta h_d$ of the local field of each color is
\begin{equation}
\delta\langle w_c\rangle_x=\frac{1-(1-x)q_1}{q}\sum_d\Big(\delta_{cd}-\frac1q\Big)\delta h_d.
\label{eq:linresp}
\end{equation}
A small $m$ gives $\delta h_d=q\Kz m\,\delta_{d,0}$ in Eq.~\eqref{eq:hc}, and a small $q_0$ gives $\delta h_d=\sqrt{q\Kt^2q_0}\,z_d$, which depends on $z$. We substitute Eq.~\eqref{eq:linresp} into the stationarity conditions \eqref{eq:sadm} and \eqref{eq:sadq0} for $m$ and $q_0$. In the condition for $q_0$, the response at fixed $z$ is squared and then averaged over $z$, as seen from Eq.~\eqref{eq:prob2}. We find that small $m$ and $q_0$ are multiplied by $\Kz[1-(1-x)q_1]$ and $\Kt^2[1-(1-x)q_1]^2$, respectively, each time they pass through the right-hand sides of the stationarity conditions. At $\mathrm M$, $x=1$ and $\Kz=\Kt_s^2$, so that both factors are $\Kt_s^2<1$. Therefore the SG branch in the vicinity of $\mathrm M$ is stable against the continuous growth of $m$ and $q_0$. This analysis concerns continuous bifurcations from $m=q_0=0$ and does not include a comparison of free energies with other branches having finite $m$ or $q_0$.

The lower end of the temperature range in which both branches are replicon stable is determined by whichever of the AT instability on the FM side, at $T_{\rm AT}$, and the Gardner instability on the SG side, at $T_{\rm G}$, appears first:
\begin{equation}
T_*=\max(T_{\rm AT},T_{\rm G}).
\label{eq:Tstar}
\end{equation}
We obtained $T_{\rm AT}$ as the zero of $\lambda_{\rm AT}$ on the coexistence line and $T_{\rm G}$ as the zero of Eq.~\eqref{eq:lamG} when the 1RSB-SG branch is followed to lower temperatures. The value of $T_{\rm AT}$ agrees with an independent calculation of the crossing point of the AT line and the coexistence line. The results are
\begin{equation}
\begin{array}{lll}
q=5:& T_{\rm AT}=0.999196,& T_{\rm G}=0.779911,\\
q=7:& T_{\rm AT}=1.004702,& T_{\rm G}=0.709340.
\end{array}
\label{eq:TATTG}
\end{equation}
In both cases, $T_{\rm G}<T_{\rm AT}$, i.e., the lower end is determined by the AT instability on the FM side. The width of the temperature range $T_{\rm AT}<T<T_{\rm M}$ in which both branches are replicon stable is $0.98\%$ of $T_{\rm M}$ for $q=5$ and $4.58\%$ for $q=7$. For $T<T_{\rm AT}$, the RS-FM branch used in the coexistence condition is AT unstable, and we do not call the continuation of the coexistence line below $T_{\rm AT}$ an equilibrium boundary. This continuation is drawn as a dashed line in the figures of the next section.

\section{Numerical results and phase diagrams}\label{sec:phasediag}

In this section, we confirm that the theory of Secs.~\ref{sec:NLid}--\ref{sec:stability} and direct numerical calculations are consistent with each other for the location of the triple point and the concrete phase diagrams. We mainly use $q=7$ as an example and also describe the case of $q=5$. When $q$ is close to $q_c=4$, the discontinuity of the transition is weak, and the AT line, the RS spinodal, and the coexistence line are close to one another near $\mathrm M$ and are difficult to distinguish. Here the RS spinodal is the limit of existence of the RS-FM solution. For $q=7$, these lines are sufficiently separated, and the structure around $\mathrm M$ can be shown directly in the phase diagram. On the other hand, $q=5$ is the smallest integer larger than $q_c$, for which the discontinuity is weak and the temperature range in which both branches are stable is narrow. It therefore provides a stringent test of the consistency on the side close to $q_c$. Both values are prime numbers, so that the basis of the color-symmetric ansatz in Sec.~\ref{sec:sym} applies directly.

We first summarize the main numerical values related to the triple point and stability, and compare them with the values in the literature for the conventional Potts glass with $q=10$ (Sec.~\ref{sec:q7num}). We then show the phase diagrams for $q=7$ and $q=5$, and describe the relative positions of the boundary, the AT line, and the NL around the triple point, together with the results of the direct numerical tracing of the boundary mentioned in Sec.~\ref{sec:bdynum} (Sec.~\ref{sec:q5}).

\subsection{Triple point and main numerical values}\label{sec:q7num}

We first determine numerically the location of the triple point $\mathrm M$ and the phase boundaries, the AT line, and the RS spinodal around $\mathrm M$, based on the results of Secs.~\ref{sec:NLid}--\ref{sec:stability}. The triple point $\mathrm M$ is determined by the nontrivial root of Eq.~\eqref{eq:Weq}. The lines involving the FM phase, namely the coexistence line of FM and SG, the coexistence line of FM and PM, the AT line, and the RS spinodal, have been obtained by solving at each temperature the stationarity conditions \eqref{eq:sadm} and \eqref{eq:sadq1} of the RS-FM branch simultaneously with one condition characterizing each line. The conditions are the equality of the free energies of the two branches for the coexistence lines, the vanishing of $\lambda_{\rm AT}$ in Eq.~\eqref{eq:lamAT} for the AT line, and the vanishing of the determinant of the Hessian with respect to $(m,Q)$ for the RS spinodal. All numerical values have been obtained by the quadrature of the Laplace-transform representations described in Appendices~\ref{app:f5} and \ref{app:f7}. The main numerical values are summarized in Table~\ref{tab:Mcomp}.

\begin{table}[tb]
\caption{Numerical values for the triple point and stability. Both triple points lie on the NL, $j_{0\rm M}=\Kt_s$. The value of $j_0$ on the AT line at $T=T_{\rm M}$ is denoted by $j_0^{\rm AT}(T_{\rm M})$. The last row is the width of the temperature range in which both branches are replicon stable.}
\label{tab:Mcomp}
\begin{ruledtabular}
\begin{tabular}{lll}
Quantity & $q=5$ & $q=7$\\
\hline
$\Kt_s$ (static SG transition) & $0.990957$ & $0.949731$\\
$T_{\rm M}$ & $1.009126$ & $1.052930$\\
$j_{0\rm M}$ & $0.990957$ & $0.949731$\\
$m_{\rm M}=q_{1\rm M}$ & $0.130316$ & $0.307855$\\
$\lambda_{\rm AT}(\mathrm M)$ & $+0.013275$ & $+0.057149$\\
$j_{0\rm M}-j_0^{\rm AT}(T_{\rm M})$ & $9.19160\times10^{-4}$ & $4.18761\times10^{-3}$\\
$T_{\rm AT}$ & $0.999196$ & $1.004702$\\
$T_{\rm G}$ & $0.779911$ & $0.709340$\\
$(T_{\rm M}-T_{\rm AT})/T_{\rm M}$ & $0.9840\%$ & $4.5803\%$\\
\end{tabular}
\end{ruledtabular}
\end{table}

We next compare our results with the values in the literature for the conventional Potts glass. As described in Sec.~\ref{sec:conv}, the 1RSB thermodynamics in the SG sector coincides with that of the conventional Potts glass, so that the temperature $T_{\rm M}$ of $\mathrm M$ and $q_{1\rm M}$ correspond to the static transition temperature and the order parameter at the transition point of the conventional Potts glass. De Santis, Parisi, and Ritort \cite{DeSantis1995} studied the 1RSB solution of the conventional Potts glass for $q=10$ and gave these values. We therefore use the same value $q=10$, instead of $q=7$ or $5$, for the comparison. Solving Eq.~\eqref{eq:Mcond} for $q=10$, we obtain $T_{\rm M}=1.131199$ and $q_{1{\rm M}}=0.454034$. The temperature agrees with $T_0=1.1312$ of De Santis \textit{et al.} to the displayed precision, and the order parameter differs from their $q_0=0.452$ by $0.45\%$. Their $q_0$ is the overlap within a block at the transition point, which corresponds to $q_{1{\rm M}}$ in the present paper, and should be distinguished from $q_0$ in the present paper. This agreement serves as a check of the 1RSB free energy \eqref{eq:main}, of the identity on the NL, and of the coincidence of the free energies of the two models in the SG sector described in Sec.~\ref{sec:meaning}. It does not serve as a check of the free energy of the FM branch with $m\ne0$ or of the two-temperature calculation.

\subsection{Phase diagrams}\label{sec:q5}

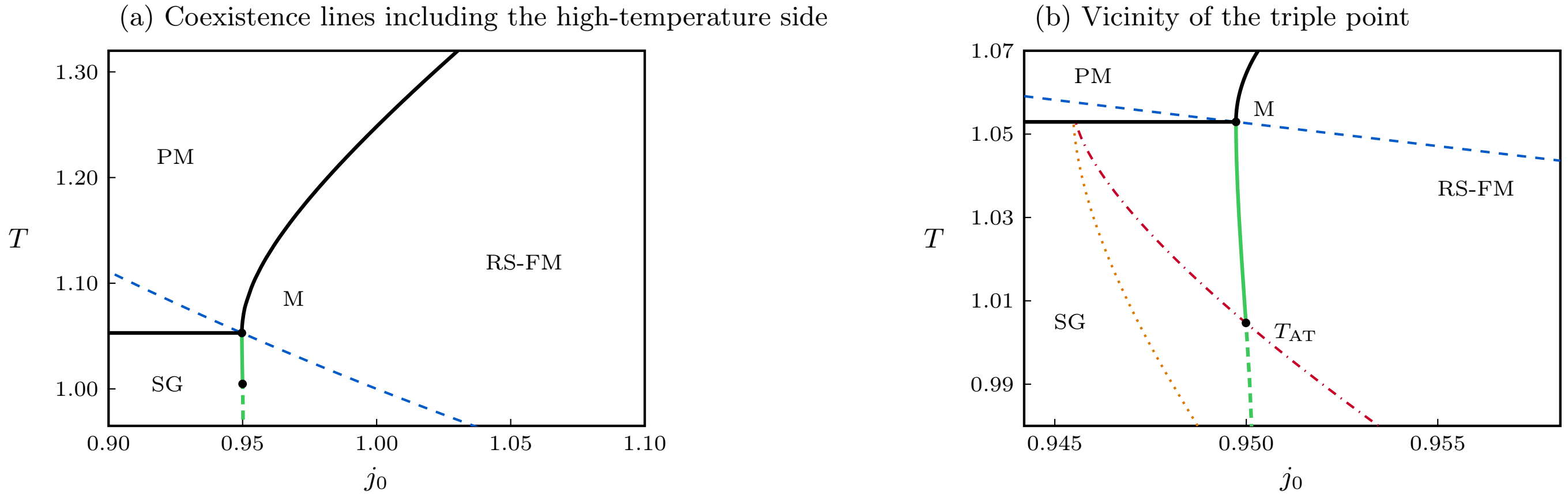
\begin{figure*}[tb]\centering
\begin{tikzpicture}[x=1cm,y=1cm]
\node[anchor=west,font=\small] at (0,4.67) {(a) Coexistence lines including the high-temperature side};
\draw[thick] (0,0) rectangle (6.15,4.3);
\draw (0.000000,0)--(0.000000,0.08);
\node[below,font=\scriptsize] at (0.000000,0) {0.90};
\draw (1.537500,0)--(1.537500,0.08);
\node[below,font=\scriptsize] at (1.537500,0) {0.95};
\draw (3.075000,0)--(3.075000,0.08);
\node[below,font=\scriptsize] at (3.075000,0) {1.00};
\draw (4.612500,0)--(4.612500,0.08);
\node[below,font=\scriptsize] at (4.612500,0) {1.05};
\draw (6.150000,0)--(6.150000,0.08);
\node[below,font=\scriptsize] at (6.150000,0) {1.10};
\draw (0,0.423944)--(0.08,0.423944);
\node[left,font=\scriptsize] at (0,0.423944) {1.00};
\draw (0,1.635211)--(0.08,1.635211);
\node[left,font=\scriptsize] at (0,1.635211) {1.10};
\draw (0,2.846479)--(0.08,2.846479);
\node[left,font=\scriptsize] at (0,2.846479) {1.20};
\draw (0,4.057746)--(0.08,4.057746);
\node[left,font=\scriptsize] at (0,4.057746) {1.30};
\node[below,font=\small] at (3.075,-0.36) {$j_0$};
\node[left,font=\small] at (-0.80,2.15) {$T$};
\begin{scope}
\clip (0,0) rectangle (6.15,4.3);
\draw[dashed,cNL,thick] plot coordinates {
(-3.075000,3.452114) (-2.934062,3.365862) (-2.793125,3.280590) (-2.652187,3.196277) (-2.511250,3.112907) (-2.370312,3.030470)
(-2.229375,2.948941) (-2.088437,2.868314) (-1.947500,2.788571) (-1.806562,2.709693) (-1.665625,2.631673) (-1.524687,2.554493)
(-1.383750,2.478138) (-1.242812,2.402603) (-1.101875,2.327864) (-0.960937,2.253917) (-0.820000,2.180743) (-0.679063,2.108337)
(-0.538125,2.036680) (-0.397188,1.965764) (-0.256250,1.895577) (-0.115313,1.826109) (0.025625,1.757347) (0.166563,1.689281)
(0.307500,1.621899) (0.448438,1.555196) (0.589375,1.489157) (0.730313,1.423774) (0.871250,1.359035) (1.012188,1.294930)
(1.153125,1.231455) (1.294063,1.168597) (1.435000,1.106348) (1.575937,1.044698) (1.716875,0.983639) (1.857812,0.923166)
(1.998750,0.863263) (2.139687,0.803929) (2.280625,0.745154) (2.421562,0.686928) (2.562500,0.629244) (2.703437,0.572095)
(2.844375,0.515474) (2.985312,0.459376) (3.126250,0.403788) (3.267188,0.348709) (3.408125,0.294130) (3.549062,0.240043)
(3.690000,0.186441) (3.830938,0.133318) (3.971875,0.080669) (4.112812,0.028488) (4.253750,-0.023233) (4.394687,-0.074501)
(4.535625,-0.125319) (4.676563,-0.175693) (4.817500,-0.225633) (4.958437,-0.275138) (5.099375,-0.324221) (5.240313,-0.372883)
(5.381250,-0.421126) (5.522187,-0.468963) (5.663125,-0.516396) (5.804063,-0.563427) (5.945000,-0.610066) (6.085937,-0.656314)
(6.226875,-0.702178) (6.367813,-0.747662) (6.508750,-0.792773) (6.649687,-0.837510) (6.790625,-0.881883) (6.931563,-0.925894)
(7.072500,-0.969549) (7.213438,-1.012853) (7.354375,-1.055806) (7.495312,-1.098416) (7.636250,-1.140685) (7.777187,-1.182616)
(7.918125,-1.224217) (8.059062,-1.265491) (8.200000,-1.306439) (8.340938,-1.347066) (8.481875,-1.387379) (8.622812,-1.427376)
(8.763750,-1.467066) (8.904687,-1.506447) (9.045625,-1.545528) (9.186562,-1.584310) (9.327500,-1.622797) (9.468437,-1.660989)
(9.609375,-1.698897) (9.750313,-1.736516) (9.891250,-1.773855) (10.032187,-1.810914) (10.173125,-1.847694) (10.314062,-1.884205)
(10.455000,-1.920444) (10.595937,-1.956418) (10.736875,-1.992127) (10.877813,-2.027575) (11.018750,-2.062766) (11.159687,-2.097700)
(11.300625,-2.132380) (11.441562,-2.166812) (11.582500,-2.200998) (11.723437,-2.234937) (11.864375,-2.268634) (12.005313,-2.302093)
(12.146250,-2.335315) (12.287187,-2.368303) (12.428125,-2.401057) (12.569062,-2.433584) (12.710000,-2.465883) (12.850937,-2.497958)
(12.991875,-2.529809) (13.132812,-2.561442) (13.273750,-2.592855) (13.414687,-2.624054) (13.555625,-2.655039) (13.696562,-2.685813)
(13.837500,-2.716380)
};
\draw[black,very thick] plot coordinates {
(-3.075000,1.065065) (1.529226,1.065065)
};
\draw[black,very thick] plot[smooth] coordinates {
(1.529228,1.065068) (1.529247,1.071972) (1.529296,1.078028) (1.529379,1.084085) (1.529490,1.090141) (1.532291,1.150704) 
(1.547020,1.271831) (1.573521,1.392958) (1.658655,1.635211) (1.780382,1.877465) (1.931718,2.119718) (2.107002,2.361972) 
(2.301859,2.604225) (2.512924,2.846479) (2.737580,3.088732) (2.973783,3.330986) (3.219894,3.573239) (3.474593,3.815493) 
(3.736801,4.057746) (4.005627,4.300000)
};
\draw[cCO,very thick] plot coordinates {
(1.537234,0.480902) (1.536021,0.545069) (1.533752,0.666197) (1.531682,0.788656) (1.530494,0.874777) (1.529732,0.949392)
(1.529465,0.987135) (1.529339,1.012377) (1.529300,1.022516) (1.529248,1.042817) (1.529226,1.063190) (1.529226,1.065065)
};
\draw[cCO,very thick,dash pattern=on 3pt off 2pt] plot coordinates {
(1.542129,0.071464) (1.541714,0.181691) (1.540278,0.302817) (1.538279,0.423945) (1.537234,0.480902)
};
\fill[black] (1.529226,1.065065) circle (1.4pt);
\node[anchor=west,font=\scriptsize,fill=white,inner sep=1pt] at (1.952039,1.459333) {$\mathrm M$};
\fill[black] (1.537234,0.480902) circle (1.4pt);
\node[anchor=center,font=\scriptsize,fill=white,inner sep=1pt] at (0.7688,3.0887) {PM};
\node[anchor=center,font=\scriptsize,fill=white,inner sep=1pt] at (4.7662,1.8775) {RS-FM};
\node[anchor=center,font=\scriptsize,fill=white,inner sep=1pt] at (0.6765,0.4845) {SG};
\end{scope}
\end{tikzpicture}
\hfill
\begin{tikzpicture}[x=1cm,y=1cm]
\node[anchor=west,font=\small] at (0,4.67) {(b) Vicinity of the triple point};
\draw[thick] (0,0) rectangle (6.15,4.3);
\draw (0.351429,0)--(0.351429,0.08);
\node[below,font=\scriptsize] at (0.351429,0) {0.945};
\draw (2.547857,0)--(2.547857,0.08);
\node[below,font=\scriptsize] at (2.547857,0) {0.950};
\draw (4.744286,0)--(4.744286,0.08);
\node[below,font=\scriptsize] at (4.744286,0) {0.955};
\draw (0,0.477778)--(0.08,0.477778);
\node[left,font=\scriptsize] at (0,0.477778) {0.99};
\draw (0,1.433333)--(0.08,1.433333);
\node[left,font=\scriptsize] at (0,1.433333) {1.01};
\draw (0,2.388889)--(0.08,2.388889);
\node[left,font=\scriptsize] at (0,2.388889) {1.03};
\draw (0,3.344444)--(0.08,3.344444);
\node[left,font=\scriptsize] at (0,3.344444) {1.05};
\draw (0,4.300000)--(0.08,4.300000);
\node[left,font=\scriptsize] at (0,4.300000) {1.07};
\node[below,font=\small] at (3.075,-0.36) {$j_0$};
\node[left,font=\small] at (-0.80,2.15) {$T$};
\begin{scope}
\clip (0,0) rectangle (6.15,4.3);
\draw[dashed,cNL,thick] plot coordinates {
(0.000000,3.779110) (0.051250,3.772858) (0.102500,3.766608) (0.153750,3.760360) (0.205000,3.754113) (0.256250,3.747867)
(0.307500,3.741623) (0.358750,3.735381) (0.410000,3.729140) (0.461250,3.722901) (0.512500,3.716663) (0.563750,3.710427)
(0.615000,3.704193) (0.666250,3.697959) (0.717500,3.691728) (0.768750,3.685498) (0.820000,3.679269) (0.871250,3.673042)
(0.922500,3.666817) (0.973750,3.660593) (1.025000,3.654371) (1.076250,3.648150) (1.127500,3.641931) (1.178750,3.635713)
(1.230000,3.629497) (1.281250,3.623282) (1.332500,3.617069) (1.383750,3.610857) (1.435000,3.604647) (1.486250,3.598439)
(1.537500,3.592231) (1.588750,3.586026) (1.640000,3.579822) (1.691250,3.573620) (1.742500,3.567419) (1.793750,3.561219)
(1.845000,3.555021) (1.896250,3.548825) (1.947500,3.542630) (1.998750,3.536437) (2.050000,3.530245) (2.101250,3.524055)
(2.152500,3.517866) (2.203750,3.511679) (2.255000,3.505493) (2.306250,3.499309) (2.357500,3.493126) (2.408750,3.486945)
(2.460000,3.480766) (2.511250,3.474587) (2.562500,3.468411) (2.613750,3.462236) (2.665000,3.456062) (2.716250,3.449890)
(2.767500,3.443720) (2.818750,3.437551) (2.870000,3.431383) (2.921250,3.425217) (2.972500,3.419053) (3.023750,3.412890)
(3.075000,3.406728) (3.126250,3.400568) (3.177500,3.394410) (3.228750,3.388253) (3.280000,3.382098) (3.331250,3.375944)
(3.382500,3.369791) (3.433750,3.363641) (3.485000,3.357491) (3.536250,3.351343) (3.587500,3.345197) (3.638750,3.339052)
(3.690000,3.332909) (3.741250,3.326767) (3.792500,3.320627) (3.843750,3.314488) (3.895000,3.308350) (3.946250,3.302215)
(3.997500,3.296080) (4.048750,3.289947) (4.100000,3.283816) (4.151250,3.277686) (4.202500,3.271558) (4.253750,3.265431)
(4.305000,3.259306) (4.356250,3.253182) (4.407500,3.247060) (4.458750,3.240939) (4.510000,3.234820) (4.561250,3.228702)
(4.612500,3.222585) (4.663750,3.216470) (4.715000,3.210357) (4.766250,3.204245) (4.817500,3.198135) (4.868750,3.192026)
(4.920000,3.185919) (4.971250,3.179813) (5.022500,3.173708) (5.073750,3.167605) (5.125000,3.161504) (5.176250,3.155404)
(5.227500,3.149306) (5.278750,3.143209) (5.330000,3.137113) (5.381250,3.131019) (5.432500,3.124927) (5.483750,3.118836)
(5.535000,3.112746) (5.586250,3.106658) (5.637500,3.100572) (5.688750,3.094487) (5.740000,3.088403) (5.791250,3.082321)
(5.842500,3.076240) (5.893750,3.070161) (5.945000,3.064083) (5.996250,3.058007) (6.047500,3.051933) (6.098750,3.045859)
(6.150000,3.039788)
};
\draw[black,very thick] plot coordinates {
(0.000000,3.484422) (2.429673,3.484422)
};
\draw[black,very thick] plot coordinates {
(2.429673,3.484422) (2.429874,3.507311) (2.430476,3.530201) (2.431481,3.553090) (2.432890,3.575980) (2.434700,3.598869)
(2.436910,3.621759) (2.439519,3.644648) (2.442528,3.667538) (2.445938,3.690427) (2.449751,3.713316) (2.453968,3.736206)
(2.458592,3.759095) (2.463624,3.781985) (2.469065,3.804874) (2.474918,3.827764) (2.481181,3.850653) (2.487849,3.873543)
(2.494913,3.896432) (2.502368,3.919322) (2.510207,3.942211) (2.518422,3.965100) (2.527007,3.987990) (2.535955,4.010879)
(2.545261,4.033769) (2.554933,4.056658) (2.564986,4.079548) (2.575433,4.102437) (2.586285,4.125327) (2.597558,4.148216)
(2.609263,4.171106) (2.621414,4.193995) (2.634024,4.216884) (2.647106,4.239774) (2.660674,4.262663) (2.674740,4.285553)
(2.689318,4.308442) (2.704409,4.331332) (2.720001,4.354221) (2.736078,4.377111) (2.752625,4.400000)
};
\draw[dotted,cSP,thick] plot coordinates {
(1.990495,0.000000) (1.937373,0.087111) (1.884352,0.174221) (1.831535,0.261332) (1.779022,0.348442) (1.726917,0.435553)
(1.675321,0.522663) (1.624335,0.609774) (1.574062,0.696884) (1.524602,0.783995) (1.476058,0.871105) (1.428532,0.958216)
(1.382089,1.045327) (1.336667,1.132437) (1.292176,1.219548) (1.248582,1.306658) (1.205916,1.393769) (1.164211,1.480879)
(1.123502,1.567990) (1.083824,1.655100) (1.045210,1.742211) (1.007694,1.829322) (0.971310,1.916432) (0.936096,2.003543)
(0.902094,2.090653) (0.869354,2.177764) (0.837924,2.264874) (0.807854,2.351985) (0.779191,2.439095) (0.751985,2.526206)
(0.726284,2.613316) (0.702137,2.700427) (0.679592,2.787538) (0.658699,2.874648) (0.639512,2.961759) (0.622108,3.048869)
(0.606568,3.135980) (0.592973,3.223090) (0.581403,3.310201) (0.571938,3.397311) (0.564657,3.484422)
};
\draw[dash dot,cAT,thick] plot coordinates {
(4.203641,-0.100000) (4.079019,-0.010389) (3.955549,0.079221) (3.833244,0.168832) (3.712137,0.258442) (3.592262,0.348053)
(3.473654,0.437663) (3.356347,0.527274) (3.240375,0.616884) (3.125773,0.706495) (3.012574,0.796106) (2.900814,0.885716)
(2.790526,0.975327) (2.681744,1.064937) (2.574501,1.154548) (2.468832,1.244158) (2.364783,1.333769) (2.262406,1.423379)
(2.161754,1.512990) (2.062880,1.602600) (1.965836,1.692211) (1.870674,1.781822) (1.777449,1.871432) (1.686212,1.961043)
(1.597051,2.050653) (1.510102,2.140264) (1.425507,2.229874) (1.343407,2.319485) (1.263944,2.409095) (1.187258,2.498706)
(1.113491,2.588316) (1.042785,2.677927) (0.975279,2.767538) (0.911116,2.857148) (0.850487,2.946759) (0.793854,3.036369)
(0.741774,3.125980) (0.694805,3.215590) (0.653501,3.305201) (0.618422,3.394811) (0.590116,3.484422)
};
\draw[cCO,very thick] plot coordinates {
(2.544055,1.180229) (2.526742,1.433333) (2.494329,1.911111) (2.464741,2.394144) (2.447772,2.733844) (2.436880,3.028156)
(2.433072,3.177031) (2.431267,3.276600) (2.430723,3.316590) (2.429966,3.396666) (2.429675,3.477028) (2.429673,3.484422)
};
\draw[cCO,very thick,dash pattern=on 3pt off 2pt] plot coordinates {
(2.613977,-0.434778) (2.608070,0.000000) (2.587553,0.477778) (2.558984,0.955556) (2.544055,1.180229)
};
\fill[black] (2.429673,3.484422) circle (1.4pt);
\node[anchor=west,font=\scriptsize,fill=white,inner sep=1pt] at (2.583423,3.634922) {$\mathrm M$};
\fill[black] (2.544055,1.180229) circle (1.4pt);
\node[anchor=west,font=\scriptsize,fill=white,inner sep=1pt] at (2.820805,1.072729) {$T_{\rm AT}$};
\node[anchor=center,font=\scriptsize,fill=white,inner sep=1pt] at (0.790714,4.013333) {PM};
\node[anchor=center,font=\scriptsize,fill=white,inner sep=1pt] at (5.183571,2.723333) {RS-FM};
\node[anchor=center,font=\scriptsize,fill=white,inner sep=1pt] at (0.527143,1.194444) {SG};
\end{scope}
\end{tikzpicture}
\caption{Phase diagram for $q=7$. (a) Overall diagram including the high-temperature side. (b) Vicinity of the triple point. Black solid lines: coexistence lines with PM. Green solid line: coexistence line of the RS-FM and 1RSB-SG branches. Blue dashed line: Nishimori line. Red dash-dotted line: AT line. Orange dotted line: RS spinodal. The AT line and the spinodal are omitted in (a). The triple point is at $(j_0,T)=(0.9497309621,1.0529297663)$, and the crossing point with the AT line is at $(0.9499913446,1.004702466)$. On the green solid line, both the AT eigenvalue of the RS-FM branch and the innermost replicon eigenvalue of the 1RSB-SG branch are positive. The green dashed line below the crossing point is a formal continuation of the coexistence line obtained with the AT-unstable RS-FM branch. The Gardner temperature $0.709340$ of SG is below the range shown. The curves are smooth interpolations through the computed points. The numerical data and plotting code used to generate this figure were produced with assistance from the generative-AI tools described in Sec.~\ref{sec:methods}.}
\label{fig:phase7}
\end{figure*}

Figure~\ref{fig:phase7} shows the phase diagram for $q=7$. The triple point $\mathrm M$ lies on the NL, and the three boundaries PM--SG, PM--FM, and FM--SG emanate from it. At $\mathrm M$, the RS-FM solution is AT stable with $\lambda_{\rm AT}=+0.05715$, and the AT line passes to the left of $\mathrm M$ by $\delta j_0\simeq-0.0042$. This is because the transition is discontinuous for $q>4$ and $m_{\rm M}=0.308\ne0$, which is qualitatively different from the case $q=4$, where the transition is continuous with $m_{\rm M}=0$ and $\lambda_{\rm AT}(\mathrm M)=0$. Just below $\mathrm M$, in the range $T_{\rm AT}<T<T_{\rm M}$, the replicon eigenvalues of both compared branches are positive, as discussed in Sec.~\ref{sec:window}, and the FM--SG boundary leaves $\mathrm M$ vertically and bends slightly toward increasing $j_0$ with $\kappa=0.202665$. The NL runs inside the AT-stable region of the FM phase and moves away from the boundary as the temperature decreases. Along the NL, $\lambda_{\rm AT}$ increases monotonically from $+0.057$ at $\mathrm M$ and approaches $1$ as the temperature decreases.

The shape of the FM--SG boundary just below $\mathrm M$ has been confirmed by the direct numerical tracing described in Sec.~\ref{sec:bdynum}. For $q=7$, $\delta j_0/(T-T_{\rm M})^2$ takes the values $0.2001$, $0.2014$, and $0.2023$ at $T_{\rm M}-T=1.0\times10^{-3}$, $5.0\times10^{-4}$, and $1.5\times10^{-4}$, respectively. Linear extrapolation from the last two points to $T\to T_{\rm M}$ gives $0.2027$, consistent with $\kappa=0.202665$. For $q=5$, the values are $0.855$, $0.879$, and $0.894$ at $T_{\rm M}-T=1.0\times10^{-3}$, $5.0\times10^{-4}$, and $2.0\times10^{-4}$, increasing as $\mathrm M$ is approached, and the same extrapolation gives $0.904$, consistent with $\kappa=0.904279$. These points are closer to $\mathrm M$ than those used to draw the figures. The values have also been recalculated by a different implementation with a different number of quadrature points, and agreement has been confirmed. Just below $\mathrm M$, the NL moves toward increasing $j_0$ as $j_{0\rm M}-\Kt_s^2\,\delta T+\cdots$, faster than the boundary, so that the boundary lies on the side of smaller $j_0$ than the NL. The RS spinodal shown as the dotted line in the figures is the limit of existence of the RS-FM solution, and lies to the left of the AT line at each temperature computed. Since this is a turning point of a solution that has already become AT unstable, it moves quantitatively when RSB is included and cannot be used as evidence for reentrance.

\begin{figure*}[tb]\centering
\begin{tikzpicture}[x=1cm,y=1cm]
\node[anchor=west,font=\small] at (0,4.67) {(a) Triple point and AT line};
\draw[thick] (0,0) rectangle (6.15,4.3);
\draw (1.076250,0)--(1.076250,0.08);
\node[below,font=\scriptsize] at (1.076250,0) {0.990};
\draw (2.613750,0)--(2.613750,0.08);
\node[below,font=\scriptsize] at (2.613750,0) {0.991};
\draw (4.151250,0)--(4.151250,0.08);
\node[below,font=\scriptsize] at (4.151250,0) {0.992};
\draw (5.688750,0)--(5.688750,0.08);
\node[below,font=\scriptsize] at (5.688750,0) {0.993};
\draw (0,0.153571)--(0.08,0.153571);
\node[left,font=\scriptsize] at (0,0.153571) {0.990};
\draw (0,0.921429)--(0.08,0.921429);
\node[left,font=\scriptsize] at (0,0.921429) {0.995};
\draw (0,1.689286)--(0.08,1.689286);
\node[left,font=\scriptsize] at (0,1.689286) {1.000};
\draw (0,2.457143)--(0.08,2.457143);
\node[left,font=\scriptsize] at (0,2.457143) {1.005};
\draw (0,3.225000)--(0.08,3.225000);
\node[left,font=\scriptsize] at (0,3.225000) {1.010};
\draw (0,3.992857)--(0.08,3.992857);
\node[left,font=\scriptsize] at (0,3.992857) {1.015};
\node[below,font=\small] at (3.075,-0.36) {$j_0$};
\node[left,font=\small] at (-0.80,2.15) {$T$};
\begin{scope}
\clip (0,0) rectangle (6.15,4.3);
\draw[dashed,cNL,thick] plot coordinates {
(0.000000,3.350273) (0.051250,3.345042) (0.102500,3.339813) (0.153750,3.334583) (0.205000,3.329354) (0.256250,3.324125)
(0.307500,3.318897) (0.358750,3.313669) (0.410000,3.308441) (0.461250,3.303213) (0.512500,3.297986) (0.563750,3.292760)
(0.615000,3.287533) (0.666250,3.282307) (0.717500,3.277082) (0.768750,3.271857) (0.820000,3.266632) (0.871250,3.261407)
(0.922500,3.256183) (0.973750,3.250959) (1.025000,3.245735) (1.076250,3.240512) (1.127500,3.235289) (1.178750,3.230067)
(1.230000,3.224845) (1.281250,3.219623) (1.332500,3.214402) (1.383750,3.209181) (1.435000,3.203960) (1.486250,3.198740)
(1.537500,3.193520) (1.588750,3.188300) (1.640000,3.183081) (1.691250,3.177862) (1.742500,3.172643) (1.793750,3.167425)
(1.845000,3.162207) (1.896250,3.156990) (1.947500,3.151772) (1.998750,3.146555) (2.050000,3.141339) (2.101250,3.136123)
(2.152500,3.130907) (2.203750,3.125692) (2.255000,3.120477) (2.306250,3.115262) (2.357500,3.110047) (2.408750,3.104833)
(2.460000,3.099620) (2.511250,3.094406) (2.562500,3.089193) (2.613750,3.083981) (2.665000,3.078769) (2.716250,3.073557)
(2.767500,3.068345) (2.818750,3.063134) (2.870000,3.057923) (2.921250,3.052712) (2.972500,3.047502) (3.023750,3.042292)
(3.075000,3.037083) (3.126250,3.031874) (3.177500,3.026665) (3.228750,3.021457) (3.280000,3.016249) (3.331250,3.011041)
(3.382500,3.005834) (3.433750,3.000626) (3.485000,2.995420) (3.536250,2.990214) (3.587500,2.985008) (3.638750,2.979802)
(3.690000,2.974597) (3.741250,2.969392) (3.792500,2.964187) (3.843750,2.958983) (3.895000,2.953779) (3.946250,2.948576)
(3.997500,2.943372) (4.048750,2.938170) (4.100000,2.932967) (4.151250,2.927765) (4.202500,2.922563) (4.253750,2.917362)
(4.305000,2.912161) (4.356250,2.906960) (4.407500,2.901760) (4.458750,2.896560) (4.510000,2.891360) (4.561250,2.886161)
(4.612500,2.880962) (4.663750,2.875763) (4.715000,2.870565) (4.766250,2.865367) (4.817500,2.860169) (4.868750,2.854972)
(4.920000,2.849775) (4.971250,2.844579) (5.022500,2.839382) (5.073750,2.834187) (5.125000,2.828991) (5.176250,2.823796)
(5.227500,2.818601) (5.278750,2.813407) (5.330000,2.808213) (5.381250,2.803019) (5.432500,2.797825) (5.483750,2.792632)
(5.535000,2.787440) (5.586250,2.782247) (5.637500,2.777055) (5.688750,2.771864) (5.740000,2.766672) (5.791250,2.761482)
(5.842500,2.756291) (5.893750,2.751101) (5.945000,2.745911) (5.996250,2.740721) (6.047500,2.735532) (6.098750,2.730343)
(6.150000,2.725155)
};
\draw[black,very thick] plot coordinates {
(0.000000,3.090718) (2.547512,3.090718)
};
\draw[black,very thick] plot coordinates {
(2.547512,3.090718) (2.547874,3.120950) (2.548956,3.151182) (2.550767,3.181414) (2.553313,3.211646) (2.556605,3.241878)
(2.560640,3.272110) (2.565414,3.302342) (2.570920,3.332574) (2.577152,3.362806) (2.584101,3.393038) (2.591763,3.423271)
(2.600130,3.453503) (2.609196,3.483735) (2.618954,3.513967) (2.629398,3.544199) (2.640528,3.574431) (2.652356,3.604663)
(2.664894,3.634895) (2.678151,3.665127) (2.692141,3.695359) (2.706875,3.725591) (2.722363,3.755823) (2.738618,3.786055)
(2.755650,3.816287) (2.773472,3.846519) (2.792095,3.876751) (2.811530,3.906983) (2.831789,3.937215) (2.852883,3.967447)
(2.874823,3.997679) (2.897597,4.027912) (2.921129,4.058144) (2.945336,4.088376) (2.970133,4.118608) (2.995435,4.148840)
(3.021159,4.179072) (3.047220,4.209304) (3.073534,4.239536) (3.100016,4.269768) (3.126583,4.300000)
};
\draw[dotted,cSP,thick] plot coordinates {
(2.505500,0.052061) (2.452103,0.128027) (2.398829,0.203994) (2.345799,0.279960) (2.293137,0.355927) (2.240965,0.431893)
(2.189406,0.507860) (2.138581,0.583826) (2.088614,0.659792) (2.039599,0.735759) (1.991555,0.811725) (1.944490,0.887692)
(1.898408,0.963658) (1.853316,1.039625) (1.809220,1.115591) (1.766127,1.191557) (1.724042,1.267524) (1.682976,1.343490)
(1.642946,1.419457) (1.603971,1.495423) (1.566071,1.571389) (1.529265,1.647356) (1.493572,1.723322) (1.459012,1.799289)
(1.425602,1.875255) (1.393398,1.951222) (1.362529,2.027188) (1.333139,2.103154) (1.305370,2.179121) (1.279364,2.255087)
(1.255264,2.331054) (1.233211,2.407020) (1.213349,2.482987) (1.195717,2.558953) (1.180079,2.634919) (1.166148,2.710886)
(1.153642,2.786852) (1.142274,2.862819) (1.131761,2.938785) (1.121817,3.014752) (1.112158,3.090718)
};
\draw[dash dot,cAT,thick] plot coordinates {
(4.831764,0.052061) (4.714119,0.128027) (4.596610,0.203994) (4.479371,0.279960) (4.362537,0.355927) (4.246245,0.431893)
(4.130628,0.507860) (4.015823,0.583826) (3.901964,0.659792) (3.789156,0.735759) (3.677416,0.811725) (3.566749,0.887692)
(3.457159,0.963658) (3.348648,1.039625) (3.241222,1.115591) (3.134882,1.191557) (3.029634,1.267524) (2.925513,1.343490)
(2.822628,1.419457) (2.721074,1.495423) (2.620900,1.571389) (2.522195,1.647356) (2.425220,1.723322) (2.329755,1.799289)
(2.235443,1.875255) (2.142180,1.951222) (2.050451,2.027188) (1.960824,2.103154) (1.873864,2.179121) (1.790140,2.255087)
(1.710218,2.331054) (1.634664,2.407020) (1.564046,2.482987) (1.498637,2.558953) (1.437904,2.634919) (1.381179,2.710886)
(1.327796,2.786852) (1.277084,2.862819) (1.228377,2.938785) (1.181006,3.014752) (1.134303,3.090718)
};
\draw[cCO,very thick] plot coordinates {
(2.628300,1.565740) (2.605757,1.860825) (2.584019,2.166432) (2.565594,2.473268) (2.552561,2.781332) (2.547512,3.090718)
};
\draw[cCO,very thick,dash pattern=on 3pt off 2pt] plot coordinates {
(2.702611,0.052061) (2.702131,0.350604) (2.690959,0.650221) (2.673441,0.951068) (2.652149,1.253143) (2.629030,1.556293)
(2.628300,1.565740)
};
\fill[black] (2.547512,3.090718) circle (1.4pt);
\node[anchor=west,font=\scriptsize,fill=white,inner sep=1pt] at (2.701262,3.241218) {$\mathrm M$};
\fill[black] (2.628300,1.565740) circle (1.4pt);
\node[anchor=west,font=\scriptsize,fill=white,inner sep=1pt] at (2.905050,1.458240) {$T_{\rm AT}$};
\node[anchor=center,font=\scriptsize,fill=white,inner sep=1pt] at (1.230000,3.946786) {PM};
\node[anchor=center,font=\scriptsize,fill=white,inner sep=1pt] at (4.920000,3.777857) {RS-FM};
\node[anchor=center,font=\scriptsize,fill=white,inner sep=1pt] at (0.768750,1.075000) {SG};
\end{scope}
\end{tikzpicture}
\hfill
\begin{tikzpicture}[x=1cm,y=1cm]
\node[anchor=west,font=\small] at (0,4.67) {(b) Displacement of the coexistence line};
\draw[thick] (0,0) rectangle (6.15,4.3);
\draw (0.405495,0)--(0.405495,0.08);
\node[below,font=\scriptsize] at (0.405495,0) {0};
\draw (2.095055,0)--(2.095055,0.08);
\node[below,font=\scriptsize] at (2.095055,0) {0.5};
\draw (3.784615,0)--(3.784615,0.08);
\node[below,font=\scriptsize] at (3.784615,0) {1};
\draw (5.474176,0)--(5.474176,0.08);
\node[below,font=\scriptsize] at (5.474176,0) {1.5};
\draw (0,0.293182)--(0.08,0.293182);
\node[left,font=\scriptsize] at (0,0.293182) {0.990};
\draw (0,1.270455)--(0.08,1.270455);
\node[left,font=\scriptsize] at (0,1.270455) {0.995};
\draw (0,2.247727)--(0.08,2.247727);
\node[left,font=\scriptsize] at (0,2.247727) {1.000};
\draw (0,3.225000)--(0.08,3.225000);
\node[left,font=\scriptsize] at (0,3.225000) {1.005};
\draw (0,4.202273)--(0.08,4.202273);
\node[left,font=\scriptsize] at (0,4.202273) {1.010};
\node[below,font=\small] at (3.075,-0.36) {$10^4(j_0-\Kt_s)$};
\node[left,font=\small] at (-0.80,2.15) {$T$};
\begin{scope}
\clip (0,0) rectangle (6.15,4.3);
\draw[dotted,black!35] plot coordinates {
(0.405495,0.000000) (0.405495,4.300000)
};
\draw[dash dot,cAT,thick] plot coordinates {
(50.608846,0.163986) (30.487731,0.925282) (11.437646,1.692636) (6.647312,1.895909) (4.838096,1.974091) (3.048464,2.052273)
(2.181075,2.090487) (1.279231,2.130455) (0.184207,2.179318) (-6.061017,2.466050) (-21.017051,3.245523) (-30.654029,4.031368)
};
\draw[cCO,very thick] plot coordinates {
(0.405495,4.031368) (0.407340,3.982846) (0.412784,3.934324) (0.421693,3.885802) (0.433934,3.837280) (0.449370,3.788758)
(0.467869,3.740236) (0.489295,3.691714) (0.513515,3.643192) (0.540397,3.594670) (0.569833,3.546148) (0.601719,3.497626)
(0.635955,3.449104) (0.672438,3.400582) (0.711065,3.352060) (0.751735,3.303538) (0.794347,3.255016) (0.838798,3.206494)
(0.885001,3.157972) (0.932870,3.109450) (0.982322,3.060928) (1.033273,3.012405) (1.085638,2.963883) (1.139333,2.915361)
(1.194274,2.866839) (1.250377,2.818317) (1.307566,2.769795) (1.365766,2.721273) (1.424905,2.672751) (1.484908,2.624229)
(1.545702,2.575707) (1.607214,2.527185) (1.669369,2.478663) (1.732094,2.430141) (1.795316,2.381619) (1.858965,2.333097)
(1.922967,2.284575) (1.987251,2.236053) (2.051745,2.187531) (2.116377,2.139009) (2.181075,2.090487)
};
\draw[cCO,very thick,dash pattern=on 3pt off 2pt] plot coordinates {
(2.181075,2.090487) (2.245289,2.042324) (2.309431,1.994162) (2.373435,1.945999) (2.437234,1.897837) (2.500762,1.849674)
(2.563953,1.801512) (2.626740,1.753349) (2.689057,1.705187) (2.750835,1.657024) (2.811984,1.608862) (2.872401,1.560699)
(2.931985,1.512537) (2.990632,1.464374) (3.048242,1.416212) (3.104711,1.368049) (3.159937,1.319887) (3.213824,1.271724)
(3.266314,1.223562) (3.317374,1.175399) (3.366967,1.127236) (3.415060,1.079074) (3.461617,1.030911) (3.506604,0.982749)
(3.549985,0.934586) (3.591690,0.886424) (3.631383,0.838261) (3.668613,0.790099) (3.702930,0.741936) (3.733882,0.693774)
(3.761017,0.645611) (3.783885,0.597449) (3.802034,0.549286) (3.815143,0.501124) (3.823621,0.452961) (3.828129,0.404799)
(3.829328,0.356636) (3.827881,0.308474) (3.824448,0.260311) (3.819693,0.212149) (3.814275,0.163986)
};
\fill[black] (0.405495,4.031368) circle (1.4pt);
\node[anchor=west,font=\scriptsize,fill=white,inner sep=1pt] at (0.559245,4.031368) {$\mathrm M$};
\fill[black] (2.181075,2.090487) circle (1.4pt);
\node[anchor=west,font=\scriptsize,fill=white,inner sep=1pt] at (2.457825,1.982987) {$T_{\rm AT}$};
\end{scope}
\end{tikzpicture}
\caption{Vicinity of the triple point for $q=5$. The lines are drawn as in Fig.~\ref{fig:phase7}. In (b), only the coexistence line of the RS-FM and 1RSB-SG branches and the AT line are shown, the horizontal axis is $10^4(j_0-\Kt_s)$, and the thin dotted line marks $j_0=\Kt_s$. The triple point is at $(j_0,T)=(0.9909569181,1.0091256055)$, and the crossing point with the AT line is at $(0.9910094637,0.999195517)$, which is $(0.5254564,0.9991955)$ in the coordinates of (b). The green dashed line is a formal continuation of the coexistence line obtained with the AT-unstable RS-FM branch and is not a low-temperature phase boundary. The Gardner temperature $0.779911$ is outside the range of the figure. The numerical data and plotting code used to generate this figure were produced with assistance from the generative-AI tools described in Sec.~\ref{sec:methods}.}
\label{fig:phase5}
\end{figure*}
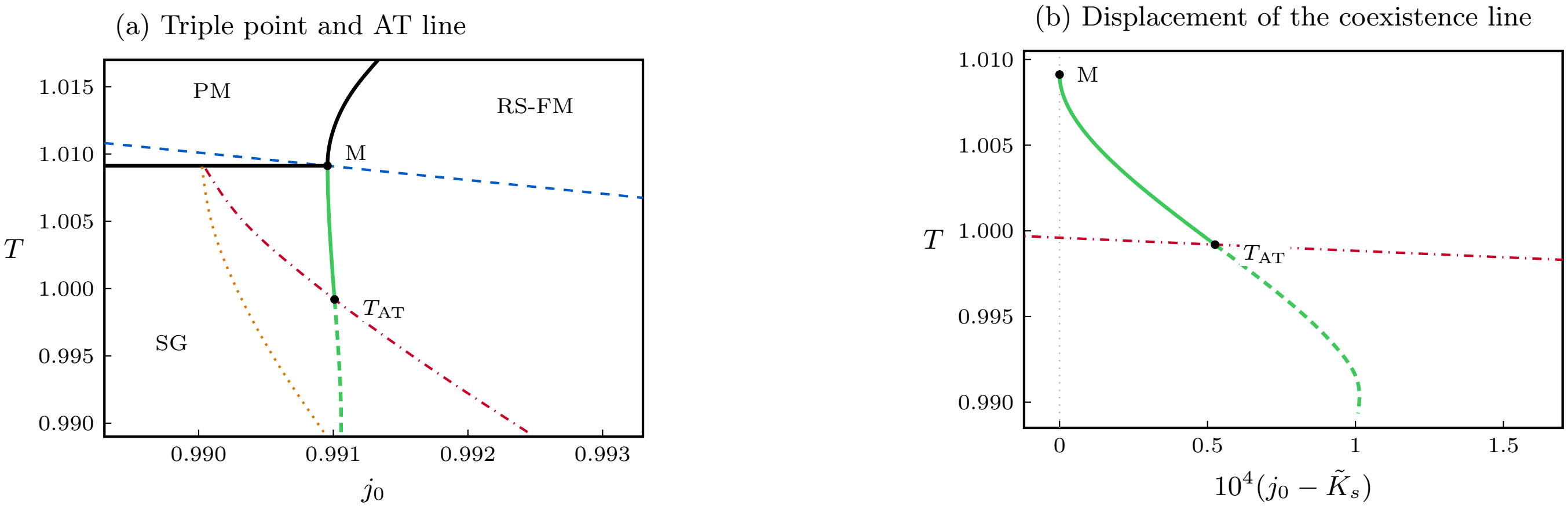

For $q=5$, shown in Fig.~\ref{fig:phase5}, the local structure of the compared branches is the same, but the discontinuity is weak because $q$ is close to $q_c=4$, and $\lambda_{\rm AT}(\mathrm M)=0.013275$ and $j_{0\rm M}-j_0^{\rm AT}(T_{\rm M})=9.19160\times10^{-4}$ are small. The difference $j_{0\rm M}-j_0^{\rm AT}(T_{\rm M})$ is $4.18761\times10^{-3}$ for $q=7$. In the figure, the range of $j_0$ has been narrowed to separate the AT line from the spinodal, and the displacement of the coexistence line is magnified in panel (b).

As $q$ is further increased, $T_{\rm M}$ moves away from $T=1$, the temperature at which the PM solution becomes locally unstable, and both $\lambda_{\rm AT}(\mathrm M)$ and the jump of $q_1$ increase, so that the structure becomes easier to see. At leading order as $q\to\infty$, the phase diagram takes a completely analytical form, and the FM--SG boundary becomes a vertical line (Sec.~\ref{sec:largeq}). We have not shown, however, that the topology of the phase diagram remains unchanged for every finite $q$.

\section{Relation to the conventional Potts glass}\label{sec:conv}

This section has three main points. (i) The conventional Potts glass \eqref{eq:CPGdef} and the Potts gauge glass have the same free-energy functional in the subspace of the color-symmetric ansatz if we restrict ourselves to the SG phase ($m=0$), and the known properties of the thermodynamics of the SG phase can be transcribed directly. (ii) In the conventional Potts glass, the disorder induces a ferromagnetic interaction. (iii) In the Potts gauge glass, gauge symmetry forbids this effect, and the strength of the ferromagnetic bias is specified by the temperature-independent ratio of the couplings $j_0$. The phase diagram can therefore be drawn with $j_0$ as the horizontal axis and the temperature $T$ as the vertical axis, and the NL is the curve $j_0=1/T$ in this plane. The results on the triple point in the present paper rely on (iii). Details of the calculations are given in Appendix~\ref{app:conv}.

The differences between the two models are summarized in Table~\ref{tab:compare}. For the conventional model, we replace $\delta_{k_ik_j}$ in Eq.~\eqref{eq:CPGdef} by $\delta_{k_ik_j}-1/q$ to align the origin of the energy. The subtracted term is a random quantity independent of the spin configuration. It shifts the disorder-averaged free energy per site by $J_0^{\rm C}/(2q)$ but does not affect the coexistence conditions.

\begin{table}[tb]
\caption{Comparison of the Potts gauge glass and the conventional Potts glass. The order parameter $Q^{rs}_{ab}$ is defined in Eq.~\eqref{eq:Qrsdef}.}
\label{tab:compare}
\begin{ruledtabular}
\begin{tabular}{p{0.30\columnwidth}p{0.29\columnwidth}p{0.33\columnwidth}}
& Potts gauge glass & Conventional Potts glass\\
\hline
Random variables per bond & $q-1$ ($J^{(r)}_{ij}$) & $1$ (real $J_{ij}$)\\
Gauge symmetry & Yes (NL) & No (except for SK with $q=2$)\\
Two-replica order parameters & $P_{ab}(d)$ ($q-1$ components) & $Q_{ab}^{rs}$ ($(q-1)^2$ components)\\
Ferromagnetism induced by disorder & No & Yes ($\propto\beta J_1^2(q-2)$)\\
\end{tabular}
\end{ruledtabular}
\end{table}

Gauge symmetry, listed in the second row of Table~\ref{tab:compare}, also distinguishes the two models when they are extended to interactions among $p$ spins. For Ising spins, the model with such interactions reduces to the REM as $p\to\infty$ \cite{Derrida1981}. Goldschmidt \cite{Goldschmidt1989} pointed out that the corresponding extension to Potts variables cannot start from the conventional Potts glass but must start from the gauge-invariant model, i.e., the Potts gauge glass.

\subsection{Coincidence in the spin glass phase}\label{sec:meaning}

We let the magnitude of randomness correspond as $\Jt\leftrightarrow J_1$ and the mean as $\Jz\leftrightarrow J_0^{\rm C}$, and adopt the diagonal ansatz $Q^{rs}_{ab}=q_{ab}\,\mathsf S(r-s)$ with a scalar amplitude $q_{ab}$ for the order parameter \eqref{eq:Qrsdef} of the conventional model and the color-symmetric ansatz $Q_{ab}(d)=Q_{ab}\,\mathsf s(d)$ for the Potts gauge glass. Then, as shown in Appendix~\ref{app:j1}, the quadratic forms of the free energy off the replica diagonal take the same expression. The one-replica terms also give the same constant in the two models for $m=0$, because the parts depending on the configuration vanish. Therefore the free energies per site coincide for $m=0$. This coincidence was shown by Carlucci \cite{Carlucci1999} under the assumption that the spin glass order parameters $Q^{(r)}_{ab}$ in Eq.~\eqref{eq:fourierOP}, which are defined for each power $\lambda_i^{\,r}$ of the spin variable ($r=1,\dots,q-1$), do not depend on the power $r$. Carlucci's assumption is the same as the color-symmetric ansatz. The coincidence was reconfirmed by Yamaguchi \cite{Yamaguchi2015} for the discrete version.

Since the coincidence holds at the level of the quadratic forms, the thermodynamic quantities derived in the subspace with $m=0$, namely $T_s$, $T_d$, $q_1$, $x$, and $\Sigma$, are common to the two models. The value $q_c=4$ at the border between the continuous transition for $q<4$ and the discontinuous transition without latent heat for $q>4$ \cite{Gross1985}, and the existence of the dynamical transition temperature $T_d>T_s$ determined by the static 1RSB calculation \cite{DeSantis1995,Caltagirone2012}, apply directly to the SG sector of the present model. The result of NS in RS that the transition is of first order for $q>6$ is an artifact of RS, and the correct border is $q=4$.

The numbers of components of the order parameters are, however, different: $(q-1)^2$ for the general color components of the conventional model, $q-1$ for the color-difference components of the Potts gauge glass, and $1$ for the color-symmetric ansatz. The conventional model may therefore have fluctuations orthogonal to the subspace of the color-symmetric ansatz. Consequently, the coincidence of the full spectra of the Hessians does not follow, and we have examined the stability separately in Sec.~\ref{sec:stability} using the replicon matrices \eqref{eq:replicon} and \eqref{eq:lamG} of the present model. In addition, for solutions with nonzero magnetization, components of $Q^{rs}_{ab}$ not proportional to $\mathsf S(r-s)$ appear, so that the free energies for $m\ne0$ cannot be identified by a simple substitution.

\subsection{Ferromagnetism induced by disorder}\label{sec:convFM}

The coincidence breaks down when $m\ne0$ is introduced, and the reason lies in the replica-diagonal terms. In the Potts gauge glass, $\av{\delta\varepsilon(d)^2}$ does not depend on $d$, as shown in Eq.~\eqref{eq:diagcov}, so that the diagonal terms give only a constant. In the conventional model, the local energy of a bond is $\varepsilon^{\rm C}(d)=-\frac{J_{ij}}{q}\mathsf S(d)$ by Eq.~\eqref{eq:CPGdef}, so that $\av{\delta\varepsilon^{\rm C}(d)^2}\propto\mathsf S(d)^2$ contains $\delta_{d,0}$, and the disorder induces a ferromagnetic interaction. The effective ferromagnetic coupling is
\begin{equation}
J_0^{\rm eff}=J_0^{\rm C}+\frac{\beta J_1^2(q-2)}{2q},
\label{eq:J0eff}
\end{equation}
as derived in Appendix~\ref{app:j2}. The ferromagnetic interaction induced by the disorder was also noted by Carlucci \cite{Carlucci1999}. The induced term vanishes for $q=2$ (SK) but is positive for $q>2$.

It is known from mean-field analyses that ferromagnetism appears as an equilibrium phase at low temperatures even for $J_0^{\rm C}=0$ \cite{DeSantis1995}. Cwilich and Kirkpatrick \cite{Cwilich1989} showed, in the mean-field theory of the conventional model with the Hamiltonian normalized by $q\delta_{k_ik_j}-1$, that the condition for freezing into the glass phase rather than the ferromagnetic phase is $J_0/J<(4-q)/2$ at the glass transition temperature, where $J_0$ and $J$ are the mean and the standard deviation of the couplings in their normalization. This inequality is the condition for the linear stability of the PM phase against ferromagnetic order, evaluated at the temperature of the continuous glass transition. For $q\ge4$, it requires an antiferromagnetic mean of the couplings, which is also due to the same induced term. For $q>4$, where the static transition is discontinuous, the comparison of free energies with ferromagnetic branches of finite magnetization is a separate problem.

On the mathematical side, it has been proven that, for the conventional model with $J_0^{\rm C}=0$ and $q\ge58$, the equilibrium densities of colors cease to be uniform in a certain range of temperatures \cite{Mourrat2025}. At sufficiently high temperatures, the color symmetry is preserved for $q\ge3$ \cite{Kim2026}. In addition, if a ferromagnetic coupling is added to the model with a correction that cancels the ferromagnetism induced by disorder, the breaking of the color symmetry and the appearance of ferromagnetism occur at the same critical value of the strength of the ferromagnetic coupling \cite{ChenHB2024Potts}.

\subsection{Status of the color-symmetric ansatz}\label{sec:ansatzstatus}

The diagonal ansatz for the conventional model has been an assumption since the work of Elderfield and Sherrington \cite{Elderfield1983}. On the mathematical side, Panchenko \cite{Panchenko2018Potts} proved a Parisi-type formula with matrix-valued order parameters, and Bates and Sohn \cite{BatesSohn2024} showed that the order parameters reduce to the diagonal form for the model with the numbers of colors constrained to be equal. The same holds for the model in which the ferromagnetism is canceled by a correction, as long as the external ferromagnetic coupling is smaller than a critical value \cite{ChenHB2024Potts}. Therefore, the diagonal ansatz for the conventional model is rigorously justified in the SG sector with uniform densities of colors, but it does not necessarily represent the equilibrium of the whole model. These are results for the conventional model and do not directly justify the color-symmetric ansatz for the Potts gauge glass.

In the Potts gauge glass, the order parameters are reduced from the outset to $P_{ab}(d)$ with $q-1$ components because the covariance of the disorder in Eq.~\eqref{eq:cov} depends only on the difference $d-d'$ of the two color differences, and the only remaining assumption is that the Fourier components $Q^{(r)}_{ab}$ do not depend on $r$. If $q$ is a prime number, all modes are connected by the symmetry of the model, and the assumption is natural. For composite $q$, modes with different $\gcd(r,q)$ are not connected, and solutions depending on $r$ are allowed in principle. We have examined the replicon sector for $q=5$ and $7$ in Sec.~\ref{sec:stability}, but have not examined the longitudinal modes depending on general colors, additional branches for composite $q$, or competing solutions with finite amplitudes.

\section{Limit $q\to\infty$}\label{sec:largeq}

It is known that the SG sector of the Potts gauge glass under the color-symmetric 1RSB ansatz reduces to the REM \cite{Derrida1981,Gross1984} as $q\to\infty$ \cite{Gross1985,Goldschmidt1989}. In this section, we include the ferromagnetic bias and replace the RS phase diagram of NS for large $q$ (Fig.~\ref{fig:NSRS}) by the 1RSB one. The result coincides with the known phase diagram of the REM with the ferromagnetic bias \cite{Nishimori2001}. It confirms that the triple point lies on the NL at leading order, consistently with the limit of the identity in Sec.~\ref{sec:NLid}, and that the decrease of $\kappa$ for large $q$ in Fig.~\ref{fig:qdep} is consistent with the approach of the boundary to a vertical line. The correspondence with the literature is described in Appendices~\ref{app:j4} and \ref{app:j5}.

If we use the variables scaled for large $q$, which are the same as those of NS,
\begin{equation}
\begin{split}
&\bar K=\sqrt{\frac{q}{\ln q}}\,\Kt,\qquad
\bar K_0=\frac{q}{\ln q}\,\Kz,\\
&\bar j_0\equiv\frac{\bar K_0}{\bar K}=\sqrt{\frac{q}{\ln q}}\,j_0,\qquad
\bar T\equiv\frac1{\bar K}=\sqrt{\frac{\ln q}{q}}\,T,
\end{split}
\label{eq:largeqscale}
\end{equation}
the transition points become $O(1)$, and the NL is given by $\bar K_0=\bar K^2$. To leading order as $q\to\infty$, i.e., to $O(\ln q)$, the free energies of PM and of the completely ferromagnetic branch with $m=Q=1$ are \cite{Nishimori1983}
\begin{equation}
-\beta f_{\rm PM}=\ln q\Big(1+\frac{\bar K^2}{4}\Big),\qquad
-\beta f_{\rm FM}=\frac{\bar K_0}{2}\ln q.
\label{eq:REMfree}
\end{equation}
The complete polarization of the FM branch at $\mathrm M$, $m_{\rm M}\to1$, is used here at leading order. It is shown for integer $q\to\infty$ in Appendix~\ref{app:j8}. The 1RSB free energy of SG is obtained by evaluating the last term of Eq.~\eqref{eq:SGf} by the extreme-value statistics described in Appendix~\ref{app:j3} as
\begin{equation}
\begin{gathered}
-\beta f_{\rm SG}(x)=\ln q\left[\frac1x+\frac{x\bar K^2}{4}\right],\\
q_1=1,\quad x^*=\frac{2}{\bar K}=\frac{T}{T_s},
\end{gathered}
\label{eq:REMres}
\end{equation}
and the stationarity with respect to $x$ gives
\begin{equation}
-\beta f_{\rm SG}=
\begin{cases}
\bar K\ln q & (\bar K\ge2),\\
\ln q\big(1+\bar K^2/4\big) & (\bar K\le2).
\end{cases}
\label{eq:REMsg}
\end{equation}
For $\bar K<2$, the stationary point appears at $x>1$, so that the physical value is the one at $x=1$, which is equal to the PM value. The expression for $-\beta f_{\rm SG}(x)$ in Eq.~\eqref{eq:REMres} holds for $x\bar K>\sqrt2$, as shown in Appendix~\ref{app:j3}, and the stationary point $x^*=2/\bar K$ lies in this range. Equation \eqref{eq:REMres} is the 1RSB free energy of the REM itself, and $q_1=1$ and $x=T/T_c$ of GKS correspond to its stationary point. The static transition occurs at $x^*=1$, i.e., $\bar K_s=2$ ($\bar T_s=1/2$), which coincides with the zero, i.e., the Kauzmann temperature, of the paramagnetic entropy
\begin{equation}
\begin{split}
&s_{\rm PM}=\ln q-\frac{(q-1)\Kt^2}{4}\ \xrightarrow{q\to\infty}\ \ln q\Big(1-\frac{\bar K^2}{4}\Big),\\
&\Kt_{S=0}\equiv2\sqrt{\frac{\ln q}{q-1}}\ \ (\bar K_{S=0}\to2).
\end{split}
\label{eq:sPM}
\end{equation}

Equating the three free energies in Eqs.~\eqref{eq:REMfree} and \eqref{eq:REMsg}, we obtain
\begin{equation}
\begin{split}
&\text{FM--SG:}\ \ \bar j_0=2\ \ \text{(vertical line)},\\
&\text{PM--FM:}\ \ \bar j_0=2\bar T+\frac{1}{2\bar T},\\
&\mathrm M=(\bar j_0,\bar T)=\Big(2,\frac12\Big),
\end{split}
\label{eq:REMphase}
\end{equation}
where $\bar K_0=\bar j_0\bar K$. The triple point satisfies $\bar K_0=\bar K^2$, i.e., lies on the NL, which is consistent with the consequence of the identity in Sec.~\ref{sec:NLid}. Since the FM--SG boundary is a vertical line, the curvature of reentrance vanishes in the leading-order theory. The dynamical transition is at
\begin{equation}
\bar T_d=\frac1{\sqrt2},\qquad\bar T_s=\frac12,\qquad
\frac{T_d}{T_s}\longrightarrow\sqrt2,
\label{eq:Tdlargeq}
\end{equation}
and remains separated from the static transition even as $q\to\infty$ \cite{Caltagirone2012}. In the notation of the present model, the condition for $q_1$ at $x=1$ can be written, by Eq.~\eqref{eq:girsanov} and the local identity \eqref{eq:NLlocal}, in the same form $q_1=\mu(q\Kt^2q_1)$ as the self-consistency condition of RS-FM on the NL. The change of $\mu(\Lambda)$ from $0$ to $1$ at $\Lambda=2\ln q$ corresponds to the step function of Caltagirone, Parisi, and Rizzo \cite{Caltagirone2012}. Since $T_d/T_s$ remains finite, the reduction to the REM is a statement about the static properties. The above phase diagram, including the ferromagnetic bias and the NL, coincides with the phase diagram of the $p\to\infty$ limit of the Ising $p$-spin model given in Sec.~5.5 of Ref.~\cite{Nishimori2001}, under correspondences such as $\ln2\leftrightarrow\ln q$ summarized in Eq.~\eqref{eq:bookdict}.

\section{Relation to temperature chaos}\label{sec:chaos}

Temperature chaos is the property that a slight change of temperature leads to a macroscopic reorganization of the typical equilibrium configurations, so that the distribution of the overlap of configurations at two distinct temperatures in the SG phase becomes a delta function at the origin in the thermodynamic limit. We then say that the overlap concentrates at zero. NOO \cite{Nishimori2025a} mention the Potts gauge glass of NS as an example to which their argument applies, and the present section serves as explicit confirmation for the present model. We verify the identities underlying the argument and the additional condition given in Ref.~\cite{Note1} (Sec.~\ref{sec:chaosNOO}). Combining them with the argument of NOO on the phase diagram, we derive from the reentrance found in Sec.~\ref{sec:nearM} that the overlap concentrates at zero for at least one pair of distinct temperatures in the SG phase, which is a necessary condition for temperature chaos (Sec.~\ref{sec:chaosresult}). We further examine this consequence by a two-temperature replica calculation, which is logically independent of the analysis of NOO (Sec.~\ref{sec:chaosaction}). Details of the construction and the proofs are given in Appendix~\ref{app:chaos}.

\subsection{Conclusion of NOO and its premises}\label{sec:chaosNOO}

NOO \cite{Nishimori2025a} used a model with correlated disorder \cite{Nishimori2024} to relate temperature chaos to the shape of the FM--SG boundary of the original model with independent disorder. Their conclusion, as corrected in Ref.~\cite{Note1}, is as follows. If an SG phase exists at finite temperature and the overlap does not concentrate at zero for any pair of distinct temperatures in the SG phase, the FM--SG boundary either is not reentrant or is reentrant with a singular line extending vertically downward from the multicritical point in the SG phase. Here, a singular line means a line on which the spin correlation function decays algebraically or an infinitesimal uniform field induces a finite magnetization. The original analysis \cite{Nishimori2025a} did not consider the possibility of a singular line, which was added in Ref.~\cite{Note1}.

We use the contrapositive of this statement. If
\begin{enumerate}
\renewcommand{\labelenumi}{(\roman{enumi})}
\item an SG phase exists at finite temperature,
\item the FM--SG boundary is reentrant, and
\item the vertical line extending from the multicritical point down to zero temperature is not a singular line,
\end{enumerate}
then the overlap concentrates at zero for at least one pair of distinct temperatures in the SG phase. For Potts spins, the overlap is the color-difference overlap defined in Eq.~\eqref{eq:Qkl} below.

The conclusion of NOO rests on two elements. The first is a set of identities that follow from the gauge symmetry and relate the magnetization in the model with correlated disorder to the overlap of configurations at two temperatures in the model with independent disorder. These identities hold exactly for finite $N$ also in the Potts gauge glass, as shown in Appendices~\ref{app:h1} and \ref{app:h2}. The second is an argument on the phase diagram in the thermodynamic limit, which is summarized in Appendix~\ref{app:h3noo}. Since this argument uses no property specific to the Ising model, it applies also to the Potts gauge glass. What we assume in the present paper is that the premises of the argument hold in the present model. In particular, we assume that the RS-FM and 1RSB-SG solutions of the replica method represent equilibrium phases, so that an equilibrium SG phase exists at finite temperature.

Condition (iii) is satisfied in the present model, in which the multicritical point is the triple point $\mathrm M$, because the free energy of the SG phase does not depend on $j_0$ and the response to a uniform field remains finite just below $\mathrm M$, as explained in Appendix~\ref{app:h3noo}. Conditions (i) and (ii) are discussed in Sec.~\ref{sec:chaosresult}.

\subsection{Consequence of reentrance}\label{sec:chaosresult}

We define the color-difference overlap vector $\bm Q(k,\ell)$ of two spin configurations $k$ and $\ell$ by its components
\begin{equation}
Q(d;k,\ell)\equiv\frac1N\sum_i\delta_{k_i-\ell_i,\,d}-\frac1q\qquad(d\in\mathbb Z_q).
\label{eq:Qkl}
\end{equation}
This is $Q_{ab}(d)$ in Eq.~\eqref{eq:Pdef} regarded as a function of the configurations. The overlap of two spin configurations drawn independently from the Boltzmann distribution is a scalar in the Ising case, but for Potts spins it is a vector on $\mathbb Z_q$, namely the distribution of color differences $P(d)=\frac1q+Q(d)$, where $P(d)$ is the fraction of sites at which the color difference $k_i-\ell_i$ is equal to $d$.

We compare the two configurations $k$ and $\ell$, which are drawn independently from the Boltzmann distributions at their respective temperatures for the same disorder sample, through the color difference at each site for two reasons. First, the color difference is the extension of the Ising overlap to Potts spins. The product of two Ising spins at a site tells whether the two spins are the same or opposite, which is the color difference for $q=2$. Second, the color difference is invariant under the gauge transformation \eqref{eq:gauge} applied to both configurations, whereas the color of each spin is not. The color difference is therefore suited to the comparison of two configurations in a model with gauge symmetry.

We say that the two configurations are correlated in the color differences if some values of $d$ appear at more sites than others. If two configurations with zero magnetization are unrelated to each other, all values of $d$ appear at the same fraction $1/q$ of the sites. The absence of correlations in the color differences thus means that $P(d)$ is uniform, i.e., that all components $Q(d)$ vanish. Temperature chaos means that this absence of correlations holds in the thermodynamic limit for equilibrium configurations at two distinct temperatures in the SG phase. As an indicator of the correlations, we use
\begin{equation}
\begin{gathered}
D_Q\equiv\frac{q}{q-1}\sum_dQ(d)^2=\frac{1}{q-1}\sum_{r=1}^{q-1}\big|Q^{(r)}\big|^2,\\
0\le D_Q\le1,
\end{gathered}
\label{eq:DRchaos}
\end{equation}
where $Q^{(r)}$ are the Fourier components in Eq.~\eqref{eq:fourierOP}, and the second equality follows from Parseval's identity. The quantity $D_Q$ vanishes only when all the components vanish, and is equal to $1$ only when the color differences of the two configurations are the same at all sites. It is invariant under a global color shift of each configuration and under the reversal $d\to-d$. Since it is the sum of the intensities of all Fourier modes, it detects correlations in any mode that appear in the distribution of color differences. The condition $D_Q=0$ is equivalent to the uniformity of the distribution of color differences and says nothing about correlations that do not appear in this distribution. An example of such correlations is given in Appendix~\ref{app:h3dq}. For $q=2$, $D_Q$ coincides with the square of the Ising overlap, $(\frac1N\sum_i\sigma_i\tau_i)^2$ with $\sigma_i=(-1)^{k_i}$ and $\tau_i=(-1)^{\ell_i}$, as shown in Appendix~\ref{app:h3dq}.

For the same disorder sample $J$, we write the two-temperature thermal average, in which the configuration $k$ is drawn from the Boltzmann distribution at inverse temperature $\Kt_1$ and $\ell$ is drawn independently at $\Kt_2$, as
\begin{equation}
\big\langle F(k,\ell)\big\rangle_{\Kt_1,\Kt_2}
\equiv\sum_{k,\ell}\frac{e^{\Kt_1B_J(k)}}{Z_J(\Kt_1)}\,
\frac{e^{\Kt_2B_J(\ell)}}{Z_J(\Kt_2)}\,F(k,\ell),
\label{eq:twotempavg}
\end{equation}
where $B_J(k)\equiv-\mathcal H(k)$ and $Z_J(\Kt)\equiv\sum_ke^{\Kt B_J(k)}$. We denote the average over the Gaussian distribution \eqref{eq:gauss} with bias $j_0=\gamma$ by $\avb{\,\cdot\,}^{\rm ind}_\gamma$, where the superscript ``ind'' means that the disorder variables on different bonds are independent and identically distributed, in contrast to those of the model with correlated disorder mentioned in Sec.~\ref{sec:chaosNOO}. Since $D_Q$ is bounded, the vanishing of
\begin{equation}
C_\gamma(\Kt_1,\Kt_2)\equiv\lim_{N\to\infty}\avb{\big\langle D_Q\big\rangle_{\Kt_1,\Kt_2}}^{\rm ind}_\gamma
\label{eq:Cgamma}
\end{equation}
for a fixed bias $\gamma$ and two inverse temperatures $\Kt_1\ne\Kt_2$ is equivalent to the concentration at $\bm Q=\bm 0$ of the disorder-averaged distribution of the overlap, i.e., to the concentration of the overlap at zero, as shown in Eq.~\eqref{eq:chaos-definition}.

Since condition (iii) in Sec.~\ref{sec:chaosNOO} is satisfied in the present model, the contrapositive of the statement of NOO can be written in terms of this indicator as
\begin{equation}
\begin{aligned}
&\text{An equilibrium SG phase exists at finite temperature,}\\
&\text{and the equilibrium FM--SG boundary is reentrant}\\
&\quad\Longrightarrow\ C_\gamma(\Kt_1,\Kt_2)=0\ \text{for some bias $\gamma$ and}\\
&\qquad\ \ \text{some pair $\Kt_1\ne\Kt_2$ in that SG phase.}
\end{aligned}
\label{eq:NOOcontra}
\end{equation}
The consequence in Eq.~\eqref{eq:NOOcontra} concerns at least one temperature pair, and is not temperature chaos in the usual sense that the overlap concentrates at zero for all pairs of distinct temperatures. This is because the assumption of the statement of NOO is given in the form that the overlap does not concentrate at zero for any pair of distinct temperatures in the SG phase, and the contrapositive gives only the negation of this assumption. This distinction was clarified in the paper on the $p$-spin model \cite{Nishimori2026pspin}.

In the present model, the 1RSB-SG solution is replicon stable just below the static transition (Sec.~\ref{sec:stability}). The FM--SG boundary determined from the equality of the free energies of the RS-FM and 1RSB-SG branches has a positive curvature $\kappa$ at $\mathrm M$, as derived for integer $q>4$ at a nondegenerate triple point in Sec.~\ref{sec:signproof} and evaluated explicitly for $q=5$ and $7$. If these two branches represent equilibrium phases, as assumed in Sec.~\ref{sec:chaosNOO}, an equilibrium SG phase exists at finite temperature and its boundary with the FM phase is reentrant. Conditions (i) and (ii) are then satisfied, and Eq.~\eqref{eq:NOOcontra} leads to the following statement:
\begin{quote}
There exists at least one pair of distinct temperatures in the SG phase of the present model for which the color-difference overlap concentrates at zero.
\end{quote}
This existence statement specifies neither the temperature pair nor the bias, and does not guarantee that both temperatures of the pair lie in the replicon-stable range. In the two-temperature replica calculation in Sec.~\ref{sec:chaosaction}, however, $j_0$ drops out of the saddle point with zero magnetization at both temperatures. If this saddle point determines the overlap distribution, a conclusion valid for one value of $j_0$ carries over to any $j_0$ for which both temperatures lie in the equilibrium SG phase. Furthermore, it is difficult to imagine that temperature pairs with and without concentration at zero coexist within the same SG phase. It is thus natural to regard temperature chaos as a property of the phase rather than of individual temperature pairs, and the following calculation is consistent with this picture.

\subsection{Two-temperature replica calculation}\label{sec:chaosaction}

To test independently the consequence of reentrance stated in Sec.~\ref{sec:chaosresult}, we follow Rizzo \cite{Rizzo2001}, Rizzo and Crisanti \cite{Rizzo2003}, and the paper on the $p$-spin model \cite{Nishimori2026pspin}, and place two species of replicas at different inverse temperatures under the same disorder sample, $n_1$ replicas at $\Kt_1$ and $n_2$ replicas at $\Kt_2$. We then evaluate $\av{Z_J(\Kt_1)^{n_1}Z_J(\Kt_2)^{n_2}}$ by the saddle-point method. In Refs.~\cite{Rizzo2001,Rizzo2003}, the overlap of configurations at the two temperatures is fixed by adding a term proportional to $\sum_i\sigma_i\tau_i$, whereas we add no term connecting the two species to the Hamiltonian. In the present paper, for a fixed disorder sample, the two species of replicas are statistically independent, and the cross overlap is treated as a variational variable determined by the stationarity conditions. The effective coupling between the two species, the last term of Eq.~\eqref{eq:Xi2Tmain}, appears only after the average over the disorder, and its strength is determined self-consistently by the cross overlap.

The free energy with the overlap constrained relative to an equilibrium configuration at one of the temperatures is the Franz--Parisi potential \cite{Franz1995}, and state following \cite{ZdeborovaKrzakala2010PRB} corresponds to a method that directly follows its minimum as a function of temperature. In contrast, we treat the two temperatures symmetrically and evaluate the action difference between a replica structure that represents a one-to-one correspondence between pure states at the two temperatures and the structure in which the two temperatures are independent.

The logic developed in Secs.~\ref{sec:2Taction} and \ref{sec:2Tcriterion} is essentially the same as that of the corresponding analysis of the $p$-spin model \cite{Nishimori2026pspin}, except that the quantities related to the order parameters are vectors. In particular, the overlap is a vector labeled by the color difference $d$ instead of a scalar. The number of replicas at temperature 2, denoted by $m$ in the $p$-spin paper, is denoted by $n_2$ here, because $m$ is used for the magnetization in the present paper.

\subsubsection{Two-temperature replica action and overlap distribution}\label{sec:2Taction}
For a pair of configurations $(k,\ell)$ drawn independently from the Boltzmann distributions at $\Kt_1$ and $\Kt_2$, the disorder-averaged distribution of the color-difference overlap vector \eqref{eq:Qkl} is given by
\begin{equation}
\begin{gathered}
P_{2,N}(\bm\zeta)=\av{\big\langle\delta\big(\bm\zeta-\bm Q(k,\ell)\big)\big\rangle_{\Kt_1,\Kt_2}},\\
P_2\equiv\lim_{N\to\infty}P_{2,N},
\end{gathered}
\label{eq:P2defmain}
\end{equation}
where $\bm\zeta$ is a $q$-component vector with zero sum of components, and $C_\gamma=\int d\bm\zeta\,D_Q(\bm\zeta)\,P_2(\bm\zeta)$. Since $D_Q$ vanishes only at $\bm\zeta=\bm 0$, the relation $P_2(\bm\zeta)=\delta(\bm\zeta)$ is equivalent to the concentration of the overlap at zero.

We classify the replica structures, i.e., the structures of the replica matrix, by the type of division into blocks and of connection between the blocks at the two temperatures, and call the subspace of the order parameters with a given replica structure a sector, in the same sense as the SG sector in Sec.~\ref{sec:saddlecond}. Since $P_2(\bm\zeta)=\delta(\bm\zeta)$ is a statement on the weight of the distribution, the existence of a stationary point in a sector with nonzero overlap does not contradict $P_2(\bm\zeta)=\delta(\bm\zeta)$ if the weight of this stationary point vanishes in the thermodynamic limit. The following calculation is designed to diagnose this weight, and details of the derivation of each equation are given in Appendices~\ref{app:h5} and \ref{app:h6}.

We denote the replicas at temperature 1 by $k^a$ ($a=1,\dots,n_1$) and those at temperature 2 by $\ell^\alpha$ ($\alpha=1,\dots,n_2$), and write the cross overlap as $s_{a\alpha}(d)\equiv\frac1N\sum_i(\delta_{k^a_i-\ell^\alpha_i,d}-\frac1q)$. Then
\begin{equation}
P_{2,N}(\bm\zeta)=\lim_{n_1,n_2\to0}
\Big\langle\frac{1}{n_1n_2}\sum_{a,\alpha}\delta\big(\bm\zeta-\bm s_{a\alpha}\big)\Big\rangle_{{\rm rep},N},
\label{eq:P2repmain}
\end{equation}
where $\langle\cdot\rangle_{{\rm rep},N}$ denotes the thermal and disorder averages over the $n_1+n_2$ replicas.

After the average over the disorder, we introduce as variational variables the overlaps $q_{ab}(d)$ within temperature 1, $r_{\alpha\beta}(d)$ within temperature 2, and the cross overlaps $s_{a\alpha}(d)$, and reduce them to amplitudes by the same color-symmetric ansatz as in Sec.~\ref{sec:sym}, $q_{ab}(d)=q_{ab}\,\ee d$ and so on. The overlap matrix is of size $(n_1+n_2)\times(n_1+n_2)$. For example, for $n_1=n_2=6$, all block sizes equal to 3, and one matched pair, it reads
{\setlength{\arraycolsep}{2.0pt}
\begin{equation}
\left(\begin{array}{ccc|ccc||ccc|ccc}
0&\tilde q_1&\tilde q_1&&&&s_1&s_1&s_1&&&\\
\tilde q_1&0&\tilde q_1&&0&&s_1&s_1&s_1&&0&\\
\tilde q_1&\tilde q_1&0&&&&s_1&s_1&s_1&&&\\ \hline
&&&0&q_1&q_1&&&&&&\\
&0&&q_1&0&q_1&&0&&&0&\\
&&&q_1&q_1&0&&&&&&\\ \hline\hline
s_1&s_1&s_1&&&&0&\tilde r_1&\tilde r_1&&&\\
s_1&s_1&s_1&&0&&\tilde r_1&0&\tilde r_1&&0&\\
s_1&s_1&s_1&&&&\tilde r_1&\tilde r_1&0&&&\\ \hline
&&&&&&&&&0&r_1&r_1\\
&0&&&0&&&0&&r_1&0&r_1\\
&&&&&&&&&r_1&r_1&0
\end{array}\right),
\label{eq:examplematmain}
\end{equation}}
where blank entries are zero. The upper-left $6\times6$ block is $q_{ab}$, the lower-right block is $r_{\alpha\beta}$, and the upper-right block separated by the double lines, together with the lower-left block, is $s_{a\alpha}$. Each diagonal block is a 1RSB cluster, and only the first cluster at temperature 1 and the first cluster at temperature 2 are connected by $s_1\ne0$. We call this pair a matched pair and regard it as the replica representation of a one-to-one correspondence between pure states at the two temperatures. The values inside the pair are denoted with tildes because they generally differ from the equilibrium values $q_1$ and $r_1$ of unmatched clusters. The equal block sizes and the single pair have been chosen for illustration. In the actual calculation, the unmatched clusters keep the block sizes $x_1$ and $x_2$ of the one-temperature 1RSB solutions, and the sizes $\tilde x_1$ and $\tilde x_2$ of the two blocks forming a pair are variational variables. The number of pairs $k$ is not a variational variable, but the sum is taken over all allowed values of $k$.

If we restrict ourselves to the SG sector with zero magnetization at both temperatures, the terms containing $j_0$ drop out irrespective of the value of the cross overlap, and we obtain the replica action $\mathcal G$, where $N\mathcal G$ is the leading exponent for large $N$,
\begin{align}
\mathcal G={}&\frac{q-1}{4}\big(n_1\Kt_1^2+n_2\Kt_2^2\big)
-\frac{q-1}{4}\Big(\Kt_1^2\sum_{a\ne b}q_{ab}^2\nonumber\\*
&+\Kt_2^2\sum_{\alpha\ne\beta}r_{\alpha\beta}^2
+2\Kt_1\Kt_2\sum_{a,\alpha}s_{a\alpha}^2\Big)+\ln\Tr\,e^{L'},
\label{eq:G2Tmain}\\
L'={}&\frac{(q-1)\Kt_1^2}{2}\sum_{a\ne b}q_{ab}\,\mathsf S_{ab}
+\frac{(q-1)\Kt_2^2}{2}\sum_{\alpha\ne\beta}r_{\alpha\beta}\,\mathsf S_{\alpha\beta}\nonumber\\*
&+(q-1)\Kt_1\Kt_2\sum_{a,\alpha}s_{a\alpha}\,\mathsf S_{a\alpha}.
\label{eq:Xi2Tmain}
\end{align}
Here $\Tr$ is the sum over the colors of all replicas at a site. The sums within a temperature, $\sum_{a\ne b}$ and $\sum_{\alpha\ne\beta}$, count the pairs $(a,b)$ and $(b,a)$ separately, whereas the sum between the temperatures, $\sum_{a,\alpha}$, counts each pair once. The one-site quantity $\mathsf S_{AB}$ corresponds to $\sigma^A\sigma^B$ in the Ising case and takes the value $1$ for coincident colors and $-1/(q-1)$ otherwise, i.e.,
\begin{equation}
\mathsf S_{AB}\equiv\frac{q\,\delta_{k^Ak^B}-1}{q-1}=\frac{\mathsf S(k^A-k^B)}{q-1}=\frac{q}{q-1}\,\mathsf s(k^A-k^B).
\label{eq:Sdictionary}
\end{equation}

If we set the cross overlaps to zero, divide the $n_1$ replicas at temperature 1 into blocks of size $x$, and denote the amplitude within a block by $q_1$, the one-site trace factorizes over blocks, and we obtain
\begin{equation}
\begin{gathered}
\mathcal G_1=\frac{q-1}{4}n_1\Kt_1^2+\frac{n_1}{x}\,g_1(x),\\
g_1(x)=-\frac{(q-1)\Kt_1^2}{4}x(x-1)q_1^2+\ln I_1(x),\\
I_1(x)=e^{-(q-1)\Kt_1^2q_1x/2}\,E_h\big[\Zone(h)^x\big].
\end{gathered}
\label{eq:g1main}
\end{equation}
The quantity $g_1(x)$ is the contribution of a single cluster and corresponds to Eq.~\eqref{eq:potts-single-block} in the Appendix. Here $E_h$ is the average over $h=(h_0,\dots,h_{q-1})$, a Gaussian field with zero sum over the colors and covariance $\Lambda_1(\delta_{cd}-1/q)$, with $\Lambda_1=q\Kt_1^2q_1$ and $\Zone(h)=\sum_ce^{h_c}$. This representation differs from the one with independent and identically distributed fields in Eq.~\eqref{eq:hc} by the common component, and the conversion between the two is given in Eq.~\eqref{eq:field-convention}. The quantity $g_2(x)$ at temperature 2 is obtained by replacing $(\Kt_1,q_1)$ by $(\Kt_2,r_1)$. We call the values chosen as solutions of the 1RSB equations at each temperature, i.e., $(q_1,x_1)$ at temperature 1 and $(r_1,x_2)$ at temperature 2, the equilibrium values, and $g_1(x_1)$ and $g_2(x_2)$ denote the functions $g_1(x)$ and $g_2(x)$ at these equilibrium values.

\subsubsection{Matched pairs and the diagnostic quantity}\label{sec:2Tcriterion}
A matched pair is a pair of a block $B_1$ consisting of $\tilde x_1$ replicas at $\Kt_1$ and a block $B_2$ consisting of $\tilde x_2$ replicas at $\Kt_2$. Inside the pair, we set
\begin{equation}
\begin{gathered}
q_{ab}=\tilde q_1\ (a\ne b\in B_1),\qquad
r_{\alpha\beta}=\tilde r_1\ (\alpha\ne\beta\in B_2),\\
s_{a\alpha}=s_1\ (a\in B_1,\ \alpha\in B_2),
\end{gathered}
\label{eq:pairansatzmain}
\end{equation}
and set all overlaps with replicas outside the pair to zero. All five quantities $(\tilde q_1,\tilde x_1;\,\tilde r_1,\tilde x_2;\,s_1>0)$, including the block sizes, are varied. The action of one pair is
\begin{equation}
\begin{aligned}
g_{12}={}&-\frac{q-1}{4}\Big(
\Kt_1^2\tilde x_1(\tilde x_1-1)\tilde q_1^2+\Kt_2^2\tilde x_2(\tilde x_2-1)\tilde r_1^2\\
&+2\Kt_1\Kt_2\tilde x_1\tilde x_2s_1^2\Big)+\ln\tilde I,\\
\tilde I={}&e^{-(q-1)(\Kt_1^2\tilde q_1\tilde x_1+\Kt_2^2\tilde r_1\tilde x_2)/2}\\
&\times E_{h}\big[\Zone(h_1)^{\tilde x_1}\Zone(h_2)^{\tilde x_2}\big].
\end{aligned}
\label{eq:g12main}
\end{equation}
The fields $(h_{1c},h_{2c})$ are Gaussian fields with zero mean and zero sum over the colors in each set, and their covariance is $E_h[h_{ic}h_{jd}]=\tilde\Lambda_{ij}(\delta_{cd}-1/q)$. Here we write $\tilde\Lambda_{11}=\tilde\Lambda_1$ and $\tilde\Lambda_{22}=\tilde\Lambda_2$, and the conjugate fields inside the pair are
\begin{equation}
\tilde\Lambda_1=q\Kt_1^2\tilde q_1,\qquad
\tilde\Lambda_2=q\Kt_2^2\tilde r_1,\qquad
\tilde\Lambda_{12}=q\Kt_1\Kt_2s_1.
\label{eq:Lamtildemain}
\end{equation}
The correlation coefficient between the two sets of fields is
\begin{equation}
\rho=\frac{\tilde\Lambda_{12}}{\sqrt{\tilde\Lambda_1\tilde\Lambda_2}}
=\frac{s_1}{\sqrt{\tilde q_1\tilde r_1}},
\label{eq:rhomain}
\end{equation}
which corresponds to the case $p=2$ of the corresponding quantity in the $p$-spin model. The representation by real Gaussian fields requires $|\rho|\le1$.

When $k$ pairs are formed, $k\tilde x_i$ of the replicas at temperature $i$ are used in the pairs, and the number of equilibrium clusters decreases from $n_i/x_i$ to $(n_i-k\tilde x_i)/x_i$. Since the action is additive over clusters and pairs, its difference from the reference case $k=0$, in which the two temperatures are treated independently, is $k\Delta$. The terms proportional to $n_1$ and $n_2$ cancel, and the action difference per matched pair remains,
\begin{equation}
\Delta=g_{12}-\frac{\tilde x_1}{x_1}g_1(x_1)-\frac{\tilde x_2}{x_2}g_2(x_2).
\label{eq:DeltaP}
\end{equation}
This $\Delta$ is unrelated to the specific-heat difference $\Delta C$. The subtractions on the right-hand side remove the action carried in the reference case by the replicas used in the pair, as parts of equilibrium clusters, and the sign of $g_{12}$ alone has no meaning. We denote the stationary value with respect to the five variational variables by $\Delta^*$.

The quantity $\Delta$ enters the overlap distribution as follows. In the matched-pair ansatz, $k\tilde x_1\tilde x_2$ of the $n_1n_2$ cross overlaps are $s_1\bm{\mathsf s}$ and the others are $\bm 0$, where $\bm{\mathsf s}$ is the vector with components $\ee d$. In the absence of external fields, the two configurations can be shifted globally in color independently of each other. We therefore use the vector $\bm{\mathsf s}^{(g)}$ with components $\delta_{d,g}-1/q$ and include with equal weights the pairs $s_1\bm{\mathsf s}^{(g)}$, whose color differences are biased toward $d=g$. We then have
\begin{equation}
\begin{split}
P_{2,N}(\bm\zeta)\simeq{}&(1-w_{{\rm pair},N})\,\delta(\bm\zeta)
+\frac{w_{{\rm pair},N}}{q}\sum_{g=0}^{q-1}\delta\big(\bm\zeta-s_1\bm{\mathsf s}^{(g)}\big),\\
w_{{\rm pair},N}={}&\lim_{n_1,n_2\to0}\frac{\tilde x_1\tilde x_2}{n_1n_2}\langle k\rangle,
\end{split}
\label{eq:P2ansatzmain}
\end{equation}
where $\langle k\rangle$ is the average number of pairs.

The second term of Eq.~\eqref{eq:P2ansatzmain} represents the pairs of configurations with nonzero overlap, whose total weight is $w_{{\rm pair},N}$. We call this term the nonzero-overlap peak. Its contribution to $C_\gamma$ is obtained as follows. We regard $D_Q$ in Eq.~\eqref{eq:DRchaos} as a function of $\bm\zeta$, $D_Q(\bm\zeta)=\frac{q}{q-1}\sum_d\zeta(d)^2$. The components of $\bm\zeta=s_1\bm{\mathsf s}^{(g)}$ are $s_1(1-\frac1q)$ at $d=g$ and $-s_1/q$ at the remaining $q-1$ values of $d$, so that
\begin{equation}
\begin{split}
D_Q\big(s_1\bm{\mathsf s}^{(g)}\big)
&=\frac{q}{q-1}\,s_1^2\Big[\Big(1-\frac1q\Big)^2+\frac{q-1}{q^2}\Big]\\
&=\frac{q}{q-1}\,s_1^2\cdot\frac{q-1}{q}=s_1^2,
\end{split}
\label{eq:DQpeak}
\end{equation}
which is independent of $g$. On the other hand, $D_Q(\bm 0)=0$, so that the first term of Eq.~\eqref{eq:P2ansatzmain} does not contribute to $C_\gamma$. Therefore, setting $w_{\rm pair}\equiv\lim_{N\to\infty}w_{{\rm pair},N}$ and inserting the second term of Eq.~\eqref{eq:P2ansatzmain} into $C_\gamma=\int d\bm\zeta\,D_Q(\bm\zeta)\,P_2(\bm\zeta)$, we obtain
\begin{equation}
\frac{w_{\rm pair}}{q}\sum_{g=0}^{q-1}D_Q\big(s_1\bm{\mathsf s}^{(g)}\big)=w_{\rm pair}\,s_1^2.
\nonumber
\end{equation}
This is the contribution to $C_\gamma$ of the stationary branch with $s_1>0$ that is followed numerically from equal temperatures in Sec.~\ref{sec:chaosresults}. We call this branch the high-overlap branch. If $w_{\rm pair}=0$, this branch does not contribute to $C_\gamma$.

Since the action is linear in $k$, we can write, with $M(k)$ the number of ways of choosing the pairs,
\begin{equation}
\av{Z_J(\Kt_1)^{n_1}Z_J(\Kt_2)^{n_2}}\propto\sum_kM(k)\,e^{Nk\Delta},
\nonumber
\end{equation}
where the factor omitted is the contribution of the reference case without pairs and does not depend on $k$. The distribution of $k$ is thus weighted by $e^{Nk\Delta}$. Here we assume the usual saddle-point interpretation and the analytic continuation of $M(k)$ to the replica limit. We further assume that the prefactor is nonzero and subexponential and that there is no cancellation between the leading contributions. The reasons why these assumptions are needed are explained in Appendix~\ref{app:h6}. Then the criterion is
\begin{equation}
\begin{split}
&s_1^*>0,\ \ \Delta^*=0\\
&\qquad\Longrightarrow\ w_{{\rm pair},N}\ \text{is not exponentially suppressed},\\
&\Delta^*<0\\
&\qquad\Longrightarrow\ w_{{\rm pair},N}=\exp\{N\Delta^*+o(N)\}\longrightarrow0.
\end{split}
\label{eq:criterionmain}
\end{equation}
In the latter case, the weight of the nonzero-overlap peak corresponding to the followed high-overlap branch vanishes. It should be noted that, for $s_1=0$ with $(\tilde q_1,\tilde x_1,\tilde r_1,\tilde x_2)=(q_1,x_1,r_1,x_2)$, the replica structure is the same as that without pairs, and $\Delta=0$. This stationary point, however, belongs to the independent sector with zero overlap and is evidence neither for nor against chaos. The criterion \eqref{eq:criterionmain} concerns the branch with $s_1^*>0$ that has been explored. Nonzero cross overlaps may also include branches with $s_1<0$ and color-difference vectors not proportional to $\ee d$. To conclude the concentration at zero of the full two-temperature distribution, it is necessary to examine also the contributions of other matched structures, including these.

\subsubsection{Results}\label{sec:chaosresults}
We evaluated the action difference \eqref{eq:DeltaP} numerically and determined its stationary point with respect to the five variational variables. The quantity $E_h[\Zone(h_1)^{\tilde x_1}\Zone(h_2)^{\tilde x_2}]$ contained in $\Delta$ was computed by extending to two temperatures the evaluation method using the Laplace transformation described in Appendix~\ref{app:f5}. The stationary point was followed as the high-overlap branch by moving $T_2$ continuously away from the structure at equal temperatures, $\tilde q_1=\tilde r_1=s_1=q_1$ and $\tilde x_1=\tilde x_2=x_1/2$. Details of the evaluation method are given in Appendix~\ref{app:h7}. In the equal-temperature limit, as shown in Appendix~\ref{app:h6b}, $\Delta=0$ holds algebraically for the structure in which one equilibrium cluster is divided into two with $\tilde q_1=\tilde r_1=s_1=q_1$ and $\tilde x_1+\tilde x_2=x_1$, and this is reproduced numerically with $|\Delta|\lesssim10^{-13}$.

As shown in Tables~\ref{tab:deltamain7} and \ref{tab:deltamain5}, a high-overlap stationary point with $s_1^*>0$ exists for pairs of distinct temperatures, but the action difference is systematically negative. Over the 21 pairs listed in Tables~\ref{tab:delta7} and \ref{tab:delta5} of Appendix~\ref{app:h7}, $\Delta^*$ ranges from $-7.2\times10^{-7}$ to $-4.4\times10^{-5}$. The quantity $|\Delta^*|$ connects continuously to zero in the equal-temperature limit and increases with the temperature difference when $q$ and the higher temperature $T_1$ are fixed, although it levels off for $T_2\lesssim0.78$ for $q=7$ and $T_1=0.90$. For small temperature differences, the data are consistent with the quadratic asymptotic form $\Delta^*\simeq-c_\Delta(T_1-T_2)^2$, where $c_\Delta$ is a positive coefficient depending on $T_1$. The correlation coefficient $\rho$ at the stationary point is $0.889$--$0.9996$, and a high correlation remains inside the pair.

\begin{table}[tb]
\caption{Stationary points in the matched-pair sector for $q=7$, extracted from Table~\ref{tab:delta7}. Both temperatures lie in the range $T_{\rm G}<T<T_{\rm M}$, i.e., $0.709<T<1.053$, in which the innermost replicon of the 1RSB-SG branch is stable. For distinct temperatures, $\Delta^*<0$ systematically.}
\label{tab:deltamain7}
\begin{ruledtabular}
\begin{tabular}{cccc}
$T_1$ & $T_2$ & $s_1^*$ & $\Delta^*$\\
\hline
1.00 & 0.97 & 0.42860 & $-5.91\times10^{-6}$\\
1.00 & 0.95 & 0.43881 & $-1.49\times10^{-5}$\\
1.00 & 0.92 & 0.44936 & $-3.20\times10^{-5}$\\
1.00 & 0.90 & 0.45393 & $-4.37\times10^{-5}$\\
0.90 & 0.85 & 0.56566 & $-7.27\times10^{-6}$\\
0.90 & 0.80 & 0.57371 & $-1.82\times10^{-5}$\\
0.90 & 0.75 & 0.58081 & $-2.06\times10^{-5}$\\
\end{tabular}
\end{ruledtabular}
\end{table}

\begin{table}[tb]
\caption{Stationary points in the matched-pair sector for $q=5$ with $T_1=0.95$, extracted from Table~\ref{tab:delta5}. The range in which the innermost replicon of the 1RSB-SG branch is stable is $0.780<T<1.009$.}
\label{tab:deltamain5}
\begin{ruledtabular}
\begin{tabular}{cccc}
$T_1$ & $T_2$ & $s_1^*$ & $\Delta^*$\\
\hline
0.95 & 0.93 & 0.29946 & $-8.69\times10^{-7}$\\
0.95 & 0.91 & 0.30739 & $-2.73\times10^{-6}$\\
0.95 & 0.89 & 0.31263 & $-4.49\times10^{-6}$\\
0.95 & 0.87 & 0.31776 & $-5.76\times10^{-6}$\\
0.95 & 0.85 & 0.32260 & $-6.52\times10^{-6}$\\
\end{tabular}
\end{ruledtabular}
\end{table}

Therefore, if we assume the usual saddle-point interpretation and the analytic continuation of the combinatorial factor, the weight of the nonzero-overlap peak corresponding to the followed high-overlap branch is exponentially suppressed as $e^{N\Delta^*}\to0$ for all pairs of distinct temperatures in the SG phase examined. This is independent numerical evidence for a restricted structure, consistent with the concentration to the delta function required by the contrapositive of the statement of NOO for at least one temperature pair. The suppression is, however, extremely weak. For the 21 points listed, $1/|\Delta^*|$ ranges from $2.3\times10^4$ to $1.4\times10^6$. If one looks only at the assumed exponential factor $e^{N\Delta^*}$, the scale at which the exponent $N|\Delta^*|$ becomes of order $1$ is $N\sim10^4$--$10^6$. Since the prefactor and finite-size corrections have not been evaluated, this does not determine the system size needed for observation.

In the $p$-spin model \cite{Nishimori2026pspin}, $\Delta^*\to0^-$ as $p$ increases, connecting continuously to the nonchaotic REM limit \cite{Derrida2021}. As seen in Sec.~\ref{sec:largeq}, the limit $q\to\infty$ of the present model also reduces to the REM as far as the one-temperature thermodynamics is concerned, but the behavior of the two-temperature action difference is not determined from it, and we have not examined $\Delta^*$ for large $q$.

If the matched-pair ansatz had given, at finite $q$, a zero-cost structure with $s_1^*>0$, $\Delta^*=0$, and finite weight for all pairs of distinct temperatures in the SG phase, the assumption of the absence of chaos would have held and would have contradicted the reentrance found in Sec.~\ref{sec:nearM} through the forward direction of the statement of NOO. No such structure was found. The limitations of the matched-pair ansatz, such as the absence of hierarchical structures between blocks and of splitting and merging of states, are described in Appendix~\ref{app:h8}.

\section{Summary and discussion}\label{sec:summary}

We have studied the infinite-range $q$-state Potts gauge glass with Gaussian disorder and a ferromagnetic bias within color-symmetric one-step replica symmetry breaking (1RSB). We have determined analytically the shape of the boundary between the ferromagnetic (FM) and spin glass (SG) phases near the triple point, where the paramagnetic (PM), FM, and SG phases meet, and have connected the resulting reentrance to temperature chaos.

For $q>4$, the triple point lies on the Nishimori line (NL), because the free-energy difference between the FM and PM branches on the NL is exactly equal to the complexity of the SG branch, which vanishes at the static transition. The deviation from the NL found by Nishimori and Stephen \cite{Nishimori1983} is thus an artifact of the replica-symmetric (RS) approximation. At the triple point, the FM--SG boundary has a tangent parallel to the temperature axis. Its curvature, i.e., the coefficient of the square of the temperature deviation from the triple point, is proportional to the difference between the specific heats of the SG and FM phases. The boundary is therefore reentrant if the specific heat is larger in the SG phase than in the FM phase.

For integer $q>4$, we have proven that the specific heat is larger in the SG phase than in the FM phase as long as the replicon eigenvalue at the triple point is positive, which holds for all integers examined. The reentrance of the boundary has thus been shown analytically under this condition. Since this eigenvalue is common to the FM and SG branches, the same condition also ensures that both branches are replicon stable just below the triple point. The curvature is $0.904$ for $q=5$ and $0.203$ for $q=7$, in agreement with the direct numerical tracing of the boundary, and is positive at all 21 values of $q$ examined in the range $4.05\le q\le40$, including noninteger values. As $q\to4^+$, the curvature diverges as $7/[4(q-4)]$. For integer $q\to\infty$, it tends to zero, consistently with the random energy model, in which the boundary is vertical.

Through the analysis of Nishimori, Ohzeki, and Okuyama (NOO) \cite{Nishimori2025a,Note1}, which consists of exact gauge identities and an argument on the phase diagram, the reentrance has a consequence for temperature chaos. If the RS-FM and 1RSB-SG branches represent the equilibrium phases, the distribution of the overlap between equilibrium configurations at two temperatures is a delta function at the origin for at least one pair of distinct temperatures in the SG phase. Since temperature pairs with and without vanishing overlap are unlikely to coexist in a single SG phase, this result strongly suggests temperature chaos for all pairs of distinct temperatures. An independent two-temperature replica calculation supports this conclusion. Within the usual saddle-point interpretation, for all 21 pairs of distinct temperatures examined for $q=5$ and $7$, a one-to-one correspondence between the pure states at the two temperatures, which would give a nonzero overlap, is exponentially suppressed with the system size. The suppression is, however, so weak that finite systems of numerically accessible sizes may appear nonchaotic.

The relation between the curvature and the specific-heat difference and the logic leading from reentrance to temperature chaos, found previously for the Ising $p$-spin model \cite{Nishimori2026pspin}, thus hold also for Potts spins. Temperature chaos is notoriously difficult to detect by comparing equilibrium states at different temperatures. The present results illustrate that it can instead be inferred from the phase diagram, which is determined at each temperature separately, without following equilibrium states as the temperature is changed \cite{KrzakalaZdeborova2010EPL,ZdeborovaKrzakala2010PRB}.

These conclusions are subject to several qualifications, which concern different aspects of the analysis. (i) The color-symmetric ansatz is natural for prime $q$, but solutions that depend on the colors, including those specific to composite $q$, have not been examined. (ii) Stability has been examined only against replicon fluctuations and against the continuous growth of the magnetization and of the overlap between different states in the SG phase. The temperature range in which both branches are replicon stable is narrow, $0.98\%$ of the triple-point temperature for $q=5$ and $4.6\%$ for $q=7$. (iii) We have not excluded another equilibrium branch intervening just below the triple point. (iv) The positivity of the replicon eigenvalue at the triple point has been shown for large integer $q$ and confirmed numerically for the integers examined, but not proven for all integers $q>4$. (v) The results for noninteger $q$ concern the analytically continued free energy. (vi) The two-temperature calculation is restricted to the one-to-one correspondence of states, and is supporting evidence for temperature chaos rather than a proof.

Several problems remain. At $q=4$, where the transition is continuous, the expansion around the triple point cannot be used, and a different method is needed. The vertical tangent and the expression of the curvature in terms of the specific-heat difference follow from the equality of the free energies of the two phases on the boundary (Sec.~\ref{sec:curvature}), and their derivation does not rely on the mean-field nature of the model. In finite dimensions, the same relations therefore hold if the FM--SG transition is of first order and the entropies of the two phases are equal at the multicritical point. On hierarchical lattices, where reentrance and temperature chaos have been found separately \cite{Nobre2001,Hinczewski2005,Guven2008,Banavar1987,Aspelmeier2002,Sasaki2003}, the analysis of NOO applies also to gauge-invariant Potts models. Finally, since temperature chaos has been discussed in connection with rejuvenation and memory effects \cite{Jonason1998,Bouchaud2001,BaityJesi2021,Baity-Jesi2023} and the Potts glass is also a mean-field model of structural glasses \cite{KirkpatrickWolynes1987,ThirumalaiKirkpatrick1988}, the response of the present model to temperature changes would be of interest.

\section{Methods: Use of generative-AI tools}\label{sec:methods}

Generative-AI tools were used extensively as research assistants in carrying out the analytical and numerical calculations reported in this work. The author determined the physical questions to be addressed, the detailed strategy of the analysis, and the calculations to be performed. Claude Opus 5, 5.5, and 5.6, and Claude Fable 5, 5.1, and 5.2 (Anthropic) were used primarily to carry out analytical derivations and numerical calculations under detailed instructions from the author.

For the analytical calculations, the author examined and independently verified each step of the AI-generated derivations. GPT-5.6 Sol, GPT-6 Astra, GPT-6.2 Astra, and GPT-6.3 Astra (OpenAI), as well as Gemini 3.1 Pro (Google) were additionally used to independently examine the derivations and identify possible errors or inconsistencies. Deep Review (Google), which is based on Gemini 4 Neon and Gemini 4 Hydrogen, was also used to examine the manuscript for this purpose. Issues found either by the author or through this cross-checking process were fed back to the Claude models for correction, after which the revised calculations were again examined by the author. This iterative procedure was repeated throughout the analytical development.

Numerical calculations were cross-checked by having the Claude and GPT models independently generate implementations of the relevant calculations and by comparing their results. The numerical results were tested by the author and the AI tools against independently established analytical results where applicable. All decisions concerning the physical approach, the acceptance or rejection of AI-generated results, and their interpretation were made by the author, who takes full responsibility for the scientific content of this work.

\section*{Data availability}
The numerical data that support the findings of this article and the source code used to generate them are publicly available \cite{NishimoriPottsData}. The numerical data include tables of individual coexistence points, the AT line, and the Gardner branch.

\section*{AI Use Disclosure}
Claude Opus 5, 5.5, and 5.6, Claude Fable 5, 5.1, and 5.2, and Claude Duet (Anthropic), with additional use of GPT-5.6 Sol, GPT-6 Astra, GPT-6.2 Astra, and GPT-6.3 Astra (OpenAI), were used extensively in drafting and revising the manuscript through iterative interaction with the author. The author provided detailed and repeated instructions for revision, correction, and restructuring, and reviewed and edited the resulting text. Generative-AI tools were also used in the analytical and numerical calculations and in producing the code for the figures. Their use in the calculations and the verification of the results are described in Sec.~\ref{sec:methods}. The author takes full responsibility for the content of this paper.

\appendix

\section{Derivation of the 1RSB free energy and the stationarity conditions}\label{app:saddle}

In this Appendix, we derive the 1RSB free energy and the stationarity conditions whose results were stated in Sec.~\ref{sec:1rsb}.

\subsection{Average over the disorder and counting}\label{app:a1}

The first term of Eq.~\eqref{eq:Zn} is $-\beta\sum_a\av{\varepsilon(d^a)}=\frac{\beta J_0}{q}\sum_a\mathsf S(d^a)=\beta J_0\sum_a\delta_{k^a_ik^a_j}+\text{const}$. We consider a variable $t_i\in\mathbb Z_q$ at each site, which is either $t_i=k^a_i$ or $t_i=t^{ab}_i$. If the number of sites with value $d$ is $N_d=\sum_i\delta_{t_i,d}$, the number of ordered pairs $(i,j)$ with $t_i=t_j$ is $\sum_dN_d^2$. Removing the $N$ diagonal pairs $i=j$ and dividing by 2, we obtain
\begin{equation}
\sum_{(ij)}\delta_{t^{ab}_i,\,t^{ab}_j}
=\frac12\Big[\sum_{d}N_d^2-N\Big]
=\frac{N^2}{2}\sum_dP_{ab}(d)^2-\frac N2,
\label{eq:bondcount}
\end{equation}
where we used $N_d=NP_{ab}(d)$. The same applies to the one-body density. From $\sum_dQ_{ab}(d)=0$ and $\sum_cm_a(c)=0$, we have
\begin{equation}
\begin{gathered}
\sum_dP_{ab}(d)^2=\frac1q+\sum_dQ_{ab}(d)^2,\\
\sum_c\rho_a(c)^2=\frac1q+\sum_cm_a(c)^2.
\end{gathered}
\label{eq:Psq}
\end{equation}
The contribution proportional to $N$ from the first term is, by $J_0=\Jz/N$ and Eq.~\eqref{eq:Kdef}, $\frac{qN\Kz}{2}\sum_a\sum_cm_a(c)^2$, apart from terms independent of $m_a$. The second term can be written, by $\av{\delta\varepsilon(d)\delta\varepsilon(d')}=\frac{J^2}{q^2}(q\delta_{d,d'}-1)$ in Eq.~\eqref{eq:cov} and Eq.~\eqref{eq:ttrick}, as
\begin{equation}
\begin{split}
\frac{\beta^2}{2}\sum_{(ij)}\sum_{a,b}&\av{\delta\varepsilon(d^a_{ij})\,\delta\varepsilon(d^b_{ij})}\\
&=\frac{\beta^2J^2}{2q}\sum_{a,b}\ \sum_{(ij)}\delta_{t^{ab}_i,\,t^{ab}_j}
-\frac{\beta^2J^2}{2q^2}\,n^2N_b,
\end{split}
\label{eq:2nd}
\end{equation}
where $N_b=N(N-1)/2$ is the number of bonds. Substituting Eqs.~\eqref{eq:bondcount} and \eqref{eq:Psq} and using $J^2=\Jt^2/N$ and $\beta^2\Jt^2=q^2\Kt^2$, we obtain $\frac{qN\Kt^2}{4}\sum_{a\ne b}\sum_dQ_{ab}(d)^2+\frac{N\Kt^2}{4}n(n-1)$ from the off-diagonal terms $a\ne b$, $\frac{qN\Kt^2}{4}n$ from the diagonal terms $a=b$, for which $P_{aa}(d)=\delta_{d,0}$, and $-\frac{N\Kt^2}{4}n^2$ from the last term, where terms of $O(1)$ have been dropped. The terms independent of the order parameters become $\frac{(q-1)\Kt^2}{4}$ per site and per replica, which is the second term of Eq.~(3.16) of NS. We thus obtain Eq.~\eqref{eq:beforeHS}.

\subsection{Hubbard--Stratonovich transformation}\label{app:a2}

We linearize the quadratic forms in Eq.~\eqref{eq:beforeHS} component by component using the identity for $\chi>0$ and real $u$,
\begin{equation}
\exp\Big[\frac{N\chi}{2}u^2\Big]
=\sqrt{\frac{N\chi}{2\pi}}\int\dd\phi\,\exp\Big[N\Big(-\frac\chi2\phi^2+\chi\,\phi\,u\Big)\Big],
\label{eq:HS}
\end{equation}
carry out the sum over the spins, and then evaluate the integral over $\phi$ at the stationary point as $N\to\infty$. At the stationary point, $\phi$ is equal to the average of $u$ with the effective one-site weight obtained after the sum over the spins. We denote the variational variables by $\phi_a(c)$ and $\psi_{ab}(d)$, and take $\chi=q\Kz$ and $u=m_a(c)$ for the term with $m_a(c)^2$ and $\chi=q\Kt^2/2$ and $u=Q_{ab}(d)$ for the term with $Q_{ab}(d)^2$ in Eq.~\eqref{eq:beforeHS}. Then
\begin{align}
&\frac{q\Kz}{2}\sum_{a,c}m_a(c)^2
\nonumber\\
&\quad\longrightarrow
-\frac{q\Kz}{2}\sum_{a,c}\phi_a(c)^2
+q\Kz\sum_{a,c}\phi_a(c)\,m_a(c),
\label{eq:HS1}\\
&\frac{q\Kt^2}{4}\sum_{a\ne b}\sum_dQ_{ab}(d)^2
\nonumber\\
&\quad\longrightarrow
-\frac{q\Kt^2}{4}\sum_{a\ne b}\sum_d\psi_{ab}(d)^2
\nonumber\\
&\qquad\quad+\frac{q\Kt^2}{2}\sum_{a\ne b}\sum_d\psi_{ab}(d)\,Q_{ab}(d).
\label{eq:HS2}
\end{align}
The uniform component of $\phi_a$ does not contribute to the linear term because $\sum_cm_a(c)=0$, so that the stationarity conditions give
\begin{equation}
\sum_c\phi_a(c)=0,\qquad \sum_d\psi_{ab}(d)=0.
\label{eq:constraint}
\end{equation}
These relations follow from the stationarity conditions and need not be imposed by hand at this stage. The linear terms become sums of site quantities,
\begin{equation}
\begin{split}
\sum_c\phi_a(c)\,m_a(c)&=\frac1N\sum_i\phi_a(k^a_i),\\
\sum_d\psi_{ab}(d)\,Q_{ab}(d)&=\frac1N\sum_i\psi_{ab}(k^a_i-k^b_i),
\end{split}
\label{eq:lin1}
\end{equation}
where the terms $-\frac1q\sum_c\phi_a(c)$ and $-\frac1q\sum_d\psi_{ab}(d)$ on the right-hand sides have been omitted because they vanish by Eq.~\eqref{eq:constraint}. The sum over the spins then decomposes into a product over sites. At the stationary point, $\phi_a(c)$ and $\psi_{ab}(d)$ coincide with $m_a(c)$ and $Q_{ab}(d)$, and returning to the same symbols, we obtain Eq.~\eqref{eq:general}. Since the terms that vanish by Eq.~\eqref{eq:constraint} have been omitted, Eq.~\eqref{eq:general} is to be varied under the constraints $\sum_cm_a(c)=0$ and $\sum_dQ_{ab}(d)=0$.

\subsection{Basis of the color-symmetric ansatz}\label{app:a3}

\subsubsection{Equivalence of the modes}
The covariance of the disorder in the Fourier representation is $\av{\delta J^{(r)}\delta J^{(r')}}=J^2\delta_{r',q-r}$, and the mean is $J_0$ independently of $r$. The $q-1$ modes have the same second-order intensity. For even $q$, the mode $r=q/2$ is self-conjugate and real, and the others form complex conjugate pairs.

\subsubsection{Symmetry permuting the modes}
If we take $u$ satisfying $\gcd(u,q)=1$, the map $k\mapsto uk$ is a bijection on $\mathbb Z_q$. Rewriting $k_i=u\,k'_i$, we can write Eq.~\eqref{eq:H} as
\begin{equation}
\begin{split}
\mathcal H&=-\frac1q\sum_{(ij)}\sum_{r=1}^{q-1}J^{(r)}_{ij}\,\omega^{ru(k'_i-k'_j)}\\
&=-\frac1q\sum_{(ij)}\sum_{s=1}^{q-1}J^{(su^{-1})}_{ij}\,\omega^{s(k'_i-k'_j)},
\end{split}
\label{eq:modeperm}
\end{equation}
where $s\equiv ru\ (\mathrm{mod}\ q)$. That is, the permutation of colors $k\to uk$ has the same effect as the permutation of the couplings $J^{(r)}\to J^{(ru^{-1})}$. This permutation maps conjugate pairs to conjugate pairs, and the second-order intensity does not depend on $r$, so that the distribution of disorder \eqref{eq:gauss} is invariant. Therefore $k^a_i\to u\,k^a_i$ is a symmetry of the model and acts on Eq.~\eqref{eq:fourierOP} as the permutation of the mode labels, $M^{(r)}_a\to M^{(ru)}_a$ and $Q^{(r)}_{ab}\to Q^{(ru)}_{ab}$. If $q$ is a prime number, choosing $u=r^{-1}r'$ for any two modes $r$ and $r'$ shows that all modes are mapped to one another. On the other hand, since $\gcd(ru,q)=\gcd(r,q)$, modes with different values of $\gcd$ are not mapped to each other when $q$ is composite. For example, for $q=6$, the modes split into $\{1,5\}$, $\{2,4\}$, and $\{3\}$, and three independent values may remain, as mentioned in Sec.~\ref{sec:ansatzstatus}.

\subsubsection{Reduction to the Ising form}
With the color-symmetric ansatz \eqref{eq:sym}, the order parameters are reduced from $q-1$ components per replica pair to a single scalar, and the description is closed in terms of the probability that two replicas coincide, $P_{ab}(0)=\frac1q+\frac{q-1}{q}Q_{ab}$. For Eq.~\eqref{eq:sym}, we have $\sum_cm_a(c)^2=\frac{q-1}{q}m^2$, $\sum_dQ_{ab}(d)^2=\frac{q-1}{q}Q_{ab}^2$, $m_a(k^a)=m(\delta_{k^a,0}-\frac1q)$, and $Q_{ab}(k^a-k^b)=Q_{ab}(\delta_{k^ak^b}-\frac1q)$. Substitution into Eq.~\eqref{eq:general} gives Eq.~\eqref{eq:symf}.

\subsection{Substitution of the 1RSB form}\label{app:a4}

The number of off-diagonal pairs within the same block is $n(x-1)$, and that of pairs in different blocks is $n(n-x)$. Hence, as $n\to0$,
\begin{equation}
\begin{split}
\frac1n\sum_{a\ne b}Q_{ab}^2\ &\to\ (x-1)q_1^2-xq_0^2,\\
\frac1n\sum_{a\ne b}Q_{ab}\ &\to\ (x-1)q_1-xq_0.
\end{split}
\label{eq:sumQ2}
\end{equation}
The interaction term of $L$ in Eq.~\eqref{eq:symf} can be written in terms of the number of replicas taking the color $c$, $N_c=\sum_a\delta_{k^a,c}$, and the corresponding number within block $B$, $N^{(B)}_c=\sum_{a\in B}\delta_{k^a,c}$, as
\begin{equation}
\begin{split}
\theta\sum_{a\ne b}Q_{ab}\delta_{k^ak^b}
={}&\theta q_0\Big[\sum_cN_c^2-n\Big]\\
&+\theta(q_1-q_0)\sum_B\Big[\sum_c\big(N^{(B)}_c\big)^2-x\Big].
\end{split}
\label{eq:Lint}
\end{equation}
We linearize the quadratic forms by the two-stage Hubbard--Stratonovich transformation
\begin{align}
e^{\theta q_0\sum_cN_c^2}&=\prod_c\int Dz_c\,e^{\sqrt{2\theta q_0}\,z_cN_c},\nonumber\\
e^{\theta(q_1-q_0)\sum_c(N^{(B)}_c)^2}&=\prod_c\int Dy^{(B)}_c\,e^{\sqrt{2\theta(q_1-q_0)}\,y^{(B)}_cN^{(B)}_c},\nonumber
\end{align}
where $2\theta=q\Kt^2$, $z_c$ is common to all replicas, and $y^{(B)}_c$ is a variable for each block. The sum over $k^a$ gives $\Zone$ for each replica and $\Zone^{\,x}$ for the $x$ replicas within a block, so that
\begin{equation}
\begin{split}
&\Tr e^L=e^{nc_0-n^2\Kt^2q_0/2}\,E_z\Big[E_y\big[\Zone^{\,x}\big]^{n/x}\Big],\\
&\lim_{n\to0}\frac1n\ln\Tr e^L=c_0+\frac1x\,E_z\ln E_y\big[\Zone^{\,x}\big].
\end{split}
\label{eq:trL}
\end{equation}
As $n\to0$, the power $n/x$ comes out of $E_z$ as $1/x$ by $A^{n/x}=1+\frac nx\ln A+O(n^2)$. The constant independent of $k^a$ is
\begin{equation}
c_0=-\Kz m-\frac{\Kt^2}{2}\Big[(q+x-1)q_1-xq_0\Big],
\label{eq:constsum}
\end{equation}
which is the sum of $-\Kz m$ from the second term of $L$, $-\theta q_1$ from the constant part of Eq.~\eqref{eq:Lint}, and $-\frac\theta q[(x-1)q_1-xq_0]$ from the last term of $L$. Since the number of pairs in different blocks is $n(n-x)$, the last term of $L$ also gives $-\frac\theta q\,n^2q_0=-n^2\Kt^2q_0/2$, which appears in the exponent of the first line of Eq.~\eqref{eq:trL} and does not contribute as $n\to0$. Substituting Eqs.~\eqref{eq:sumQ2}--\eqref{eq:constsum} into Eq.~\eqref{eq:symf}, we obtain Eq.~\eqref{eq:main}.

\subsection{Stationarity conditions}\label{app:a5}

\subsubsection{Stationarity conditions for the one-body density and $m$}
Differentiating Eq.~\eqref{eq:general} with respect to $m_a(c)$ under the constraint $\sum_cm_a(c)=0$, we obtain the stationarity condition $\rho_a(c)=\langle\delta_{k^a,c}\rangle_L$, where $\langle\cdot\rangle_L$ is the average over the $n$ replica spins at a site weighted by $e^L$. The term $\frac1q$ in $\rho_a(c)=\frac1q+m_a(c)$ results from the Lagrange multiplier for the constraint. Writing the right-hand side in the 1RSB representation, we have
\begin{equation}
\begin{split}
\big\langle\delta_{k^a,c}\big\rangle_L
&=\frac{E_z\big[E_y[\Zone^{\,x}]^{n/x-1}E_y[\Zone^{\,x-1}e^{h_c}]\big]}{E_z\big[E_y[\Zone^{\,x}]^{n/x}\big]}\\
&\xrightarrow{\ n\to0\ }\
E_z\big\langle w_c\big\rangle_x,
\end{split}
\end{equation}
which gives Eq.~\eqref{eq:rhoiswc}. Substituting Eq.~\eqref{eq:sym} into its $c=0$ component gives Eq.~\eqref{eq:sadm}. In what follows, we write the local term of Eq.~\eqref{eq:main} as
\begin{equation}
\mathcal L\equiv\frac1xE_z\ln E_y\big[\Zone^{\,x}\big],
\label{eq:LocalA}
\end{equation}
and set $A=\sqrt{\Lambda_0}$ and $B=\sqrt{\Lambda_1-\Lambda_0}$. The local field is $h_c=H\delta_{c,0}+Az_c+By_c$.

\subsubsection{Stationarity condition for $q_1$}
Since $\partial_Bh_c=y_c$, we have $\partial_B\mathcal L=E_z\langle\sum_cw_cy_c\rangle_x$. Applying Gaussian integration by parts with respect to $y_c$, $E_y[y_c\,g]=E_y[\partial_{y_c}g]$, to $g_c=\Zone^{x-1}e^{h_c}$, for which $\partial_{y_c}g_c=B\,\Zone^{x}[(x-1)w_c^2+w_c]$, and using $\sum_cw_c=1$, we obtain
\begin{equation}
\begin{split}
&\partial_B\mathcal L=B\Big[1+(x-1)\overline{W_2}\Big],\qquad
\overline{W_2}\equiv E_z\Big\langle\sum_cw_c^2\Big\rangle_x,\\
&\frac{\partial\mathcal L}{\partial\Lambda_1}=\frac{1}{2B}\partial_B\mathcal L=\frac12\Big[1+(x-1)\overline{W_2}\Big].
\end{split}
\label{eq:dphidL1}
\end{equation}
Differentiating Eq.~\eqref{eq:main} with $\partial_{q_1}=q\Kt^2\partial_{\Lambda_1}$, we have
\begin{equation}
\begin{split}
&-\frac{(q-1)\Kt^2}{2}(x-1)q_1-\frac{\Kt^2(q+x-1)}{2}\\
&\quad+\frac{q\Kt^2}{2}\Big[1+(x-1)\overline{W_2}\Big]\\
&=\frac{\Kt^2}{2}(x-1)\Big[-(q-1)q_1-1+q\overline{W_2}\Big]=0,
\end{split}
\end{equation}
which is Eq.~\eqref{eq:factor} and hence gives Eq.~\eqref{eq:sadq1} for $x\ne1$.

\subsubsection{Stationarity condition for $q_0$}
Similarly, integration by parts with respect to $z_c$ gives $\partial_A\mathcal L=A[1+(x-1)\overline{W_2}-x\overline{W_0}]$ with $\overline{W_0}\equiv E_z\sum_c\langle w_c\rangle_x^2$. Since $\Lambda_0$ enters both $A$ and $B$, with $\partial_{\Lambda_0}A=\frac{1}{2A}$ and $\partial_{\Lambda_0}B=-\frac{1}{2B}$, we have $\partial\mathcal L/\partial\Lambda_0=-\frac{x}{2}\overline{W_0}$. Differentiating Eq.~\eqref{eq:main} with respect to $q_0$ and setting the result to zero gives $\frac{(q-1)\Kt^2}{2}xq_0+\frac{\Kt^2x}{2}-\frac{q\Kt^2x}{2}\overline{W_0}=0$, i.e., Eq.~\eqref{eq:sadq0}.

\subsubsection{Inequality $q_0\ge m^2$}
With $a_c(z)\equiv\langle w_c\rangle_x$, Eqs.~\eqref{eq:sadm} and \eqref{eq:sadq0} give $q_0-m^2=\frac{q}{q-1}\sum_c\mathrm{Var}_z(a_c)\ge0$. Therefore, $m>0$ and $q_0=0$ cannot coexist in the same 1RSB stationary solution, and the RS-FM branch on the NL with $q_0=q_1=Q=m$ and the SG side with $m=q_0=0$ are different solutions.

\subsubsection{Components with $d\ne0$ and self-consistency of the color-symmetric ansatz}
Differentiating Eq.~\eqref{eq:general} with respect to $Q_{ab}(d)$ under the constraint $\sum_dQ_{ab}(d)=0$, we similarly obtain $P_{ab}(d)=\langle\delta_{k^a-k^b,d}\rangle_L$. Two replicas in the same block take colors independently under the same local field, so that
\begin{equation}
P_{ab}(d)=E_z\big\langle\pi_2(d)\big\rangle_x,
\qquad
\pi_2(d)\equiv\sum_cw_cw_{c-d}.
\label{eq:Pfrompi2}
\end{equation}
For the local field \eqref{eq:hc}, $h_1,\dots,h_{q-1}$ have the same distribution, so that, for $d\ne0$,
\begin{equation}
P_{ab}(d)=2\,E_z\big\langle w_0w_1\big\rangle_x+(q-2)\,E_z\big\langle w_1w_2\big\rangle_x,
\label{eq:selfcons}
\end{equation}
which does not depend on $d$. For pairs in different blocks, $\langle w_cw_{c-d}\rangle_x$ is replaced by $\langle w_c\rangle_x\langle w_{c-d}\rangle_x$. The normalization and Eq.~\eqref{eq:sadq1} imply $Q_{ab}(d)=Q_{ab}\,\mathsf s(d)$, and the same holds for $m_a(c)$, so that the color-symmetric ansatz \eqref{eq:sym} is closed under the stationarity conditions.

\subsubsection{Reduction to RS}
In RS, i.e., for $q_1=q_0=Q$ and $B=0$, the average $\langle\cdot\rangle_x$ becomes trivial, and $\overline{W_2}=\overline{W_0}=E_z\sum_cw_c^2$. Equation \eqref{eq:dphidL1} remains finite as $B\to0$, and the derivative along the diagonal $\Lambda_1=\Lambda_0=\Lambda$ is
\begin{equation}
\frac{d\mathcal L(\Lambda,\Lambda)}{d\Lambda}
=\frac12\Big[1+(x-1)\overline{W_2}\Big]-\frac x2\overline{W_0}
=\frac12\Big[1-E_z\sum_cw_c^2\Big],
\end{equation}
which is independent of $x$. Both Eqs.~\eqref{eq:sadq1} and \eqref{eq:sadq0} reduce to $E_z\sum_cw_c^2=\frac1q+\frac{q-1}{q}Q$, which is the stationarity condition of RS in Sec.~\ref{sec:special}.

\subsection{Agreement with the RS free energy of NS}\label{app:a6}

We write the RS local field $h_c=q\Kz m\,\delta_{c,0}+\sqrt{q\Kt^2Q}\,z_c$ in terms of Fourier components. Using the Fourier components of the independent standard normal variables $z_c$,
\begin{equation}
\begin{split}
&\hat z_r\equiv\frac1{\sqrt q}\sum_cz_c\,\omega^{rc}\quad(r=0,\dots,q-1),\\
&E_z\big[\hat z_r\hat z_{r'}^{\,*}\big]=\delta_{rr'},\qquad \hat z_{q-r}=\hat z_r^{\,*},
\end{split}
\label{eq:zhat}
\end{equation}
and separating the uniform component $\bar z\equiv\frac1q\sum_cz_c$, we have
\begin{equation}
\begin{gathered}
h_c=\Kz m+\Kt\sqrt{qQ}\,\bar z+\sum_{r\ne0}\Omega(\hat z_r)\,\omega^{-rc},\\
\Omega(z)\equiv\Kz m+\Kt\sqrt Q\,z.
\end{gathered}
\label{eq:hFourier}
\end{equation}
If we write $\lambda=\omega^c$, the third term is precisely $\sum_r\Omega(z_r)\lambda^{-r}$ of NS, with $z_r$ of NS corresponding to $\hat z_r$ here.

The part independent of $c$ only adds $\Kz m$ to $E_z\ln\sum_ce^{h_c}$. This cancels $-\Kz m$ in Eq.~\eqref{eq:RS}, and combining the three terms with $\Kt^2$, we obtain
\begin{equation}
\begin{split}
-\beta f_{\rm RS}={}&\frac{(q-1)\Kt^2}{4}(1-Q)^2-\frac{(q-1)\Kz}{2}m^2\\
&+E_{\hat z}\ln\sum_c\exp\Big[\sum_{r\ne0}\Omega(\hat z_r)\,\omega^{-rc}\Big].
\end{split}
\label{eq:RSfourier}
\end{equation}
This is Eq.~(3.1) of NS, and the two expressions are equal without approximation. The stationarity conditions also correspond to each other. In RS, $\rho(0)=\frac1q+\frac{q-1}{q}m$ and $\rho(c\ne0)=\frac1q-\frac mq$, and for $r\ne0$,
\begin{equation}
E_z\big[\langle\lambda^r\rangle\big]=\sum_c\rho(c)\,\omega^{rc}=\rho(0)-\rho(c\ne0)=m.
\label{eq:NSm}
\end{equation}
Similarly, Eqs.~\eqref{eq:sadq1} and \eqref{eq:selfcons} give
\begin{equation}
E_z\big[\langle\lambda^r\rangle\langle\lambda^{q-r}\rangle\big]
=E_z[\pi_2(0)]-E_z[\pi_2(d\ne0)]=Q.
\label{eq:NSQ}
\end{equation}
These are the stationarity conditions of NS, and the left-hand sides are nothing but $M^{(r)}$ and $Q^{(r)}$ in Eq.~\eqref{eq:fourierOP} evaluated at the saddle point.

\subsection{Complexity and the meaning of $x$}\label{app:a7}

For the reader's convenience, we derive in the notation of the present paper the relations of the complexity used in Sec.~\ref{sec:special} of the main text. The content belongs to the general theory of 1RSB \cite{Monasson1995,Kirkpatrick1989,CastellaniCavagna2005,Mezard2009}, and the metastable states and the dynamical transition of the mean-field Potts glass have been discussed in Refs.~\cite{KirkpatrickWolynes1987,ThirumalaiKirkpatrick1988}. We write $\varphi\equiv-\beta f$ below.

\subsubsection{Decomposition into pure states and the complexity}
In the 1RSB picture, the partition function is expressed as the sum of contributions from the pure states $\alpha$,
\begin{equation}
Z=\sum_\alpha e^{-\beta Nf_\alpha},
\label{eq:Zstates}
\end{equation}
where the states include long-lived metastable states and $f_\alpha$ is the free energy per site of state $\alpha$. If the number of states with free-energy density around $f$ is written as
\begin{equation}
\mathcal N(f)\,df\simeq e^{N\Sigma(f)}\,df,
\label{eq:Ncomplexity}
\end{equation}
then $\Sigma(f)\ge0$ is the complexity. This is the logarithmic density of the number of states and is a quantity different from the usual entropy, which measures the randomness inside a single state. We denote the minimum of the values of the free-energy density $f_\alpha$ of the states by $f_{\min}$. In the picture of the random first-order transition, $\Sigma=0$ at $f_{\min}$, and $\Sigma$ increases with $f$ near $f_{\min}$. We do not assume that $\Sigma$ increases monotonically over the whole range of $f$.

\subsubsection{Meaning of $x$}
Evaluating by the saddle-point method, with Eq.~\eqref{eq:Ncomplexity}, the sum in which each state is counted with the weight raised to the power $x$, we obtain
\begin{equation}
\begin{split}
\frac1N\ln\sum_\alpha e^{-x\beta Nf_\alpha}
&=\frac1N\ln\int_{D}df\,e^{N[\Sigma(f)-x\beta f]+o(N)}\\
&=\sup_{f\in D}\big[\Sigma(f)-x\beta f\big]+o(1),
\end{split}
\label{eq:xsum}
\end{equation}
where $D$ is the range of $f$ in which states actually exist, and Eq.~\eqref{eq:Ncomplexity} is an approximation for the leading term of the exponent. The function $\hat\varphi(x)$ obtained by the replica method coincides with Eq.~\eqref{eq:xsum} divided by $x$ in the range where its stationary branch corresponds to a saddle point inside the actual states, and gives Eq.~\eqref{eq:xPhi} of the main text. Equation \eqref{eq:xPhi} expresses the fact that $x\hat\varphi(x)$ is the Legendre transform of $\Sigma(f)$. That is, $x\beta$ is the variable conjugate to $f$ in the Legendre transformation of the complexity, and choosing $x$ corresponds to choosing the states with which $f$ are picked up. It should be noted that the second relation in Eq.~\eqref{eq:xPhi} is the condition for the case where the maximum point $f^*$ is in the interior of $D$ and $\Sigma$ is differentiable there, and cannot be used when the maximum is at an end point.

Differentiating Eq.~\eqref{eq:xPhi} with respect to $x$, the contribution from the change of $f^*$ cancels by $\Sigma'(f^*)=x\beta$, and we have
\begin{equation}
\frac{d}{dx}\big[x\hat\varphi(x)\big]=-\beta f^*.
\label{eq:dxphi}
\end{equation}
Inserting this back into Eq.~\eqref{eq:xPhi}, we obtain
\begin{equation}
\begin{split}
\Sigma(f^*)&=x\hat\varphi(x)+x\beta f^*\\
&=x\hat\varphi(x)-x\frac{d}{dx}\big[x\hat\varphi(x)\big]
=-x^2\frac{\partial\hat\varphi}{\partial x},
\end{split}
\label{eq:SigmaDeriv}
\end{equation}
which is Eq.~\eqref{eq:SigmaPhi} of the main text. Since $\hat\varphi$ has $q_1$ at its stationary value for each $x$, the total derivative with respect to $x$ equals the partial derivative.

\subsubsection{The case $x=1$ and the distinction between the formal branch and the actual states}
The value $x=1$ corresponds to counting the states with the usual Boltzmann weight $e^{-\beta Nf_\alpha}$, and the left-hand side of Eq.~\eqref{eq:xsum} coincides with the original $N^{-1}\ln Z$. Equation \eqref{eq:xPhi} then becomes $\hat\varphi(1)=\Sigma-\beta f^*$, i.e., the free energy is lowered by the amount of the complexity. For $T_s<T<T_d$, the paramagnetic free energy is reproduced including the contribution of the states with $\Sigma>0$, and Eq.~\eqref{eq:x1slice} of the main text is its explicit form.

A distinction is, however, necessary here. Equation \eqref{eq:xsum} counts only actual states with $\Sigma\ge0$. On the other hand, $\hat\varphi(x)$ of the replica method is a formal 1RSB branch with the order parameters at their stationary values for each $x$, and the right-hand side of Eq.~\eqref{eq:SigmaDeriv} can be continued to negative values. In the range corresponding to actual states, Eq.~\eqref{eq:SigmaDeriv} gives the physical complexity, whereas in the continued part it only defines a formal complexity. For $x\ge x^*$, where the lower end $f_{\min}$ of the range of $f$ dominates, Eq.~\eqref{eq:xsum} becomes $-x\beta f_{\min}$, and this value divided by $x$ is the constant $-\beta f_{\min}$. This constant does not coincide with the value obtained by continuing the formal branch directly to $x=1$. Therefore, Eq.~\eqref{eq:x1slice} gives $N^{-1}\ln Z$ only for $T\ge T_s$, where $x=1$ lies in the range of actual states. At the static transition point, $x^*=1$ and $\Sigma=0$, and the counting of actual states and the formal 1RSB branch are connected, so that the relation $\sigma=-\Sigma|_{x=1}$ used for the triple point in Sec.~\ref{sec:NLid} holds as it stands.

\subsubsection{Static transition and latent heat}
As the temperature is lowered, $\Sigma$ of the states contributing to the equilibrium decreases, and the temperature at which $\Sigma=0$ is the Kauzmann temperature, i.e., the static transition temperature $T_s$. For $T<T_s$, $\Sigma=0$, and the number of states contributing to the equilibrium is $e^{o(N)}$. If Eq.~\eqref{eq:SigmaDeriv} is applied to the formal 1RSB branch, the condition that the formal complexity vanishes is $\partial_x\hat\varphi=0$, which is the stationarity condition \eqref{eq:sadx} determining $x^*<1$. At this $x^*$, the formal branch connects to the lower end $f_{\min}$ of the range of $f$. In the present paper, $T_s=T_{\rm M}$.

At this transition, the order parameter $q_1$ jumps discontinuously at $T_s$, but the free energy and its first derivative are continuous, and there is no latent heat. At the static transition point, $x^*=1$, and the free energy coincides with the paramagnetic value by Eq.~\eqref{eq:x1slice}. Furthermore, if $\varphi^*_{\rm SG}$ denotes the value of $\varphi_{\rm SG}$ with $(q_1,x)$ at their stationary values, the relation
\begin{equation}
\frac{d\varphi^*_{\rm SG}}{d\beta}
=\frac{\partial\varphi_{\rm SG}}{\partial\beta}
+\frac{\partial\varphi_{\rm SG}}{\partial q_1}\frac{dq_1}{d\beta}
+\frac{\partial\varphi_{\rm SG}}{\partial x}\frac{dx^*}{d\beta}
=\frac{d\varphi_{\rm PM}}{d\beta}
\label{eq:nolatent}
\end{equation}
holds at the transition point. The second and third terms vanish by the stationarity conditions, and the first term is equal to $d\varphi_{\rm PM}/d\beta$ because Eq.~\eqref{eq:x1slice} holds for any $q_1$ and any $\beta$. Therefore, the internal energies $u=-d\varphi^*/d\beta$ also coincide, and the latent heat is zero. The equality of the free energies alone does not imply the coincidence of the first derivatives. Also, $\Sigma=0$ alone does not imply $x=1$, since $\Sigma=0$ and $x^*<1$ at low temperatures. The relation $u_{\rm SG}=u_{\rm PM}$ at the triple point used in Sec.~\ref{sec:curvature} is based on this property.

\subsubsection{Dynamical transition}
The dynamical transition occurs at a temperature $T_d$ higher than $T_s$. This is the temperature at which a solution with $q_1\ne0$ first appears at $x=1$ for the condition that the expression in the square brackets of Eq.~\eqref{eq:factor} vanishes. Since $\Sigma>0$ at $T_d$, the dynamical transition does not cause a singularity in the equilibrium free energy. In the general theory of mean-field glass models, this temperature coincides with the temperature at which the relaxation freezes \cite{KirkpatrickWolynes1987,ThirumalaiKirkpatrick1988}. The temperature $T_d$ in the present paper is determined by the static 1RSB calculation, and we have not studied the real-time dynamics of the present model.

\section{Analytical expressions for the specific heats and the curvature at $\mathrm M$}\label{app:curvature}

In this Appendix, we derive the expressions for the second derivatives used in Table~\ref{tab:curv} of Sec.~\ref{sec:curvnum} and the relations used in Sec.~\ref{sec:signproof} to determine the sign of the specific-heat difference for integer $q$.

\subsection{Notation and starting expressions}\label{app:e0}

In the units of Eq.~\eqref{eq:unit}, $\Kt=\beta$, $T=\Kt^{-1}$, and $\Kz=j_0\Kt$, so that the derivatives with respect to $\beta$ and $\Kt$ are identical. We write $\varphi\equiv-\beta f$, and the specific heat at fixed $j_0$ is given by
\begin{equation}
C=\beta^2\frac{d^2(-\beta f)}{d\beta^2}
=\Kt^2\frac{d^2\hat\varphi}{d\Kt^2}.
\label{eq:Cdef}
\end{equation}
Here $\hat\varphi$ is the function with the variational variables of the phase at their stationary values, the variational variables being $(m,Q)$ for FM and $(q_1,x)$ for SG. The derivative $d/d\Kt$ is the total derivative including the $\Kt$ dependence of the stationary values.

On the FM side, treated in RS, we divide Eq.~\eqref{eq:RS} into a polynomial part and a local term as
\begin{equation}
\begin{gathered}
\varphi_{\rm FM}(m,Q;\Kt,j_0)=\varphi_{\rm poly}+\mathcal L(H,\Lambda),\\
\mathcal L(H,\Lambda)\equiv E_z\big[\ln\Zone\big],\\
\varphi_{\rm poly}=\frac{(q-1)\Kt^2}{4}(1-Q)^2-\frac{(q-1)j_0\Kt}{2}m^2-j_0\Kt m,
\end{gathered}
\label{eq:FMsplit}
\end{equation}
where $H=qj_0\Kt m$ and $\Lambda=q\Kt^2Q$. The stationarity conditions in RS are $qE_z[w_0]=1+(q-1)m$ and $E_z[S_2]=\frac1q+\frac{q-1}{q}Q$. On the SG side, treated in 1RSB with $m=q_0=0$, we have, with $\Lambda_1=q\Kt^2q_1$, $\Zone=\sum_ce^{\sqrt{\Lambda_1}y_c}$, and $\ell(x)\equiv\ln E_y[\Zone^{\,x}]$,
\begin{equation}
\begin{split}
\varphi_{\rm SG}(\Kt,x,q_1)={}&\frac{(q-1)\Kt^2}{4}
-\frac{(q-1)\Kt^2}{4}(x-1)q_1^2\\
&-\frac{\Kt^2}{2}(q+x-1)q_1+\frac{\ell(x)}{x},
\end{split}
\label{eq:EphiSG}
\end{equation}
and the stationarity condition for $q_1$ factorizes as
\begin{equation}
\begin{gathered}
\varphi_{q_1}=(x-1)\,G(\Kt,x,q_1)=0,\\
G\equiv\frac{\Kt^2}{2}\Big[-(q-1)q_1-1+q\big\langle S_2\big\rangle_x\Big],
\end{gathered}
\label{eq:EfactorG}
\end{equation}
which is Eq.~\eqref{eq:factor} of the main text. At $\mathrm M$, $x^*=1$, $m_{\rm M}=q_{1{\rm M}}$, and $j_0=\Kt_s$, so that $H_{\rm M}=\Lambda_{\rm M}=q\Kt_s^2q_{1{\rm M}}$.

\subsection{Derivatives of the local free energy}\label{app:e1}

We derive the derivatives of $\mathcal L(H,\Lambda)=E_z[\ln\Zone]$ up to second order. The tools are the derivative of the weights,
\begin{equation}
\frac{\partial w_{c'}}{\partial h_c}=w_{c'}\big(\delta_{cc'}-w_c\big),
\label{eq:dwdh}
\end{equation}
and the identity of the heat equation for Gaussian variables,
\begin{equation}
\frac{\partial}{\partial\Lambda}E_z\big[F(\{h_c\})\big]
=\frac12E_z\Big[\sum_c\frac{\partial^2F}{\partial h_c^2}\Big].
\label{eq:heateq}
\end{equation}
Since the variance of $\sqrt\Lambda z_c$ is $\Lambda$, this is equivalent to two Gaussian integrations by parts. The derivative with respect to $H$ moves only $h_0$. From $\partial_{h_c}\ln\Zone=w_c$, we obtain $\mathcal L_H=E_z[w_0]$ and $\mathcal L_{HH}=E_z[w_0-w_0^2]$, and from $\sum_c\partial_{h_c}^2\ln\Zone=1-S_2$, we obtain $\mathcal L_\Lambda=\frac12E_z[1-S_2]$. The derivative $\mathcal L_{H\Lambda}$ follows from $\partial_HS_2=2(w_0^2-w_0S_2)$, and $\mathcal L_{\Lambda\Lambda}$ is obtained by applying Eq.~\eqref{eq:heateq} to $F=S_2$ and summing $\partial_{h_c}^2S_2=2(2w_c^2-4w_c^3-w_cS_2+3w_c^2S_2)$ over $c$. The results are
\begin{equation}
\begin{aligned}
\mathcal L_H&=E_z[w_0],\qquad
\mathcal L_{HH}=E_z[w_0-w_0^2],\\
\mathcal L_\Lambda&=\tfrac12E_z[1-S_2],\qquad
\mathcal L_{H\Lambda}=-E_z[w_0^2-w_0S_2],\\
\mathcal L_{\Lambda\Lambda}&=-\tfrac12E_z[S_2-4S_3+3S_2^2],
\end{aligned}
\label{eq:LderivsA}
\end{equation}
which are Eq.~\eqref{eq:Lderivs} of the main text. For $q=2$, with $h=(h_0-h_1)/2$ and $t=\tanh h$, we have $w_{0,1}=(1\pm t)/2$ and $S_2-4S_3+3S_2^2=\frac{(1-t^2)(1-3t^2)}{4}$, and $\mathcal L_{\Lambda\Lambda}$ coincides, including the coefficient, with the second derivative of the local term of the SK model, $E_\zeta\ln2\cosh(H/2+\sqrt{\Lambda/2}\,\zeta)$, where $E_\zeta$ is the average over a standard normal variable $\zeta$.

On the NL, where $H=\Lambda$, the argument using Bayes' formula that leads to Eq.~\eqref{eq:EwC} applies also to $w_C^2$ and to $w_CF$, where $F$ is a function of the local field invariant under permutations of the colors. It gives $E_z[w_0^2]=E_z[S_3]$ and $E_z[w_0F]=E_z[S_2F]$, and in particular $E_z[w_0S_2]=E_z[S_2^2]$. Since $E_z[w_0]$ in Eq.~\eqref{eq:mudef} is $\mathcal L_H$ at $H=\Lambda$, the derivative of $\mu(\Lambda)$ follows from Eqs.~\eqref{eq:NLlocal} and \eqref{eq:LderivsA} and these relations as
\begin{equation}
\begin{split}
\mu'(\Lambda)&=\frac{q}{q-1}\big(\mathcal L_{HH}+\mathcal L_{H\Lambda}\big)\Big|_{H=\Lambda}\\
&=\frac{q}{q-1}E_z\big[S_2-2S_3+S_2^2\big].
\end{split}
\label{eq:muprimeB}
\end{equation}

\subsection{Second derivatives on the FM side}\label{app:e2}

The six partial derivatives needed in Eq.~\eqref{eq:CFMonshell} are, with the coefficients of the chain rule $H_m=qj_0\Kt$, $H_{\Kt}=qj_0m$, $\Lambda_Q=q\Kt^2$, and $\Lambda_{\Kt}=2q\Kt Q$,
\begin{align}
\varphi_{mm}&=-(q-1)j_0\Kt+\mathcal L_{HH}H_m^2,
\label{eq:phimm}\\
\varphi_{mQ}&=\mathcal L_{H\Lambda}H_m\Lambda_Q,\\
\varphi_{QQ}&=\tfrac{(q-1)\Kt^2}{2}+\mathcal L_{\Lambda\Lambda}\Lambda_Q^2,\\
\varphi_{m\Kt}&=-(q-1)j_0m-j_0+qj_0\mathcal L_H
\nonumber\\
&\quad+\mathcal L_{HH}H_mH_{\Kt}+\mathcal L_{H\Lambda}H_m\Lambda_{\Kt},\\
\varphi_{Q\Kt}&=-(q-1)\Kt(1-Q)+2q\Kt\mathcal L_\Lambda
\nonumber\\
&\quad+\mathcal L_{H\Lambda}\Lambda_QH_{\Kt}+\mathcal L_{\Lambda\Lambda}\Lambda_Q\Lambda_{\Kt},\\
\varphi_{\Kt\Kt}&=\tfrac{q-1}{2}(1-Q)^2+2qQ\mathcal L_\Lambda
+\mathcal L_{HH}H_{\Kt}^2
\nonumber\\
&\quad+2\mathcal L_{H\Lambda}H_{\Kt}\Lambda_{\Kt}
+\mathcal L_{\Lambda\Lambda}\Lambda_{\Kt}^2.
\label{eq:phiKK}
\end{align}
Each is the sum of terms obtained by differentiating $\varphi_{\rm poly}$ directly and terms obtained by differentiating $\mathcal L(H,\Lambda)$ by the chain rule. The term $2qQ\mathcal L_\Lambda$ in $\varphi_{\Kt\Kt}$ comes from $\Lambda_{\Kt\Kt}=2qQ$. Since $H_{mm}=H_{\Kt\Kt}=0$, there are no terms from these second derivatives of $H$, and the mixed derivative $H_{m\Kt}=qj_0$ gives the term $qj_0\mathcal L_H$ in $\varphi_{m\Kt}$. Evaluating these expressions at the values at $\mathrm M$, $(m_{\rm M},Q_{\rm M}=m_{\rm M};\Kt_s,j_0=\Kt_s)$, and substituting them into Eq.~\eqref{eq:CFMonshell}, we obtain $C_{\rm FM}$. Equation \eqref{eq:CFMonshell} contains the inverse of the Hessian $\mathsf H_{\rm FM}$ with respect to $(m,Q)$. At the RS spinodal, $\det\mathsf H_{\rm FM}=0$, and $C_{\rm FM}$ diverges if $\bm v$ has a component along the eigenvector with zero eigenvalue. At $\mathrm M$, $\det\mathsf H_{\rm FM}=-0.0152$ for $q=5$, so that the Hessian is nondegenerate. Both diagonal elements are positive there, $\varphi_{mm}=0.4778$ and $\varphi_{QQ}=0.5560$, with $\varphi_{mQ}=-0.5299$. The negative determinant means that the second derivative with respect to $m$ after the elimination of $Q$ by its stationarity condition, $\det\mathsf H_{\rm FM}/\varphi_{QQ}$, is negative. Only the existence of the inverse matrix is needed here, and the closed form of the determinant is given in Eq.~\eqref{eq:HFMreduced}. The displacement of the RS spinodal at the temperature of the triple point is $\delta j_0=-9.3356\times10^{-4}$ for $q=5$ and $-4.2456\times10^{-3}$ for $q=7$, so that the spinodal does not coincide with the triple point.

\subsection{SG side: Reduction at $x=1$}\label{app:e3}

\subsubsection{Derivatives of the stationary function reduce to partial derivatives}
The first derivatives of $\hat\varphi_{\rm SG}(\Kt,x)=\varphi_{\rm SG}(\Kt,x,q_1(\Kt,x))$ are $\hat\varphi_x=\varphi_x$ and $\hat\varphi_{\Kt}=\varphi_{\Kt}$ by $\varphi_{q_1}=0$. The second derivatives are $\hat\varphi_{xx}=\varphi_{xx}+\varphi_{xq_1}\,q_{1,x}$ and $\hat\varphi_{\Kt x}=\varphi_{\Kt x}+\varphi_{xq_1}\,q_{1,\Kt}$, where $q_{1,x}$ and $q_{1,\Kt}$ are the partial derivatives of $q_1(\Kt,x)$. Differentiation of $\varphi_{q_1}=(x-1)G$ gives
\begin{equation}
\varphi_{xq_1}=G+(x-1)G_x,
\qquad
\varphi_{\Kt q_1}=(x-1)G_{\Kt}.
\label{eq:mixedq1A}
\end{equation}
The quantity $\varphi_{xq_1}$ does not vanish at $x=1$ alone, but $q_{1{\rm M}}$ at $\mathrm M$ is determined by $G(\Kt_s,1,q_{1{\rm M}})=0$, so that $\varphi_{xq_1}|_{\mathrm M}=0$. At $x=1$ on the branch determined by $G=0$, and in particular at $\mathrm M$, the two derivatives $\hat\varphi_{xx}$ and $\hat\varphi_{\Kt x}$ therefore coincide with the corresponding partial derivatives at fixed $q_1$.

\subsubsection{Evaluation of $\varphi_{xx}$}
We have $\partial_x^2[\ell/x]=2\ell/x^3-2\ell_x/x^2+\ell_{xx}/x$, and at $x=1$, $\ell=\ln q+\Lambda_1/2$, $\ell_x=\langle\ln\Zone\rangle_1$, and $\ell_{xx}=\mathrm{Var}_1(\ln\Zone)$, where $\langle\cdot\rangle_1=E_y[\Zone\,\cdot\,]/E_y[\Zone]$. From $\sigma=\varphi_x|_{x=1}=0$, we have $\ell_x-\ell=\frac{(q-1)\Kt^2}{4}q_1^2+\frac{\Kt^2}{2}q_1$, and therefore
\begin{equation}
\begin{split}
\varphi_{xx}\big|_{\mathrm M}&=2\ell-2\ell_x+\ell_{xx}\\
&=\mathrm{Var}_1(\ln\Zone)-\frac{(q-1)\Kt_s^2}{2}q_{1{\rm M}}^2-\Kt_s^2q_{1{\rm M}}.
\end{split}
\label{eq:PhixxA}
\end{equation}

\subsubsection{Evaluation of $\varphi_{\Kt x}$}
We differentiate $\varphi_x=-\frac{(q-1)\Kt^2}{4}q_1^2-\frac{\Kt^2}{2}q_1-\frac{\ell}{x^2}+\frac{\ell_x}{x}$, obtained by differentiating Eq.~\eqref{eq:EphiSG} with respect to $x$, with respect to $\Kt$ at fixed $q_1$ and $x$. Since $\Kt$ enters $\ell$ through $\Lambda_1=q\Kt^2q_1$, we have
\begin{equation}
\varphi_{\Kt x}
=-\frac{(q-1)\Kt}{2}q_1^2-\Kt q_1
+2q\Kt q_1\Big[-\frac{\partial_{\Lambda_1}\ell}{x^2}+\frac{\partial_{\Lambda_1}\ell_x}{x}\Big].
\label{eq:varphiKx0}
\end{equation}
At $x=1$, $\partial_{\Lambda_1}\ell=\frac12$, and the numerator and denominator of $\ell_x=E_y[\Zone\ln\Zone]/E_y[\Zone]$ are differentiated by the heat equation \eqref{eq:heateq}, which holds in the same form for $E_y$ and $\Lambda_1$. Using $\sum_c\partial^2_{h_c}(\Zone\ln\Zone)=\Zone(\ln\Zone+1+S_2)$ and $\sum_c\partial^2_{h_c}\Zone=\Zone$, we obtain
\begin{equation}
\partial_{\Lambda_1}\ell_x\big|_{x=1}=\frac12\big(1+\langle S_2\rangle_1\big).
\label{eq:dellx}
\end{equation}
Inserting these, the expression in the square brackets becomes $\frac12\langle S_2\rangle_1$, and using the stationarity condition for $q_1$, $\langle S_2\rangle_1=\frac1q+\frac{q-1}{q}q_1$, we have
\begin{equation}
\begin{split}
\varphi_{\Kt x}\big|_{\mathrm M}
&=-\frac{(q-1)\Kt}{2}q_1^2-\Kt q_1+q\Kt q_1\langle S_2\rangle_1\\
&=\frac{(q-1)\Kt}{2}q_1^2,
\end{split}
\end{equation}
which gives Eq.~\eqref{eq:PhiKx}.

\subsubsection{Relation between the averages on the two sides}
At $\mathrm M$, $\Lambda_{1{\rm M}}=H_{\rm M}=\Lambda_{\rm M}$. Equation~\eqref{eq:girsanov} gives the relation that $\langle F\rangle_1$ is equal to the arithmetic mean over $c'$ of the averages over the distributions shifted toward each color $c'$. Therefore $\langle F\rangle_1=E_z[F]$, where $E_z$ is the average over the local field $h_c=\Lambda_{\rm M}\delta_{c,0}+\sqrt{\Lambda_{\rm M}}\,z_c$ on the FM side, holds when $F$ is invariant under a common cyclic shift of the colors, and in particular when $F$ is invariant under permutations of the colors. It does not hold in general. For example, it does not hold for $F=w_0$. The quantities $S_2$, $\ln\Zone$, and $(\ln\Zone)^2$ needed in this subsection are all invariant under color permutations, so that $\langle S_2\rangle_1$, $\langle\ln\Zone\rangle_1$, and $\mathrm{Var}_1(\ln\Zone)$ can be computed with the same samples and the same weights as on the FM side. The quadrature errors of the local quantities of the two phases are then correlated and largely cancel in the difference $C_{\rm SG}-C_{\rm FM}$. This is why a higher precision is achieved than by tracing the boundary numerically.

\subsection{Numerical evaluation}\label{app:e4}

We determined the triple point, the averages in Eq.~\eqref{eq:Lderivs}, and $\mathrm{Var}[\ln\Zone]$ by the Laplace-transform representation of Appendix~\ref{app:f5}, and evaluated Eqs.~\eqref{eq:CFMonshell} and \eqref{eq:envelope2nd}. Within the same setting, we checked the stationarity conditions and the identity on the NL, and we also compared the results with different quadrature settings and with product Gauss--Hermite quadrature. The curvatures in Table~\ref{tab:curv}, $\kappa=0.904279$ for $q=5$ and $\kappa=0.202665$ for $q=7$, are consistent with these checks. The agreement between different orders is an observed convergence and not a rigorous error bound.

\subsection{Ordering of the specific heats for integer $q$}\label{app:e5}

We derive the relations used in Sec.~\ref{sec:signproof}. In this subsection, $q$ is an integer larger than $4$, all quantities are evaluated at $\mathrm M$, and $\lambda_{\mathsf s}$ stands for $\lambda_{\mathsf s}(\mathrm M)$ in Eq.~\eqref{eq:lamsdef}. As in Sec.~\ref{sec:signproof}, we assume that the triple point is nondegenerate, $\lambda_{\mathsf s}>0$. Together with $\nu>0$ shown below Eq.~\eqref{eq:nudef}, this assumption ensures that the matrix $\mathsf H_{\rm FM}$ in Eq.~\eqref{eq:HFMreduced} is invertible. The local field is $h_c=\Lambda_{\rm M}\delta_{c,0}+\sqrt{\Lambda_{\rm M}}\,z_c$ in the averages $E_z[\cdots]$ and $h_c=\sqrt{\Lambda_{\rm M}}\,y_c$ in the averages $\langle\cdots\rangle_1$.

\subsubsection{Reduction of the specific heat on the FM side}
On the NL, $E_z[w_0^2]=E_z[S_3]$ and $E_z[w_0S_2]=E_z[S_2^2]$, as shown in Appendix~\ref{app:e1}, so that $\mathcal L_{HH}=E_z[S_2-S_3]$ and $\mathcal L_{H\Lambda}=-E_z[S_3-S_2^2]$ in Eq.~\eqref{eq:LderivsA}. By Eqs.~\eqref{eq:lamsdef}, \eqref{eq:nudef}, and \eqref{eq:muprimeB},
\begin{equation}
\begin{split}
\frac{q^2\Kt_s^2}{q-1}E_z\big[S_2-2S_3+S_2^2\big]&=1-\lambda_{\mathsf s},\\
\frac{q^2\Kt_s^2}{q-1}E_z\big[S_3-S_2^2\big]&=\nu-\lambda_{\mathsf s},
\end{split}
\label{eq:lamnu}
\end{equation}
and the averages appearing in Eqs.~\eqref{eq:phimm}--\eqref{eq:phiKK} through $\mathcal L_{HH}$, $\mathcal L_{H\Lambda}$, and $\mathcal L_{\Lambda\Lambda}$ are linear combinations of these two. Using also the stationarity conditions, $j_0=\Kt_s$, and $Q=m_{\rm M}$, we obtain
\begin{equation}
\begin{gathered}
\mathsf H_{\rm FM}=(q-1)\Kt_s^2
\begin{pmatrix}\nu-2\lambda_{\mathsf s}&-(\nu-\lambda_{\mathsf s})\\
-(\nu-\lambda_{\mathsf s})&\nu-\frac12\lambda_{\mathsf s}\end{pmatrix},\\
\det\mathsf H_{\rm FM}=-\frac12\big[(q-1)\Kt_s^2\big]^2\lambda_{\mathsf s}\,\nu,\\
\bm v=(q-1)\Kt_s\,m_{\rm M}(1-\nu)\begin{pmatrix}1\\-1\end{pmatrix},\\
\varphi_{\Kt\Kt}=(q-1)\Big[\frac{1-m_{\rm M}^2}{2}-m_{\rm M}^2(1-\nu)\Big].
\end{gathered}
\label{eq:HFMreduced}
\end{equation}
The quadratic form of $\mathsf H_{\rm FM}^{-1}$ for the vector $(1,-1)$ is $1/[(q-1)\Kt_s^2\nu]$, so that $\bm v^{\!\top}\mathsf H_{\rm FM}^{-1}\bm v=(q-1)m_{\rm M}^2(1-\nu)^2/\nu$, and Eq.~\eqref{eq:CFMonshell} gives
\begin{equation}
C_{\rm FM}=(q-1)\Kt_s^2\Big[\frac{1-m_{\rm M}^2}{2}-\frac{m_{\rm M}^2(1-\nu)}{\nu}\Big].
\label{eq:CFMreduced}
\end{equation}
With $C_{\rm PM}=(q-1)\Kt_s^2/2$, this is the first equation of Eq.~\eqref{eq:Cdiffs}. The determinant is proportional to $\lambda_{\mathsf s}$, but the quadratic form in the direction of $\bm v$ does not contain $\lambda_{\mathsf s}$. The second equation of Eq.~\eqref{eq:Cdiffs} is Eq.~\eqref{eq:CSGbound} with Eq.~\eqref{eq:PhiKx} and $q_{1{\rm M}}=m_{\rm M}$.

\subsubsection{Integration by parts}
The functions $U$ and $V$ in Eq.~\eqref{eq:UVdef} are invariant under permutations of the colors. For such a function $F$, Eq.~\eqref{eq:girsanov} gives $E_z[F]=\langle F\rangle_1$, as explained in Appendix~\ref{app:e3}, where $\langle F\rangle_1=E_y[\Zone F]/E_y[\Zone]$ with the field $h_c=\sqrt{\Lambda_{\rm M}}\,y_c$, in which all colors are equivalent. For each color $c$ and a function $\Phi_c$ of the field, Gaussian integration by parts with $\partial\Zone/\partial h_c=\Zone w_c$ gives
\begin{equation}
\langle h_c\Phi_c\rangle_1=\Lambda_{\rm M}\Big\langle w_c\Phi_c+\frac{\partial\Phi_c}{\partial h_c}\Big\rangle_1.
\label{eq:ibp}
\end{equation}
Setting $\Phi_c=(w_c-\frac1q)F$, summing over $c$, and using $\sum_c\partial w_c/\partial h_c=1-S_2$ from Eq.~\eqref{eq:dwdh}, we obtain
\begin{equation}
\langle UF\rangle_1=\Lambda_{\rm M}\sum_c\Big\langle\Big(w_c-\frac1q\Big)\frac{\partial F}{\partial h_c}\Big\rangle_1.
\label{eq:UF}
\end{equation}
For $F=1$, this gives $E_z[U]=0$. For $F=V$, we have $\partial V/\partial h_c=w_c-\frac1q$, and $\langle S_2\rangle_1=\frac1q+\frac{q-1}{q}m_{\rm M}$ gives $\mathrm{Cov}(V,U)=\Lambda_{\rm M}\langle S_2-\frac1q\rangle_1=\Theta$. For $F=U$, we have $\partial U/\partial h_c=w_c-\frac1q+w_c\big(h_c-\sum_{c'}h_{c'}w_{c'}\big)$, and
\begin{equation}
\mathrm{Var}[U]=\Theta+\Lambda_{\rm M}\Big\langle\sum_ch_cw_c(w_c-S_2)\Big\rangle_1.
\end{equation}
Applying Eq.~\eqref{eq:ibp} once more with $\Phi_c=w_c(w_c-S_2)$, for which $\sum_cw_c\Phi_c=S_3-S_2^2$ and $\sum_c\partial\Phi_c/\partial h_c=S_2-4S_3+3S_2^2$, we find
\begin{equation}
\begin{split}
\mathrm{Var}[U]&=\Theta+\Lambda_{\rm M}^2E_z\big[S_2-3S_3+2S_2^2\big]\\
&=\Theta+\Theta(1-\nu)=\Theta(2-\nu),
\end{split}
\label{eq:VarU}
\end{equation}
where we used the definition of $\nu$ in Eq.~\eqref{eq:nudef} and $\Lambda_{\rm M}=q\Kt_s^2m_{\rm M}$. Finally, since $V=\ln\sum_ce^{h_c-\bar h}$, $V$ depends on the field only through the differences $h_c-\bar h$. For the field $h_c=\Lambda_{\rm M}\delta_{c,0}+\sqrt{\Lambda_{\rm M}}\,z_c$, we have $\bar h=\Lambda_{\rm M}/q+\sqrt{\Lambda_{\rm M}}\,\bar z$ with $\bar z=\frac1q\sum_cz_c$, and $\bar z$ is independent of the differences $z_c-\bar z$. Hence $\mathrm{Var}[\ln\Zone]=\mathrm{Var}[V]+\Lambda_{\rm M}/q$, and Eq.~\eqref{eq:PhixxA} becomes $\hat\varphi_{xx}=\mathrm{Var}[V]-\Theta/2$. These are the relations in Eq.~\eqref{eq:covid}.

\subsubsection{Strict inequality and an upper bound}
If $\mathrm{Var}[V]\,\mathrm{Var}[U]$ were equal to $\mathrm{Cov}(V,U)^2$, there would exist constants $a_1$, $a_2$, and $a_3$, not all zero, such that $a_1V+a_2U+a_3=0$ with probability one, and hence, by continuity, for all values of the field. For $h_c=t\,\delta_{c,0}$ with $t\to\infty$, we have $V=\frac{q-1}{q}t+O(e^{-t})$ and $U=\frac{q-1}{q}(t-\Lambda_{\rm M})+O(te^{-t})$, so that such a relation must be proportional to $V-U-\frac{q-1}{q}\Lambda_{\rm M}=0$. The left-hand side is identically equal to $\ln\Zone-\sum_ch_cw_c=-\sum_cw_c\ln w_c$, which is the Shannon entropy of the weights $w_c$. It tends to zero in the above limit, but it is positive for all finite values of the field. At $h_c=0$, for example, $V=\ln q$ and $U=-\frac{q-1}{q}\Lambda_{\rm M}$, and the left-hand side is $\ln q$. Therefore
\begin{equation}
\mathrm{Var}[V]\,\mathrm{Var}[U]>\mathrm{Cov}(V,U)^2=\Theta^2.
\label{eq:strictCS}
\end{equation}
With Eq.~\eqref{eq:VarU}, this gives $\nu<2$ and $\mathrm{Var}[V]>\Theta/(2-\nu)$, and Eq.~\eqref{eq:phixxbound} follows from $\hat\varphi_{xx}=\mathrm{Var}[V]-\Theta/2$. Equation \eqref{eq:dCcov} is obtained by taking the difference of the two equations in Eq.~\eqref{eq:Cdiffs} and rewriting the numerator with Eq.~\eqref{eq:covid}.

An upper bound follows from the Poincar\'e inequality for independent standard Gaussian variables, $\mathrm{Var}[F]\le E_z\big[\sum_c(\partial F/\partial z_c)^2\big]$. The equality holds only if $F$ is a polynomial of degree at most one in $z_c$, as seen from the expansion of $F$ in Hermite polynomials. For $F=V$, which is not such a polynomial, we have $\partial V/\partial z_c=\sqrt{\Lambda_{\rm M}}\,(w_c-\frac1q)$ and
\begin{equation}
\mathrm{Var}[V]<\Lambda_{\rm M}E_z\Big[S_2-\frac1q\Big]=\Theta.
\label{eq:Poincare}
\end{equation}
Together with $\mathrm{Var}[V]>\Theta/(2-\nu)$, this gives $\nu<1$. The right-hand side of Eq.~\eqref{eq:dCcov} with $\hat\varphi_{xx}=\mathrm{Var}[V]-\Theta/2$ is an increasing function of $\mathrm{Var}[V]$ at fixed $\Theta$ and $\nu$, so that Eq.~\eqref{eq:Poincare} leads to
\begin{equation}
0<C_{\rm SG}-C_{\rm FM}<\frac{\Theta\,(1-\nu)}{\nu}.
\label{eq:dCupper}
\end{equation}
This upper bound is not needed for the ordering in Eq.~\eqref{eq:ordering} and is used in Appendix~\ref{app:j8} to show that the scaled curvature $\bar\kappa$ vanishes as $q\to\infty$.

\subsubsection{Numerical check}
Table~\ref{tab:covcheck} lists the quantities appearing in these relations for the twelve integer values of $q$ included in Fig.~\ref{fig:qdep}, computed by the Laplace-transform representation of Appendix~\ref{app:f5} with the same settings as for Table~\ref{tab:curv}. In all cases, $\lambda_{\mathsf s}(\mathrm M)>0$, $0<\nu<1$, and $\hat\varphi_{xx}$ exceeds the lower bound \eqref{eq:phixxbound}. The inequality \eqref{eq:Poincare} is also satisfied, with $\mathrm{Var}[V]/\Theta$ increasing from $0.547$ at $q=5$ to $0.839$ at $q=40$.

\begin{table}[tb]
\caption{Quantities at $\mathrm M$ entering the ordering of the specific heats for integer $q$, computed by the Laplace-transform representation. The sixth column is the lower bound \eqref{eq:phixxbound} on $\hat\varphi_{xx}$, and $\Delta C=C_{\rm SG}-C_{\rm FM}$.}
\label{tab:covcheck}
\begin{ruledtabular}
\begin{tabular}{rcccccc}
$q$ & $\lambda_{\mathsf s}(\mathrm M)$ & $\nu$ & $\Theta$ & $\hat\varphi_{xx}$ & $\frac{\Theta\nu}{2(2-\nu)}$ & $\Delta C$\\
\hline
5 & 0.01328 & 0.1482 & 0.06671 & 0.003135 & 0.002669 & 0.06199\\
6 & 0.03510 & 0.2668 & 0.2523 & 0.02201 & 0.01942 & 0.09627\\
7 & 0.05715 & 0.3540 & 0.5129 & 0.06140 & 0.05515 & 0.1213\\
8 & 0.07778 & 0.4193 & 0.8126 & 0.1186 & 0.1078 & 0.1404\\
9 & 0.09670 & 0.4697 & 1.129 & 0.1893 & 0.1733 & 0.1552\\
10 & 0.1140 & 0.5099 & 1.450 & 0.2693 & 0.2481 & 0.1667\\
12 & 0.1442 & 0.5699 & 2.078 & 0.4453 & 0.4140 & 0.1832\\
15 & 0.1813 & 0.6301 & 2.949 & 0.7229 & 0.6782 & 0.1978\\
20 & 0.2281 & 0.6913 & 4.198 & 1.170 & 1.109 & 0.2093\\
25 & 0.2632 & 0.7293 & 5.236 & 1.576 & 1.502 & 0.2136\\
30 & 0.2909 & 0.7555 & 6.114 & 1.939 & 1.856 & 0.2148\\
40 & 0.3328 & 0.7902 & 7.537 & 2.556 & 2.461 & 0.2136\\
\end{tabular}
\end{ruledtabular}
\end{table}

The relations for $U$ in Eq.~\eqref{eq:covid} were also confirmed by product Gauss--Hermite quadrature in the $q$-dimensional space of $z_c$, independently of the Laplace-transform representation. With $28$, $22$, $22$, and $17$ points along each axis for $q=5$, $6$, $7$, and $8$, the deviations of $E_z[U]$, $\mathrm{Cov}(V,U)$, and $\mathrm{Var}[U]$ from $0$, $\Theta$, and $\Theta(2-\nu)$ are below $10^{-15}$, $2\times10^{-9}$, $2\times10^{-7}$, and $4\times10^{-5}$ for $q=5$, $6$, $7$, and $8$, respectively, where $\Theta$ and $\nu$ are evaluated by the same quadrature.

\section{Numerical calculation by the Laplace transformation}\label{app:numerics}

In this Appendix, we summarize the methods of calculation used to obtain the numerical values in the main text. All numerical values were obtained by deterministic calculations without random numbers. The calculations were carried out with Python and NumPy in IEEE 754 double precision. The ratios $\lambda_{\mathsf s}/\tau^2$ just below $T_c$ in Appendix~\ref{app:dlit} were calculated with 50-digit arithmetic. The basis of the double-precision calculations is the Laplace-transform representation, which reduces the $q$-dimensional Gaussian integrals to one-dimensional integrals using the fact that the $q-1$ components with $c\ne0$ are independent and identically distributed. The precision was checked by agreement with calculations with different orders of quadrature and different ranges of integration. The settings of the calculations, the methods of root finding, and the records of the checks will be included in the dataset to be made public.

\subsection{Calculation for continuous $q$}\label{app:f5}

For the local field on the NL, $h_0=\Lambda+\sqrt\Lambda z_0$ and $h_c=\sqrt\Lambda z_c$ for $c\ne0$, we write $u\equiv e^{h_0}$, $v_c\equiv e^{h_c}$, and $\Zone=u+\sum_{c\ne0}v_c$, and use the Laplace transformations
\begin{equation}
\begin{gathered}
\frac{1}{\Zone^{\,n}}=\frac{1}{\Gamma(n)}\int_0^\infty t^{n-1}e^{-t\Zone}\,dt,\\
\ln\Zone=\int_0^\infty\frac{dt}{t}\big(e^{-t}-e^{-t\Zone}\big).
\end{gathered}
\label{eq:laplace}
\end{equation}
The exponent $n>0$ of the inverse power is unrelated to the number of replicas. Factorizing $e^{-t\Zone}=e^{-tu}\prod_{c\ne0}e^{-tv_c}$ and defining
\begin{equation}
A_k(t)\equiv E_z\big[u^ke^{-tu}\big],
\qquad
B_k(t)\equiv E_z\big[v^ke^{-tv}\big]
\end{equation}
with $u=e^{\Lambda+\sqrt\Lambda z}$ and $v=e^{\sqrt\Lambda z}$, we have, for example,
\begin{align}
E_z[w_0]&=\int_0^\infty A_1(t)\,B_0(t)^{q-1}\,dt,\\
E_z[S_2]&=\int_0^\infty t\Big[A_2B_0^{q-1}+(q-1)A_0B_2B_0^{q-2}\Big]dt,\\
E_z[\ln\Zone]&=\int_0^\infty\frac{dt}{t}\Big(e^{-t}-A_0(t)B_0(t)^{q-1}\Big).
\end{align}
The six averages in Eq.~\eqref{eq:Lderivs}, $E_z[w_0]$, $E_z[w_0^2]$, $E_z[S_2]$, $E_z[w_0S_2]$, $E_z[S_3]$, and $E_z[S_2^2]$, can all be written in this form, and $q$ appears only in the exponents of $B_0$ and in the combinatorial coefficients $q-1$ and $(q-1)(q-2)$. This defines a specific analytic continuation to real $q>4$. Since the continuation of a function from its values at integer points is not unique, what we treat below is this particular continuation, and we have not constructed a microscopic model that interprets real $q$ as a ``noninteger number of colors.''

The variance $\mathrm{Var}[\ln\Zone]$ becomes a double integral,
\begin{equation}
\mathrm{Var}\big[\ln\Zone\big]
=\int_0^\infty\!\!\int_0^\infty\frac{dt\,ds}{ts}
\Big[F(t+s)-F(t)F(s)\Big],
\end{equation}
with $F(t)\equiv E_z[e^{-t\Zone}]=A_0(t)B_0(t)^{q-1}$. As $t,s\to0$, the integrand converges to $\mathrm{Var}[\Zone]$. Since $F(t+s)-F(t)F(s)$ is a difference of two nearly equal numbers in this limit, we evaluate $\ln F$ with \texttt{log1p} and \texttt{expm1} and take the difference in the form $e^{\ln F(t+s)}\{-\mathrm{expm1}[\ln F(t)+\ln F(s)-\ln F(t+s)]\}$. For the logarithmic average, we separate the reference value $\ln q$ as $E_z[\ln\Zone]=\ln q+\int_0^\infty t^{-1}[e^{-qt}-F(t)]\,dt$. In the basic calculation adopted, we used 240-point Gauss--Hermite quadrature for the $z$ integral and 1200-point Gauss--Legendre quadrature in the range $-35\le y\le15$ for the integral over $y=\ln t$. The double integral for the variance also used 1200 points in each direction, and $F(t+s)$ was evaluated directly at each point without interpolation. As $q\to4^+$, the subtractions become severe, and we do not assume the same precision for all $q$ with the same setting. With $N_z$ and $N_t$ denoting the numbers of quadrature points for $z$ and $\ln t$, the cost is $O(N_tN_z)$ for single integrals and $O(N_t^2N_z)$ for the variance, and the exponential growth of the $q$-dimensional product quadrature disappears. For the integers $q=5$ and $7$, the method reproduces the values obtained by product Gauss--Hermite quadrature, and for $q=7$ it is more precise than product quadrature. The curvature for $q=7$ is $\kappa=0.20267$ by this method, whereas product quadrature gives $0.2109$ with 8 points and $0.2112$ with 9 points along each axis.

\subsection{Laplace representation of color-symmetric 1RSB-SG with $x<1$}\label{app:f7}

We set $m=q_0=0$, $\Lambda=\Lambda_1=q\Kt^2q_1$, and $a=1-x$, and write $S_k=\sum_cw_c^k$. Let $E_0$ denote the average over $h_c=\sqrt\Lambda z_c$, and $E_\Lambda$ the average over $h_0=\Lambda+\sqrt\Lambda z_0$ and $h_c=\sqrt\Lambda z_c$ for $c\ne0$. For a function $G$ of the local field, unrelated to $G$ in Eq.~\eqref{eq:EfactorG}, that is invariant under permutations of the colors, such as $1$, $S_2$, $S_3$, $S_2^2$, $S_4$, and $\ln\Zone$, the relation $\Zone^x=\sum_ce^{\sqrt\Lambda z_c}\Zone^{x-1}$ and completion of the square give
\begin{equation}
E_0[\Zone^xG]=q e^{\Lambda/2}E_\Lambda[\Zone^{-a}G].
\label{eq:SGshiftLaplace}
\end{equation}
This relation holds more generally for $G$ invariant under a common cyclic shift of the colors and cannot be applied to $G$ without this invariance. With $F_\Lambda(t)=E_\Lambda[e^{-t\Zone}]$, we have
\begin{align}
I(a,\Lambda)&=\int_0^\infty t^{a-1}[F_\Lambda(t)-e^{-qt}]\,dt,\nonumber\\
\mathcal M(a,\Lambda)&=E_\Lambda[\Zone^{-a}]
=q^{-a}+\frac{a}{\Gamma(1+a)}I(a,\Lambda),\label{eq:SGstableM}\\
\ln E_y\big[\Zone^{\,x}\big]&=\ln q+\frac\Lambda2+\ln\mathcal M(1-x,\Lambda).\nonumber
\end{align}
The function $\mathcal M$ is unrelated to the triple point $\mathrm M$. The integral $I$ with the reference term subtracted is finite even as $a\downarrow0$, so that it can be used also near $x=1$. If $I_a=\int_0^\infty t^{a-1}\ln t\,[F_\Lambda(t)-e^{-qt}]\,dt$ is computed on the same grid, then $\mathcal M_a=-q^{-a}\ln q+\{[1-a\psi(1+a)]I+aI_a\}/\Gamma(1+a)$ and $\langle\ln\Zone\rangle_x=-\mathcal M_a/\mathcal M$, where $\psi$ is the digamma function. The moments weighted by $\Zone^x$ are expressed in terms of $A_k$ and $B_k$ of Appendix~\ref{app:f5} as
\begin{equation}
\begin{split}
\langle S_2\rangle_x
&=\frac{\int_0^\infty t^{a+1}[A_2B_0^{q-1}+(q-1)A_0B_2B_0^{q-2}]dt}{\mathcal M\Gamma(a+2)},\\
\langle S_3\rangle_x
&=\frac{\int_0^\infty t^{a+2}[A_3B_0^{q-1}+(q-1)A_0B_3B_0^{q-2}]dt}{\mathcal M\Gamma(a+3)},
\end{split}
\end{equation}
\begin{equation}
\begin{split}
\langle S_2^2\rangle_x
={}&\frac1{\mathcal M\Gamma(a+4)}\int_0^\infty t^{a+3}
\big[A_4B_0^{q-1}\\
&+2(q-1)A_2B_2B_0^{q-2}
+(q-1)A_0B_4B_0^{q-2}\\
&+(q-1)(q-2)A_0B_2^2B_0^{q-3}\big]dt.
\end{split}
\end{equation}
The functions $A_k$ are evaluated with the distribution whose mean is shifted by $\Lambda$, and $B_k$ with the unshifted distribution. For the residuals of the stationarity conditions of SG,
\begin{equation}
\begin{split}
e_q&=\frac{q\langle S_2\rangle_x-1}{q-1}-q_1,\\
e_x&=-\frac{q-1}{4}\Kt^2q_1^2-\frac12\Kt^2q_1-\frac{\ln E_y[\Zone^{\,x}]}{x^2}+\frac{\langle\ln\Zone\rangle_x}{x},
\end{split}
\end{equation}
we solve $e_q=e_x=0$ for the unknowns $(\Lambda,x)$. The innermost replicon eigenvalue is $\lambda_{\rm G}=1-\frac{q^2\Kt^2}{q-1}\langle S_2-2S_3+S_2^2\rangle_x$, and at the zero of the Gardner eigenvalue we solved $(e_q,e_x,\lambda_{\rm G})=0$ for $(\Lambda,x,T)$ with $T$ added to the unknowns.

\section{Limits of the $q$ dependence of the curvature}\label{app:eps}

In this Appendix, we summarize the reason why $\kappa$ diverges as $q\to4^+$ in Fig.~\ref{fig:qdep} of Sec.~\ref{sec:curvnum}, and the main points of the asymptotic form as $q\to\infty$. The former is shown by an expansion in $\epsilon\equiv q-4$. We write $A\equiv\Lambda_{\rm M}$. What is needed is to obtain $E_z[w_0]$, $E_z[S_2]$, $E_z[\ln\Zone]$, and so on for the local field on the NL, $h_c=A\delta_{c,0}+\sqrt A\,z_c$, as power series in $A$. This local field is obtained by setting $H=\Lambda=A$ in Eq.~\eqref{eq:hc}.

\subsection{Generating operator}\label{app:gen}
For a smooth function $F(h)$ of $h$, we define $u(A)\equiv E_z[F(A\delta_{c,0}+\sqrt A\,z_c)]$. The Gaussian average with variance $A$ satisfies the heat equation \eqref{eq:heateq}, and the mean $A\delta_{c,0}$ of color $0$ gives $E_z[\partial_{h_0}F]$ by the chain rule, so that
\begin{equation}
\frac{du}{dA}=E_z\big[\mathcal DF\big],\qquad
\mathcal D\equiv\partial_{h_0}+\frac12\sum_c\partial_{h_c}^2.
\label{eq:Dgen}
\end{equation}
At $A=0$, the fields vanish and no average is needed, so that we obtain the asymptotic expansion of finite order
\begin{equation}
E_z[F]=\sum_{n=0}^{N}\frac{A^n}{n!}\,\mathcal D^nF\Big|_{h=0}+O(A^{N+1}).
\label{eq:Dexpansion}
\end{equation}
With $w_c=e^{h_c}/\Zone$, $L\equiv\ln\Zone-\ln q$, $r\equiv w_0$, and $S_k\equiv\sum_cw_c^k$, the relation $\partial_{h_c}w_d=w_d(\delta_{cd}-w_c)$ gives
\begin{equation}
\begin{split}
\mathcal DL&=r+\tfrac12(1-S_2),\qquad
\mathcal Dr=r(1+S_2-2r),\\
\mathcal DS_k&=k(r^k-rS_k)\\
&\quad+\tfrac k2\big[(k-1)S_k-2kS_{k+1}+(k+1)S_2S_k\big].
\end{split}
\label{eq:DL}
\end{equation}
For products, $\mathcal D(UV)=U\,\mathcal DV+V\,\mathcal DU+\sum_c\partial_{h_c}U\,\partial_{h_c}V$ holds, and the last sum is also a polynomial in $L$, $r$, and $S_k$. For example, $\sum_c(\partial_{h_c}r)^2=r^2(1-2r+S_2)$. Therefore, polynomials in $\{L,r,S_2,S_3,\dots\}$ are closed under $\mathcal D$, and $\mathcal D^nF$ is obtained only by rewriting polynomials. Finally, substituting the values at $h=0$, namely $L=0$, $r=1/q$, and $S_k=q^{1-k}$, we obtain the coefficients as rational functions of $q$. For example, for $\mu(A)=(qE_z[w_0]-1)/(q-1)=\sum_{n\ge1}\mu_nA^n$, $\mathcal Dr$ in Eq.~\eqref{eq:DL} gives $\mu_1=1/q$, and another application of $\mathcal D$ gives $\mu_2=(q-4)/(2q^2)$. The factor $(q-4)$, which vanishes at $q=4$, appears at second order. Here and below, power series in $A$ such as $\sum_{n\ge1}\mu_nA^n$ are understood as asymptotic expansions truncated at finite order as in Eq.~\eqref{eq:Dexpansion}, and their convergence is not assumed. The coefficients below were obtained by implementing this rule in symbolic computation, and the same values were obtained by a different implementation.

\subsection{Magnetization and the triple point}\label{app:g1}

By the method of Appendix~\ref{app:gen}, we obtain
\begin{equation}
\begin{split}
\mu(A)={}&\frac{A}{q}+\frac{q-4}{2q^2}A^2
+\frac{q^2-18q+42}{6q^3}A^3\\
&+\frac{q^3-64q^2+516q-888}{24q^4}A^4+O(A^5).
\end{split}
\label{eq:muexp}
\end{equation}
The vanishing of the second-order coefficient at $q=4$ is the origin of $q_c=4$. For the local field on the NL, Eq.~\eqref{eq:NLlocal} holds for any $A$, so that
\begin{equation}
W'(A)=\frac{q-1}{2q}\mu(A),\qquad W(0)=0,
\label{eq:Wprime}
\end{equation}
where $W$ is the function in Eq.~\eqref{eq:Weq}. The equation for the triple point \eqref{eq:Weq} becomes
\begin{equation}
W(A)-\frac{q-1}{4q}A\,\mu(A)=-\frac{q-1}{4q}\sum_{n\ge2}\frac{n-1}{n+1}\mu_nA^{n+1}=0.
\label{eq:Weqseries}
\end{equation}
The left-hand side starts at $A^3$, so that the nontrivial root is the root of
\begin{equation}
\frac{\mu_2}{3}+\frac{\mu_3}{2}A+\frac35\mu_4A^2+O(A^3)=0.
\label{eq:rootseries}
\end{equation}
Expanding the coefficients for $q=4+\epsilon$ and solving, we obtain
\begin{equation}
\begin{split}
A&=\frac47\epsilon+\frac{193}{1715}\epsilon^2+O(\epsilon^3),\\
m_{\rm M}&=\mu(A)=\frac17\epsilon-\frac{13}{1715}\epsilon^2+O(\epsilon^3),\\
\Kt_s^2&=\frac{A}{qm_{\rm M}}=1-\frac{\epsilon^2}{42}+O(\epsilon^3).
\end{split}
\label{eq:Aeps}
\end{equation}
The magnetization vanishes linearly in $\epsilon$, not as $\epsilon^{1/2}$.

\subsection{Specific-heat difference and curvature}\label{app:g2}

We expand the averages in the expressions for the specific heats in Sec.~\ref{sec:curvnum} by the method of Appendix~\ref{app:gen} and insert Eq.~\eqref{eq:Aeps}. The denominator on the SG side, $\hat\varphi_{xx}=\epsilon^3/343+O(\epsilon^4)$, vanishes at third order, and $C_{\rm PM}-C_{\rm SG}=\frac{9}{28}\epsilon+O(\epsilon^2)$ and $C_{\rm PM}=\frac32+\frac\epsilon2+O(\epsilon^2)$. On the FM side, $\det\mathsf H_{\rm FM}=-3\epsilon^3/196+O(\epsilon^4)$, and the inverse matrix becomes singular, so that Eq.~\eqref{eq:CFMonshell} must be expanded to higher orders. In terms of the quantities in Eq.~\eqref{eq:nudef}, we have $\lambda_{\mathsf s}(\mathrm M)=\epsilon^2/42+O(\epsilon^3)$, $\nu=\epsilon/7+O(\epsilon^2)$, and $\Theta=3\epsilon^2/49+O(\epsilon^3)$, in agreement with the closed form of the determinant in Eq.~\eqref{eq:HFMreduced}. The triple point is thus nondegenerate for small $\epsilon>0$ in this expansion. The results are
\begin{equation}
\begin{split}
C_{\rm FM}&=\frac32+\frac1{14}\epsilon+\frac{51}{6860}\epsilon^2+O(\epsilon^3),\\
C_{\rm SG}&=\frac32+\frac5{28}\epsilon-\frac{2507}{27440}\epsilon^2+O(\epsilon^3),\\
\Delta C&=\frac3{28}\epsilon-\frac{2711}{27440}\epsilon^2+O(\epsilon^3).
\end{split}
\label{eq:Ceps}
\end{equation}
The denominator of Eq.~\eqref{eq:Kpotts} is $(q-1)m_{\rm M}^2=\frac{3}{49}\epsilon^2+\frac{167}{12005}\epsilon^3+O(\epsilon^4)$, and $\Kt_s=1+O(\epsilon^2)$, so that
\begin{equation}
\kappa=\frac{7}{4\epsilon}-\frac{3379}{1680}+O(\epsilon).
\label{eq:kappaeps}
\end{equation}
In the term of $O(1)$, the correction to the denominator and the coefficient of $\epsilon^2$ in $\Delta C$ contribute at the same order.

\subsection{Leading coefficients and the meaning of the divergence}\label{app:g3}

In summary, with $\epsilon\equiv q-4$,
\begin{equation}
\begin{split}
&m_{\rm M}=\frac{\epsilon}{7}+O(\epsilon^2),
\qquad
C_{\rm SG}-C_{\rm FM}=\frac{3}{28}\epsilon+O(\epsilon^2),\\
&\kappa=\frac{7}{4\epsilon}-\frac{3379}{1680}+O(\epsilon).
\end{split}
\label{eq:qto4}
\end{equation}
The specific-heat difference vanishes, but the curvature diverges. This is because the denominator $(q-1)m_{\rm M}^2\propto\epsilon^2$ of Eq.~\eqref{eq:Kpotts} vanishes at one order higher than the numerator $\Kt_s\,\Delta C\propto\epsilon$. The ratios at $q=4.05$, $m_{\rm M}/\epsilon=0.1425$, $\Delta C/\epsilon=0.1025$, and $\kappa\epsilon=1.655$, are within about $5\%$ of the limiting values $1/7=0.14286$, $3/28=0.10714$, and $7/4=1.75$, and if the term of $O(1)$ is included for $\kappa\epsilon$, we have $\frac74-\frac{3379}{1680}\epsilon=1.649$, and the difference is reduced to $0.4\%$.

This divergence does not mean that the phase boundary bends strongly at $q=4$. The divergence as $q\to4^+$ of the second-order coefficient of the coexistence line at fixed $q>4$, as a function of temperature, is due to the degeneracy of the denominator $F_{j_0}\propto m_{\rm M}^2$ when the coexistence condition is solved for $j_0$. The free energies themselves can be expanded in $\epsilon$ as above. The local expansion \eqref{eq:expansion} at fixed $q$ cannot necessarily be extended uniformly to $q=4$, so that the shape of the boundary exactly at $q=4$ is not determined by this divergence alone.

\subsection{Asymptotic form of the curvature for large $q$}\label{app:j7}

For the branch corresponding to the leading-order phase diagram of Sec.~\ref{sec:largeq}, satisfying $m_{\rm M}\to1$ and $\Kt_s\sim2\sqrt{\ln q/q}$, Eq.~\eqref{eq:Kpotts} gives
\begin{equation}
\kappa(q)=\frac{2\,\Delta C(q)\sqrt{\ln q}}{q^{3/2}}\,[1+o(1)].
\label{eq:Klargeq}
\end{equation}
This is not an equality for finite $q$. For example, for $q=40$, the left-hand side is $0.005659$, and the leading term of the right-hand side is $0.003243$. Since $\sqrt{\ln q}$ increases, the rate of decay of $\kappa$ is not determined without an asymptotic estimate of $\Delta C(q)$. In the scan over $q\le40$, $\Delta C$ has a maximum of about $0.215$ near $q\simeq30$, and auxiliary calculations for $q>40$ give decreasing values, $0.207$ for $q=60$ and $0.195$ for $q=100$.

The upper bound on the specific heat allows us to bound $|\kappa|$. We make the following premises. (i) In the FM and SG regions adjacent to $\mathrm M$, the RS-FM and 1RSB-SG branches, respectively, represent equilibrium phases, and both branches extend to $\mathrm M$ with continuous second derivatives. The latter part is the regularity discussed in Sec.~\ref{sec:regularity}. (ii) The stationary branch in the interior of SG satisfies $\hat\varphi_{xx}>0$ and reaches $\mathrm M$ without degeneracy. (iii) The paramagnetic solution represents the equilibrium branch down to the static transition, and its entropy is nonnegative. Then the specific heat of each phase is nonnegative as the variance of the energy, and $C_{\rm FM}\le(q-1)\Kt_s^2/2=C_{\rm PM}$ from the upper bound \eqref{eq:Cbound} on the specific heat on the NL, and $C_{\rm SG}\le C_{\rm PM}$ from Eq.~\eqref{eq:CSGbound}, so that $|\Delta C|\le C_{\rm PM}$. Inserting this into Eq.~\eqref{eq:Kpotts} and using $\Kt_s\le\Kt_{S=0}=2\sqrt{\ln q/(q-1)}$, which follows from (iii) and Eq.~\eqref{eq:sPM}, we obtain
\begin{equation}
|\kappa|\le\frac{\Kt_s^3}{2m_{\rm M}^2}\le\frac{4}{m_{\rm M}^2}\Big(\frac{\ln q}{q-1}\Big)^{3/2}.
\label{eq:kappabound}
\end{equation}
The right-hand side tends to zero as $q\to\infty$ if $m_{\rm M}$ does not approach zero. This upper bound is loose. The value of $\Kt_s^3/(2m_{\rm M}^2)$ is $28.65$ for $q=5$ and $4.52$ for $q=7$, whereas the actual curvatures are $\kappa=0.904$ and $0.203$.

The existence of a large root, for which $m_{\rm M}$ does not approach zero, can be shown as follows. As $q\to\infty$, the maximum of $q-1$ independent standard normal variables is of order $\sqrt{2\ln q}$. This is the same extreme-value statistics as in the REM \cite{Derrida1981}, which is also treated in Appendix~\ref{app:j3}. With $A=a\ln q$, the shifted field of color $0$, $h_0=A+\sqrt Az_0$, exceeds the maximum $\sqrt{2A\ln q}$ of the fields of the other colors when $A>2\ln q$, i.e., $a>2$. In this range, $\ln\sum_{c\ne0}e^{h_c}$ is equal to this maximum to leading order, so that $w_0\to1$. For $a<2$, the maximum exceeds $h_0$, and $w_0\to0$. Hence $\mu(a\ln q)$ tends, as $q\to\infty$, to $0$ for $a<2$ and to $1$ for $a>2$. By Eq.~\eqref{eq:Wprime}, the coexistence equation \eqref{eq:Weqseries} can be written as $2\int_0^A\mu(u)\,\dd u-A\mu(A)=0$, and, together with $0\le\mu\le1$, the left-hand side divided by $\ln q$ tends to $2(a-2)-a=a-4$ for $a>2$. Therefore, for sufficiently large $q$, the left-hand side is negative at $A=3\ln q$ and positive at $A=5\ln q$, and by continuity there is a root in between. At this root, $A/\ln q\to4$, $m=\mu(A)\to1$, and $\Kt^2=A/(qm)\sim4\ln q/q$, corresponding to the triple point of the leading-order phase diagram. This existence argument alone does not identify this root with the minimum point of $g$ selected by Eq.~\eqref{eq:gmin}. The identification is given for integer $q\to\infty$ in Appendix~\ref{app:j8}. The comparison of free energies with color-asymmetric solutions is not included. Numerically, the scan by the Laplace-transform representation gives
\begin{equation}
\begin{split}
m_{\rm M}={}&0.130\ (q=5),\ 0.308\ (7),\ 0.454\ (10),\ 0.576\ (15),\\
&0.641\ (20),\ 0.713\ (30),\ 0.752\ (40),
\end{split}
\end{equation}
increasing monotonically, which is consistent with $m_{\rm M}$ not approaching zero. Therefore, $\kappa\to0$ is a conclusion under the above premises, consistent with the numerical trend in Fig.~\ref{fig:qdep}.

To compare with the leading-order phase diagram of Sec.~\ref{sec:largeq}, we need to look at the curvature in the variables scaled for large $q$, Eq.~\eqref{eq:largeqscale}. Defining it by $\delta\bar j_0=\bar\kappa\,\delta\bar T^2$, we have
\begin{equation}
\bar\kappa=\Big(\frac{q}{\ln q}\Big)^{3/2}\kappa\simeq\frac{2\,\Delta C(q)}{m_{\rm M}^2\,\ln q}.
\label{eq:kappabar}
\end{equation}
The second expression is obtained by inserting $\Kt_s\simeq2\sqrt{\ln q/q}$ into Eq.~\eqref{eq:Kpotts}. The upper bound \eqref{eq:kappabound} gives for $\bar\kappa$ only the boundedness $\bar\kappa\lesssim4/m_{\rm M}^2$, and $\kappa\to0$ alone does not imply that the boundary approaches a vertical line in the scaled phase diagram. For $\bar\kappa\to0$, it suffices that $\Delta C$ grows more slowly than $\ln q$. Numerically, $\bar\kappa$ decreases as $4.95$, $1.38$, $0.72$, $0.34$, $0.25$, and $0.20$ for $q=5$, $7$, $10$, $20$, $30$, and $40$, and $\Delta C$ also turns to decrease for $q\gtrsim30$, in accordance with the limit $\bar\kappa\to0$ shown for integer $q\to\infty$ in Appendix~\ref{app:j8}. The upper bound obtained there is, however, too weak to describe the decrease in the range of $q$ examined numerically.

\subsection{Minimum point of $g$ and the scaled curvature for large integer $q$}\label{app:j8}

In this subsection, we show for integer $q\to\infty$ that any minimum point of $g$ in Eq.~\eqref{eq:gmin} satisfies $\Lambda_{\rm M}/\ln q\to4$, so that the root selected by Eq.~\eqref{eq:gmin} is the large root of Appendix~\ref{app:j7}, and that $\lambda_{\mathsf s}(\mathrm M)\to1$ and $\bar\kappa\to0$. As in the rest of this Appendix, the local field is $h_c=A\delta_{c,0}+\sqrt A\,z_c$.

We first bound $1-E_z[w_0]$. With $R\equiv\sum_{c\ne0}e^{h_c-h_0}$, we have $1-w_0=R/(1+R)\le R^t$ for $0<t<1$. Averaging first over the fields with $c\ne0$ by Jensen's inequality, $E_z[R^t\,|\,h_0]\le\big[(q-1)e^{A/2-h_0}\big]^t$, and then over $h_0$, we obtain
\begin{equation}
1-E_z[w_0]\le(q-1)^t\exp\Big[-\frac{t(1-t)}{2}A\Big].
\label{eq:w0bound}
\end{equation}
For $A=a\ln q$ with $a>2$, the right-hand side tends to zero if $t<1-2/a$, so that $\mu(a\ln q)\to1$, uniformly for $a\ge a_0$ with any fixed $a_0>2$. For $a<2$, $\mu(a\ln q)\to0$, as shown in Appendix~\ref{app:j7}.

We next bound $g$ from below. From $\mu\le1$, we have $g(A)\ge A/(2q)$, as in Sec.~\ref{sec:Meq}. From Eq.~\eqref{eq:muprimeB} and $S_2^2\le S_3$, we have $\mu'\le\frac{q}{q-1}E_z[S_2]=\mu+\frac{1}{q-1}$, so that $\mu(A)\le(e^A-1)/(q-1)$ and $\int_0^A\mu(A')\,\dd A'\le A^2e^A/[2(q-1)]$. Therefore
\begin{equation}
g(A)=\frac{A^2}{2q\int_0^A\mu(A')\,\dd A'}\ge\max\Big\{\frac{A}{2q},\ \frac{q-1}{q}\,e^{-A}\Big\}.
\label{eq:gbounds}
\end{equation}
On the other hand, the limits of $\mu$ give $\int_0^{4\ln q}\mu(A')\,\dd A'=[2+o(1)]\ln q$, i.e., $g(4\ln q)=[4+o(1)]\ln q/q$. A minimum point $A_*$ of $g$ satisfies $g(A_*)\le g(4\ln q)$, and Eq.~\eqref{eq:gbounds} then gives $1-o(1)\le A_*/\ln q\le8+o(1)$. Along any subsequence with $A_*/\ln q\to a$, the bounded convergence of $\mu$ gives $q\,g(A_*)/\ln q\to a^2/[2(a-2)]$ for $a>2$, and this ratio diverges for $a\le2$. The limit cannot exceed $4$, and $a^2/[2(a-2)]\le4$ holds only for $a=4$. Therefore, for every minimum point,
\begin{equation}
\begin{gathered}
\Lambda_{\rm M}\sim4\ln q,\qquad
m_{\rm M}=\mu(\Lambda_{\rm M})\to1,\\
\Kt_s^2=g(\Lambda_{\rm M})\sim\frac{4\ln q}{q}.
\end{gathered}
\label{eq:largeqmin}
\end{equation}
This result does not use the uniqueness of the root at finite $q$.

For sufficiently large $q$, we have $\Lambda_{\rm M}\ge3\ln q$, and Eq.~\eqref{eq:w0bound} with $t=1/6$ gives $1-E_z[w_0]\le q^{-1/24}$, i.e., $1-m_{\rm M}\le\frac{q}{q-1}q^{-1/24}$. The quantity $S_2-2S_3+S_2^2$ is the sum of the squares of the eigenvalues of the matrix $w_c\delta_{cc'}-w_cw_{c'}$. These eigenvalues lie between $0$ and $1$, and their sum is $1-S_2$, so that $S_2-2S_3+S_2^2\le1-S_2$. With $E_z[1-S_2]=\frac{q-1}{q}(1-m_{\rm M})$, Eq.~\eqref{eq:lamnu}, $S_2^2\le S_3$, and $\nu<1$, which was shown below Eq.~\eqref{eq:Poincare}, give
\begin{equation}
0\le1-\nu\le1-\lambda_{\mathsf s}(\mathrm M)\le q\Kt_s^2\,(1-m_{\rm M})=\frac{\Lambda_{\rm M}(1-m_{\rm M})}{m_{\rm M}}.
\label{eq:lamlargeq}
\end{equation}
The right-hand side is $O(q^{-1/24}\ln q)$. Hence $\lambda_{\mathsf s}(\mathrm M)\to1$ and $\nu\to1$, and the triple point is nondegenerate for sufficiently large integer $q$. Inserting Eq.~\eqref{eq:lamlargeq} and $\Theta\le\Lambda_{\rm M}$ into Eq.~\eqref{eq:dCupper}, we obtain
\begin{equation}
\begin{split}
0<\Delta C&<\frac{\Theta(1-\nu)}{\nu}\le\frac{\Lambda_{\rm M}^2(1-m_{\rm M})}{m_{\rm M}\,\nu}\\
&=O\big(q^{-1/24}(\ln q)^2\big).
\end{split}
\label{eq:dClargeq}
\end{equation}
Thus $\Delta C\to0$, and Eq.~\eqref{eq:kappabar} gives $\bar\kappa\to0$. The exponent $1/24$ results from crude estimates, and the bound \eqref{eq:dClargeq} is far above the numerical values, $\Delta C\le0.215$ for $q\le100$. It shows only that the scaled curvature vanishes in the limit and does not give the law of decay. As in Appendix~\ref{app:e5}, the argument concerns integer $q$ and the two color-symmetric branches that meet at $\mathrm M$.

\section{Derivation of the replicon eigenvalues}\label{app:replicon}

In this Appendix, we derive Eqs.~\eqref{eq:replicon} and \eqref{eq:lamAT} by the same procedure as the stability analysis of de Almeida and Thouless for the SK model \cite{deAlmeida1978}, which is also summarized in Sec.~3.1 of Ref.~\cite{Nishimori2001}. The only difference from SK is that the order parameters become vectors labeled by $c$ or $d$.

\subsection{Starting point and second-order expansion}\label{app:d1}

Since $Q_{ba}(d)=Q_{ab}(-d)$, we take the independent replica pairs as $a<b$, and with $\theta\equiv q\Kt^2/2$, Eq.~\eqref{eq:general} can be written as
\begin{equation}
\begin{split}
n(-\beta f)={}&\frac{n(q-1)\Kt^2}{4}
-\frac{q\Kz}{2}\sum_a\sum_cm_a(c)^2\\
&-\theta\sum_{a<b}\sum_dQ_{ab}(d)^2
+\ln\Tr\,e^{L},
\end{split}
\label{eq:D1}
\end{equation}
\begin{equation}
\begin{split}
&L=q\Kz\sum_a\sum_cm_a(c)\,Y_a(c)
+2\theta\sum_{a<b}\sum_dQ_{ab}(d)\,X_{ab}(d),\\
&Y_a(c)\equiv\delta_{k^a,c},\qquad
X_{ab}(d)\equiv\delta_{k^a-k^b,\,d}.
\end{split}
\label{eq:D2}
\end{equation}
The quantities corresponding to $S_\alpha$ and $S_\alpha S_\beta$ of SK become the $q$ quantities $Y_a(c)$ and $X_{ab}(d)$ labeled by $c$ or $d\in\mathbb Z_q$. We expand around the RS solution as
\begin{equation}
m_a(c)=m(c)+\epsilon_a(c),\qquad
Q_{ab}(d)=Q(d)+\eta_{ab}(d).
\label{eq:D3}
\end{equation}
Since the order parameters have zero sum by definition, the fluctuations also satisfy
\begin{equation}
\sum_c\epsilon_a(c)=0,\qquad\sum_d\eta_{ab}(d)=0.
\label{eq:Dconstr}
\end{equation}
Writing $L=L_0+\delta L$, we have by the cumulant expansion
\begin{equation}
\begin{split}
\ln\Tr\,e^{L_0+\delta L}
={}&\ln\Tr\,e^{L_0}+\langle\delta L\rangle_{L_0}\\
&+\frac12\Big[\langle(\delta L)^2\rangle_{L_0}-\langle\delta L\rangle_{L_0}^2\Big]
+O(\delta L^3),
\end{split}
\label{eq:D4}
\end{equation}
where $\langle\cdot\rangle_{L_0}$ is the average over the $n$ replica spins with the RS weight $e^{L_0}$.

The condition that the first-order term vanishes for any $\eta$ satisfying the constraint \eqref{eq:Dconstr} is that the coefficient is equal to a constant independent of $d$. This constant plays the role of a Lagrange multiplier, and determining the multiplier by summing over $d$, we obtain
\begin{equation}
Q(d)=\big\langle X_{ab}(d)\big\rangle_{L_0}-\frac1q.
\label{eq:Dsaddle}
\end{equation}
As $n\to0$, $\langle X_{ab}(d)\rangle_{L_0}=E_z[\pi_2(d)]$, and the $d=0$ component is nothing but Eq.~\eqref{eq:sadq1} in RS. The term $-1/q$ results from the treatment of the constraint by the Lagrange multiplier. Similarly, we obtain Eq.~\eqref{eq:rhoiswc} for $\epsilon$.

\subsection{Hessian}\label{app:d4}

Writing the quadratic form of $n\beta f$, the sign-reversed form of Eq.~\eqref{eq:D1}, as $\delta^2\!F$, we have
\begin{equation}
\begin{split}
\delta^2\!F={}&\frac12\sum_{a,b}\sum_{c,c'}\epsilon_a(c)\,\epsilon_b(c')\\
&\times\Big[q\Kz\,\delta_{ab}\delta_{cc'}-(q\Kz)^2\langle Y_a(c)Y_b(c')\rangle_{\rm c}\Big]\\
&+\frac12\sum_{a<b}\sum_{a'<b'}\sum_{d,d'}\eta_{ab}(d)\,\eta_{a'b'}(d')\\
&\times\Big[2\theta\,\delta_{(ab)(a'b')}\delta_{dd'}-(2\theta)^2\langle X_{ab}(d)X_{a'b'}(d')\rangle_{\rm c}\Big]\\
&+(\text{cross terms of $\epsilon$ and $\eta$}),
\end{split}
\label{eq:D5}
\end{equation}
where $\langle AB\rangle_{\rm c}\equiv\langle AB\rangle_{L_0}-\langle A\rangle_{L_0}\langle B\rangle_{L_0}$. The stability condition is that $\delta^2\!F$ is positive definite. The coefficient matrix of $\eta$ splits into three types of $q\times q$ matrices according to how the replica pairs $(ab)$ and $(a'b')$ overlap:
\begin{align}
\mathsf P(d,d')&=2\theta\Big[\delta_{dd'}-2\theta\,\langle X_{ab}(d)X_{ab}(d')\rangle_{\rm c}\Big],
\label{eq:DP}\\
\mathsf Q(d,d')&=-(2\theta)^2\,\langle X_{ab}(d)X_{a\gamma}(d')\rangle_{\rm c},
\label{eq:DQ}\\
\mathsf R(d,d')&=-(2\theta)^2\,\langle X_{ab}(d)X_{\gamma\delta}(d')\rangle_{\rm c}.
\label{eq:DR}
\end{align}
Here $\mathsf P$ is for $\{a,b\}=\{a',b'\}$, $\mathsf Q$ for pairs sharing one index with $\gamma\ne a,b$, and $\mathsf R$ for pairs sharing no index with $\gamma,\delta\ne a,b$.

\subsection{Replicon sector}\label{app:d5}

If $d$ is fixed and $\eta_{ab}$ is regarded as a matrix in the replica indices, the components even under $d\to-d$ are symmetric in the replicas and the odd components are antisymmetric, because $\eta_{ba}(d)=\eta_{ab}(-d)$. The longitudinal and anomalous modes form the set of vectors that can be written as $\eta_{ab}=u_a\pm u_b$, and since the RS Hessian commutes with the permutations of replicas, the orthogonal complement of this set is the replicon sector. For the inner product $\sum_{a<b}\eta_{ab}\eta'_{ab}$, we have $\langle\eta,u_a\pm u_b\rangle=\sum_au_a\sum_{b\ne a}\eta_{ab}$, so that the replicon sector is characterized, irrespective of parity, by
\begin{equation}
\sum_{b\,(\ne a)}\eta_{ab}(d)=0\qquad\text{for all }a\text{ and }d.
\label{eq:Drepl}
\end{equation}
This condition and the constraint \eqref{eq:Dconstr} in the space of $d$ are the two conditions that define the replicon sector.

When the Hessian acts on $\eta_{ab}(d)$ in this sector, contributions of type $\mathsf P$ come from $(ab)$ itself, those of type $\mathsf Q$ from $(a\gamma)$ and $(b\gamma)$, and those of type $\mathsf R$ from the other pairs. Carrying out the sums over the replica indices by Eq.~\eqref{eq:Drepl}, we have $\sum_{\gamma\ne a,b}\eta_{a\gamma}(d')=-\eta_{ab}(d')$ and $\sum_{\gamma\ne a,b}\eta_{b\gamma}(d')=-\eta_{ab}(-d')$. Since $\mathsf R$ is even in $d'$, only the part of $\eta$ even in $d'$, which is symmetric in the replica indices, contributes to the sum over the pairs sharing no index, and for this part the sum gives $+\eta_{ab}$. We thus obtain
\begin{equation}
(\mathsf H_{\rm rep}\eta)_{ab}(d)=\sum_{d'}\Big[\mathsf P(d,d')-2\mathsf Q(d,d')+\mathsf R(d,d')\Big]\eta_{ab}(d').
\label{eq:DP2QR}
\end{equation}
The cross terms with $\epsilon$ vanish by Eq.~\eqref{eq:Drepl}, and the replicon sector is closed in $\eta$ alone. However, the term of type $(b\gamma)$, sharing the second index, has a form different from that of type $(a\gamma)$ when the local field is fixed:
\begin{equation}
\begin{split}
\big\langle X_{ab}(d)X_{a\gamma}(d')\big\rangle_{k\mid z}&=\sum_s w_s\,w_{s-d}\,w_{s-d'}=\pi_3(d,d'),\\
\big\langle X_{ab}(d)X_{b\gamma}(d')\big\rangle_{k\mid z}&=\sum_s w_{s+d}\,w_s\,w_{s-d'}.
\end{split}
\label{eq:Qag}
\end{equation}
Since the term of type $(b\gamma)$ is combined with $-\eta_{ab}(-d')$, replacing $d'\to-d''$ and changing the summation index as $s\to-s$ gives the same form as $\pi_3$ for $\tilde w_s\equiv w_{-s}$. For the RS local field, $\{h_c\}$ and $\{h_{-c}\}$ have the same distribution, so that after taking $E_z$ the two terms give the same contribution to the replicon matrix, and Eq.~\eqref{eq:DP2QR} holds without restrictions on the $d$ dependence of $\eta_{ab}(d)$. In $\mathsf P-2\mathsf Q+\mathsf R$, the disconnected parts cancel as $-1+2-1=0$, and
\begin{equation}
\begin{split}
\mathsf P-2\mathsf Q+\mathsf R=2\theta\Big[\delta_{dd'}-2\theta\Big(&
\langle X_{ab}(d)X_{ab}(d')\rangle_{L_0}\\
&-2\langle X_{ab}(d)X_{a\gamma}(d')\rangle_{L_0}\\
&+\langle X_{ab}(d)X_{\gamma\delta}(d')\rangle_{L_0}\Big)\Big].
\end{split}
\label{eq:DPQR2}
\end{equation}
In the SK model, the expression in the square brackets corresponds to $1-\Kt^2(1-2E_z[\tanh^2h]+E_z[\tanh^4h])$, with $h$ defined below Eq.~\eqref{eq:lamAT}.

\subsection{One-site representation as $n\to0$}\label{app:d6}

At the RS saddle point, as $n\to0$, $\langle\cdot\rangle_{L_0}$ reduces to the one-site average with the weights $w_c$ and $E_z$, and the three correlations become $\delta_{dd'}E_z[\pi_2(d)]$, $E_z[\pi_3(d,d')]$, and $E_z[\pi_2(d)\pi_2(d')]$. The third expression is a product inside $E_z$ because the four replicas are independent for the same $z$. Therefore
\begin{equation}
\begin{split}
&\mathsf P-2\mathsf Q+\mathsf R=2\theta\Big[I-2\theta\,\mathcal R\Big],\\
&\mathcal R(d,d')=E_z\Big[\delta_{dd'}\pi_2(d)-2\pi_3(d,d')+\pi_2(d)\pi_2(d')\Big],
\end{split}
\label{eq:DK}
\end{equation}
which is Eq.~\eqref{eq:replicon}. The Hessian in the replicon sector acts on the replica indices as the identity and on the color difference $d$ as a $q\times q$ matrix. The eigenvectors can therefore be chosen as $\eta_{ab}(d)=u_{ab}\,v(d)$ with $u_{ab}$ satisfying $\sum_{b\ne a}u_{ab}=0$, and $v$ belongs to the $(q-1)$-dimensional subspace satisfying
\begin{equation}
\sum_dv(d)=0.
\label{eq:vconstraint}
\end{equation}
We call this subspace the zero-sum subspace. From $\sum_{d'}\pi_3(d,d')=\pi_2(d)$ and $\sum_{d'}\pi_2(d')=1$, we have $\sum_{d'}\mathcal R(d,d')=0$, and the uniform direction is an eigenvector with zero eigenvalue. The stability condition is that $I-2\theta\mathcal R$ is positive definite on the zero-sum subspace, i.e., $1-2\theta\lambda_{\max}(\mathcal R)>0$, and since $2\theta=q\Kt^2$, we obtain Eq.~\eqref{eq:lamAT}.

The stability condition for the longitudinal modes consisting of $\epsilon$ and $\eta$ uniform over all replicas reduces, within the color-symmetric ansatz, to the conditions on the second derivatives of the RS free energy with respect to $m$ and $Q$. This is an eigenvalue problem in the longitudinal sector including the multiplicity of replica pairs. Since we have not evaluated this sector in the present paper, we only state ``replicon stable'' in the main text.

\subsection{Reduction to $q=2$}\label{app:dq2}
For $q=2$, with $h=(h_0-h_1)/2$ and $u=\tanh h$, we have $w_{0,1}=(1\pm u)/2$, and the zero-sum subspace is one-dimensional, spanned by $v=(1,-1)/\sqrt2$. From $\pi_2(0)=\frac{1+u^2}{2}$, $\pi_3(0,0)=1-3w_0w_1$, and $\pi_3(1,1)=\pi_3(0,1)=w_0w_1=\frac{1-u^2}{4}$, we have $v^{\rm T}\mathcal Rv=\frac12E_z[(1-u^2)^2]$. Inserting this into Eq.~\eqref{eq:lamAT} gives $\lambda_{\rm AT}=1-\Kt^2E_z[\mathrm{sech}^4h]$. The RS local field given below Eq.~\eqref{eq:RS} leads to $h=\Kz m+\Kt\sqrt Q\,z$ with the standard normal variable $z=(z_0-z_1)/\sqrt2$, and the stationarity conditions in RS given below Eq.~\eqref{eq:FMsplit}, $qE_z[w_0]=1+(q-1)m$ and $E_z[S_2]=\frac1q+\frac{q-1}{q}Q$, become $m=E_z[\tanh h]$ and $Q=E_z[\tanh^2h]$. The condition $\lambda_{\rm AT}>0$ therefore coincides exactly with the AT condition of the SK model. This also confirms the coefficient $q\Kt^2$.

\subsection{Innermost replicon of the 1RSB solution}\label{app:d9}

We perform the same calculation for pairs of replicas within the same block $\mathcal B$. With the 1RSB weights, as $n\to0$, the average over the replicas within the same block reduces to $\langle\cdot\rangle_x$, and that between blocks to $E_z$. The condition for the replicon sector is $\sum_{b\in\mathcal B,\,b\ne a}\eta_{ab}(d)=0$, and all replicas appearing in $\mathsf P$, $\mathsf Q$, and $\mathsf R$ lie in the same block, so that
\begin{equation}
\mathcal R_1(d,d')=E_z\Big\langle\delta_{dd'}\pi_2(d)-2\pi_3(d,d')+\pi_2(d)\pi_2(d')\Big\rangle_x,
\end{equation}
which gives Eq.~\eqref{eq:lamG}. For $q_0\to q_1$, $\langle\cdot\rangle_x$ becomes trivial, and Eq.~\eqref{eq:DK} is recovered.

\subsection{Three types of eigenvalues}\label{app:dbranch}

Since $\pi_2$, $\pi_3$, and their products are invariant under a common shift of the colors $c\to c+a$, $\mathcal R$ can be computed with the mixture distribution in which the special color is chosen uniformly from the $q$ colors, and this distribution is invariant under all permutations of the colors. Then $\mathcal R(d_1,d_2)$ is determined only by the coincidences among $0$, $d_1$, and $d_2$ and the relation between $d_1$ and $d_2$. For color differences with $d\ne-d$, which include all $d\ne0$ for odd $q$, $\mathcal R$ takes only the five kinds of values
\begin{equation}
\begin{gathered}
\mathcal R(0,0)=A,\qquad
\mathcal R(0,d)=\mathcal R(d,0)=-\frac{A}{q-1}\quad(d\ne0),\\
\mathcal R(d,d)=B,\qquad
\mathcal R(d,-d)=D\quad(d\ne-d),\\
\mathcal R(d,e)=C\quad(d,e\ne0,\ e\ne\pm d),
\end{gathered}
\label{eq:Rstruct}
\end{equation}
where $A=E_z[S_2-2S_3+S_2^2]$, and $\mathcal R(0,d)$ is determined from $\mathcal R\bm1=0$.

For even $q$, the color difference $d=q/2$ satisfies $d=-d$, and $\mathcal R(q/2,q/2)$ takes a value different from $B$. To evaluate it, we write $c_4=E(w_i^2w_j^2)$, $d_4=E(w_i^2w_jw_k)$, and $e_4=E(w_iw_jw_kw_l)$ for mutually distinct colors $i$, $j$, $k$, and $l$. These are averages over the mixture distribution and do not depend on the choice of the colors. Counting the coincidences of the colors in the products of the weights, we obtain
\begin{equation}
\begin{split}
E[\pi_2(d)^2]&=\begin{cases}
q\,[c_4+2d_4+(q-3)e_4]&(d\ne-d),\\
q\,[2c_4+(q-2)e_4]&(d=q/2),
\end{cases}\\
E[\pi_2(d)\pi_2(e)]&=q\,[4d_4+(q-4)e_4]\quad(e\ne\pm d),
\end{split}
\label{eq:pi2moments}
\end{equation}
for $d,e\ne0$. The averages of $\pi_2(d)$ and $\pi_3(d,d)$ are the same for $d=q/2$ as for the other $d\ne0$, so that $\mathcal R(q/2,q/2)-B=q(c_4-2d_4+e_4)$ by the first equation. Since $\pi_3(d,-d)$ and $\pi_3(d,e)$ with $e\ne\pm d$ have the same average, $D-C$ is also equal to $q(c_4-2d_4+e_4)$. We therefore have $\mathcal R(q/2,q/2)=B+D-C$.

It follows that, for both odd and even $q$, the block with $d\ne0$ can be written as $(B-C)I+(D-C)\Pi+CJ$, where $\Pi$ is the exchange $d\to-d$ and $J$ is the matrix with all elements equal to $1$. For even $q$, $\Pi$ leaves $d=q/2$ unchanged, and the diagonal element at $d=q/2$ is $B+D-C$, as required. The eigenvalues in the zero-sum subspace are therefore as follows: (1) $r_{\rm odd}=B-D$ for the odd vectors with $v(0)=0$ and $v(-d)=-v(d)$; (2) $r_{{\rm even}\perp}=B+D-2C$ for the vectors with $v(0)=0$, $v(-d)=v(d)$, and $\sum_{d\ne0}v(d)=0$; and (3) $r_{\mathsf s}=\frac{q}{q-1}A$ in the direction of $\mathsf s(d)$, with degeneracy $1$. The degeneracies of (1) and (2) are $(q-1)/2$ and $(q-3)/2$ for odd $q$, and both are $(q-2)/2$ for even $q$. The replicon eigenvalues are $\lambda=1-q\Kt^2r$. The matrix $\mathcal R$ itself does not commute with cyclic shifts of $d$. At $\mathrm M$ for $q=5$, the elements of the commutator are at most $0.047$. Therefore this classification follows not from cyclic symmetry but from the structure described above.

The ordering of the eigenvalues is shown as follows. Using $\sum_cw_c=1$ to raise the lower moments to fourth order, we obtain
\begin{equation}
\begin{split}
r_{\mathsf s}&=q^2\big[2c_4+(q-2)d_4\big],\\
r_{\rm odd}&=q^2\big[3d_4+(q-3)e_4\big],\\
r_{{\rm even}\perp}&=r_{\rm odd}+2q\,(c_4-2d_4+e_4).
\end{split}
\end{equation}
These expressions reproduce the numerical values in the main text to all digits at $\mathrm M$ for $q=5$. From $c_4-2d_4+e_4=\frac14E[(w_i-w_j)^2(w_k-w_l)^2]\ge0$ and $d_4-e_4=\frac12E[w_iw_j(w_k-w_l)^2]\ge0$, we have $r_{{\rm even}\perp}\ge r_{\rm odd}$ and $r_{\mathsf s}-r_{{\rm even}\perp}=q(q-1)[2(c_4-2d_4+e_4)+q(d_4-e_4)]\ge0$, i.e., $\lambda_{\mathsf s}\le\lambda_{{\rm even}\perp}\le\lambda_{\rm odd}$ for any integer $q\ge4$. For $q=3$, there are no even modes orthogonal to $\mathsf s$, and $r_{\mathsf s}-r_{\rm odd}=18(c_4-d_4)\ge0$. For $q=2$, the zero-sum subspace is one-dimensional. Therefore $r_{\mathsf s}$ is the largest eigenvalue of $\mathcal R$ in the zero-sum subspace, i.e., $\lambda_{\mathsf s}$ is the smallest replicon eigenvalue, for any integer $q$. The same holds for $\mathcal R_1$ of the color-symmetric 1RSB-SG branch, for which $\langle\cdot\rangle_x$ is included in the average $E$. Numerically, the eigenvalues of $I-q\Kt_s^2\mathcal R$ at $\mathrm M$ are $0.0351$, $0.4818$ (twofold), and $0.5088$ (twofold) for $q=6$, and $0.0778$, $0.662$ (threefold), and $0.697$ (threefold) for $q=8$, in agreement with this ordering and the degeneracies. These results concern the families of local fields of RS-FM and color-symmetric 1RSB-SG, and do not cover general longitudinal modes, other 1RSB sectors, or color-asymmetric solutions.

For the local field of RS-FM on the NL, the eigenvalue in the direction of $\mathsf s$ is equal to the derivative of $\mu(\Lambda)$ in Eq.~\eqref{eq:mudef}. Indeed, the right-hand side of Eq.~\eqref{eq:muprimeB} is $\frac{q}{q-1}A$ with $A$ given below Eq.~\eqref{eq:Rstruct}, which is $r_{\mathsf s}$. We therefore have
\begin{equation}
\mu'(\Lambda)=r_{\mathsf s},\qquad
\lambda_{\mathsf s}=1-q\Kt^2\mu'(\Lambda).
\label{eq:muprime}
\end{equation}
At $\mathrm M$, $1-q\Kt_s^2\mu'(\Lambda_{\rm M})$ obtained from the numerical derivative of $\mu$ is $0.0132754$ for $q=5$ and $0.0571494$ for $q=7$, in agreement with $\lambda_{\mathsf s}(\mathrm M)$ obtained from the replicon matrix. Equation \eqref{eq:Gq1M} in the main text uses Eq.~\eqref{eq:muprime}.

\subsection{Relation to the literature and a check for $q=3$}\label{app:dlit}

The stability of the RS solution and of the PM phase of the Potts glass was treated by Elderfield and Sherrington \cite{Elderfield1983} and by Erzan and Lage \cite{ErzanLage1983}. The mixed phase was studied by Lage and Erzan \cite{LageErzan1983}, and the case including ferromagnetism by Elderfield and Sherrington \cite{Elderfield1983b} by a perturbative expansion near the multicritical point. We could not find in these references the $q\times q$ replicon matrix including color-asymmetric local fields given in closed form for general $q$ and temperature. The derivation in the present Appendix covers such fields if their distribution is invariant under the reversal $c\to-c$, as is the case for the RS-FM branch. For the innermost replicon of 1RSB, Luchinskaya and Tareeva \cite{Lutchinskaia1992} gave the eigenvalues of the stability matrix for $q=3$ by representing the Potts spins with quadrupole operators, and Gribova, Ryzhov, and Tareyeva \cite{Gribova2003} evaluated them at all temperatures. The vicinity of the transition temperature $T_c$ was treated perturbatively by GKS \cite{Gross1985} and by Cwilich and Kirkpatrick \cite{Cwilich1989}. It should be noted that $T_G$ of De Santis \textit{et al.} \cite{DeSantis1995} is the dynamical transition temperature, which corresponds to $T_d$ in the present paper and is different from $T_{\rm G}$ in the present paper, i.e., $T_2$ of GKS.

We applied the replicon matrix \eqref{eq:lamG} of the 1RSB solution to the SG sector for $q=3$ and compared the results with those of Gribova \textit{et al.} By the correspondence in Sec.~\ref{sec:conv}, this is the same problem as for the conventional Potts glass with $q=3$. Our $T$ corresponds to $1/2$ of their $kT/J$, their overlap $v$ to $2q_1$, and their breakpoint $m$ to $x$. The point that they reported as the point of instability corresponds to $T/T_c=0.2$ in the present paper, where $T_c$ is the temperature of the continuous transition for $q=3$. There, our solution has $q_1=0.921682$ and $x=0.149607$, i.e., $v=1.84336$, reproducing their $v_c=1.84$ and $m_c=0.15$. Their replicon expression, $\lambda_5=4-2t^2[8-4v+r_4-2t_3]$ in their Eq.~(13), is analytically identical on the stationary solution to the eigenvalue in the direction of $\mathsf s$ of the replicon matrix of this Appendix. Indeed, denoting the three probabilities in the quadrupole representation by $w_0$ and $w_\pm$, and setting $a\equiv1-3w_0$ and $b\equiv w_+-w_-$, we have $a^2+3b^2=6S_2-2$, $-a^3+9ab^2=36S_3-36S_2+8$, and $(a^2+3b^2)^2=36S_2^2-24S_2+4$. Using the stationarity condition $v=3\langle S_2\rangle_x-1$, we obtain $8-4v+r_4-2t_3=36\langle S_2-2S_3+S_2^2\rangle_x$, and with $t=\Kt/2$, $\lambda_5/4=1-\frac92\Kt^2\langle S_2-2S_3+S_2^2\rangle_x=\lambda_{\mathsf s}$.

\begin{table}[tb]
\caption{The 1RSB solution in the SG sector for $q=3$ and the eigenvalue in the direction of $\mathsf s$ of the innermost replicon. On the stationary solution, it coincides with $\lambda_5/4$ of Eq.~(13) of Gribova \textit{et al.}}
\label{tab:q3check}
\begin{ruledtabular}
\begin{tabular}{cccr}
$T/T_c$ & $q_1$ & $x$ & $\lambda_{\mathsf s}=\lambda_5/4$\\
\hline
0.98 & 0.037531 & 0.466301 & $+0.0000295$\\
0.95 & 0.088815 & 0.437810 & $-0.000413$\\
0.90 & 0.168631 & 0.412033 & $-0.003045$\\
0.80 & 0.317946 & 0.383995 & $-0.015623$\\
0.60 & 0.581153 & 0.334140 & $-0.078679$\\
0.40 & 0.784723 & 0.259513 & $-0.250983$\\
0.20 & 0.921682 & 0.149607 & $-0.872054$\\
\end{tabular}
\end{ruledtabular}
\end{table}

On the other hand, the temperatures at which the eigenvalue vanishes do not agree. For the color-symmetric 1RSB branch for $q=3$ that we followed, $\lambda_{\mathsf s}$ is positive in a narrow temperature range just below $T_c$, vanishes at $T/T_c\simeq0.973564$, and is negative at lower temperatures. The solution at the zero has $q_1\simeq0.048891$ and $x\simeq0.458667$. Table~\ref{tab:q3check} shows the values at each temperature. Just below $T_c$, with $\tau\equiv1-T/T_c$, $\lambda_{\mathsf s}/\tau^2$ is $0.350$, $0.435$, and $0.466$ for $\tau=0.005$, $0.002$, and $0.001$, respectively, approaching the coefficient $1/2$ as $\tau\to0$ obtained from Eq.~(5) of Jani\v{s} and Kl\'{\i}\v{c} \cite{Janis2011}. For $q=3$, the odd modes never become unstable first; their eigenvalue at the zero of $\lambda_{\mathsf s}$ is about $0.086$. The stability of the 1RSB solution just below $T_c$ is consistent with that found by GKS and with the analysis of Jani\v{s} and Kl\'{\i}\v{c} that 1RSB is locally stable near the transition point, but the temperature $T/T_c\simeq0.9736$ at which $\lambda_{\mathsf s}$ vanishes does not agree with the point of instability $T/T_c\simeq0.2$ reported by Gribova \textit{et al.} Their expression $\lambda_5$, evaluated with the same solution as theirs at $T/T_c\simeq0.2$, does not vanish, as seen in Table~\ref{tab:q3check}, and we have not identified the origin of the difference.

\section{Correspondence with the conventional Potts glass and the limit of large $q$}\label{app:conv}

In this Appendix, we summarize the known results used in Secs.~\ref{sec:conv} and \ref{sec:largeq} in the notation of the present paper.

\subsection{Coincidence of the free energies in the spin glass phase}\label{app:j1}

The covariance of the disorder is $\av{\delta\varepsilon(d)\delta\varepsilon(d')}=\frac{\Jt^2}{Nq^2}\mathsf S(d-d')$ in Eq.~\eqref{eq:cov} for the Potts gauge glass, and $\frac{J_1^2}{Nq^2}\mathsf S(d)\mathsf S(d')$ for the conventional model, from $\varepsilon^{\rm C}(d)=-\frac{J_{ij}}{q}\mathsf S(d)$. Using the identity $\sum_r\mathsf S(x-r)\mathsf S(y-r)=q\,\mathsf S(x-y)$, the quadratic form off the replica diagonal is proportional to $\frac1q\sum_r[q\,Q_{ab}(r)]^2$, written in terms of the $(q-1)$-component quantity $\frac1N\sum_i\mathsf S(t^{ab}_i-r)=q\,Q_{ab}(r)$, for the Potts gauge glass, and to $\frac{1}{q^2}\sum_{r,s}(Q^{rs}_{ab})^2$, written in terms of
\begin{equation}
Q^{rs}_{ab}\equiv\frac1N\sum_i\mathsf S\big(k^a_i-r\big)\mathsf S\big(k^b_i-s\big)
\label{eq:Qrsdef}
\end{equation}
for the conventional model. The coefficients of proportionality are the same for $\Jt=J_1$. The quantity $Q^{rs}_{ab}$ has $(q-1)^2$ components. Under the diagonal ansatz for the conventional model,
\begin{equation}
Q^{rs}_{ab}=q_{ab}\,\mathsf S(r-s),
\label{eq:diagansatz}
\end{equation}
and the color-symmetric ansatz \eqref{eq:sym} for the Potts gauge glass, for which $q\,Q_{ab}(d)=Q_{ab}\,\mathsf S(d)$, both expressions are equal to $(q-1)q_{ab}^2$ if we set $q_{ab}=Q_{ab}$, by $\sum_d\mathsf S(d)^2=q(q-1)$, and the two coincide. The one-replica terms give the same constant in the two models for $m=0$, because the parts depending on the configuration vanish, as shown in Appendix~\ref{app:j2}. Therefore, with $\Jt=J_1$, the free energies coincide for $m=0$. For $m\ne0$, the one-replica term of the conventional model has the induced term \eqref{eq:J0eff} in addition to the correspondence $\Jz\leftrightarrow J_0^{\rm C}$. For solutions with magnetization, an outer-product component $(q\rho(r)-1)(q\rho(s)-1)$ appears in $Q^{rs}_{ab}$ of the conventional model, which is not proportional to $q_{ab}\mathsf S(r-s)$.

\subsection{Replica-diagonal terms and induced ferromagnetism}\label{app:j2}

The contribution per bond of the terms with $a=b$ in Eq.~\eqref{eq:Zn} is a constant $\frac{\beta^2(q-1)\Jt^2}{2Nq^2}n$ for the Potts gauge glass by Eq.~\eqref{eq:diagcov}. For the conventional model, $\mathsf S(d)^2=q(q-2)\delta_{d,0}+1$ gives $\frac{\beta^2J_1^2}{2Nq^2}\sum_a[q(q-2)\delta_{d^a,0}+1]$, and a ferromagnetic interaction proportional to $\delta_{d^a,0}$ is induced by the disorder. Combined with the mean term $\frac{\beta J_0^{\rm C}}{N}\delta_{d^a,0}$, this gives Eq.~\eqref{eq:J0eff}. For $m=0$, $\sum_{(ij)}\delta_{k_ik_j}=N^2/(2q)$, so that this contribution is $N\beta^2J_1^2(q-1)/(4q^2)$ per replica to leading order in $N$, which coincides with the constant of the Potts gauge glass for $\Jt=J_1$. In the literature in which the Hamiltonian is normalized by $q\delta_{k_ik_j}-1$, the corresponding induced term does not contain the factor $1/q$.

\subsection{Extreme-value statistics for large $q$}\label{app:j3}

For large $q$, the variance of the local field, $\Lambda_1=q\Kt^2q_1=\bar K^2q_1\ln q$, diverges in proportion to $\ln q$, and $\Zone=\sum_ce^{\sqrt{\Lambda_1}y_c}$ becomes a sum of $q$ independent log-normal variables. By the same extreme-value statistics as in the REM \cite{Derrida1981,Gross1984,Gross1985}, for fixed $\Lambda_1/\ln q$ and $0<x\le1$, the leading term, with $o(\ln q)$ omitted, is divided into three regions,
\begin{equation}
\frac1x\ln E_y[\Zone^x]\simeq
\begin{cases}
\ln q+\dfrac{\Lambda_1}{2} & (\Lambda_1<2\ln q),\\[3mm]
\sqrt{2\Lambda_1\ln q} & (2\ln q<\Lambda_1<2\ln q/x^2),\\[3mm]
\dfrac{\ln q}{x}+\dfrac{x\Lambda_1}{2} & (\Lambda_1>2\ln q/x^2).
\end{cases}
\label{eq:branchcond}
\end{equation}
The first border is where the typical $\Zone$ begins to be dominated by its largest term, and the second border is where the contribution of rare configurations exceeds the typical value. At $x=1$, the intermediate region disappears, consistently with the exact result $E_y[\Zone]=qe^{\Lambda_1/2}$. Equation \eqref{eq:REMres} is obtained by inserting the expression of the third region into Eq.~\eqref{eq:SGf}, and since $x^{*2}\Lambda_1=4\ln q>2\ln q$ at the stationary point, the use of this region is justified.

\subsection{Phase diagram for large $q$ and comparison with the literature}\label{app:j4}

On the ferromagnetic side, Eq.~(3.11) of NS gives $-\beta f_{\rm FM}=\frac{\bar K_0}{2}\ln q$. Equating this with Eq.~\eqref{eq:REMsg}, we find that the FM--SG boundary is the vertical line $\bar j_0=2$, and the PM--FM boundary is $\bar K_0=2+\bar K^2/2$ in Eq.~(3.13) of NS. The intersection of the PM--SG, PM--FM, and FM--SG boundaries, $(\bar K,\bar K_0)=(2,4)$, lies on the NL $\bar K_0=\bar K^2$, and NS themselves noted that this point lies on the line where the model can be solved exactly. With the inclusion of 1RSB, this point becomes the triple point.

Goldschmidt \cite{Goldschmidt1989} showed that the version of the Potts gauge glass with $p$-body interactions,
\begin{equation}
\mathcal H=-\sum_{(i_1\cdots i_p)}\sum_{r}
J^{(r)}_{i_1\cdots i_p}\,\lambda_{i_1}^{\,r}\cdots\lambda_{i_p}^{\,r},
\label{eq:GSpspin}
\end{equation}
reduces exactly to the REM in the infinite-range case as $p\to\infty$, where $p$ is the number of spins in an interaction. Goldschmidt obtained
\begin{equation}
\begin{split}
&-\beta f=\ln q+\frac{(q-1)}{4}\,\beta^2J_{\rm G}^2\ \ (T>T_c),\\
&T_c=\frac{J_{\rm G}}{2}\sqrt{\frac{q-1}{\ln q}},\qquad
f\big|_{T<T_c}=-J_{\rm G}\sqrt{(q-1)\ln q},
\end{split}
\label{eq:GSrem}
\end{equation}
where $J_{\rm G}$ is the magnitude of randomness. Under the identification $\beta J_{\rm G}\leftrightarrow\Kt$, these coincide simultaneously with the paramagnetic free energy \eqref{eq:x1slice} of the present paper, the zero $\Kt_{S=0}$ of the paramagnetic entropy in Eq.~\eqref{eq:sPM}, and the leading term $\bar K\ln q$ of the low-temperature SG free energy in Eq.~\eqref{eq:REMsg}.

Section~5.5 of Ref.~\cite{Nishimori2001} gives the phase diagram of the $p\to\infty$ limit of the Ising $p$-spin model with a ferromagnetic bias $j_0$:
\begin{equation}
\begin{split}
&-\beta f_{\rm SG}=\frac{\beta^2J^2}{4}x+\frac{\ln 2}{x},\qquad
f_{\rm F}=-j_0,\\
&\text{SG--F:}\ \ j_0=J\sqrt{\ln 2}\ \ \text{(vertical)},\\
&\text{P--F:}\ \ j_0=\frac{J^2}{4T}+T\ln 2 .
\end{split}
\label{eq:bookREM}
\end{equation}
The triple point lies on the NL $\beta J^2=2j_0$. The correspondence with the results of the present paper for large $q$,
\begin{equation}
\ln 2\ \longleftrightarrow\ \ln q,\quad
\beta J\ \longleftrightarrow\ \bar K\sqrt{\ln q},\quad
\beta j_0\ \longleftrightarrow\ \frac{\bar K_0}{2}\ln q,
\label{eq:bookdict}
\end{equation}
is complete, including the 1RSB free energy, both boundaries, the triple point, and the NL. The replacement $\ln 2\to\ln q$ reflects the change of the number of configurations from $2^N$ to $q^N$.

\subsection{Recalculation in RS and the model of Yamaguchi}\label{app:j5}

NS \cite{Nishimori1983} reported $\bar K_c\simeq3.65$ in the RS analysis for large $q$. If Eq.~\eqref{eq:branchcond} is applied directly to the RS free energy with $m=0$, equating the value of the branch with $Q\ne0$, for which the second line of Eq.~\eqref{eq:branchcond} applies and the stationarity condition is $\bar K\sqrt Q\,(1-Q)=\sqrt2$, to the PM value $1+\bar K^2/4$ gives $Q_c=1/2$, $\bar K_c=4$, and the RS triple point $(\bar j_0,\bar T)=(5/2,1/4)$. The branch with $Q\ne0$ exists only for $\bar K\ge\sqrt{27/2}\simeq3.674$, where $Q=1/3$. We have not identified the origin of the difference from the value of NS, but the qualitative conclusion that the RS triple point is not on the NL and returns to $(2,1/2)$ in 1RSB remains unchanged.

Yamaguchi \cite{Yamaguchi2015} showed by an RS mean-field calculation for the discrete version that the multicritical point lies on the NL, and compared this with the fact that the RS coexistence point for large $q$ deviates from the NL in the Gaussian version of NS. However, the model of Yamaguchi has finite connectivity, with each bond present with probability $\xi/N$, and is not the same limit as the dense fully connected Gaussian model of the present paper. In addition, the condition for the multicritical point used by Yamaguchi is the linear instability of PM, which differs from the coexistence condition of the nontrivial branch for the discontinuous transition with $q>4$. What Eq.~\eqref{eq:identity} of the present paper shows is that a nontrivial coexistence point is obtained on the NL in the color-symmetric 1RSB calculation for the dense Gaussian version. To attribute the difference between the results of NS and Yamaguchi solely to the failure of RS, a study with the same connectivity, distribution, and approximation for the models would be needed.

\section{Potts version of the theory of temperature chaos}\label{app:chaos}

In this Appendix, we summarize the construction and the equations used in Sec.~\ref{sec:chaos}. Appendices~\ref{app:h1} and \ref{app:h2} rewrite the constructions of Nishimori \cite{Nishimori2024} and NOO \cite{Nishimori2025a,Note1} for the Ising case in terms of the $\mathbb Z_q$ gauge transformation \eqref{eq:gauge}, and contain no new content. What changes for Potts spins are the following three points: the magnetization and the overlap become vectors on $\mathbb Z_q$, the exchange of the two inverse temperatures is accompanied by the reversal $d\to-d$ of the components, and the indicator $D_Q$ including all Fourier components is needed to judge the concentration of the overlap at zero. Appendix~\ref{app:h3} summarizes the properties of the indicator $D_Q$ of the concentration at zero and the assumptions used in the argument of NOO on the phase diagram. Appendices~\ref{app:h5} and \ref{app:h6} treat the two-temperature replica action and its reduction to matched pairs, Appendix~\ref{app:h6b} the equal-temperature limit, Appendix~\ref{app:h7} the results for finite $q$, and Appendix~\ref{app:h8} the limitations of the two-temperature calculation.

\subsection{Distributions of disorder and the model with correlated disorder}\label{app:h1}

For $\mathcal H$ in Eq.~\eqref{eq:H}, we write
\begin{equation}
\begin{split}
B_J(k)&\equiv-\mathcal H(k)=\frac1q\sum_{(ij)}\sum_{r=1}^{q-1}J^{(r)}_{ij}\omega^{r(k_i-k_j)},\\
Z_J(\beta)&\equiv\sum_{k\in\mathbb Z_q^N}e^{\beta B_J(k)}.
\end{split}
\label{eq:chaosBZ}
\end{equation}
In this Appendix, we write the inverse temperatures as $\beta$, $b$, and $\gamma$, following NOO. In the units of Eq.~\eqref{eq:unit}, $\beta=\Kt$. Under the gauge transformation $k_i\to k_i+g_i$ and $J^{(r)}_{ij}\to(J^g)^{(r)}_{ij}=J^{(r)}_{ij}\omega^{-r(g_i-g_j)}$, we have $B_{J^g}(k+g)=B_J(k)$ and $Z_{J^g}(\beta)=Z_J(\beta)$. As the gauge-invariant reference distribution, we take the Gaussian distribution with zero mean obtained by setting $J_0=0$ in Eq.~\eqref{eq:gauss},
\begin{equation}
\mathcal P_0\{J\}\equiv\prod_{(ij)}\mathcal P\{J^{(r)}_{ij}\}\Big|_{J_0=0},
\qquad J^2=\frac{\Jt^2}{N}.
\label{eq:base-gauss}
\end{equation}
Denoting the configuration with all sites in color $0$ by $\bm 0$ and setting $C_N(\gamma)\equiv\int\dd J\,\mathcal P_0\{J\}\,e^{\gamma B_J(\bm 0)}$, we define the distributions of disorder of the model with independent disorder and of the NOO-type model with correlated disorder as
\begin{align}
\mathcal P^{\rm ind}_\gamma\{J\}&=\frac{\mathcal P_0\{J\}}{C_N(\gamma)}\,e^{\gamma B_J(\bm 0)},
\label{eq:iid}\\
\mathcal P^{\rm corr}_{b,\gamma}\{J\}&=\frac{\mathcal P_0\{J\}}{C_N(\gamma)}\,
e^{bB_J(\bm 0)}\,\frac{Z_J(\gamma)}{Z_J(b)}.
\label{eq:correlated}
\end{align}
Averaging over the $q^N$ gauge transformations gives $C_N(\gamma)=q^{-N}\int\dd J\,\mathcal P_0\{J\}\,Z_J(\gamma)$ by $\sum_ge^{bB_J(-g)}=Z_J(b)$, and Eq.~\eqref{eq:correlated} is normalized for finite $N$. For $b=\gamma$, the model with independent disorder is recovered. If $B_J(\bm 0)$ in Eq.~\eqref{eq:iid} is added to the exponent of each bond and the square is completed, the mean is shifted to $J_0=\gamma J^2/q$. The model with independent disorder is therefore the Gaussian distribution \eqref{eq:gauss} with
\begin{equation}
\gamma=\frac{q\Jz}{\Jt^2},
\label{eq:nl-match}
\end{equation}
and its Nishimori condition $\beta=\gamma$ coincides with $\Kt=j_0$ in Eq.~\eqref{eq:NL}. We write the disorder averages with these distributions as $\avb{A}^{\rm ind}_\gamma$ and $\avb{A}^{\rm corr}_{b,\gamma}$. The average $\avb{A}^{\rm ind}_{j_0}$ is equal to $\av{A}$ in the main text. For gauge-invariant $A$, the same gauge average gives
\begin{equation}
\avb{A}^{\rm corr}_{b,\gamma}
=\frac{1}{q^NC_N(\gamma)}\int\dd J\,\mathcal P_0\{J\}\,Z_J(\gamma)\,A
=\avb{A}^{\rm ind}_\gamma.
\label{eq:gauge-average}
\end{equation}
The quantity $A$ can include the free energy, the internal energy, and thermal averages of bounded functions of the two-temperature overlap for a fixed sample.

\subsection{Distribution identity}\label{app:h2}

For a configuration $k$ and a pair of configurations $(k,\ell)$, we write Eqs.~\eqref{eq:rhodef} and \eqref{eq:Pdef} as functions of the configurations,
\begin{equation}
\begin{split}
m(c;k)&\equiv\frac1N\sum_i\Big(\delta_{k_i,c}-\frac1q\Big),\\
Q(d;k,\ell)&\equiv\frac1N\sum_i\Big(\delta_{k_i-\ell_i,d}-\frac1q\Big)
\end{split}
\label{eq:MR}
\end{equation}
with $c,d\in\mathbb Z_q$. The distribution of the magnetization vector $\bm m$ at inverse temperature $\beta$ in the model with correlated disorder \eqref{eq:correlated} coincides with the distribution of the color-difference overlap $\bm Q$ of two configurations drawn independently, for the same disorder sample of the model with independent disorder \eqref{eq:iid}, from the Boltzmann distributions at inverse temperatures $\beta$ and $b$:
\begin{equation}
P^{\rm corr}_m(\bm u\mid\beta,b,\gamma)
=P^{\rm ind}_Q(\bm u\mid\beta,b;\gamma).
\label{eq:chaos-identity}
\end{equation}
The proof is the same as in NOO. In the average of the left-hand side for a bounded test function $F$, we replace $J\to J^g$ and $k\to k+g$ and average over $g$. The quantities $\mathcal P_0$ and $Z_J$ are invariant, and $B_{J^g}(\bm 0)=B_J(-g)$ and $B_{J^g}(k+g)=B_J(k)$. What is newly needed for Potts spins is only $m(d;k+g)=Q(d;k,-g)$. Setting $\ell=-g$, the average of the left-hand side becomes
\begin{equation}
\begin{split}
&\frac{1}{q^NC_N(\gamma)}\int\dd J\,\mathcal P_0\{J\}\,Z_J(\gamma)\\
&\quad\times\sum_{k,\ell}\frac{e^{\beta B_J(k)+bB_J(\ell)}}{Z_J(\beta)Z_J(b)}F(\bm Q(k,\ell)).
\end{split}
\end{equation}
The part $\sum_{k,\ell}$ is the two-temperature thermal average \eqref{eq:twotempavg} and is gauge invariant, so that, by Eq.~\eqref{eq:gauge-average}, this is equal to $\avb{\langle F(\bm Q)\rangle_{\beta,b}}^{\rm ind}_\gamma$. If the two inverse temperatures are exchanged, the reversal of the components $d\to-d$ appears by $Q(d;\ell,k)=Q(-d;k,\ell)$. For $q=2$, this reversal disappears. The derivation of Eqs.~\eqref{eq:gauge-average} and \eqref{eq:chaos-identity} uses neither the spatial dimension, the order of the transition, nor the number of steps of RSB.

\subsection{Concentration of the overlap at zero and the argument on the phase diagram}\label{app:h3}

\subsubsection{Properties of $D_Q$ and the concentration at zero}\label{app:h3dq}

If $P(d)$ denotes the fraction of sites at which the color difference of the two configurations is $d$, then $Q(d)=P(d)-\frac1q$, and
\begin{equation}
\sum_dQ(d)^2=\sum_dP(d)^2-\frac1q.
\label{eq:sumQ2P}
\end{equation}
From $P(d)\ge0$, we have $\sum_dP(d)^2\le(\sum_dP(d))^2=1$, with equality only when $P(d)=\delta_{d,d_0}$ for some $d_0$, i.e., when $k_i-\ell_i\equiv d_0$ at all sites. Therefore
\begin{equation}
0\le D_Q=\frac{q}{q-1}\Big(\sum_dP(d)^2-\frac1q\Big)\le1,
\label{eq:DQrange}
\end{equation}
and $D_Q=0$ is equivalent to $Q(d)=0$ for all $d$, and $D_Q=1$ to the equality of the color differences of the two configurations at all sites. The condition $D_Q=0$ only states that the distribution of color differences is uniform and does not imply that the two configurations are mutually independent. For example, for $q=5$ and a configuration $k$ with equal numbers of sites of each color, if we set $\ell_i\equiv2k_i\pmod5$, then $\ell$ is completely determined by $k$, but the distribution of the color differences $k_i-\ell_i\equiv-k_i$ is uniform and $D_Q=0$. What we call the concentration of the overlap at zero in the present paper is a property of the color-difference overlap. Each component is bounded as
\begin{equation}
Q(d)^2\le\sum_{d'}Q(d')^2=\frac{q-1}{q}\,D_Q.
\label{eq:Qcomp}
\end{equation}
Since $\widehat P^{(r)}\equiv\sum_dP(d)\omega^{rd}$ is equal to $Q^{(r)}$ for $r\ne0$, the two expressions in Eq.~\eqref{eq:DRchaos} coincide by Parseval's identity. Since $D_Q$ is determined only by the color differences $k_i-\ell_i$, it is invariant under local gauge transformations common to the two configurations. It is also invariant under a global color shift of only one of the configurations, because such a shift only permutes the components cyclically as $Q(d)\to Q(d-g)$. For $q=2$, $\frac1N\sum_i\sigma_i\tau_i=P(0)-P(1)=2Q(0)$ and $Q(1)=-Q(0)$, so that $D_Q=4Q(0)^2$ is the square of the Ising overlap.

Setting $C_{\gamma,N}(\Kt_1,\Kt_2)\equiv\avb{\langle D_Q\rangle_{\Kt_1,\Kt_2}}^{\rm ind}_\gamma$ and $C_\gamma\equiv\lim_{N\to\infty}C_{\gamma,N}$, and assuming that the limit exists, we have
\begin{equation}
C_\gamma(\Kt_1,\Kt_2)=0
\quad\Longleftrightarrow\quad
P^{\rm ind}_Q\Longrightarrow\delta_{\bm 0},
\label{eq:chaos-definition}
\end{equation}
where the right-hand side is the concentration of the overlap at zero. The implication from left to right follows from Markov's inequality ${\rm Prob}(D_Q>\epsilon)\le C_{\gamma,N}/\epsilon$ and Eq.~\eqref{eq:Qcomp}, and that from right to left from $D_Q\le1$. To call it temperature chaos within the SG phase, one checks that both temperatures belong to the same SG phase and that $C_\gamma(\Kt_a,\Kt_a)>0$.

\subsubsection{Restriction to the plane of independent disorder and the argument of NOO on the phase diagram}\label{app:h3noo}
If the second moment of Eq.~\eqref{eq:chaos-identity} is restricted to the plane of independent disorder $b=\gamma$, we have
\begin{equation}
\avb{\langle D_m\rangle_\beta}^{\rm ind}_\gamma=C_{\gamma,N}(\beta,\gamma),
\label{eq:original-plane}
\end{equation}
where $D_m\equiv\frac{q}{q-1}\sum_cm(c)^2$. One of the two temperatures on the right-hand side is the temperature $T=1/\gamma$ on the NL with the same bias. In the SG phase, the left-hand side vanishes as $N\to\infty$, so that the overlap concentrates at zero for the pair of an arbitrary temperature in the SG phase and the temperature on the NL with the same bias. If the point on the NL is in the FM phase, this only states that the overlap of configurations in the FM and SG phases vanishes, and does not prove that both temperatures are in the SG phase. It is the argument of NOO on the phase diagram that gives ``at least one pair of distinct temperatures within the SG phase,'' which does not follow from a single identity alone.

The line of reasoning of NOO on the phase diagram is as follows. We fix $\gamma$ and consider the model with correlated disorder in the cross section with $b$ and the temperature as coordinates. By Eq.~\eqref{eq:chaos-identity}, whether, at a point $(\beta,b)$ of this cross section, the distribution of the magnetization vector concentrates at zero is the same as whether the color-difference overlap of configurations at inverse temperatures $\beta$ and $b$ in the model with independent disorder with bias $\gamma$ concentrates at zero. Gauge-invariant quantities do not depend on $b$ by Eq.~\eqref{eq:gauge-average}, so that phase boundaries determined by singularities of gauge-invariant quantities, such as the boundary between the paramagnetic and ordered phases, do not depend on $b$ in this cross section. NOO derived that the boundary of the FM phase of the model with correlated disorder does not depend on $\beta$, from the fact that the overlap of configurations at two inverse temperatures does not concentrate at zero in the absence of temperature chaos. Since the model with independent disorder corresponds to the plane $b=\gamma$, its FM--SG boundary is the intersection of this plane with the above boundary surface and is not reentrant.

This argument makes the following assumptions on the phase diagram. First, each phase is determined as an equilibrium phase in the thermodynamic limit, and the limits of the distributions of the magnetization vector and of the overlap exist. Second, the model with independent disorder has an SG phase at finite temperature. Third, the assumption of the absence of temperature chaos is applied to two temperatures of the model with independent disorder with the same bias $\gamma$. Fourth, for biases beyond the multicritical point, the boundary of the region with nonzero magnetization remains, down to low temperatures, on the surface that bounds this region for smaller biases.

The argument of NOO is incomplete in the fourth assumption. If the FM--SG boundary of the model with independent disorder is reentrant, the boundary of the region with nonzero magnetization can bend at the vertical line extending downward from the multicritical point, and the plane $b=\gamma$ then only touches this region on the line. With this possibility taken into account, the contrapositive needs the additional condition that this vertical line is not a singular line in the SG phase \cite{Note1}.

This additional condition is satisfied in the present model, in which the multicritical point is the triple point $\mathrm M$. Since $m=0$ in the SG phase, its free energy does not depend on $j_0$ (Sec.~\ref{sec:curvature}), so that no singularity arises in the SG phase as $j_0$ is varied at fixed temperature. Just below $\mathrm M$, an infinitesimal uniform field does not induce a finite magnetization because the FM branch has a higher free energy, and the response to the field remains finite because it tends to that of the PM phase, whose transition to the FM phase is of first order for $q>4$.

The temperature pair for which the overlap concentrates at zero in the contrapositive \eqref{eq:NOOcontra} also consists of two temperatures with the same bias. The argument uses no property specific to the Ising model, and the four assumptions, with the fourth one corrected as described above, take the same form for the Potts gauge glass. What the mean-field calculation of the present paper provides is the existence of the SG phase and the shape of the FM--SG boundary, under the premise that the solutions of the replica method represent equilibrium phases.

\subsection{Two-temperature replica action}\label{app:h5}

From this subsection through Appendix~\ref{app:h6b}, we derive the equations in Sec.~\ref{sec:chaosaction}. In this subsection, we derive the two-temperature replica action and the replica representation of the overlap distribution, and extract the contribution of a single equilibrium cluster at one temperature. Appendix~\ref{app:h6} treats the action of matched pairs and the stationarity conditions, and Appendix~\ref{app:h6b} the equal-temperature limit.

\subsubsection{General two-temperature replica action}
For the same disorder sample, we introduce $n_1$ replicas $k^a$ at inverse temperature $\Kt_1$ and $n_2$ replicas $\ell^\alpha$ at $\Kt_2$. We label all $n_1+n_2$ replicas consecutively by $A$, and denote the inverse temperature of replica $A$ by $\Kt_A$, which is either $\Kt_1$ or $\Kt_2$. For the partition functions $Z_J(\Kt_1)$ and $Z_J(\Kt_2)$ of the whole system, we have
\begin{equation}
\begin{split}
\av{Z_J(\Kt_1)^{n_1}Z_J(\Kt_2)^{n_2}}
&=\int\dd J\,\mathcal P\{J\}\\
&\quad\times\Tr\exp\Big[\sum_{(ij)}\sum_{r=1}^{q-1}J^{(r)}_{ij}\,\mathcal A^{(r)}_{ij}\Big],\\
\mathcal A^{(r)}_{ij}&=\frac1q\sum_A\Kt_A\,\omega^{r(k^A_i-k^A_j)},
\end{split}
\label{eq:Z2rep}
\end{equation}
where $\Tr$ here is the sum over the configurations of all replicas. The Gaussian integral over each bond can be carried out independently, giving
\begin{equation}
\begin{split}
&\av{Z_J(\Kt_1)^{n_1}Z_J(\Kt_2)^{n_2}}\\
&\quad=\Tr\exp\sum_{(ij)}\Big[J_0\sum_r\mathcal A^{(r)}_{ij}
+\frac{J^2}{2}\sum_r\mathcal A^{(r)}_{ij}\mathcal A^{(q-r)}_{ij}\Big].
\end{split}
\label{eq:afterJ}
\end{equation}
Using $\mathsf S(d)=\sum_{r=1}^{q-1}\omega^{rd}$ and $t^{AB}_i\equiv k^A_i-k^B_i$, we have
\begin{equation}
\begin{split}
\sum_r\mathcal A^{(r)}_{ij}&=\frac1q\sum_A\Kt_A\,\mathsf S\big(k^A_i-k^A_j\big),\\
\sum_r\mathcal A^{(r)}_{ij}\mathcal A^{(q-r)}_{ij}
&=\frac1{q^2}\sum_{A,B}\Kt_A\Kt_B\,\mathsf S\big(t^{AB}_i-t^{AB}_j\big),
\end{split}
\label{eq:Asum}
\end{equation}
and, if the frequency of the value $d$ of a site variable $t_i$ is written as $\frac1q+Q_t(d)$, Eqs.~\eqref{eq:bondcount} and \eqref{eq:Psq} give, for finite $N$,
\begin{equation}
\sum_{(ij)}\mathsf S(t_i-t_j)=\frac{qN^2}{2}\sum_dQ_t(d)^2-\frac{(q-1)N}{2}.
\label{eq:Sbond}
\end{equation}
Inserting these into Eq.~\eqref{eq:afterJ} with $J_0=qj_0/N$ and $J^2=q^2/N$ in the units of Eq.~\eqref{eq:unit}, we obtain
\begin{equation}
\begin{split}
&\av{Z_J(\Kt_1)^{n_1}Z_J(\Kt_2)^{n_2}}\\
&\quad=e^{c_N}\,\Tr\exp\Big[N\Big(\frac{q-1}{4}\sum_A\Kt_A^2\\
&\qquad+\frac{q}{4}\sum_{A\ne B}\Kt_A\Kt_B\sum_dQ_{AB}(d)^2\\
&\qquad+\frac{qj_0}{2}\sum_A\Kt_A\sum_cm_A(c)^2\Big)\Big],
\end{split}
\label{eq:expbeforeOP}
\end{equation}
which holds exactly for finite $N$. The factor $e^{c_N}$ is a factor of $O(1)$ independent of the configurations and cancels in normalized averages. The quantity $Q_{AB}(d)$ is the color-difference overlap of replicas $A$ and $B$, and $m_A(c)$ is the magnetization vector of replica $A$, obtained by applying Eq.~\eqref{eq:MR} to each replica. The overlap $Q_{AB}$ is $q_{ab}(d)$ or $r_{\alpha\beta}(d)$ for the same temperature and the cross overlap $s_{a\alpha}(d)$ for different temperatures.

We check the origin of each term in Eq.~\eqref{eq:expbeforeOP}. The first term comes from the terms with $A=B$ in the second relation of Eq.~\eqref{eq:Asum}. In this case, $t^{AA}_i=0$ and $\mathsf S(0)=q-1$, so that it is a constant independent of the configurations. The terms with $A\ne B$ give the square of the overlap within a temperature for the same temperature and the square of the cross overlap for different temperatures. Since the replicas $k^a$ at temperature 1 and $\ell^\alpha$ at temperature 2 are different variables, the cross terms have no diagonal components corresponding to $A=B$, and all $n_1n_2$ pairs $(a,\alpha)$ contribute as overlap terms. The last term is the contribution of the ferromagnetic bias, coming from the first relation of Eq.~\eqref{eq:Asum}.

\subsubsection{Promotion to variational variables}
The quantities $Q_{AB}(d)$ and $m_A(c)$ in Eq.~\eqref{eq:expbeforeOP} are still functions of the configurations. To make them independent variational variables, we insert, for each pair $A<B$ and each $d$,
\begin{equation}
1=N\int\dd Q_{AB}(d)\;\delta\Big(NQ_{AB}(d)-\sum_i\Big(\delta_{k^A_i-k^B_i,\,d}-\frac1q\Big)\Big),
\nonumber
\end{equation}
and similar expressions for $m_A(c)$ for each $A$ and $c$. Since $Q_{BA}(d)=Q_{AB}(-d)$, we rewrite $\sum_{A\ne B}$ in Eq.~\eqref{eq:expbeforeOP} as $2\sum_{A<B}$. Introducing the conjugate variables $\lambda^Q_{AB}(d)$ and $\lambda^m_A(c)$ through the Fourier representation of the delta functions, the whole exponent is proportional to $N$ and can be evaluated by the saddle-point method. Differentiating the expression in the parentheses of Eq.~\eqref{eq:expbeforeOP} with respect to $Q_{AB}(d)$ and $m_A(c)$, the conjugate variables at the saddle point are
\begin{equation}
\begin{gathered}
\lambda^Q_{AB}(d)=q\,\Kt_A\Kt_B\,Q_{AB}(d)\quad(A<B),\\
\lambda^m_A(c)=qj_0\,\Kt_A\,m_A(c).
\end{gathered}
\label{eq:conjsaddle}
\end{equation}
The trace over the spins factorizes over sites, and the terms containing the conjugate variables give $\ln\Tr e^{L}$ per site. The terms $-\frac1q$ vanish because $\sum_dQ_{AB}(d)=0$ and $\sum_cm_A(c)=0$. At the same time, the subtracted terms $-N\sum\lambda^QQ-N\sum\lambda^mm$ subtract twice the polynomial part through Eq.~\eqref{eq:conjsaddle}, so that the signs of the squared terms of the overlaps and the magnetization are reversed. The replica action per site is thus
\begin{align}
\mathcal G={}&\frac{q-1}{4}\sum_A\Kt_A^2
-\frac{qj_0}{2}\sum_A\Kt_A\sum_cm_A(c)^2\nonumber\\*
&-\frac q4\sum_{A\ne B}\Kt_A\Kt_B\sum_dQ_{AB}(d)^2
+\ln\Tr\,e^{L},
\label{eq:two-temp-action}\\
L={}&qj_0\sum_A\Kt_A\,m_A(k^A)\nonumber\\*
&+\frac q2\sum_{A\ne B}\Kt_A\Kt_B\,Q_{AB}(k^A-k^B),
\label{eq:two-temp-local}
\end{align}
where $\Tr$ here is the sum over the colors of all replicas at a site. This is the one-temperature action \eqref{eq:general} with the replacements $\Kt^2\to\Kt_A\Kt_B$ and $\Kz\to j_0\Kt_A$. The quantity $\mathcal G$ is unrelated to $G$ in Eq.~\eqref{eq:EfactorG}.

\subsubsection{SG sector and the color-symmetric ansatz}
We introduce the same color-symmetric ansatz as in Sec.~\ref{sec:sym}, $m_A(c)=m_A\,\ee c$ and $Q_{AB}(d)=Q_{AB}\,\ee d$. By $\sum_d\ee d^2=\frac{q-1}{q}$, we have $\frac q4\sum_dQ_{AB}(d)^2=\frac{q-1}{4}Q_{AB}^2$, and by Eq.~\eqref{eq:Sdictionary}, $Q_{AB}(k^A-k^B)=Q_{AB}\big(\delta_{k^Ak^B}-\frac1q\big)=\frac{q-1}{q}Q_{AB}\,\mathsf S_{AB}$. If we take the SG sector $m_A=0$ at both temperatures, the terms containing $j_0$ vanish irrespective of the values of the cross overlaps. Denoting the amplitudes within the temperatures by $q_{ab}$ and $r_{\alpha\beta}$ and the amplitudes of the cross overlaps by $s_{a\alpha}$, we obtain
\begin{align}
\mathcal G={}&\frac{q-1}{4}\big(n_1\Kt_1^2+n_2\Kt_2^2\big)
-\frac{q-1}{4}\Big(\Kt_1^2\sum_{a\ne b}q_{ab}^2\nonumber\\*
&+\Kt_2^2\sum_{\alpha\ne\beta}r_{\alpha\beta}^2
+2\Kt_1\Kt_2\sum_{a,\alpha}s_{a\alpha}^2\Big)+\ln\Tr\,e^{L'},
\label{eq:G2T}\\
L'={}&\frac{(q-1)\Kt_1^2}{2}\sum_{a\ne b}q_{ab}\,\mathsf S_{ab}
+\frac{(q-1)\Kt_2^2}{2}\sum_{\alpha\ne\beta}r_{\alpha\beta}\,\mathsf S_{\alpha\beta}\nonumber\\*
&+(q-1)\Kt_1\Kt_2\sum_{a,\alpha}s_{a\alpha}\,\mathsf S_{a\alpha},
\label{eq:Xi2T}
\end{align}
which are Eqs.~\eqref{eq:G2Tmain} and \eqref{eq:Xi2Tmain} of the main text. The sums within the temperatures, $\sum_{a\ne b}$ and $\sum_{\alpha\ne\beta}$, count the pairs $(a,b)$ and $(b,a)$ separately. In $\sum_{A\ne B}$, the pairs between the temperatures appear twice, as $(a,\alpha)$ and $(\alpha,a)$, so that, if written with $\sum_{a,\alpha}$ counting each pair once, the coefficient of the cross-overlap term is twice that of the terms within the temperatures. The stationarity conditions take the form $q_{ab}=\langle\mathsf S_{ab}\rangle_{L'}$ and so on, the same form as $q_{ab}=\langle\sigma^a\sigma^b\rangle$ in the Ising case.

\subsubsection{Replica representation of the overlap distribution}
The two-temperature overlap distribution is
\begin{equation}
\begin{split}
P_{2,N}(\bm\zeta;\Kt_1,\Kt_2,\gamma)
&=\Big[\sum_{k,\ell}\frac{e^{\Kt_1B_J(k)}}{Z_J(\Kt_1)}\frac{e^{\Kt_2B_J(\ell)}}{Z_J(\Kt_2)}\\
&\qquad\times\delta\big(\bm\zeta-\bm Q(k,\ell)\big)\Big]^{\rm ind}_\gamma\\
&=P^{\rm ind}_Q(\bm\zeta\mid\Kt_1,\Kt_2;\gamma).
\end{split}
\label{eq:P2def}
\end{equation}
Removing the denominators $1/Z_J(\Kt_i)$ by $\lim_{n_i\to0}Z_J(\Kt_i)^{n_i-1}$, the right-hand side is represented by the same $n_1+n_2$ replicas as in Eq.~\eqref{eq:Z2rep}. The argument of the delta function becomes the cross overlap $\bm s_{11}$ of a specific pair, for example $(a,\alpha)=(1,1)$. Since the replica labels are arbitrary, we may average over all $n_1n_2$ pairs, and Eq.~\eqref{eq:P2repmain} follows.

\subsubsection{Independent equilibrium clusters}
Before introducing matched pairs, we restrict ourselves to one temperature, introduce the 1RSB structure, and extract the contribution of a single independent equilibrium cluster. This is the usual 1RSB calculation, but we show the steps for comparison with matched pairs in Appendix~\ref{app:h6}. Setting $s_{a\alpha}=0$, the two temperatures decouple completely, and the action with only the $n_1$ replicas at temperature 1 is
\begin{equation}
\begin{split}
\mathcal G_1={}&\frac{q-1}{4}n_1\Kt_1^2
-\frac{q-1}{4}\Kt_1^2\sum_{a\ne b}q_{ab}^2\\
&+\ln\Tr\exp\Big[\frac{(q-1)\Kt_1^2}{2}\sum_{a\ne b}q_{ab}\,\mathsf S_{ab}\Big].
\end{split}
\label{eq:G1T}
\end{equation}
As the 1RSB ansatz in the SG sector, we divide the $n_1$ replicas into $n_1/x$ blocks of size $x$ and set
\begin{equation}
q_{ab}=
\begin{cases}
q_1 & (a\ne b\ \text{in the same block}),\\[2pt]
q_0=0 & (\text{different blocks}).
\end{cases}
\label{eq:1RSBansatz}
\end{equation}
In the polynomial part, since $\sum_{a\ne b}$ counts the pairs $(a,b)$ and $(b,a)$ separately, each block gives $x(x-1)$ terms, and there are $n_1/x$ blocks, so that
\begin{equation}
\sum_{a\ne b}q_{ab}^2=\frac{n_1}{x}\cdot x(x-1)\cdot q_1^2=n_1(x-1)q_1^2.
\label{eq:polyblock}
\end{equation}
In the exponent, if $N^{(B)}_c$ denotes the number of replicas in block $B$ taking color $c$, then $\sum_{a\ne b\in B}\delta_{k^ak^b}=\sum_c(N^{(B)}_c)^2-x$, and completing the square with $\sum_cN^{(B)}_c=x$, we have
\begin{equation}
\begin{split}
\sum_{a\ne b\in B}\mathsf S_{ab}
&=\frac{q\sum_c(N^{(B)}_c)^2-qx-x(x-1)}{q-1}\\
&=\frac{q}{q-1}\sum_c\Big(N^{(B)}_c-\frac xq\Big)^2-x.
\end{split}
\nonumber
\end{equation}
Therefore
\begin{equation}
\begin{split}
&\frac{(q-1)\Kt_1^2}{2}\sum_{a\ne b}q_{ab}\,\mathsf S_{ab}\\
&\quad=\sum_B\Big[\frac{\Lambda_1}{2}\sum_c\Big(N^{(B)}_c-\frac xq\Big)^2
-\frac{(q-1)\Kt_1^2q_1x}{2}\Big],
\end{split}
\label{eq:Lam1}
\end{equation}
with $\Lambda_1=q\Kt_1^2q_1$. The variance $\Lambda_1$ appears naturally at this stage as the coefficient of the conjugate field. We linearize this quadratic form with the Gaussian field with zero sum over the colors constructed from independent standard normal variables $y_c$ for each color,
\begin{equation}
\begin{gathered}
h_c=\sqrt{\Lambda_1}\,(y_c-\bar y),\quad \bar y=\frac1q\sum_cy_c,\\
E_h[h_ch_d]=\Lambda_1\Big(\delta_{cd}-\frac1q\Big).
\end{gathered}
\label{eq:zerosumfield}
\end{equation}
We call this field satisfying $\sum_ch_c=0$ the zero-sum Gaussian field, or simply the zero-sum field. Since $\sum_ch_cN_c=\sqrt{\Lambda_1}\sum_cy_c(N_c-\frac xq)$, we have
\begin{equation}
E_h\Big[e^{\sum_ch_cN_c}\Big]
=\exp\Big[\frac{\Lambda_1}{2}\sum_c\Big(N_c-\frac xq\Big)^2\Big].
\label{eq:HSzs}
\end{equation}
Since $q_0=0$, different blocks are not coupled, and it is sufficient to introduce an independent field $h$ for each block. Since $e^{\sum_ch_cN_c}=\prod_{a\in B}e^{h_{k^a}}$ is a product over replicas, carrying out the sum over the color of each replica factorizes the one-site trace completely over blocks, and we obtain
\begin{equation}
\begin{split}
&\Tr\exp\Big[\cdots\Big]
=\prod_B\Big[e^{-(q-1)\Kt_1^2q_1x/2}\,E_h\big[\Zone(h)^x\big]\Big]\\
&\quad\equiv\big(I_1(x)\big)^{n_1/x},\qquad
\Zone(h)=\sum_ce^{h_c}.
\end{split}
\label{eq:blockfact}
\end{equation}
Inserting Eqs.~\eqref{eq:polyblock} and \eqref{eq:blockfact} into Eq.~\eqref{eq:G1T}, $\mathcal G_1$ separates into a term proportional to $n_1$ and a term proportional to the number of blocks $n_1/x$,
\begin{equation}
\begin{split}
&\mathcal G_1=\frac{q-1}{4}n_1\Kt_1^2+\frac{n_1}{x}\,g_1(x),\\
&g_1(x)=-\frac{q-1}{4}\Kt_1^2x(x-1)q_1^2+\ln I_1(x).
\end{split}
\label{eq:potts-single-block}
\end{equation}
The quantity $g_1(x)$ is the contribution to the replica action of a single 1RSB cluster at temperature 1. As $n_1\to0$, $\varphi=\frac{q-1}{4}\Kt_1^2+g_1(x)/x$ coincides with Eq.~\eqref{eq:main} for $m=q_0=0$. The independent and identically distributed field $h'_c=\sqrt{\Lambda_1}\,y_c$ in Eq.~\eqref{eq:main} is the sum of the zero-sum field and the common component $\sqrt{\Lambda_1}\bar y$. The common component is independent of the zero-sum field and has variance $\Lambda_1/q$, and $\Zone(h')=e^{\sqrt{\Lambda_1}\bar y}\Zone(h)$, so that the conversion
\begin{equation}
\ln E^{\rm iid}\big[\Zone^{\,x}\big]=\ln E^{\rm zs}\big[\Zone^{\,x}\big]+\frac{x^2\Kt_1^2q_1}{2}
\label{eq:field-convention}
\end{equation}
holds. The choice of the field only changes how the constant terms and $\ln E$ are divided, and the free energy is the same. The weights within a state, $w_c=e^{h_c}/\Zone(h)$, are not changed by the common component, so that averages of functions of $w_c$ are the same whichever field is used.

The quantity $g_2(x)$ at temperature 2 is obtained by the replacements $\Kt_1\to\Kt_2$ and $q_1\to r_1$. We denote the solutions of the one-temperature 1RSB equations $\partial\varphi/\partial q_1=\partial\varphi/\partial x=0$ by $(q_1,x_1)$ at temperature 1 and $(r_1,x_2)$ at temperature 2, and call them the equilibrium values. A block carrying these values is called an equilibrium cluster. The equilibrium values are determined independently at each temperature before the matched pairs are varied. In what follows, $g_1(x_1)$ and $g_2(x_2)$ always denote $g_i$ at these equilibrium values.

\subsection{Reduction to matched pairs and stationarity conditions}\label{app:h6}

\subsubsection{Construction of matched pairs}
A matched pair is a pair of a block $B_1$ consisting of $\tilde x_1$ replicas at temperature 1 and a block $B_2$ consisting of $\tilde x_2$ replicas at temperature 2. We form $k$ such pairs, and the remaining blocks stay as unmatched equilibrium clusters. By the interior of a pair, we mean the set of $\tilde x_1+\tilde x_2$ replicas belonging to one pair. Extending the one-temperature 1RSB ansatz \eqref{eq:1RSBansatz}, we divide all replicas into unmatched blocks and pairs of blocks, and set inside a pair
\begin{equation}
\begin{gathered}
q_{ab}=\tilde q_1\ (a\ne b\in B_1),\qquad
r_{\alpha\beta}=\tilde r_1\ (\alpha\ne\beta\in B_2),\\
s_{a\alpha}=s_1\ (a\in B_1,\ \alpha\in B_2).
\end{gathered}
\label{eq:scalar-ansatz}
\end{equation}
All overlaps with replicas outside the pair are set to zero, i.e., $q_0=r_0=0$, and the cross overlaps with replicas outside the pair also vanish. The tildes indicate variational variables defined only inside a pair, and their values generally differ from the equilibrium values $(q_1,x_1)$ and $(r_1,x_2)$ of the unmatched blocks. We also allow the block sizes to satisfy $\tilde x_1\ne x_1$, $\tilde x_2\ne x_2$, and $\tilde x_1\ne\tilde x_2$, and vary all five quantities inside a pair, $(\tilde q_1,\tilde x_1;\,\tilde r_1,\tilde x_2;\,s_1)$.

\subsubsection{Example of the overlap matrix}
The structure is most transparent in the $(n_1+n_2)\times(n_1+n_2)$ overlap matrix. This matrix consists of the upper-left $n_1\times n_1$ part with $q_{ab}$ between the replicas at temperature 1, the lower-right $n_2\times n_2$ part with $r_{\alpha\beta}$ between the replicas at temperature 2, the upper-right $n_1\times n_2$ part with the cross overlaps $s_{a\alpha}$, and its transpose in the lower-left part. Each element is the amplitude of the overlap vector of color differences. For example, the value at the position of $q_{ab}$ represents the vector $q_{ab}\,\ee d$. Compared with the one-temperature 1RSB matrix, the new information is which elements of the cross-overlap part are nonzero, which determines which blocks form pairs.

As an example, we take $n_1=n_2=6$, all block sizes equal to 3, and $k=1$. We divide the replicas at temperature 1 into $B_1=\{k^1,k^2,k^3\}$ and $B_1'=\{k^4,k^5,k^6\}$ and those at temperature 2 into $B_2=\{\ell^1,\ell^2,\ell^3\}$ and $B_2'=\{\ell^4,\ell^5,\ell^6\}$. Pairing $B_1$ with $B_2$ gives the overlap matrix
{\setlength{\arraycolsep}{2.0pt}
\begin{equation}
\left(\begin{array}{ccc|ccc||ccc|ccc}
0&\tilde q_1&\tilde q_1&&&&s_1&s_1&s_1&&&\\
\tilde q_1&0&\tilde q_1&&0&&s_1&s_1&s_1&&0&\\
\tilde q_1&\tilde q_1&0&&&&s_1&s_1&s_1&&&\\ \hline
&&&0&q_1&q_1&&&&&&\\
&0&&q_1&0&q_1&&0&&&0&\\
&&&q_1&q_1&0&&&&&&\\ \hline\hline
s_1&s_1&s_1&&&&0&\tilde r_1&\tilde r_1&&&\\
s_1&s_1&s_1&&0&&\tilde r_1&0&\tilde r_1&&0&\\
s_1&s_1&s_1&&&&\tilde r_1&\tilde r_1&0&&&\\ \hline
&&&&&&&&&0&r_1&r_1\\
&0&&&0&&&0&&r_1&0&r_1\\
&&&&&&&&&r_1&r_1&0
\end{array}\right),
\label{eq:examplemat}
\end{equation}}
which is the same as Eq.~\eqref{eq:examplematmain} in the main text. Blank entries are zero, and the double lines separate the parts of temperatures 1 and 2. This matrix is read as follows.
\begin{itemize}
\item In the upper-left part, the interior of $B_1$ forms a pair and has the overlap $\tilde q_1$, the interior of $B_1'$ is unmatched and keeps the equilibrium value $q_1$, and the overlap between the two blocks is $q_0=0$. The lower-right part is analogous, with $\tilde r_1$, $r_1$, and $r_0=0$.
\item In the cross-overlap part, only the $\tilde x_1\tilde x_2$ elements in $B_1\times B_2$ are $s_1$, and all others vanish. There is no diagonal zero in this block because $k^1$ and $\ell^1$ are different replicas. This is the matrix representation of the absence of diagonal components in the cross term of Eq.~\eqref{eq:expbeforeOP}.
\item The diagonal zeros are symbols indicating that self-overlaps do not enter the action, corresponding to the restriction $a\ne b$ in the sums within a temperature.
\end{itemize}
The block sizes have been chosen equal for illustration. In general, we allow $\tilde x_1\ne x_1$, $\tilde x_2\ne x_2$, and $\tilde x_1\ne\tilde x_2$.

An unmatched block is a block such as $B_1'$ or $B_2'$ in this example, for which the corresponding row or column of the cross-overlap part vanishes identically, i.e., a block without a partner. Since it is not constrained to correspond to a state at the other temperature, both its internal overlap and its block size remain at the one-temperature equilibrium values, and $g_1(x_1)$ and $g_2(x_2)$ of Appendix~\ref{app:h5} are the contributions of one such block. In contrast, $B_1$ is constrained to have a partner at the other temperature, so that the selection of states is biased, and the internal overlap and the block size shift to $\tilde q_1\ne q_1$ and $\tilde x_1\ne x_1$.

Which block is paired with which is arbitrary, and pairings related by permutations of the replica labels have the same action. Their number enters only as a multiplicity. Increasing $k$ corresponds to placing $k$ copies of the block structure of $\tilde q_1$, $\tilde r_1$, and $s_1$ in Eq.~\eqref{eq:examplemat}, so that the action is linear in $k$. The five quantities inside a pair are not given by hand but are determined self-consistently by the stationarity conditions below. In particular, $s_1$ is not chosen by hand. In the replica limit $n_1,n_2\to0$, the number of blocks $n_1/x_1$ itself tends to zero, so that Eq.~\eqref{eq:examplemat} is only a formal illustration, and what remains after analytic continuation is the coefficient linear in $k$.

\subsubsection{Direction of the color difference}
For the color-symmetric ansatz for the color difference, $s_{a\alpha}(d)=s_1\,\ee d$, we have
\begin{equation}
P_{a\alpha}(0)=\frac1q+s_1\frac{q-1}{q},\qquad
P_{a\alpha}(d)=\frac1q-\frac{s_1}{q}\quad(d\ne0),
\label{eq:Pcross}
\end{equation}
and $s_1>0$ represents a pair whose color differences are biased toward $d=0$. In the absence of external fields, each pure state has $q$ copies related by global color shifts. If a state is paired with a copy shifted on the side of temperature 2, the frequency is biased toward $d=g$, and $s_{a\alpha}(d)=s_1(\delta_{d,g}-\frac1q)$. The indicator $D_Q$ does not depend on this shift, but the sum with equal weights over the $q$ color shifts in Eq.~\eqref{eq:P2ansatzmain} is due to this arbitrariness. Negative $s_1$ corresponds to a pair whose color differences avoid $d=0$ and are spread uniformly over the other values, which is a different structure not related by a color shift for $q\ge3$. The present calculation does not examine it and is restricted to the branch followed continuously from the equal-temperature structure with $s_1=q_1>0$.

\subsubsection{Action of a pair}
We restrict Eq.~\eqref{eq:Xi2T} to one pair. With $N^{(1)}_c=\sum_{a\in B_1}\delta_{k^a,c}$ and $N^{(2)}_c=\sum_{\alpha\in B_2}\delta_{\ell^\alpha,c}$ inside the pair, the same calculation as in Eq.~\eqref{eq:Lam1} gives
\begin{equation}
\begin{split}
L'\big|_{\rm pair}
={}&\frac{\tilde\Lambda_1}{2}\sum_c\Big(N^{(1)}_c-\frac{\tilde x_1}{q}\Big)^2\\
&+\frac{\tilde\Lambda_2}{2}\sum_c\Big(N^{(2)}_c-\frac{\tilde x_2}{q}\Big)^2\\
&+\tilde\Lambda_{12}\sum_c\Big(N^{(1)}_c-\frac{\tilde x_1}{q}\Big)\Big(N^{(2)}_c-\frac{\tilde x_2}{q}\Big)\\
&-\frac{q-1}{2}\big(\Kt_1^2\tilde q_1\tilde x_1+\Kt_2^2\tilde r_1\tilde x_2\big),
\end{split}
\label{eq:Xipair}
\end{equation}
where the coefficients are precisely those of the conjugate fields in Eq.~\eqref{eq:Xi2T},
\begin{equation}
\tilde\Lambda_1=q\Kt_1^2\tilde q_1,\qquad
\tilde\Lambda_2=q\Kt_2^2\tilde r_1,\qquad
\tilde\Lambda_{12}=q\Kt_1\Kt_2s_1.
\label{eq:Lamtilde}
\end{equation}
The cross term comes from $\sum_{a\in B_1,\alpha\in B_2}\mathsf S_{a\alpha}=\frac{1}{q-1}\big(q\sum_cN^{(1)}_cN^{(2)}_c-\tilde x_1\tilde x_2\big)$ and produces no constant term. The cross term has no factor $\frac12$ because $\sum_{a,\alpha}$ counts each pair once, whereas $\sum_{a\ne b}$ within a temperature counts each pair twice.

We linearize this quadratic form with two sets of zero-sum Gaussian fields,
\begin{equation}
E_h[h_{ic}h_{jd}]=\tilde\Lambda_{ij}\Big(\delta_{cd}-\frac1q\Big),\quad
(\tilde\Lambda_{ij})=\begin{pmatrix}\tilde\Lambda_1&\tilde\Lambda_{12}\\ \tilde\Lambda_{12}&\tilde\Lambda_2\end{pmatrix}.
\label{eq:potts-covariance}
\end{equation}
Since $\sum_ch_{ic}=0$, we have $\sum_ch_{ic}N^{(i)}_c=\sum_ch_{ic}(N^{(i)}_c-\tilde x_i/q)$, and
\begin{equation}
\begin{split}
E_h&\Big[e^{\sum_c(h_{1c}N^{(1)}_c+h_{2c}N^{(2)}_c)}\Big]\\
&=\exp\Big[\frac12\sum_{i,j=1}^{2}\tilde\Lambda_{ij}\sum_c\Big(N^{(i)}_c-\frac{\tilde x_i}{q}\Big)\Big(N^{(j)}_c-\frac{\tilde x_j}{q}\Big)\Big]
\end{split}
\label{eq:HSpair}
\end{equation}
holds. The exponent on the right-hand side is equal to the first three terms of Eq.~\eqref{eq:Xipair}. This is the extension of Eq.~\eqref{eq:HSzs} to two sets of fields. Using independent zero-sum vectors $\bm z_1$ and $\bm z_2$, we can write
\begin{equation}
\begin{split}
&h_{1c}=\sqrt{\tilde\Lambda_1}\,z_{1c},\qquad
h_{2c}=\sqrt{\tilde\Lambda_2}\Big(\rho\,z_{1c}+\sqrt{1-\rho^2}\,z_{2c}\Big),\\
&\rho=\frac{s_1}{\sqrt{\tilde q_1\tilde r_1}},
\end{split}
\label{eq:rho}
\end{equation}
where $\rho$ is the correlation coefficient between the two sets of fields. The representation by real Gaussian fields requires that the covariance matrix $(\tilde\Lambda_{ij})$ be positive semidefinite, i.e., $|\rho|\le1$.

The meaning of this upper bound becomes clear when the overlaps are written in terms of pure states. Let $\pi^{(1)}_i(c)$ and $\pi^{(2)}_i(c)$ be the probabilities of the colors at site $i$ in the two pure states forming a pair, and set $u^{(j)}_i(c)\equiv\pi^{(j)}_i(c)-\frac1q$. Reading the amplitudes of the color-symmetric ansatz from the component with color difference $d=0$, we have for the replicas inside the pair
\begin{equation}
\begin{gathered}
\tilde q_1=\frac{q}{(q-1)N}\sum_i\sum_cu^{(1)}_i(c)^2,\\
\tilde r_1=\frac{q}{(q-1)N}\sum_i\sum_cu^{(2)}_i(c)^2,\\
s_1=\frac{q}{(q-1)N}\sum_i\sum_cu^{(1)}_i(c)\,u^{(2)}_i(c).
\end{gathered}
\label{eq:overlapPS}
\end{equation}
The sums run over all $N$ sites, and $1/N$ is the normalization per spin, unrelated to the number of pairs. The Cauchy--Schwarz inequality then gives $|s_1|\le\sqrt{\tilde q_1\tilde r_1}$, the same condition as $|\rho|\le1$.

Tracing over the spins inside the pair gives $(\Zone(h_1))^{\tilde x_1}(\Zone(h_2))^{\tilde x_2}$, and the constant term of Eq.~\eqref{eq:Xipair} gives the prefactor, so that the contribution of one pair is
\begin{align}
g_{12}={}&-\frac{q-1}{4}\Big(
\Kt_1^2\tilde x_1(\tilde x_1-1)\tilde q_1^2+\Kt_2^2\tilde x_2(\tilde x_2-1)\tilde r_1^2\nonumber\\*
&+2\Kt_1\Kt_2\tilde x_1\tilde x_2s_1^2\Big)+\ln\tilde I,
\label{eq:potts-paired-action}\\
\tilde I={}&e^{-(q-1)(\Kt_1^2\tilde q_1\tilde x_1+\Kt_2^2\tilde r_1\tilde x_2)/2}\nonumber\\*
&\times E_h\big[\Zone(h_1)^{\tilde x_1}\Zone(h_2)^{\tilde x_2}\big],
\label{eq:Itilde}
\end{align}
which is Eq.~\eqref{eq:g12main} of the main text. The polynomial part is the polynomial term of Eq.~\eqref{eq:G2T} restricted to the interior of the pair, and comes from the numbers of terms within the temperatures, $\tilde x_1(\tilde x_1-1)$ and $\tilde x_2(\tilde x_2-1)$, and the number of terms between the temperatures, $\tilde x_1\tilde x_2$. Within a temperature, the pairs $(a,b)$ and $(b,a)$ are counted separately. Compared with $g_1$ at one temperature, the single set of color fields is replaced by two sets of color fields coupled through the cross overlap. The $q$ components of each set have zero sum, and the number of independent components is $q-1$.

\subsubsection{Action difference}
Since the action is additive over clusters, the action difference can be obtained by keeping only the parts that change when a pair is formed. In the reference case with $k=0$, there are $n_1/x_1$ equilibrium clusters at temperature 1 and $n_2/x_2$ at temperature 2, and the two sets are independent. The part of the action that depends on the clusters is
\begin{equation}
\mathcal G(0)=\frac{n_1}{x_1}g_1(x_1)+\frac{n_2}{x_2}g_2(x_2).
\label{eq:G0}
\end{equation}
When $k$ pairs are formed, the total number $n_1$ of replicas at temperature 1 does not change. Of these, $k\tilde x_1$ belong to pairs, and the remaining $n_1-k\tilde x_1$ belong to equilibrium clusters of size $x_1$. Therefore the number of equilibrium clusters at temperature 1 decreases from $n_1/x_1$ to $(n_1-k\tilde x_1)/x_1$, i.e., by $\tilde x_1/x_1$ per pair. At temperature 2, it similarly decreases by $\tilde x_2/x_2$. Each pair gives $g_{12}$, so that
\begin{equation}
\begin{split}
\mathcal G(k)={}&k\,g_{12}
+\Big(\frac{n_1}{x_1}-k\frac{\tilde x_1}{x_1}\Big)g_1(x_1)\\
&+\Big(\frac{n_2}{x_2}-k\frac{\tilde x_2}{x_2}\Big)g_2(x_2).
\end{split}
\label{eq:Gk}
\end{equation}
Taking the difference, all terms proportional to $n_1$ and $n_2$ cancel, and $\mathcal G(k)-\mathcal G(0)=k\Delta$ with
\begin{equation}
\Delta=g_{12}-\frac{\tilde x_1}{x_1}g_1(x_1)-\frac{\tilde x_2}{x_2}g_2(x_2),
\label{eq:Delta}
\end{equation}
which is Eq.~\eqref{eq:DeltaP} of the main text.

The meaning of the subtraction is simple. Merely adding $g_{12}$ would count the replicas used in the pair twice. Before the pair was formed, those replicas contributed through $g_1$ and $g_2$ as parts of equilibrium clusters, and these contributions must be removed. The factors $\tilde x_i/x_i$ come from the fact that a pair uses $\tilde x_i$ replicas while one equilibrium cluster contains $x_i$ replicas. Therefore $\Delta$ is the change of the action when one pair is formed, relative to the reference case in which the two temperatures are treated independently. The quantity $g_{12}$ alone is only the absolute contribution of one pair, and its sign has no meaning without a reference. Since $\mathcal G(k)-\mathcal G(0)$ is linear in $k$, only the coefficient $\Delta$ matters, and there is no need to specify a particular value of $k$.

\subsubsection{Overlap distribution and the criterion}
According to Eq.~\eqref{eq:P2repmain}, $P_2$ is the histogram of the $n_1n_2$ cross overlaps $\bm s_{a\alpha}$. In the matched-pair ansatz, exactly $k\tilde x_1\tilde x_2$ of the elements of the cross-overlap part of Eq.~\eqref{eq:examplemat} are $s_1$ and all others vanish, so that only two kinds of vectors, $s_1\bm{\mathsf s}$ and $\bm 0$, appear. Including with equal weights the $q$ copies related by global color shifts, we obtain
\begin{equation}
\begin{split}
P_{2,N}(\bm\zeta)\simeq{}&(1-w_{{\rm pair},N})\,\delta(\bm\zeta)
+\frac{w_{{\rm pair},N}}{q}\sum_{g=0}^{q-1}\delta\big(\bm\zeta-s_1\bm{\mathsf s}^{(g)}\big),\\
w_{{\rm pair},N}={}&\lim_{n_1,n_2\to0}\frac{\tilde x_1\tilde x_2}{n_1n_2}\langle k\rangle,
\end{split}
\label{eq:P2ansatz}
\end{equation}
which is Eq.~\eqref{eq:P2ansatzmain} of the main text. Here $k$ is the number of pairs in a particular replica structure, and $\langle k\rangle$ is its average with respect to the sum over $k$ described next. Replica structures with all values of $k$ contribute to $\av{Z_J(\Kt_1)^{n_1}Z_J(\Kt_2)^{n_2}}$, so that $k$ need not be fixed. Since the action is linear in $k$ as in Eq.~\eqref{eq:Gk}, we can write, with $M(k)$ the number of ways of choosing $k$ pairs,
\begin{equation}
\av{Z_J(\Kt_1)^{n_1}Z_J(\Kt_2)^{n_2}}\propto\sum_kM(k)\,e^{Nk\Delta},
\label{eq:ksum}
\end{equation}
where the omitted factor $\exp\{N[\frac{q-1}{4}(n_1\Kt_1^2+n_2\Kt_2^2)+\mathcal G(0)]\}$ does not depend on $k$. The distribution of $k$ is thus weighted by $e^{Nk\Delta}$.

Care is required for $M(k)$. When the five variational variables are fixed, $k=0$ and $1$ are both allowed, and $M(1)\ne0$, we have $\langle k\rangle\simeq[M(1)/M(0)]e^{N\Delta}$ for $\Delta<0$. If $\tilde x_i=x_i$, a pair is formed by choosing one existing equilibrium block at each temperature, so that $M(1)/M(0)=n_1n_2/(x_1x_2)$, the factor $n_1n_2$ cancels, and the prefactor becomes $\tilde x_1\tilde x_2/(x_1x_2)=1$. In the present paper, however, $\tilde x_i\ne x_i$ is allowed and the block sizes are also varied, so that the number of ways of repartitioning the replica labels into blocks of different sizes is needed, and this expression does not hold in general. In an example with integer numbers of replicas, $n_1=n_2=8$, $x_1=x_2=2$, and $\tilde x_1=\tilde x_2=4$, we have $M(1)/M(0)=4$. In repartitions with integer numbers of replicas, the sector with $k=1$ may not even exist. For $n_1=n_2=6$, $x_1=x_2=3$, $\tilde x_1=1$, and $\tilde x_2=2$, only $k=0$ and $3$ are allowed. Furthermore, in the replica limit, the numbers of blocks $n_1/x_1$ and $n_2/x_2$ themselves tend to zero, so that any counting requires the analytic continuation of the combinatorial coefficients $M(k)$. Therefore, we assume the usual saddle-point evaluation and the replica continuation, and write
\begin{equation}
w_{{\rm pair},N}=\exp\{N\Delta^*+o(N)\}
\label{eq:conditionalrate}
\end{equation}
in the case where the coefficient of the sector $k=1$, normalized by $n_1n_2$ after the continuation, is positive and nonzero, its logarithm is $o(N)$, and cancellations with other contributions do not change the leading exponent. This is the basis for interpreting $-\Delta^*>0$ as ``the rate of exponential suppression of the nonzero-overlap peak in this restricted sector,'' and is not a result established by the calculation of the action alone.

We call the case $\Delta^*=0$ in the criterion \eqref{eq:criterionmain} zero cost. If $\Delta^*=0$, a replica structure that pairs pure states at the two temperatures with a finite overlap $s_1^*$ is not exponentially suppressed, and $P_2$ may retain a peak at the position $D_Q=s_1^{*2}$. This is the picture expected in the absence of temperature chaos. If $\Delta^*<0$, the weight of this peak vanishes as $N\to\infty$, and, within the present ansatz, the weight of $P_2$ is concentrated at $\bm\zeta=\bm 0$. However, what $\Delta^*<0$ excludes is only the peak associated with the type of correspondence explored by the matched-pair ansatz. Within the matched-pair ansatz, zero cost is a necessary but not a sufficient condition for the absence of chaos. If $\Delta=0$, all sectors of $k$ in Eq.~\eqref{eq:ksum} have the same exponential weight, and $w_{\rm pair}$ is determined only by the prefactor, which is not guaranteed to be $O(1)$. In the $p$-spin model, the absence of chaos was concluded only by combining $\Delta^*\to0$ as $p\to\infty$ with the exact result for the REM that the nonzero-overlap peak has a weight of $O(1)$ \cite{Derrida2021,Nishimori2026pspin}.

\subsubsection{Stationarity conditions}
The stationarity conditions are obtained by differentiating $\Delta$ with respect to the five variational variables $(\tilde q_1,\tilde r_1,s_1,\tilde x_1,\tilde x_2)$. We define the weighted average with respect to the Gaussian distribution $E_h$ as
\begin{equation}
\begin{gathered}
\langle O\rangle_{12}\equiv
\frac{E_h\big[\mathcal W\,O\big]}{E_h\big[\mathcal W\big]},
\quad
\mathcal W\equiv\Zone(h_1)^{\tilde x_1}\Zone(h_2)^{\tilde x_2},\\
w_{ic}=\frac{e^{h_{ic}}}{\Zone(h_i)}.
\end{gathered}
\label{eq:avgdef12}
\end{equation}
The denominator is $\tilde I$ in Eq.~\eqref{eq:Itilde} with the prefactor removed.

We first consider the overlap variables $(\tilde q_1,\tilde r_1,s_1)$. The Gaussian distribution is specified only by the covariance, and the integrand does not depend explicitly on the overlaps, so that $\ln\tilde I$ depends on them only through the covariance $(\tilde\Lambda_1,\tilde\Lambda_2,\tilde\Lambda_{12})$. For example,
\begin{equation}
\frac{\partial\Delta}{\partial\tilde q_1}
=-\frac{q-1}{2}\Kt_1^2\tilde x_1(\tilde x_1-1)\tilde q_1
+q\Kt_1^2\,\frac{\partial\ln\tilde I}{\partial\tilde\Lambda_1},
\label{eq:chain}
\end{equation}
where the first term is the derivative of the polynomial part, and the factor $q\Kt_1^2$ is $\partial\tilde\Lambda_1/\partial\tilde q_1$. The same applies to $\tilde r_1$ and $s_1$, the latter of which enters through $\tilde\Lambda_{12}$.

The derivatives with respect to the covariance are obtained as follows. We write the components of the fields collectively as $\bm h=(h_I)$ and the covariance as $C_{IJ}=E_h[h_Ih_J]$. If a test function $F$ is written in the Fourier representation $F(\bm h)=\int\dd\bm k\,\hat F(\bm k)\,e^{i\bm k\cdot\bm h}$, then, for Gaussian fields with zero mean, $E_h[e^{i\bm k\cdot\bm h}]=e^{-\bm k^{\mathsf T}C\bm k/2}$, and
\begin{equation}
E_h[F]=\int\dd\bm k\,\hat F(\bm k)\,e^{-\bm k^{\mathsf T}C\bm k/2}.
\label{eq:Ffourier}
\end{equation}
When $C$ depends on a variable $\lambda$, $\partial_\lambda$ brings down $-\frac12\bm k^{\mathsf T}(\partial_\lambda C)\bm k$ into the integrand, and $\partial_I\partial_J$ brings down $(ik_I)(ik_J)=-k_Ik_J$, so that
\begin{equation}
\frac{\partial E_h[F]}{\partial\lambda}=\frac12\sum_{I,J}\frac{\partial C_{IJ}}{\partial\lambda}\,E_h\big[\partial_I\partial_JF\big].
\label{eq:heatgeneral}
\end{equation}
This is the generalization of Eq.~\eqref{eq:heateq} for independent and identically distributed fields. This form holds even if the covariance matrix is degenerate, and can be used directly for the zero-sum fields. The same expression holds for exponentially growing functions such as $\mathcal W$, because the Gaussian distribution decays rapidly. In Eq.~\eqref{eq:potts-covariance}, $\partial C_{1c,1d}/\partial\tilde\Lambda_1=\delta_{cd}-\frac1q$, and the term $-\frac1q$ gives the second term below. The cross covariance appears at the two positions $(1c,2d)$ and $(2d,1c)$, so that there is no factor $\frac12$ in the second relation. We thus obtain the heat equation for the zero-sum Gaussian fields,
\begin{equation}
\begin{split}
\frac{\partial E_h[F]}{\partial\tilde\Lambda_1}
={}&\frac12E_h\Big[\sum_c\frac{\partial^2F}{\partial h_{1c}^2}-\frac1q\Big(\sum_c\frac{\partial}{\partial h_{1c}}\Big)^2F\Big],\\
\frac{\partial E_h[F]}{\partial\tilde\Lambda_{12}}
={}&E_h\Big[\sum_c\frac{\partial^2F}{\partial h_{1c}\partial h_{2c}}\\
&-\frac1q\Big(\sum_c\frac{\partial}{\partial h_{1c}}\Big)\Big(\sum_c\frac{\partial}{\partial h_{2c}}\Big)F\Big].
\end{split}
\label{eq:gaussIBP}
\end{equation}
The derivatives of $\mathcal W$ follow from $\partial\mathcal W/\partial h_{1c}=\tilde x_1w_{1c}\mathcal W$ and $\partial w_{1c}/\partial h_{1c}=w_{1c}(1-w_{1c})$ as
\begin{equation}
\begin{gathered}
\sum_c\frac{\partial^2\mathcal W}{\partial h_{1c}^2}=\tilde x_1\Big[1+(\tilde x_1-1)\sum_cw_{1c}^2\Big]\mathcal W,
\\
\Big(\sum_c\frac{\partial}{\partial h_{1c}}\Big)^2\mathcal W=\tilde x_1^2\,\mathcal W,
\\
\sum_c\frac{\partial^2\mathcal W}{\partial h_{1c}\partial h_{2c}}=\tilde x_1\tilde x_2\sum_cw_{1c}w_{2c}\,\mathcal W,
\\
\Big(\sum_c\frac{\partial}{\partial h_{1c}}\Big)\Big(\sum_c\frac{\partial}{\partial h_{2c}}\Big)\mathcal W=\tilde x_1\tilde x_2\,\mathcal W.
\end{gathered}
\label{eq:d2F}
\end{equation}
The second and fourth relations follow from $\sum_cw_{ic}=1$. Using Eqs.~\eqref{eq:gaussIBP} and \eqref{eq:d2F} in $\ln\tilde I=-\frac{q-1}{2q}(\tilde\Lambda_1\tilde x_1+\tilde\Lambda_2\tilde x_2)+\ln E_h[\mathcal W]$, we obtain
\begin{equation}
\begin{split}
\frac{\partial\ln\tilde I}{\partial\tilde\Lambda_1}
&=\frac{\tilde x_1(\tilde x_1-1)}{2}\Big[\Big\langle\sum_cw_{1c}^2\Big\rangle_{12}-\frac1q\Big],\\
\frac{\partial\ln\tilde I}{\partial\tilde\Lambda_{12}}
&=\tilde x_1\tilde x_2\Big[\Big\langle\sum_cw_{1c}w_{2c}\Big\rangle_{12}-\frac1q\Big].
\end{split}
\label{eq:dlnI}
\end{equation}
In the first relation, the derivative of the prefactor, $-\frac{(q-1)\tilde x_1}{2q}$, and the terms from the heat equation combine, and the whole becomes proportional to $\tilde x_1(\tilde x_1-1)$. There is no contribution from the prefactor for the cross covariance. Inserting these into Eq.~\eqref{eq:chain} and its counterparts, the same prefactor as in the polynomial part can be factored out, and
\begin{equation}
\begin{aligned}
\frac{\partial\Delta}{\partial\tilde q_1}
&=\frac{q-1}{2}\Kt_1^2\tilde x_1(\tilde x_1-1)\Big[\frac{q\langle\sum_cw_{1c}^2\rangle_{12}-1}{q-1}-\tilde q_1\Big],\\
\frac{\partial\Delta}{\partial s_1}
&=(q-1)\Kt_1\Kt_2\tilde x_1\tilde x_2\Big[\frac{q\langle\sum_cw_{1c}w_{2c}\rangle_{12}-1}{q-1}-s_1\Big].
\end{aligned}
\label{eq:dDelta}
\end{equation}
The same applies to $\tilde r_1$. Therefore the three stationarity conditions for the overlaps close as
\begin{equation}
\begin{gathered}
\tilde q_1=\frac{q\langle\sum_cw_{1c}^2\rangle_{12}-1}{q-1},\qquad
\tilde r_1=\frac{q\langle\sum_cw_{2c}^2\rangle_{12}-1}{q-1},\\
s_1=\frac{q\langle\sum_cw_{1c}w_{2c}\rangle_{12}-1}{q-1}.
\end{gathered}
\label{eq:crossstationary}
\end{equation}
The quantity $\frac{q\sum_cw_{1c}w_{2c}-1}{q-1}$ is the average of $\mathsf S$ when one color is drawn independently from each of the local weights $w_{1c}$ and $w_{2c}$, and corresponds to $\tanh h_1\tanh h_2$ in the Ising case. For $q=2$, these conditions coincide with $\tilde q_1=\langle\tanh^2h_1\rangle$ and $s_1=\langle\tanh h_1\tanh h_2\rangle$ of the $p$-spin model with $p=2$.

On the other hand, $\tilde x_1$ and $\tilde x_2$ enter the exponent and the prefactor of $\tilde I$ directly, not through the covariance, so that their derivatives have a different form. Using $\partial\ln E_h[\mathcal W]/\partial\tilde x_1=\langle\ln\Zone(h_1)\rangle_{12}$, the condition that the derivative of $g_{12}$ balances the subtraction terms in Eq.~\eqref{eq:Delta} is, on the side of temperature 1,
\begin{equation}
\begin{split}
-\frac{q-1}{4}&\Big(\Kt_1^2(2\tilde x_1-1)\tilde q_1^2+2\Kt_1\Kt_2\tilde x_2s_1^2\Big)
-\frac{q-1}{2}\Kt_1^2\tilde q_1\\
&+\big\langle\ln\Zone(h_1)\big\rangle_{12}
=\frac{g_1(x_1)}{x_1}.
\end{split}
\label{eq:blockstationary}
\end{equation}
The condition on the side of temperature 2 is obtained by the exchange $1\leftrightarrow2$. Only points satisfying all five conditions, i.e., the three relations in Eq.~\eqref{eq:crossstationary}, Eq.~\eqref{eq:blockstationary}, and its counterpart under $1\leftrightarrow2$, are regarded as candidates for $\Delta^*$. These are the conditions for a smooth stationary branch with $\tilde q_1,\tilde r_1>0$, $s_1^2<\tilde q_1\tilde r_1$, and block sizes in the interior, and candidates on the boundary $|\rho|=1$, where the covariance saturates, are not excluded. All 21 pairs reported lie in the interior $0<\rho<1$. Equations~\eqref{eq:gaussIBP}--\eqref{eq:dlnI} have been checked by comparison with numerical derivatives at points that are not saddle points, with agreement to six digits for $q=3$.

\subsubsection{Stationary point with $s_1=0$}
The solution with $s_1=0$ has the same replica structure as that without pairs. For $s_1=0$, $\rho=0$ and the two sets of fields are independent, and the weight $\mathcal W$ also factorizes, so that $\langle\sum_cw_{1c}w_{2c}\rangle_{12}=\sum_c\langle w_{1c}\rangle_{12}\langle w_{2c}\rangle_{12}$. The distribution of the zero-sum fields and $\Zone$ are invariant under color permutations, so that $\langle w_{ic}\rangle_{12}=\frac1q$ and the right-hand side is $\frac1q$. Hence the third relation of Eq.~\eqref{eq:crossstationary} is satisfied with $s_1=0$. Then $g_{12}$ separates into the sum of the contributions of single clusters at the two temperatures, and with $(\tilde q_1,\tilde x_1,\tilde r_1,\tilde x_2)=(q_1,x_1,r_1,x_2)$ the remaining four conditions become the equilibrium 1RSB equations at each temperature, and $\Delta=0$. However, this is a stationary point corresponding to a structure with zero overlap, and zero cost at $s_1=0$ is not evidence for the absence of chaos. The existence of this stationary point does not determine whether the whole distribution of the overlap concentrates at zero. What is needed for the interpretation as the absence of chaos is a zero-cost stationary point with nonzero overlap. The condition $s_1^*>0$ in the criterion \eqref{eq:criterionmain} concerns the branch explored, and nonzero cross overlaps in general also include branches with $s_1<0$ and color-difference vectors not proportional to $\ee d$.

\subsection{Equal-temperature limit}\label{app:h6b}

For $\Kt_1=\Kt_2$, the equilibrium values at temperature 2 are the same as those at temperature 1, $(r_1,x_2)=(q_1,x_1)$. We divide one equilibrium 1RSB cluster into two as
\begin{equation}
\tilde q_1=\tilde r_1=s_1=q_1,\qquad
\tilde x_1+\tilde x_2=x_1.
\label{eq:equalT}
\end{equation}
Then $\tilde\Lambda_1=\tilde\Lambda_2=\tilde\Lambda_{12}=\Lambda_1$ from Eq.~\eqref{eq:Lamtilde}, the covariance saturates with $\rho=1$, and $h_{1c}=h_{2c}$ from Eq.~\eqref{eq:rho}. The weight of the spin trace becomes $\Zone(h_1)^{\tilde x_1}\Zone(h_2)^{\tilde x_2}=\Zone(h_1)^{x_1}$, which is the one-temperature weight, and the prefactor of $\tilde I$ becomes $e^{-(q-1)\Kt_1^2q_1x_1/2}$, so that $\tilde I=I_1(x_1)$. Furthermore,
\begin{equation}
\tilde x_1(\tilde x_1-1)+\tilde x_2(\tilde x_2-1)+2\tilde x_1\tilde x_2=x_1(x_1-1),
\nonumber
\end{equation}
so that the polynomial part also reduces to that of the equilibrium cluster. Therefore
\begin{equation}
g_{12}=g_1(x_1),\qquad
\Delta=g_1(x_1)\Big(1-\frac{\tilde x_1+\tilde x_2}{x_1}\Big)=0
\label{eq:equalTDelta}
\end{equation}
holds algebraically.

The five stationarity conditions also reduce to the one-temperature 1RSB equations. Since $h_{1c}=h_{2c}$, we have $w_{1c}=w_{2c}$, and, writing the average with the weight $\Zone(h_1)^{x_1}$ as $\langle\cdot\rangle_{x_1}$, each of the three relations in Eq.~\eqref{eq:crossstationary} becomes
\begin{equation}
q_1=\frac{q\langle\sum_cw_c^2\rangle_{x_1}-1}{q-1}.
\nonumber
\end{equation}
This is precisely the equation for the equilibrium cluster obtained by differentiating $g_1$ in Eq.~\eqref{eq:potts-single-block} with respect to $q_1$. The left-hand side of Eq.~\eqref{eq:blockstationary} depends on $\tilde x_1$ and $\tilde x_2$ only through their sum and becomes
\begin{equation}
\begin{split}
&-\frac{q-1}{4}\Kt_1^2(2x_1-1)q_1^2-\frac{q-1}{2}\Kt_1^2q_1\\
&\quad+\big\langle\ln\Zone(h)\big\rangle_{x_1}=g_1'(x_1),
\end{split}
\nonumber
\end{equation}
so that the condition is $x_1g_1'(x_1)=g_1(x_1)$, which coincides with the one-temperature breakpoint condition $\partial(g_1/x)/\partial x=0$. The condition on the side of temperature 2 gives the same equation.

As long as $\tilde x_1+\tilde x_2=x_1$ is kept, $\Delta=0$ independently of the splitting ratio $\tilde x_1/x_1$, which is a flat direction of $\Delta$. Physically, this expresses the fact that, when the temperatures are equal, it makes no difference in what proportion the replicas of the same state are assigned to the two species. Since this zero-cost structure requires $\tilde x_1+\tilde x_2=x_1$, it cannot be reproduced even in the equal-temperature limit if $\tilde x_1$ and $\tilde x_2$ are fixed separately to the equilibrium values $x_1$ and $x_2$. This is why it is essential to treat $\tilde x_1$ and $\tilde x_2$ as variational variables.

As shown in Appendix~\ref{app:h7}, the numerical calculation reproduces this zero-cost structure with $|\Delta|\le2\times10^{-13}$. The values of $|\Delta^*|$ for the 21 pairs of distinct temperatures in Tables~\ref{tab:delta7} and \ref{tab:delta5} are larger by more than six orders of magnitude. However, the agreement at equal temperatures is a check of the factorization and normalization, and the estimate of numerical errors at distinct temperatures is described in the checks in Appendix~\ref{app:h7}.

\subsection{Results for finite $q$}\label{app:h7}

\subsubsection{Method of evaluation}
We computed $E_h[\Zone(h_1)^{\tilde x_1}\Zone(h_2)^{\tilde x_2}]$ with two-dimensional Gaussian fields $(h_{1c},h_{2c})\sim\mathcal N(0,\tilde\Lambda)$, independent and identically distributed for each color, and converted the result back by the relation to the zero-sum fields, $\ln E^{\rm iid}=\ln E^{\rm zs}+\frac{1}{2q}(\tilde x_1^2\tilde\Lambda_1+2\tilde x_1\tilde x_2\tilde\Lambda_{12}+\tilde x_2^2\tilde\Lambda_2)$. With $Z_i\equiv\Zone(h_i)$ and $a_i\equiv1-\tilde x_i\in(0,1)$, applying Eq.~\eqref{eq:laplace} to $Z_i^{\tilde x_i}=Z_i\cdot Z_i^{-a_i}$ gives
\begin{equation}
\begin{split}
E\big[Z_1^{\tilde x_1}Z_2^{\tilde x_2}\big]
={}&\frac{1}{\Gamma(a_1)\Gamma(a_2)}\int_0^\infty\!\!\int_0^\infty t_1^{a_1-1}t_2^{a_2-1}\\
&\times E\big[Z_1Z_2\,e^{-t_1Z_1-t_2Z_2}\big]\dd t_1\dd t_2.
\end{split}
\label{eq:laplacepair}
\end{equation}
Using the expectation value for a single color, $\phi_{\epsilon_1\epsilon_2}(t_1,t_2)\equiv E[e^{\epsilon_1h_1+\epsilon_2h_2}\exp(-t_1e^{h_1}-t_2e^{h_2})]$ with $\epsilon_i\in\{0,1\}$, and expanding $Z_1Z_2$ as a sum over colors, separated into $q$ terms with $c=d$ and $q(q-1)$ terms with $c\ne d$, we obtain
\begin{equation}
E\big[Z_1Z_2e^{-t_1Z_1-t_2Z_2}\big]
=q\,\phi_{11}\,\phi_{00}^{\,q-1}+q(q-1)\,\phi_{10}\,\phi_{01}\,\phi_{00}^{\,q-2},
\label{eq:pairlaplace}
\end{equation}
and the $2q$-dimensional Gaussian integral reduces to two-dimensional Gaussian integrals for a single color. The double integral over $t_1$ and $t_2$ was evaluated by Gauss--Legendre quadrature in $\ln t_i$, and $\phi$ by product Gauss--Hermite quadrature in $(z_1,z_2)$. The one-temperature equilibrium values were also obtained by the same method. For $q=7$ and $T=1.0$, $q_1=0.407859$ and $x=0.853149$, in agreement with the calculation of Appendix~\ref{app:f7}.

The stationary points were obtained as zeros of the gradient of $\Delta$ with respect to the five variables by Newton's method. The initial values were taken at the equal-temperature structure $\tilde q_1=\tilde r_1=s_1=q_1$ and $\tilde x_1=\tilde x_2=x_1/2$, and the high-overlap branch was followed by moving $T_2$ away from $T_1$ in steps of $0.01$--$0.02$ and using the previous solution as the next initial value. If the equations are solved directly from distant initial values, the solution may fall into a degenerate branch with $\Delta\to0$ as $\tilde x_2\to0$ or into another stationary point with low overlap.

The function $\Delta$ is ill-conditioned because of the flat direction connected to the splitting ratio at equal temperatures, and the block sizes are determined less accurately than the action difference. For $q=7$ and $T_1=1.00$, the eigenvalue of smallest absolute value of the Hessian of $\Delta$ with respect to the five variables at the stationary point is $1.6\times10^{-5}$, $4.0\times10^{-6}$, $1.0\times10^{-6}$, and $2.6\times10^{-7}$ for $T_1-T_2=0.02$, $0.01$, $0.005$, and $0.0025$, decreasing in proportion to $(T_1-T_2)^2$.

\subsubsection{Checks}
At equal temperatures $T_1=T_2$ with $\tilde q_1=\tilde r_1=s_1=q_1$ and $\tilde x_1+\tilde x_2=x_1$, we obtained $|\Delta|\le2\times10^{-13}$, and $|\Delta|<10^{-15}$ for $s_1=0$. The former is the result for $q=7$ and $T=1.0$ with splitting ratios $1/2$ and $0.3/0.7$. This is a check of the factorization and normalization, not an error bound at distinct temperatures. At distinct temperatures, increasing the orders of quadrature $(N_z,N_t)$ from $(56,200)$ to $(96,320)$ changes $\Delta$ at fixed variational point by less than $3\times10^{-9}$. Between the zero of the numerical gradient and the root recomputed with the analytical gradient, $\tilde x$ moves by at most $2.4\times10^{-4}$, and the latter values have been adopted in the tables.

As independent checks, we carried out the recomputation of the roots with the analytical gradient, a reevaluation with $(160,500)$, and evaluations with $\ln t\in[-45,30]$ and $N_t=600$ at representative points, and the negative sign was maintained at all 21 points. Furthermore, an implementation written separately from the equations in the main text recomputed 7 of the 21 points in Tables~\ref{tab:delta7} and \ref{tab:delta5} and the points with small temperature differences described below. The variational variables agreed within $1$ in the last digit of the tables, and $\Delta^*$ agreed to the three digits of the tables. We also confirmed numerically that $\Delta$ is unchanged and the stationarity conditions are preserved under the exchange of the temperatures $(T_1,T_2)\to(T_2,T_1)$ together with the exchange of the variational variables $(\tilde q_1,\tilde x_1)\leftrightarrow(\tilde r_1,\tilde x_2)$. These are empirical convergence checks in double precision, not rigorous error bounds.

In a check on finite systems by complete enumeration for the discrete version on a triangle graph with $N=N_b=3$ and $q=2,3,5,7$, the difference between the distributions on the two sides of Eq.~\eqref{eq:chaos-identity} was below $3\times10^{-16}$. Separately, for the replica action of the Gaussian model, we compared the coefficients of Eq.~\eqref{eq:two-temp-action} and the prefactor in Eq.~\eqref{eq:Itilde}, which comes from the last term of Eq.~\eqref{eq:Xipair}, with the direct sum over the replica spins at a site for the integer block sizes $(\tilde x_1,\tilde x_2)=(1,1)$, $(1,2)$, and $(2,2)$ and $q=2,3,5,7$. They agreed to within $2\times10^{-14}$.

\subsubsection{Results}
\begin{table*}[tb]
\caption{Stationary points of the two-temperature high-overlap branch for $q=7$. The variational variables have been obtained by recomputing the roots with the analytical gradient at $(N_z,N_t)=(96,320)$, and $\Delta^*$ by reevaluation at $(160,500)$.}
\label{tab:delta7}
\begin{ruledtabular}
\begin{tabular}{cccccccccc}
$T_1$ & $T_2$ & $r_1$ & $x_2$ & $\tilde q_1$ & $\tilde r_1$ & $s_1^*$ & $\tilde x_1$ & $\tilde x_2$ & $\Delta^*$\\
\hline
1.00 & 0.99 & 0.42372 & 0.83351 & 0.41135 & 0.42013 & 0.41555 & 0.41947 & 0.42379 & $-7.19\times10^{-7}$\\
1.00 & 0.98 & 0.43894 & 0.81534 & 0.41453 & 0.43190 & 0.42245 & 0.41236 & 0.42161 & $-2.75\times10^{-6}$\\
1.00 & 0.97 & 0.45361 & 0.79839 & 0.41740 & 0.44324 & 0.42860 & 0.40502 & 0.42014 & $-5.91\times10^{-6}$\\
1.00 & 0.96 & 0.46776 & 0.78248 & 0.41997 & 0.45420 & 0.43405 & 0.39725 & 0.41948 & $-1.00\times10^{-5}$\\
1.00 & 0.95 & 0.48146 & 0.76749 & 0.42225 & 0.46484 & 0.43881 & 0.38882 & 0.41976 & $-1.49\times10^{-5}$\\
1.00 & 0.94 & 0.49474 & 0.75328 & 0.42426 & 0.47524 & 0.44292 & 0.37949 & 0.42113 & $-2.03\times10^{-5}$\\
1.00 & 0.93 & 0.50763 & 0.73976 & 0.42602 & 0.48548 & 0.44642 & 0.36901 & 0.42371 & $-2.61\times10^{-5}$\\
1.00 & 0.92 & 0.52016 & 0.72685 & 0.42754 & 0.49565 & 0.44936 & 0.35720 & 0.42759 & $-3.20\times10^{-5}$\\
1.00 & 0.91 & 0.53234 & 0.71448 & 0.42887 & 0.50585 & 0.45183 & 0.34395 & 0.43276 & $-3.79\times10^{-5}$\\
1.00 & 0.90 & 0.54421 & 0.70260 & 0.43006 & 0.51618 & 0.45393 & 0.32938 & 0.43901 & $-4.37\times10^{-5}$\\
\hline
0.90 & 0.875 & 0.57258 & 0.67469 & 0.54929 & 0.56679 & 0.55691 & 0.33448 & 0.35375 & $-2.10\times10^{-6}$\\
0.90 & 0.85 & 0.59929 & 0.64890 & 0.55300 & 0.58779 & 0.56566 & 0.31206 & 0.36168 & $-7.27\times10^{-6}$\\
0.90 & 0.825 & 0.62449 & 0.62476 & 0.55539 & 0.60829 & 0.57067 & 0.27657 & 0.38106 & $-1.34\times10^{-5}$\\
0.90 & 0.80 & 0.64832 & 0.60196 & 0.55718 & 0.63016 & 0.57371 & 0.22649 & 0.41166 & $-1.82\times10^{-5}$\\
0.90 & 0.775 & 0.67089 & 0.58022 & 0.55918 & 0.65362 & 0.57700 & 0.17728 & 0.43874 & $-2.06\times10^{-5}$\\
0.90 & 0.75 & 0.69229 & 0.55935 & 0.56144 & 0.67720 & 0.58081 & 0.13824 & 0.45479 & $-2.06\times10^{-5}$\\
\end{tabular}
\end{ruledtabular}
\end{table*}

\begin{table*}[tb]
\caption{Stationary points of the two-temperature high-overlap branch for $q=5$. The setting of the evaluation is the same as in Table~\ref{tab:delta7}. Here $T_1=0.95$, and the equilibrium values are $q_1=0.284194$ and $x_1=0.759716$.}
\label{tab:delta5}
\begin{ruledtabular}
\begin{tabular}{ccccccccc}
$T_2$ & $r_1$ & $x_2$ & $\tilde q_1$ & $\tilde r_1$ & $s_1^*$ & $\tilde x_1$ & $\tilde x_2$ & $\Delta^*$\\
\hline
0.93 & 0.32148 & 0.72169 & 0.29118 & 0.31283 & 0.29946 & 0.33781 & 0.40226 & $-8.69\times10^{-7}$\\
0.91 & 0.35590 & 0.69025 & 0.29526 & 0.34049 & 0.30739 & 0.27319 & 0.44758 & $-2.73\times10^{-6}$\\
0.89 & 0.38813 & 0.66326 & 0.29828 & 0.37109 & 0.31263 & 0.20268 & 0.49649 & $-4.49\times10^{-6}$\\
0.87 & 0.41856 & 0.63946 & 0.30116 & 0.40264 & 0.31776 & 0.15647 & 0.52096 & $-5.76\times10^{-6}$\\
0.85 & 0.44746 & 0.61804 & 0.30382 & 0.43330 & 0.32260 & 0.12676 & 0.52972 & $-6.52\times10^{-6}$\\
\end{tabular}
\end{ruledtabular}
\end{table*}

As seen in Tables~\ref{tab:delta7} and \ref{tab:delta5}, (i) $\Delta^*$ is negative for all pairs of distinct temperatures examined; (ii) it connects continuously to zero in the equal-temperature limit; (iii) when the higher temperature $T_1$ is fixed and $T_2$ is lowered, $|\Delta^*|$ increases, but it levels off for $T_2\lesssim0.78$ for $q=7$ and $T_1=0.90$; and (iv) the block size $\tilde x_1$ on the side of temperature 1 decreases with the temperature difference, whereas $\tilde x_2$ on the side of temperature 2 increases for $q=5$ and for $q=7$ with $T_1=0.90$, and first decreases and then increases for $q=7$ with $T_1=1.00$. The correlation coefficient $\rho$ lies in the range from $0.889$ for $q=5$ at $(T_1,T_2)=(0.95,0.85)$ to $0.9996$ for $q=7$ at $(1.00,0.99)$.

When smaller temperature differences are solved for $q=7$ and $T_1=1.00$, $-\Delta^*/(T_1-T_2)^2$ approaches a constant value as $0.00719$, $0.00734$, $0.00742$, and $0.00747$ for $T_1-T_2=0.01$, $0.005$, $0.0025$, and $0.001$, so that $\Delta^*\simeq-c_\Delta(T_1-T_2)^2$ with $c_\Delta\simeq0.0075$ on this branch. Since $|\Delta^*|\simeq7.5\times10^{-9}$ is small for $T_1-T_2=0.001$, these four points were checked by recomputing the stationary points for each setting of quadrature. The difference of $\Delta^*$ between $(N_z,N_t)=(96,320)$ and $(128,400)$ is below $10^{-12}$ for all four points.

When compared at the same temperature difference $T_1-T_2$, the ratio $|\Delta^*_5|/|\Delta^*_7|$ is $0.32$ for $T_1-T_2=0.02$, $0.27$ for $0.04$, and $0.15$ for $0.10$. This is, however, a comparison with different $T_1$ for $q=5$ and $q=7$. In the $p$-spin model with $p=3$, $\Delta^*$ ranged from $-6.79\times10^{-6}$ to $-2.03\times10^{-4}$ with $s_1^*\simeq0.880$--$0.926$ \cite{Nishimori2026pspin}. The values of $|\Delta^*|$ in the present model are comparable or somewhat smaller, and $s_1^*$ is smaller in accordance with the values of $q_1$, but $\rho$ is similarly close to $1$.

\subsection{Limitations of the two-temperature calculation}\label{app:h8}

The two-temperature calculation in this Appendix has the following limitations concerning the completeness of the saddle-point search and its interpretation. What $\Delta^*<0$ excludes is only the peak associated with the type of correspondence explored by the matched-pair ansatz.
\begin{itemize}
\item[(i)] Matched pairs assume a one-to-one correspondence of states. Structures in which one state partially overlaps with several states at the other temperature, or the splitting and merging of states with the change of temperature, would require hierarchical structures between blocks outside the matched pairs. The matched-pair ansatz does not include such structures.
\item[(ii)] The block sizes themselves are varied, but the fluctuations of the block sizes around the stationary point are not integrated. These fluctuations appear in the exact analysis of the REM \cite{Derrida2021}.
\item[(iii)] As described in Appendix~\ref{app:h6}, the analytic continuation of the combinatorial factor $M(k)$ has not been justified, and $\Delta^*$ has not been identified with the large-deviation rate of the distribution $P_2$. The exchange of the order of the replica limit $n_1,n_2\to0$ and the thermodynamic limit $N\to\infty$ is also assumed. A direct derivation would require constructing a constrained two-temperature free energy with fixed cross overlap and showing a large-deviation relation of the form $P_{2,N}(\bm\zeta)\sim e^{N\Delta(\bm\zeta)}$. This remains an open problem.
\item[(iv)] Unlike constrained free energies such as those with fixed cross overlap \cite{Rizzo2001,Rizzo2003} or the Franz--Parisi potential \cite{Franz1995}, the matched structure is imposed as an ansatz.
\item[(v)] As a point specific to Potts spins, we have not examined structures in which $s_{a\alpha}(d)$ is not proportional to $\ee d$, i.e., structures outside the color-symmetric ansatz for the color difference. The branch with $s_1<0$ has not been examined either.
\item[(vi)] The search for stationary points is restricted to branches in the interior, $0<\rho<1$ and $0<\tilde x_i<1$, followed continuously from the equal-temperature structure. The limit $\tilde x_i\to0$, the boundary $|\rho|=1$ where the covariance saturates, and optimization with all color-difference components of the cross overlap varied independently remain to be examined. The existence of the followed stationary points and the sign of their action difference do not determine the weights of branches not explored.
\end{itemize}

For cross-overlap structures not explored here, the reentrance found in Sec.~\ref{sec:nearM} gives one constraint through the contrapositive of the statement of NOO. If we accept the calculation of the phase boundary in Sec.~\ref{sec:nearM} and the existence of a finite-temperature SG phase, the contrapositive implies that the overlap concentrates at zero for at least one pair of distinct temperatures in the SG phase. For that temperature pair, no structure, including hierarchical structures between blocks, can support a nonzero-overlap peak with a weight of $O(1)$. Therefore, at least for one temperature pair, this constraint guarantees that no zero-cost structure missed here carries a peak with finite weight. This is, however, the nonconstructive existence statement emphasized in Sec.~\ref{sec:chaosresult}; it does not identify the temperature pair and does not extend to all pairs of distinct temperatures.

The limited result established in this Appendix is thus as follows. For $q=5$ and $7$ at the temperature pairs examined, the most natural stationary point of matched pairs representing the absence of chaos has nonzero overlap but a negative action difference. Under the assumptions on the combinatorial factor and on the order of the limits described in (iii) above, the weight of the corresponding peak is exponentially suppressed in the thermodynamic limit. This is numerical evidence supporting the conclusion of the main text, but it is not a classification of all two-temperature replica saddle points. These reservations concern the completeness of the saddle-point search, and the claim itself that the overlap concentrates at zero for at least one pair of distinct temperatures in the SG phase follows, under the conditions described in Sec.~\ref{sec:chaosresult}, from the result on reentrance and the contrapositive of the statement of NOO, independently of the two-temperature calculation.

\section*{List of symbols}
The symbols used repeatedly in this paper are summarized below together with the places where they are defined. Latin letters are listed first and Greek letters next, each in alphabetical order, followed by the notation for averages. For the order parameters of magnetization and overlap, a symbol with an argument denotes a vector on $\mathbb Z_q$, and the same symbol without the argument denotes its scalar amplitude (this convention does not apply to distribution functions in general).
\columnendhere
\vspace{3mm}

{\small
\setlength{\tabcolsep}{3pt}
\renewcommand{\arraystretch}{1.1}

\noindent\begin{tabular}{@{}p{17mm}p{47mm}p{17mm}@{}}
\toprule
\multicolumn{3}{@{}l}{\textbf{Latin letters}}\\
\midrule
\raggedright Symbol & \raggedright Meaning and definition & \raggedright Defined in\tabularnewline
\midrule
\raggedright $A$, $B$ & \raggedright $A=\sqrt{\Lambda_0}$ and $B=\sqrt{\Lambda_1-\Lambda_0}$ (coefficients of the Gaussian variables in the local field) & \raggedright App.~\ref{app:a5}\tabularnewline
\raggedright $A_k(t)$, $B_k(t)$, $F(t)$ & \raggedright One-dimensional Gaussian integrals $E_z[u^ke^{-tu}]$ and $E_z[v^ke^{-tv}]$ in the Laplace representation, and $F=A_0B_0^{q-1}=E_z[e^{-t\Zone}]$ & \raggedright App.~\ref{app:f5}\tabularnewline
\raggedright $a$, $b$ & \raggedright Replica indices & \raggedright Eq.~\eqref{eq:Zn}\tabularnewline
\bottomrule
\end{tabular}

\columnendhere

\noindent\begin{tabular}{@{}p{17mm}p{47mm}p{17mm}@{}}
\toprule
\multicolumn{3}{@{}l}{\textbf{Latin letters (continued)}}\\
\midrule
\raggedright $C_{\rm PM}$, $C_{\rm FM}$, $C_{\rm SG}$ & \raggedright Specific heats per site of the three phases; the sign of $C_{\rm SG}-C_{\rm FM}$ at $\mathrm M$ determines whether the boundary is reentrant & \raggedright Eqs.~\eqref{eq:FTT}, \eqref{eq:CSGbound}\tabularnewline
\raggedright $C_\gamma(\Kt_1,\Kt_2)$ & \raggedright Disorder and thermal average of the color-difference overlap $D_Q$ at two temperatures (indicator of temperature chaos) & \raggedright Eq.~\eqref{eq:Cgamma}\tabularnewline
\raggedright $D_Q$, $D_m$ & \raggedright Normalized squared norms of all components of the color-difference overlap vector and of the magnetization vector, such as $\frac{q}{q-1}\sum_dQ(d)^2$, with $0\le D\le1$; indicators of temperature chaos & \raggedright Eqs.~\eqref{eq:DRchaos}, \eqref{eq:original-plane}\tabularnewline
\raggedright $d^a_{ij}$ & \raggedright $d^a_{ij}=k^a_i-k^a_j$ (color difference on a bond in replica $a$) & \raggedright Eq.~\eqref{eq:Zn}\tabularnewline
\raggedright $E_z[\,\cdot\,]$, $E_y[\,\cdot\,]$ & \raggedright Averages over the Gaussian variables $z_c$ (common to all states) and $y_c$ (different from state to state) & \raggedright Eq.~\eqref{eq:Ezy}\tabularnewline
\raggedright $E_h[\,\cdot\,]$ & \raggedright Average over the Gaussian fields with zero sum over the colors in the two-temperature calculation & \raggedright Eqs.~\eqref{eq:g1main}, \eqref{eq:g12main}\tabularnewline
\raggedright $F(T,j_0)$ & \raggedright Free-energy difference $f_{\rm FM}-f_{\rm SG}$, which vanishes on the FM--SG boundary & \raggedright Sec.~\ref{sec:curvature}\tabularnewline
\raggedright $f$ & \raggedright Free energy per site & \raggedright Eq.~\eqref{eq:general}\tabularnewline
\raggedright $G$ & \raggedright Function $G(\Kt,x,q_1)$ that remains when the factor $x-1$ is removed from the stationarity condition for $q_1$ & \raggedright Eqs.~\eqref{eq:factor}, \eqref{eq:EfactorG}\tabularnewline
\raggedright $\mathcal G$ & \raggedright Two-temperature replica action (unrelated to $G$) & \raggedright Eq.~\eqref{eq:G2Tmain}\tabularnewline
\raggedright $g(\Lambda)$ & \raggedright Function whose minimum over $\Lambda>0$ gives $\Kt_s^2$ & \raggedright Eqs.~\eqref{eq:gdef}, \eqref{eq:gmin}\tabularnewline
\raggedright $g_{12}$, $g_i(x)$ & \raggedright Actions of one matched pair and of one equilibrium cluster in the two-temperature calculation (unrelated to $g(\Lambda)$) & \raggedright Eqs.~\eqref{eq:g1main}, \eqref{eq:g12main}\tabularnewline
\raggedright $\mathcal H$, $\mathcal H^{\rm C}$ & \raggedright Hamiltonians of the Potts gauge glass and of the conventional Potts glass & \raggedright Eqs.~\eqref{eq:H}, \eqref{eq:CPGdef}\tabularnewline
\raggedright $\mathsf H_{\rm FM}$ & \raggedright Hessian of $\varphi_{\rm FM}$ with respect to $(m,Q)$ & \raggedright Eq.~\eqref{eq:CFMonshell}\tabularnewline
\raggedright $H$ & \raggedright Ferromagnetic field $H=q\Kz m$ (coefficient of $\delta_{c,0}$ in the local field) & \raggedright Eq.~\eqref{eq:Hdef}\tabularnewline
\raggedright $h_c$ & \raggedright Local field at a site & \raggedright Eq.~\eqref{eq:hc}\tabularnewline
\raggedright $J$, $J_0$ & \raggedright Standard deviation and mean of the couplings & \raggedright Eq.~\eqref{eq:gauss}\tabularnewline
\raggedright $J^{(r)}_{ij}$ & \raggedright Coupling of the $r$th component on bond $(ij)$ ($r=1,\dots,q-1$) & \raggedright Eq.~\eqref{eq:H}\tabularnewline
\bottomrule
\end{tabular}

\columnendhere

\noindent\begin{tabular}{@{}p{17mm}p{47mm}p{17mm}@{}}
\toprule
\multicolumn{3}{@{}l}{\textbf{Latin letters (continued)}}\\
\midrule
\raggedright $J_0^{\rm eff}$ & \raggedright Effective ferromagnetic coupling induced by disorder in the conventional model & \raggedright Eq.~\eqref{eq:J0eff}\tabularnewline
\raggedright $J_1$, $J_0^{\rm C}$ & \raggedright Scaled disorder parameters of the conventional Potts glass (standard deviation $J_1/\sqrt N$ and mean $J_0^{\rm C}/N$ of the couplings) & \raggedright Eq.~\eqref{eq:CPGdef}\tabularnewline
\raggedright $J_{\rm G}$ & \raggedright Strength of randomness of Goldschmidt \cite{Goldschmidt1989} ($\beta J_{\rm G}\leftrightarrow\Kt$) & \raggedright Eq.~\eqref{eq:GSrem}\tabularnewline
\raggedright $\Jt$, $\Jz$ & \raggedright Scaled quantities, $J=\Jt/\sqrt N$ and $J_0=\Jz/N$ & \raggedright Sec.~\ref{sec:gauge}\tabularnewline
\raggedright $j_0$ & \raggedright $j_0=\Kz/\Kt=\Jz/\Jt$ (temperature-independent coupling ratio) & \raggedright Eq.~\eqref{eq:j0T}\tabularnewline
\raggedright $j_0^{\rm AT}(T)$ & \raggedright Value of $j_0$ on the AT line at temperature $T$ & \raggedright Table~\ref{tab:Mcomp}\tabularnewline
\raggedright $\bar j_0$, $\bar T$ & \raggedright Coupling ratio and temperature for large $q$, $\bar j_0=\bar K_0/\bar K$ and $\bar T=1/\bar K$ & \raggedright Eq.~\eqref{eq:largeqscale}\tabularnewline
\raggedright $\Kt_1$, $\Kt_2$ & \raggedright Inverse temperatures of the two species of replicas in the two-temperature calculation (the inverse temperature of replica $A$ is written as $\Kt_A$) & \raggedright Eq.~\eqref{eq:twotempavg}\tabularnewline
\raggedright $\bar K$, $\bar K_0$ & \raggedright Scaled variables for large $q$, $\bar K=\sqrt{q/\ln q}\,\Kt$ and $\bar K_0=(q/\ln q)\Kz$ & \raggedright Eq.~\eqref{eq:largeqscale}\tabularnewline
\raggedright $\Kt$, $\Kz$ & \raggedright $\Kt=\beta\Jt/q$ and $\Kz=\beta\Jz/q$ (dimensionless inverse-temperature variables) & \raggedright Eq.~\eqref{eq:Kdef}\tabularnewline
\raggedright $\Kt_{S=0}$ & \raggedright Zero of the paramagnetic entropy, $2\sqrt{\ln q/(q-1)}$; coincides with the static transition only for $q\to\infty$ & \raggedright Eq.~\eqref{eq:sPM}\tabularnewline
\raggedright $\Kt_s$ & \raggedright Inverse temperature of the static transition and of the triple point, $\Kt_s=T_s^{-1}=T_{\rm M}^{-1}$ & \raggedright Eq.~\eqref{eq:Mfrom}\tabularnewline
\raggedright $k_i$, $\lambda_i$ & \raggedright Potts spin $k_i\in\mathbb Z_q$ and $\lambda_i=\omega^{k_i}$ & \raggedright Sec.~\ref{sec:hamiltonian}\tabularnewline
\raggedright $k$, $M(k)$ & \raggedright Number of matched pairs in the two-temperature calculation and the number of ways of choosing them & \raggedright Sec.~\ref{sec:chaosaction}\tabularnewline
\raggedright $L$ & \raggedright Effective action at a site & \raggedright Eq.~\eqref{eq:general}\tabularnewline
\raggedright $\mathcal L$ & \raggedright Local free energy. In RS, $\mathcal L(H,\Lambda)=E_z[\ln\Zone]$ is the last term of Eq.~\eqref{eq:RS}, and in 1RSB, $\mathcal L=\frac1xE_z\ln E_y[\Zone^x]$ & \raggedright Sec.~\ref{sec:Meq}; Eq.~\eqref{eq:LocalA}\tabularnewline
\raggedright $\mathcal L_{\rm NL}(\Lambda)$ & \raggedright Local free energy $\mathcal L(\Lambda,\Lambda)$ on the NL ($H=\Lambda$) & \raggedright Eq.~\eqref{eq:Lfun}\tabularnewline
\raggedright $\mathrm M$ & \raggedright Triple point (where the PM, FM, and SG phases meet); on the NL within the color-symmetric 1RSB ansatz & \raggedright Sec.~\ref{sec:identity}\tabularnewline
\raggedright $M^{(r)}_a$ & \raggedright Fourier components of the order parameter ($r$th magnetization) & \raggedright Eq.~\eqref{eq:fourierOP}\tabularnewline
\bottomrule
\end{tabular}

\columnendhere

\noindent\begin{tabular}{@{}p{17mm}p{47mm}p{17mm}@{}}
\toprule
\multicolumn{3}{@{}l}{\textbf{Latin letters (continued)}}\\
\midrule
\raggedright $m_{\rm M}$, $q_{1\rm M}$, $j_{0\rm M}$ & \raggedright Magnetization, overlap, and coupling ratio at $\mathrm M$, with $m_{\rm M}=q_{1\rm M}$ & \raggedright Eq.~\eqref{eq:Mfrom}\tabularnewline
\raggedright $m(c;k)$, $Q(d;k,\ell)$ & \raggedright Magnetization vector of a configuration and color-difference overlap vector of two configurations ($m_a(c)$ and $Q_{ab}(d)$ as functions of configurations) & \raggedright Eqs.~\eqref{eq:Qkl}, \eqref{eq:MR}\tabularnewline
\raggedright $m_a(c)$, $m$ & \raggedright One-replica order parameter (magnetization vector) $=\rho_a(c)-\frac1q$; $m\,\mathsf s(c)$ in the color-symmetric ansatz & \raggedright Eq.~\eqref{eq:rhodef}\tabularnewline
\raggedright $N$ & \raggedright Number of sites & \raggedright Sec.~\ref{sec:hamiltonian}\tabularnewline
\raggedright $N_b$ & \raggedright Number of bonds, $N(N-1)/2$ & \raggedright Sec.~\ref{sec:gauge}\tabularnewline
\raggedright $n$, $n_1$, $n_2$ & \raggedright Number of replicas; $n_1$ and $n_2$ at temperatures 1 and 2 in the two-temperature calculation & \raggedright Eq.~\eqref{eq:Zn}; Sec.~\ref{sec:chaosaction}\tabularnewline
\raggedright $P_1(0)$, $P_0(0)$ & \raggedright Probabilities that two spins coincide within a state and between states & \raggedright Eqs.~\eqref{eq:prob1}, \eqref{eq:prob2}\tabularnewline
\raggedright $\mathcal P\{J\}$ & \raggedright Distributions of disorder: $\mathcal P_0$ (zero mean), $\mathcal P^{\rm ind}_\gamma$, and $\mathcal P^{\rm corr}_{b,\gamma}$ & \raggedright Eqs.~\eqref{eq:gauss}, \eqref{eq:base-gauss}, \eqref{eq:iid}, \eqref{eq:correlated}\tabularnewline
\raggedright $P_{ab}(d)$ & \raggedright Frequency of the color difference $d$ between two replicas (distinct from the distribution $P_Q$ of the overlap vector itself); also written as $P_1(d)$ and $P_0(d)$ within a block and between blocks & \raggedright Eq.~\eqref{eq:Pdef}\tabularnewline
\raggedright $P_m$, $P_Q$ & \raggedright Distributions of the magnetization vector and of the color-difference overlap vector & \raggedright Eq.~\eqref{eq:chaos-identity}\tabularnewline
\raggedright $P_2(\bm\zeta)$, $w_{\rm pair}$ & \raggedright Two-temperature overlap distribution and the weight of its nonzero peak & \raggedright Eqs.~\eqref{eq:P2defmain}, \eqref{eq:P2ansatzmain}\tabularnewline
\raggedright $Q^{(r)}_{ab}$ & \raggedright Fourier components of the order parameter ($r$th SG order parameter) & \raggedright Eq.~\eqref{eq:fourierOP}\tabularnewline
\raggedright $Q^{rs}_{ab}$, $q_{ab}$ & \raggedright Two-replica order parameter of the conventional model and the scalar in its diagonal ansatz & \raggedright Eqs.~\eqref{eq:Qrsdef}, \eqref{eq:diagansatz}\tabularnewline
\raggedright $Q_{ab}$, $Q$ & \raggedright Overlap amplitudes in the color-symmetric ansatz ($Q$ in RS; $q_1$ and $q_0$ in 1RSB) & \raggedright Eq.~\eqref{eq:sym}\tabularnewline
\raggedright $Q_{ab}(d)$ & \raggedright Two-replica order parameter (overlap vector) $=P_{ab}(d)-\frac1q$; $Q_{ab}\mathsf s(d)$ in the color-symmetric ansatz & \raggedright Eq.~\eqref{eq:Pdef}\tabularnewline
\raggedright $q$ & \raggedright Number of Potts colors (integer $q\ge2$); unrelated to $q_0$ and $q_1$ & \raggedright Sec.~\ref{sec:hamiltonian}\tabularnewline
\raggedright $q_c$ & \raggedright Border between continuous and discontinuous transitions, $q_c=4$ & \raggedright Sec.~\ref{sec:meaning}\tabularnewline
\bottomrule
\end{tabular}

\columnendhere

\noindent\begin{tabular}{@{}p{17mm}p{47mm}p{17mm}@{}}
\toprule
\multicolumn{3}{@{}l}{\textbf{Latin letters (continued)}}\\
\midrule
\raggedright $q_1$, $q_0$ & \raggedright Overlaps within a block and between blocks ($0\le q_0\le q_1\le1$) & \raggedright Sec.~\ref{sec:1rsbsub}\tabularnewline
\raggedright $\tilde q_1$, $\tilde r_1$, $s_1$ & \raggedright Overlaps at temperatures 1 and 2 and the cross overlap inside a matched pair (same symbols as in Ref.~\cite{Nishimori2026pspin}) & \raggedright Eq.~\eqref{eq:pairansatzmain}\tabularnewline
\raggedright $\mathcal R(d_1,d_2)$ & \raggedright Replicon matrix (the Hessian is $2\theta[I-2\theta\mathcal R]$) & \raggedright Eq.~\eqref{eq:replicon}\tabularnewline
\raggedright $\mathcal R_1(d_1,d_2)$ & \raggedright Innermost 1RSB replicon matrix & \raggedright Eq.~\eqref{eq:lamG}\tabularnewline
\raggedright $r_1$, $x_2$ & \raggedright Overlap and block size of the equilibrium 1RSB solution at temperature 2 in the two-temperature calculation; $q_1$ and $x_1$ at temperature 1 & \raggedright Eq.~\eqref{eq:g1main}\tabularnewline
\raggedright $\mathsf S(d)$ & \raggedright $\mathsf S(d)=\sum_{r\ne0}\omega^{rd}=q\delta_{d,0}-1$; unnormalized function of the color difference; $\mathsf S(k_i-k_j)$ corresponds to $\sigma_i\sigma_j$ of Ising spins & \raggedright Eq.~\eqref{eq:Sdef}\tabularnewline
\raggedright $\mathsf s(d)$ & \raggedright $\mathsf S(d)/q=\delta_{d,0}-1/q$; direction vector of the color-symmetric ansatz ($\sum_d\mathsf s(d)=0$, $\sum_d\mathsf s(d)^2=\frac{q-1}{q}$); distinct from the italic $S_k$, $s_1$, and $s_{\rm FM}$ & \raggedright Eq.~\eqref{eq:edef}\tabularnewline
\raggedright $\mathsf S_{AB}$ & \raggedright $\mathsf S(k^A-k^B)/(q-1)$; normalized product of the spins of two replicas at the same site ($1$ if they coincide and $-1/(q-1)$ otherwise) & \raggedright Eq.~\eqref{eq:Sdictionary}\tabularnewline
\raggedright $S_k$ & \raggedright Power sum of the weights $\sum_cw_c^k$ (e.g., $S_2=\sum_cw_c^2$) & \raggedright Eq.~\eqref{eq:NLlocal}\tabularnewline
\raggedright $s_{a\alpha}(d)$, $r_{\alpha\beta}(d)$ & \raggedright Cross overlap and overlap within temperature 2 in the two-temperature calculation (vectors with amplitudes $s_{a\alpha}$ and $r_{\alpha\beta}$) & \raggedright Eq.~\eqref{eq:P2repmain}\tabularnewline
\raggedright $s_{\rm FM}$, $s_{\rm SG}$ & \raggedright Entropies per site of the two phases, which coincide at $\mathrm M$ & \raggedright Eq.~\eqref{eq:sM}\tabularnewline
\raggedright $T$ & \raggedright Temperature, $T=\Kt^{-1}$ & \raggedright Eq.~\eqref{eq:j0T}\tabularnewline
\raggedright $T_*$ & \raggedright Lower end of the temperature range where both the RS-FM and 1RSB-SG branches are replicon stable, $T_*=\max(T_{\rm AT},T_{\rm G})$ & \raggedright Eq.~\eqref{eq:Tstar}\tabularnewline
\raggedright $T_{\rm AT}$, $T_{\rm G}$ & \raggedright Temperature at which $\lambda_{\rm AT}$ vanishes on the FM--SG boundary, and the Gardner temperature, at which $\lambda_{\rm G}$ vanishes & \raggedright Sec.~\ref{sec:stability}\tabularnewline
\raggedright $T_{\rm M}$, $T_s$, $T_d$ & \raggedright Temperature of the triple point ($=T_s$, static transition) and of the dynamical transition & \raggedright Sec.~\ref{sec:special}; Eq.~\eqref{eq:Mfrom}\tabularnewline
\raggedright $\bar T_s$ & \raggedright Static transition temperature for large $q$, $\bar T_s=1/2$ ($T_s\simeq\frac12\sqrt{q/\ln q}$ to leading order in the original temperature) & \raggedright Eq.~\eqref{eq:sPM}\tabularnewline
\bottomrule
\end{tabular}

\columnendhere

\noindent\begin{tabular}{@{}p{17mm}p{47mm}p{17mm}@{}}
\toprule
\multicolumn{3}{@{}l}{\textbf{Latin letters (continued)}}\\
\midrule
\raggedright $t^{ab}_i$ & \raggedright $t^{ab}_i=k^a_i-k^b_i$ (color difference of two replicas) & \raggedright Eq.~\eqref{eq:ttrick}\tabularnewline
\raggedright $u_{\rm PM}$, $u_{\rm FM}$, $u_{\rm SG}$ & \raggedright Internal energies per site of the three phases, which coincide at $\mathrm M$ & \raggedright Sec.~\ref{sec:curvature}\tabularnewline
\raggedright $U$, $V$ & \raggedright Functions of the local field used for the sign of the specific-heat difference, $V=\ln\Zone-\bar h$ and $U=\sum_ch_cw_c-\bar h-\frac{q-1}{q}\Lambda_{\rm M}$ with $\bar h=\frac1q\sum_ch_c$ & \raggedright Eq.~\eqref{eq:UVdef}\tabularnewline
\raggedright $v(d)$ & \raggedright Part of the replicon eigenvector $\eta_{ab}(d)=u_{ab}v(d)$ depending on the color difference $d$; a vector in the space of $d$ on which $\mathcal R$ acts, with zero sum $\sum_dv(d)=0$ & \raggedright Eq.~\eqref{eq:vconstraint}\tabularnewline
\raggedright $W(\Lambda)$ & \raggedright Function in the equation that determines $\Lambda_{\rm M}$ & \raggedright Eq.~\eqref{eq:Weq}\tabularnewline
\raggedright $\overline{W_2}$, $\overline{W_0}$ & \raggedright $E_z\langle\sum_cw_c^2\rangle_x$ and $E_z\sum_c\langle w_c\rangle_x^2$ & \raggedright App.~\ref{app:a5}\tabularnewline
\raggedright $w_c$ & \raggedright One-site weight, $w_c=e^{h_c}/\Zone$ & \raggedright Eq.~\eqref{eq:xtilt}\tabularnewline
\raggedright $X_{ab}(d)$, $Y_a(c)$ & \raggedright One-site quantities used in the stability analysis, $X_{ab}(d)=\delta_{k^a-k^b,d}$ and $Y_a(c)=\delta_{k^a,c}$ & \raggedright Eq.~\eqref{eq:D2}\tabularnewline
\raggedright $x$, $x^*$ & \raggedright 1RSB breakpoint (block size); $x^*$ is its stationary value, with $x^*=1$ at $\mathrm M$ & \raggedright Sec.~\ref{sec:1rsbsub}; Eq.~\eqref{eq:xstar}\tabularnewline
\raggedright $\tilde x_1$, $\tilde x_2$ & \raggedright Block sizes of a matched pair (distinct from $x_1$ and $x_2$ of equilibrium clusters) & \raggedright Sec.~\ref{sec:chaosaction}\tabularnewline
\raggedright $y_c$, $z_c$ & \raggedright Independent standard normal variables; $z_c$ is common to all states, and $y_c$ differs from state to state & \raggedright Eq.~\eqref{eq:hc}\tabularnewline
\raggedright $Z$, $Z_J(\Kt)$ & \raggedright Partition function of the whole system, and the same quantity for the disorder sample $J$ as a function of $\Kt$ & \raggedright Eqs.~\eqref{eq:Zn}, \eqref{eq:twotempavg}\tabularnewline
\raggedright $\Zone$ & \raggedright $\Zone=\sum_ce^{h_c}$ (one-site partition function) & \raggedright Eq.~\eqref{eq:Hdef}\tabularnewline
\raggedright $\hat z_r$, $\bar z$ & \raggedright Fourier components and uniform component of $z_c$ ($z_r$ of NS is $\hat z_r$) & \raggedright Eq.~\eqref{eq:zhat}\tabularnewline
\bottomrule
\end{tabular}

\vspace{3mm}

\noindent\begin{tabular}{@{}p{17mm}p{47mm}p{17mm}@{}}
\toprule
\multicolumn{3}{@{}l}{\textbf{Greek letters}}\\
\midrule
\raggedright $\beta$ & \raggedright Inverse temperature & \raggedright Eq.~\eqref{eq:avdef}\tabularnewline
\raggedright $\gamma$, $b$ & \raggedright Bias and auxiliary inverse temperature of the correlated disorder distribution $\mathcal P^{\rm corr}_{b,\gamma}\{J\}$; $b=\gamma$ gives the model with independent disorder, and $\gamma$ corresponds to $j_0$ & \raggedright Eqs.~\eqref{eq:Cgamma}, \eqref{eq:correlated}\tabularnewline
\raggedright $\delta j_0$ & \raggedright Deviation of $j_0$ from $\mathrm M$, $\delta j_0\equiv j_0-j_{0\rm M}=j_0-\Kt_s$ & \raggedright Eq.~\eqref{eq:expansion}\tabularnewline
\bottomrule
\end{tabular}

\columnendhere

\noindent\begin{tabular}{@{}p{17mm}p{47mm}p{17mm}@{}}
\toprule
\multicolumn{3}{@{}l}{\textbf{Greek letters (continued)}}\\
\midrule
\raggedright $\Delta$ & \raggedright Action difference per matched pair in the two-temperature calculation; under the saddle-point interpretation of the main text and the assumption on the analytic continuation of the combinatorial factor, $-\Delta^*$ is the rate of exponential suppression of the peak of the followed branch (unrelated to $\Delta C$) & \raggedright Eq.~\eqref{eq:DeltaP}\tabularnewline
\raggedright $\Delta C$ & \raggedright Specific-heat difference $C_{\rm SG}-C_{\rm FM}$ at $\mathrm M$ (unrelated to $\Delta$) & \raggedright Eq.~\eqref{eq:Klargeq-main}\tabularnewline
\raggedright $\varepsilon_{ij}(d)$, $\varepsilon^{\rm C}(d)$ & \raggedright Local energy of bond $(ij)$ as a function of the color difference $d$; $\varepsilon^{\rm C}(d)$ for the conventional model & \raggedright Eq.~\eqref{eq:H}; Sec.~\ref{sec:convFM}\tabularnewline
\raggedright $\epsilon$ & \raggedright $\epsilon=q-4$, the expansion parameter for $q\to4^+$ (distinct from $\varepsilon_{ij}(d)$ and $\epsilon_a(c)$) & \raggedright Eq.~\eqref{eq:kappaeps-main}\tabularnewline
\raggedright $\epsilon_a(c)$, $\eta_{ab}(d)$ & \raggedright Fluctuations around the order parameters (stability analysis) & \raggedright Eq.~\eqref{eq:D3}\tabularnewline
\raggedright $\theta$ & \raggedright $\theta=q\Kt^2/2$ & \raggedright Eq.~\eqref{eq:symf}\tabularnewline
\raggedright $\Theta$ & \raggedright $\Theta=(q-1)\Kt_s^2m_{\rm M}^2$; equal to $\mathrm{Cov}(V,U)$ & \raggedright Eq.~\eqref{eq:nudef}\tabularnewline
\raggedright $\kappa$, $\bar\kappa$ & \raggedright Curvature coefficient of the FM--SG boundary at $\mathrm M$, $\delta j_0=\kappa(T-T_{\rm M})^2+o((T-T_{\rm M})^2)$; $\bar\kappa=(q/\ln q)^{3/2}\kappa$ in the variables scaled for large $q$ & \raggedright Eqs.~\eqref{eq:expansion}, \eqref{eq:Kpotts}, \eqref{eq:kappabar}\tabularnewline
\raggedright $\Lambda$, $\Lambda_1$, $\Lambda_0$, $\Lambda_{\rm M}$ & \raggedright Variances of the local field; $\Lambda=q\Kt^2Q$ in RS, and $\Lambda_1=q\Kt^2q_1$ and $\Lambda_0=q\Kt^2q_0$ in 1RSB; $\Lambda_{\rm M}$ is the value of $\Lambda$ at $\mathrm M$ & \raggedright Eqs.~\eqref{eq:hc}, \eqref{eq:Weq}\tabularnewline
\raggedright $\lambda_{\rm AT}$ & \raggedright Replicon eigenvalue; the corresponding RS replicon direction is stable for $\lambda_{\rm AT}>0$ & \raggedright Eq.~\eqref{eq:lamAT}\tabularnewline
\raggedright $\lambda_{\rm G}$ & \raggedright Innermost replicon eigenvalue, whose zero gives the Gardner temperature $T_{\rm G}$ & \raggedright Eq.~\eqref{eq:lamG}\tabularnewline
\raggedright $\lambda_{\mathsf s}$ & \raggedright Replicon eigenvalue in the direction of $\mathsf s$; at $\mathrm M$, $\lambda_{\mathsf s}(\mathrm M)=1-q\Kt_s^2\mu'(\Lambda_{\rm M})$, positive at a nondegenerate triple point & \raggedright Eqs.~\eqref{eq:lamsdef}, \eqref{eq:muprime}\tabularnewline
\raggedright $\lambda_{{\rm even}\perp}$, $\lambda_{\rm odd}$ & \raggedright Replicon eigenvalues for the even modes orthogonal to $\mathsf s$ and for the odd modes & \raggedright Sec.~\ref{sec:replicon}\tabularnewline
\raggedright $\mu(\Lambda)$ & \raggedright Known function of $\Lambda$ constructed from $E_z[w_0]$ with the local field on the NL, $(qE_z[w_0]-1)/(q-1)$; distinct from the variational variable $m$, with $m=\mu(\Lambda)$ at the stationary point; $\mu(A)=\sum_n\mu_nA^n$ in Appendix~\ref{app:eps} & \raggedright Eq.~\eqref{eq:mudef}\tabularnewline
\bottomrule
\end{tabular}

\columnendhere

\noindent\begin{tabular}{@{}p{17mm}p{47mm}p{17mm}@{}}
\toprule
\multicolumn{3}{@{}l}{\textbf{Greek letters (continued)}}\\
\midrule
\raggedright $\mu_i$, $\tilde k_i$ & \raggedright Parameters of the gauge transformation (distinct from $\mu(\Lambda)$ above), $\mu_i=\omega^{\tilde k_i}$ & \raggedright Eq.~\eqref{eq:gauge}\tabularnewline
\raggedright $\nu$ & \raggedright $\nu=\lambda_{\mathsf s}(\mathrm M)+\frac{q^2\Kt_s^2}{q-1}E_z[S_3-S_2^2]$; positive number in the specific-heat differences at $\mathrm M$ & \raggedright Eq.~\eqref{eq:nudef}\tabularnewline
\raggedright $\pi_2(d)$, $\pi_3(d_1,d_2)$ & \raggedright Local coincidence probabilities $\sum_cw_cw_{c-d}$ and $\sum_cw_cw_{c-d_1}w_{c-d_2}$; $P_1(0)=E_z\langle\pi_2(0)\rangle_x$ & \raggedright Eq.~\eqref{eq:replicon}\tabularnewline
\raggedright $\rho$ & \raggedright Correlation coefficient $s_1/\sqrt{\tilde q_1\tilde r_1}$ of the Gaussian fields in a matched pair in the two-temperature calculation & \raggedright Eq.~\eqref{eq:rhomain}\tabularnewline
\raggedright $\rho(c)$, $\rho(0)$ & \raggedright One-body density at the saddle point, $\rho(c)=E_z\langle w_c\rangle_x=\rho_a(c)$ & \raggedright Eq.~\eqref{eq:rhoiswc}\tabularnewline
\raggedright $\rho_a(c)$ & \raggedright One-body density & \raggedright Eq.~\eqref{eq:rhodef}\tabularnewline
\raggedright $\Sigma$, $\sigma$ & \raggedright Complexity (logarithmic density of the number of states), $\Sigma(x)=-x^2\partial_x\hat\varphi(x)$, with $\Sigma|_{x=1}=-\sigma$ and $\sigma=\partial_x(-\beta f_{\rm SG})|_{x=1}$ & \raggedright Eqs.~\eqref{eq:SigmaPhi}, \eqref{eq:sigma}; App.~\ref{app:a7}\tabularnewline
\raggedright $\varphi$ & \raggedright $\varphi\equiv-\beta f$; the phase is indicated by a subscript (e.g., $\varphi_{\rm FM}$), the value at the stationary point by a hat, and partial derivatives by subscripts & \raggedright Sec.~\ref{sec:identity}\tabularnewline
\raggedright $\hat\varphi_{\rm FM}$, $\hat\varphi_{\rm SG}$ & \raggedright Values of $\varphi$ at stationary points; $\hat\varphi_{\rm FM}(\Kt,j_0)$ is made stationary in $(m,Q)$, and $\hat\varphi_{\rm SG}(\Kt,x)$ only in $q_1$ & \raggedright Eqs.~\eqref{eq:hvFM}, \eqref{eq:PhiHat}\tabularnewline
\raggedright $\phi_a(c)$, $\psi_{ab}(d)$ & \raggedright Variational variables introduced by the Hubbard--Stratonovich transformation (later replaced by $m_a(c)$ and $Q_{ab}(d)$) & \raggedright Eqs.~\eqref{eq:HS1}, \eqref{eq:HS2}\tabularnewline
\raggedright $\chi$ & \raggedright Coefficient in the Hubbard--Stratonovich identity (generic symbol) & \raggedright Eq.~\eqref{eq:HS}\tabularnewline
\raggedright $\Omega(z)$ & \raggedright Local field in the Fourier representation of NS, $\Omega(z)=\Kz m+\Kt\sqrt Q\,z$ & \raggedright Eq.~\eqref{eq:hFourier}\tabularnewline
\raggedright $\omega$ & \raggedright $\omega=e^{2\pi i/q}$ & \raggedright Sec.~\ref{sec:hamiltonian}\tabularnewline
\bottomrule
\end{tabular}

\vspace{3mm}

\noindent\begin{tabular}{@{}p{17mm}p{47mm}p{17mm}@{}}
\toprule
\multicolumn{3}{@{}l}{\textbf{Averages}}\\
\midrule
\raggedright $\langle\,\cdot\,\rangle$, $\av{\,\cdot\,}$ & \raggedright Thermal average (Boltzmann average for a single sample) and disorder average; in Sec.~\ref{sec:chaosresult} and Appendix~\ref{app:chaos}, $\avb{\,\cdot\,}^{\rm ind}_\gamma$ and so on (with ``av'' omitted) & \raggedright Eq.~\eqref{eq:avdef}\tabularnewline
\raggedright $\langle\,\cdot\,\rangle_L$, $\langle\,\cdot\,\rangle_{L_0}$ & \raggedright Average over the $n$ replica spins at a site with the weight $e^L$ ($e^{L_0}$ in RS) & \raggedright App.~\ref{app:a5}; Eq.~\eqref{eq:D4}\tabularnewline
\raggedright $\langle AB\rangle_{\rm c}$ & \raggedright Connected correlation $\langle AB\rangle_{L_0}-\langle A\rangle_{L_0}\langle B\rangle_{L_0}$ & \raggedright Eq.~\eqref{eq:DP}\tabularnewline
\bottomrule
\end{tabular}

\columnendhere

\noindent\begin{tabular}{@{}p{17mm}p{47mm}p{17mm}@{}}
\toprule
\multicolumn{3}{@{}l}{\textbf{Averages (continued)}}\\
\midrule
\raggedright $\langle\,\cdot\,\rangle_x$ & \raggedright Average with the weight $\Zone^x$, $E_y[\Zone^x\,\cdot\,]/E_y[\Zone^x]$ & \raggedright Eq.~\eqref{eq:xtilt}\tabularnewline
\raggedright $\langle\,\cdot\,\rangle_{\Kt_1,\Kt_2}$ & \raggedright Thermal average over two configurations drawn independently at inverse temperatures $\Kt_1$ and $\Kt_2$ for the same disorder sample & \raggedright Eq.~\eqref{eq:twotempavg}\tabularnewline
\bottomrule
\end{tabular}

\belowtable{5.8pt}

\noindent\begin{tabular}{@{}p{17mm}p{47mm}p{17mm}@{}}
\toprule
\multicolumn{3}{@{}l}{\textbf{Averages (continued)}}\\
\midrule
\raggedright $\langle\,\cdot\,\rangle_{12}$ & \raggedright Average with the weight $\Zone(h_1)^{\tilde x_1}\Zone(h_2)^{\tilde x_2}$ in the two-temperature calculation & \raggedright Eq.~\eqref{eq:avgdef12}\tabularnewline
\raggedright $\mathrm{Var}[\,\cdot\,]$, $\mathrm{Cov}(\,\cdot\,,\,\cdot\,)$ & \raggedright Variance and covariance at $\mathrm M$ & \raggedright Sec.~\ref{sec:curvnum}\tabularnewline
\bottomrule
\end{tabular}

\belowtable{27.0pt}
}

\makeatletter\expandafter\def\csname b@apsrev42Control\endcsname{}\makeatother
\nocite{apsrev42Control}
\bibliographystyle{apsrev4-2}
\bibliography{ref}
\end{document}